\documentclass[a4paper,10pt, fleqn]{article}

\usepackage[T1]{fontenc}
\usepackage[utf8]{inputenc}

\usepackage[a4paper,tmargin=3truecm,bmargin=3truecm,hmargin=2truecm]{geometry}

\usepackage{xcolor}

\usepackage[square,numbers,sort,compress,semicolon,merge]{natbib}
\usepackage[french, english]{babel}

\usepackage[libertinus]{newtx} 
\usepackage[cal=cm, frak=euler, bb=ams]{mathalpha}

\usepackage{array,booktabs}
\usepackage{enumitem}

\usepackage[colorlinks=true, pdfstartview=FitV, linkcolor=blue, citecolor=blue, urlcolor=blue]{hyperref}
\usepackage{notoccite}
\usepackage{amsmath, mathtools, bm}
\usepackage{amsthm}
\usepackage{dsfont}

\usepackage{xifthen}

\usepackage{cancel}
\usepackage{tikz-cd}

\tikzcdset{
	arrow style=tikz,
	diagrams={
		column sep=25pt,
  		row sep=16pt,
		>={Straight Barb[scale=0.8]},
		}
}

\usepackage[shadow,backgroundcolor=red!20]{todonotes}

\newcounter{mnotecount}[section]
\renewcommand{\themnotecount}{\thesection.\arabic{mnotecount}}
\newcommand{\mnote}[1]%
{\protect{\stepcounter{mnotecount}}${}^{\text{\footnotesize$\bullet$\themnotecount}}$%
\marginpar{\raggedright\tiny$\!\!\!\!\!\!\,\bullet$\themnotecount: #1}}

\numberwithin{equation}{section}

\newcommand{\omi}[1]{\buildrel { \buildrel{#1}\over{\vee} } \over .} 
\newcommand{\bbbone}{{\text{\usefont{U}{bbold}{m}{n}\char49}}}

\newcommand{\defeq}{\vcentcolon=}
\newcommand{\rdefeq}{=\vcentcolon}

\newcommand{\vsoplus}{\boxplus}

\newcommand\dd{\text{\textup{d}}} 
\newcommand\ds{\text{\textup{s}}} 
\newcommand\cdotaction{\mathord{\cdot}} 
\newcommand\exter{{\textstyle\bigwedge}} 
\newcommand\ordwedge{\mathord{\wedge}} 
\newcommand\ad{{\textup{ad}}} 
\newcommand\sign{{\text{\textup{sign}}}}
\newcommand\inv{{\text{\textup{inv}}}} 
\newcommand\der{{\text{\textup{Der}}}} 
\newcommand\loc{{\text{\textup{loc}}}}

\newcommand\Ad{{\text{\textup{Ad}}}} 

\newcommand\lieKernel{{\text{\textup{ker}}}}
\newcommand\lieAlgd{{\text{\textup{algd}}}}
\newcommand\lieRep{{\text{\textup{rep}}}}
\newcommand\lieFun{{\text{\textup{fun}}}}
\newcommand\alg{{\text{\textup{alg}}}} 

\newcommand\locto{\rightsquigarrow} 

\newcommand{\Act}{\mathcal{S}}
\newcommand{\dvol}{\textnormal{dvol}}

\newcommand{\hodgeast}[1][]{\mathop{\star\ifthenelse{\isempty{#1}}{}{_{#1}}}}

\newcommand{\grast}{\bullet}

\newcommand{\tla}{{\lienotation{TLA}}}
\newcommand{\maxinner}{{\text{m.i.}}}
\newcommand{\inner}{{\text{\textup{inner}}}}

\newcommand{\source}{{\textup{S}}}
\newcommand{\intermediate}{{\textup{I}}}
\newcommand{\target}{{\textup{T}}}
\newcommand{\lieAlgdSrc}{\lieA_\source}
\newcommand{\lieAlgdItmd}{\lieA_\intermediate}
\newcommand{\lieAlgdTgt}{\lieA_\target}
\newcommand{\lieKerSrc}{\lieL_\source}
\newcommand{\lieKerItmd}{\lieL_\intermediate}
\newcommand{\lieKerTgt}{\lieL_\target}
\newcommand{\manMSrc}{\manM_\source}
\newcommand{\manMItmd}{\manM_\intermediate}
\newcommand{\manMTgt}{\manM_\target}
\newcommand{\ancSrc}{\rho_\source}
\newcommand{\ancItmd}{\rho_\intermediate}
\newcommand{\ancTgt}{\rho_\target}
\newcommand{\incSrc}{\iota_\source}
\newcommand{\incItmd}{\iota_\intermediate}
\newcommand{\incTgt}{\iota_\target}
\newcommand{\repSrc}{\hpsi_\source}
\newcommand{\repItmd}{\hpsi_\intermediate}
\newcommand{\repTgt}{\hpsi_\target}
\newcommand{\manESrc}{\manE_\source}
\newcommand{\manEItmd}{\manE_\intermediate}
\newcommand{\manETgt}{\manE_\target}
\newcommand{\manLSrc}{\manL_\source}
\newcommand{\manLItmd}{\manL_\intermediate}
\newcommand{\manLTgt}{\manL_\target}

\newcommand{\PhiST}{\Phi_{\source\shortDash\target}}
\newcommand{\PhiSI}{\Phi_{\source\shortDash\intermediate}}
\newcommand{\PhiIT}{\Phi_{\intermediate\shortDash\target}}
\newcommand{\mapAlgdTS}{\phi^\lieAlgd_{\target\shortDash\source}}
\newcommand{\mapAlgdTI}{\phi^\lieAlgd_{\target\shortDash\intermediate}}
\newcommand{\mapAlgdIS}{\phi^\lieAlgd_{\intermediate\shortDash\source}}

\newcommand{\mapRepST}{\phi^\lieRep_{\source\shortDash\target}}
\newcommand{\mapRepSI}{\phi^\lieRep_{\source\shortDash\intermediate}}
\newcommand{\mapRepIT}{\phi^\lieRep_{\intermediate\shortDash\target}}
\newcommand{\mapInftyST}{\phi^\infty_{\source\shortDash\target}}
\newcommand{\mapInftySI}{\phi^\infty_{\source\shortDash\intermediate}}
\newcommand{\mapInftyIT}{\phi^\infty_{\intermediate\shortDash\target}}
\newcommand{\mapKernelST}{\phi^\lieKernel_{\source\shortDash\target}}
\newcommand{\mapKernelSI}{\phi^\lieKernel_{\source\shortDash\intermediate}}
\newcommand{\mapKernelIT}{\phi^\lieKernel_{\intermediate\shortDash\target}}
\newcommand{\mapFunTS}{\phi^\lieFun_{\target\shortDash\source}}
\newcommand{\mapFunTI}{\phi^\lieFun_{\target\shortDash\intermediate}}
\newcommand{\mapFunIS}{\phi^\lieFun_{\intermediate\shortDash\source}}

\newcommand{\shortDash}{\text{-}}

\newcommand{\mcf}{\mathfrak{a}} 

\newcommand{\boldnabla}{\boldsymbol{\nabla}}

\newcommand{\algzero}{\mathsf{0}}

\newcommand\sfX{{\mathsf X}}

\newcommand\bbR{\mathbb{R}}
\newcommand\bbN{\mathbb{N}}
\newcommand\bbC{\mathbb{C}}

\newcommand\kg{\mathfrak{g}}

\newcommand\kD{\mathfrak{D}}
\newcommand\kS{\mathfrak{S}}
\newcommand\kX{\mathfrak{X}}
\newcommand\kY{\mathfrak{Y}}

\newcommand{\tg}{\widetilde{g}}
\newcommand{\tp}{\widetilde{p}}
\newcommand{\tv}{\widetilde{v}}

\newcommand{\tchi}{\widetilde{\chi}}

\newcommand{\tphi}{\widetilde{\phi}}
\newcommand{\tiota}{\widetilde{\iota}}
\newcommand{\tgamma}{\widetilde{\gamma}}
\newcommand{\trho}{\widetilde{\rho}}
\newcommand{\tpsi}{\widetilde{\psi}}

\newcommand{\raR}{{\widetilde{R}}} 

\newcommand{\tmanE}{{\widetilde{\manE}}}
\newcommand{\tmanF}{{\widetilde{\manF}}}
\newcommand{\tmanP}{{\widetilde{\manP}}}

\newcommand{\hd}{\widehat{\dd}} 
\newcommand{\hg}{{\widehat{g}}}

\newcommand{\hA}{{\widehat{A}}}

\newcommand{\hG}{{\widehat{G}}}

\newcommand{\hX}{\widehat{X}}

\newcommand{\hrho}{\widehat{\rho}}

\newcommand{\halpha}{\widehat{\alpha}}
\newcommand{\homega}{\widehat{\omega}}
\newcommand{\hgamma}{\widehat{\gamma}}

\newcommand{\hpsi}{\widehat{\psi}}
\newcommand{\hnabla}{{\widehat{\nabla}}}

\newcommand{\hOmega}{\widehat{\Omega}}

\newcommand{\hlieA}{\widehat{\lieA}}
\newcommand{\hlieL}{\widehat{\lieL}}

\newcommand{\hotimes}{\mathbin{\widehat{\otimes}}}

\newcommand{\bg}{\bar{g}}

\newcommand{\bG}{\widebar{G}}

\newcommand{\mrA}{\mathring{A}}
\newcommand{\mrF}{\mathring{F}}

\newcommand{\mromega}{\mathring{\omega}}
\newcommand{\mrOmega}{\mathring{\Omega}}

\newcommand{\mrnabla}{\mathring{\nabla}}

\newcommand{\kerisoplus}{\phi^\oplus} 

\newcommand{\kerisocup}{\phi^\sqcup} 
\newcommand{\adsqc}{\ad^\sqcup}
\newcommand{\rhosqc}{\rho^\sqcup}
\newcommand{\iotasqc}{\iota^\sqcup}
\newcommand{\gammasqc}{\gamma^\sqcup}
\newcommand{\etasqc}{\eta^\sqcup}
\newcommand{\sigmasqc}{\sigma^\sqcup}
\newcommand{\alphasqc}{\alpha^\sqcup}
\newcommand{\omegasqc}{\omega^\sqcup}
\newcommand{\homegasqc}{\homega^\sqcup}
\newcommand{\mromegasqc}{\mromega^\sqcup}
\newcommand{\hOmegasqc}{\hOmega^\sqcup}
\newcommand{\Psisqc}{\Psi^\sqcup}
\newcommand{\hpsisqc}{\hpsi^\sqcup}

\newcommand{\nablasqc}{\nabla^\sqcup}

\newcommand{\manMsqc}{\manM^\sqcup}
\newcommand{\manUsqc}{\manU^\sqcup}
\newcommand{\manLsqc}{\manL^\sqcup}
\newcommand{\manEsqc}{\manE^\sqcup}
\newcommand{\manFsqc}{\manF^\sqcup}

\newcommand{\lieAsqc}{\lieA^\sqcup}
\newcommand{\lieLsqc}{\lieL^\sqcup}

\newcommand{\asqc}{a^\sqcup}
\newcommand{\ssqc}{s^\sqcup}
\newcommand{\fsqc}{f^\sqcup}
\newcommand{\gsqc}{g^\sqcup}
\newcommand{\hsqc}{h^\sqcup}
\newcommand{\Dsqc}{D^\sqcup}
\newcommand{\Xsqc}{X^\sqcup}
\newcommand{\Ysqc}{Y^\sqcup}

\newcommand{\kXsqc}{\kX^\sqcup}
\newcommand{\kYsqc}{\kY^\sqcup}

\newcommand{\hgsqc}{\hg^\sqcup}

\newcommand{\hodgeastsqc}{\mathop{\star^\sqcup}}
\newcommand{\hodgeastrho}{\mathop{\star^\rho}}

\newcommand{\lieArho}{\lieA^\rho}
\newcommand{\lieLrho}{\lieL^\rho}
\newcommand{\adrho}{\ad^\rho}
\newcommand{\hgrho}{\hg^\rho}
\newcommand{\iotarho}{\iota^\rho}
\newcommand{\omegarho}{\omega^\rho}
\newcommand{\homegarho}{\homega^\rho}
\newcommand{\mromegarho}{\mromega^\rho}
\newcommand{\Omegarho}{\Omega^\rho}
\newcommand{\hOmegarho}{\hOmega^\rho}
\newcommand{\mrOmegarho}{\mrOmega^\rho}
\newcommand{\nablarho}{\nabla^\rho}
\newcommand{\nablanotrho}{\nabla^{0,\rho}}
\newcommand{\Psirho}{\Psi^\rho}
\newcommand{\tpsirho}{\tpsi^\rho}
\newcommand{\hpsirho}{\hpsi^\rho}
\newcommand{\gammarho}{\gamma^\rho}

\newcommand{\alpharho}{\alpha^\rho}

\newcommand{\kYrho}{\kY^\rho}

\DeclareMathOperator{\vol}{vol}
\DeclareMathOperator{\Diff}{Diff} 
\DeclareMathOperator{\Id}{Id}

\DeclareMathOperator{\im}{Im}

\DeclareMathOperator{\Hom}{\mathsf{Hom}} 
\DeclareMathOperator{\End}{End} 
\DeclareMathOperator{\GL}{GL} 

\newcommand\manifoldnotation[1]{{\mathcal{#1}}}
\newcommand\algebranotation[1]{{\mathbf{#1}}}
\newcommand\lienotation[1]{{\mathbf{\mathsf{#1}}}}
\newcommand\modulenotation[1]{{\boldsymbol{#1}}}

\newcommand\manL{{\manifoldnotation{L}}}
\newcommand\manM{{\manifoldnotation{M}}}

\newcommand\manP{{\manifoldnotation{P}}}
\newcommand\manU{{\manifoldnotation{U}}}
\newcommand\manE{{\manifoldnotation{E}}}
\newcommand\manF{{\manifoldnotation{F}}}
\newcommand\algA{{\algebranotation{A}}}
\newcommand\algB{{\algebranotation{B}}}
\newcommand\lieA{{\lienotation{A}}}

\newcommand\lieL{{\lienotation{L}}}

\newcommand\modM{{\modulenotation{M}}}
\newcommand\modN{{\modulenotation{N}}}

\newtheorem{theorem}{Theorem}[section]
\newtheorem{lemma}[theorem]{Lemma}
\newtheorem{corollary}[theorem]{Corollary}
\newtheorem{proposition}[theorem]{Proposition}
\theoremstyle{definition}
\newtheorem{definition}[theorem]{Definition}
\newtheorem{remark}[theorem]{Remark}  
\newtheorem{hypothesis}{Hypothesis}

\hypersetup{
pdfauthor={L. Portela, S. Lazzarini, T. Masson},
pdftitle={Direct sums of Lie Algebroids},
pdfsubject={},
pdfcreator={pdflatex},
pdfproducer={pdflatex},
pdfkeywords={}
}

\hypersetup{
plainpages=false,
colorlinks=true,
linkcolor=black, 
anchorcolor=black, 
citecolor=red, 
urlcolor=black, 
menucolor=black, 
filecolor=black, 
bookmarksopen=true,
bookmarksnumbered=true}

\begin{document}

\title{Direct Sums of Transitive Lie Algebroids\\ and Constructions of Gauge Field Theories}

\author{ S. Lazzarini, T. Masson, and L. Portela\\[2.5mm]
{\normalsize Centre de Physique Théorique}\\
{\normalsize Aix Marseille Univ, Université de Toulon, CNRS, CPT, Marseille, France.}%
} 

\date{December 22, 2026}

\maketitle

\bigskip

\begin{abstract}
In this paper, we introduce and study two notions of direct sums of transitive Lie algebroids and we investigate the mathematical structures on top of them required to construct gauge field theories. The first construction is defined over the disjoint union of the underlying manifolds, while the second one relies on a pull-back along the anchor maps of transitive Lie algebroids defined over the same base manifold. We study and compare the mathematical structures involved in the construction of gauge field theories in both situations, namely differential calculi, representations, metrics, Hodge star operators, connections, curvature and action.

We show that, in the case of the direct sum along the anchors, ordinary connections decompose into families of ordinary connections on the individual Lie algebroids, whereas generalized connections exhibit additional degrees of freedom relating the different summands. We investigate the contributions of these new scalar fields to the corresponding Yang--Mills--Higgs action functionals. The particular case of Atiyah Lie algebroids associated with principal fiber bundles whose structure groups are direct products of Lie groups is also investigated.
\end{abstract}



\newpage

\tableofcontents

\section{Introduction}
\label{sec introduction}

Noncommutative Geometry (NCG) provides a natural geometric setting for the formulation of gauge field theories of Yang--Mills--Higgs (YMH) type \cite{DuboKernMado90a,DuboKernMado90b,ConnLott90a}. One of its main features, shared by both the derivation-based approach \cite{DuboKernMado90a,DuboKernMado90b,CagnMassWall11a} and the spectral-triple formalism \cite{ConnLott90a,ChamConnMarc07a,ConnMarc08b}, is that Yang--Mills gauge potentials and scalar Higgs fields both emerge as components of a single noncommutative connection, so that a natural curvature-squared action functional directly yields a YMH Lagrangian with a spontaneous symmetry breaking potential.

In this context, a bottom-up approach toward Grand Unified Theories (GUTs) was recently proposed by T.~Masson and G.~Nieuviarts, first in the framework of derivation-based NCG \cite{MassNieu21a} and subsequently in the framework of spectral triples \cite{MassNieu23a} (see also \cite{Nieu22a}). Rather than postulating a large unifying gauge group at high energy and breaking it down successively, this program starts from the inductive sequence of finite-dimensional $C^\ast$-algebras defining an approximately finite-dimensional ($AF$) $C^\ast$-algebra and lifts it to a sequence of Noncommutative Gauge Field Theories (NCGFTs). This construction relied on two main steps:
\begin{enumerate}[label=\emph{(\alph*)}]
\item
\emph{Direct sums:} Since every finite-dimensional $C^\ast$-algebra is isomorphic to a finite direct sum of matrix algebras, $\algA \simeq \oplus_{k=1}^{r} M_{n_k}(\bbC)$, Masson-Nieuviarts investigated how to construct an NCGFT on a direct sum of algebras and they have shown how its geometric structures relate to those of the individual summands.
\item
\emph{$\phi$-compatibility:} Given an algebra embedding $\phi : \algA \hookrightarrow \algB$ connecting two successive steps within the inductive sequence, they imposed compatibility conditions relating the differential calculi, modules, connections, metrics, and action functionals respectively defined on $\algA$ and $\algB$. It allows to keep track of the degrees of freedom inherited from $\algA$ beside those newly generated in $\algB$ and to analyze their respective roles within the resulting Lagrangian.
\end{enumerate}

Besides the Grand Unification issue, the first step which deals with direct sums, is of immediate physical interest in the spirit of Standard-Model-like gauge theories. Indeed, when several fundamental interactions coexist on the same space-time manifold $\manM$, the gauge group takes the product form $G = G_1 \times \cdots \times G_r$, such as $U(1) \times SU(2) \times SU(3)$ in the Standard Model of Particle Physics.

\smallskip
Independently of NCG, YMH gauge field theories have also been formulated within the framework of transitive Lie algebroids \cite{LazzMass12a,FourLazzMass13a,Four13a}. In \cite{LazzMass12a}, a close correspondence was established between noncommutative connections in derivation-based NCG (for the algebra of endomorphisms of a vector bundle) and generalized connections on transitive Lie algebroids, where the Atiyah Lie algebroid of a principal fiber bundle plays a central role. Building on this correspondence, a complete differential geometric formulation of gauge field theories on a transitive Lie algebroid $\lieA$ (including metrics, Hodge star operators, integration along the algebraic kernel $\lieL$, and gauge-invariant action functionals) was developed in \cite{FourLazzMass13a,Four13a}. In this framework, relaxing the normalization condition $\omega \circ \iota = -\Id_{\lieL}$ of an ordinary connection $1$-form yields a generalized connection $\homega$, whose extra degrees of freedom are encoded in the $C^\infty(\manM)$-linear endomorphism $\tau \defeq \homega \circ \iota + \Id_{\lieL} : \lieL \to \lieL$. In the curvature-squared action, the local components of $\tau$ naturally give rise to scalar Higgs fields with covariant kinetic terms and a quartic potential. 

Whereas NCG-based constructions are typically constrained by the algebraic structure of matrix algebras to specific families of gauge groups (such as unitary, orthogonal, or symplectic groups), the Lie algebroid formulation has the advantage of allowing to choose freely any Lie group (and its Lie algebra) as the underlying gauge symmetry.

\smallskip
The general goal of our program is to transfer the two-step construction developed in NCG \cite{MassNieu21a,MassNieu23a} to the setting of transitive Lie algebroids. Our study would bring new directions in phenomenology for model building while providing a way to compare different theoretical frameworks and better understand their respective contributions. 
The present paper is devoted to the first step, namely the study of direct sums of transitive Lie algebroids and the construction of their associated gauge field theories. The second step will be addressed in a forthcoming paper. It will deal with the extension of the notion of $\phi$-compatibility within a sequence of embeddings of transitive Lie algebroids and then the comparison of gauge theories outcoming from the sequence.

\smallskip
It is worth noticing that implementing direct sums in the category of transitive Lie algebroids reveals a fundamental geometric subtlety that has no direct counterpart in the algebraically trivial product $C^\infty(\manM) \otimes \oplus_{k=1}^{r} M_{n_k}(\bbC)$ in NCG (see \cite{MassNieu21a}). Indeed, for a finite family of transitive Lie algebroids $(\lieA_k, \lieL_k, \manM_k, \rho_k, \iota_k)$ ($k = 1, \dots, r$), the Leibniz rule $[\kX, f\kY] = f[\kX, \kY] + (\rho(\kX)\cdotaction f)\kY$ tightly couples the Lie bracket to the action of functions via the anchor map. This is exemplified in the case where $\manM_1 = \cdots = \manM_r = \manM$, by considering the direct sum of the $\lieA_k$ as $C^\infty(\manM)$-modules, equipped with the componentwise Lie bracket. Hence, for $\kX=(\kX_k)_{k=1}^r$, $\kY=(\kY_k)_{k=1}^r$ and $f\in C^\infty(\manM)$, one has $[\kX, f\kY]_k = f[\kX_k, \kY_k] + (\rho_k(\kX_k)\cdotaction f)\kY_k$, where the distinct vector fields $\rho_k(\kX_k)$ act on the same function $f$, thus violating the Leibniz rule for a single Lie algebroid over $\manM$. In order to restore the Leibniz rule, two distinct notions of direct sum naturally arise:
\begin{enumerate}[label=\emph{(\roman*)}]
\item \emph{Direct sum over the disjoint union of base manifolds:} The Leibniz rule is restored by letting each anchor $\rho_k(\kX_k)$ act independently on its own algebra of functions $C^\infty(\manM_k)$, with a separate function $f_k \in C^\infty(\manM_k)$ on each summand. This defines a transitive Lie algebroid $\lieAsqc \defeq \vsoplus_{k=1}^{r} \lieA_k$ over the disjoint union $\manMsqc \defeq \sqcup_{k=1}^{r} \manM_k$ (where the base manifolds $\manM_k$ need not even coincide).

\item \emph{Direct sum along the anchors over a single base manifold:} Keeping a single base manifold $\manM$, the Leibniz rule is restored by requiring all anchor images to coincide, i.e., restricting to tuples projecting onto the same tangent vector field. This yields the pull-back (fiber product) along the anchor maps,
\begin{equation*}
  \lieArho \defeq \left\{ \kX_1 \vsoplus \cdots \vsoplus \kX_r \in \lieAsqc \;\middle|\; \rho_1(\kX_1) = \cdots = \rho_r(\kX_r) \right\},
\end{equation*}
which is a transitive Lie algebroid over $\manM$ with kernel $\lieLrho = \oplus_{k=1}^{r} \lieL_k$.
\end{enumerate}
For each of these two constructions, we carry out a systematic study of all the ingredients required to build gauge field theories: differential calculi, ordinary and generalized connections, metrics, representations, local trivializations, Hodge star operators, integration, and YMH action functionals, as in \citep{FourLazzMass13a}. While the disjoint-union construction $\lieAsqc$ decomposes every geometric structure and action functional completely into independent summands, the direct sum along the anchors $\lieArho$ is both geometrically richer and physically more relevant, as it supports multiple gauge interactions on a single space-time $\manM$ and naturally reproduces the Atiyah Lie algebroid of a principal fiber bundle with product structure group $G = G_1 \times \cdots \times G_r$. A third way to bypass the Leibniz-rule obstruction is the standard product Lie algebroid $\lieA^\times$ over the Cartesian product manifold $\manM^\times = \manM_1 \times \cdots \times \manM_r$. However, since it multiplies the dimension of the base manifold and relies on tensor products rather than direct sums of differential calculi, it is not suited to our physical and algebraic objectives, and we restrict our remarks on $\lieA^\times$ and its relation to $\lieAsqc$ and $\lieArho$ to Subsection~\ref{subsec product lie algebroid}.

\smallskip
The whole paper is organized as follows. In Section~\ref{sec notations and useful results}, we fix our notations, recall the basic definitions of transitive Lie algebroids, their representations, and their differential calculi, and establish general results on morphisms induced between differential calculi. Section~\ref{subsec formulation of gauge theories} reviews the formulation of gauge field theories on a single transitive Lie algebroid, covering ordinary and generalized connections, metrics, Hodge star operators, inner integration, and YMH actions. Section~\ref{sec direct sums lie algebroids} is devoted to the first notion of direct sum, $\lieAsqc$ over the disjoint union $\manMsqc$, and shows how all differential geometric structures and the resulting gauge action decouple along the summands. Section~\ref{sec pull-back module along the anchors} develops the second construction, the direct sum along the anchors $\lieArho$ over a single manifold $\manM$, including its differential calculus, decomposable and general connections, inner-decomposable metrics, representations, local trivializations, factorized Hodge star operators and partial inner integrations, and the full YMH action exhibiting the mixing Higgs degrees of freedom. In Section~\ref{sec atiyah lie algebroids}, we apply these results to Atiyah Lie algebroids associated with principal fiber bundles whose structure groups are direct products $G = G_1 \times \cdots \times G_r$, establishing their canonical isomorphism with $\lieArho$ and analyzing their representations. Section~\ref{sec comments constructions} briefly addresses the standard product Lie algebroid, compares the two direct-sum constructions, including summary diagrams that synthesize the maps between the differential calculi of the two approaches, discusses their relations with derivation-based NCG, and comments on the resulting gauge field theories. Finally, Appendix~\ref{subsec hodge star operators and block decomposition of the metric} collects general results on Hodge star operators for block-diagonal metrics, and Appendix~\ref{subsec local description of representations} provides the local description of representations of transitive Lie algebroids.

\smallskip
Let us add that the paper is two-fold in the sense that it combines structural developments together with explicit local field-theoretic computations.

Firstly, our approach is of mathematical interest. To the best of our knowledge, this paper contains new mathematical results: the systematic parallel analysis of both notions of direct sums of transitive Lie algebroids, the general functorial mechanism for induced maps between their differential calculi, the detailed comparison diagrams relating the differential calculi of $\lieAsqc$ and $\lieArho$, the factorized Hodge star operators and partial inner integrations on 
$\lieArho$, and the canonical decomposition of Atiyah Lie algebroids and their representations for product structure groups. A mathematically oriented reader may focus on the algebraic and differential geometric framework in Section~\ref{sec notations and useful results}, the structural subsections of Sections~\ref{sec direct sums lie algebroids} and~\ref{sec pull-back module along the anchors}, the Atiyah Lie algebroid analysis in Section~\ref{sec atiyah lie algebroids}, the structural comparisons in Section~\ref{sec comments constructions}, and Appendices~\ref{subsec hodge star operators and block decomposition of the metric} and~\ref{subsec local description of representations}. 

Secondly, it is also of physical interest. In the direct sum along the anchors $\lieArho$, although every ordinary connection still decomposes into a family of ordinary connections on the individual factors $\lieA_k$, a (non-decomposable) generalized connection $\homegarho$ involves an endomorphism $\tau$ of $\lieLrho = \oplus_{k=1}^{r} \lieL_k$ whose off-diagonal components $\tau_k^\ell : \lieL_k \to \lieL_\ell$ ($k \neq \ell$, locally represented by scalar fields $B_k^\ell$) \emph{mix the different factors of the direct sum}. We compute the exact YMH Lagrangian density for $\homegarho$ and show how these off-diagonal Higgs degrees of freedom generate new covariant kinetic terms as well as new commutator-type contributions to the scalar potential, leading to generalized conditions for vacuum configurations and spontaneous symmetry breaking.
A physics-oriented reader primarily interested in gauge theories and YMH Lagrangians may skip the more technical differential calculus proofs and concentrate on Section~\ref{subsec formulation of gauge theories}, the connections, metrics, and gauge theory subsections of Sections~\ref{sec direct sums lie algebroids} and~\ref{sec pull-back module along the anchors}, the principal bundle interpretation in Section~\ref{sec atiyah lie algebroids}, and the discussion in Section~\ref{sec comments constructions}.

\section{Notations and Useful Results}
\label{sec notations and useful results}

In this section, we recall the basic algebraic and differential geometric structures associated with transitive Lie algebroids, following \cite{LazzMass12a,FourLazzMass13a} (see also \cite{AttaFranLazzMass20a}), and we establish general results on morphisms induced between differential calculi that will be used throughout the paper.

Let us first fix our basic notations. Throughout Sections~\ref{sec notations and useful results} and~\ref{subsec formulation of gauge theories}, $\manM$ denotes a connected $m$-dimensional smooth manifold, $C^\infty(\manM)$ the associative algebra of smooth complex-valued functions on $\manM$, and $\Gamma(T\manM)$ the space of smooth complexified vector fields on $\manM$, equipped with its standard $C^\infty(\manM)$-module structure and Lie bracket. All Lie algebroids, kernels, and Lie algebras considered below are understood as complexifications of underlying real structures, and metrics on them are $\bbC$-bilinear extensions of real symmetric bilinear forms (non-degenerate when specified) on the underlying real bundles (orientability always referring to these real bundles).

\subsection{Transitive Lie algebroids}
\label{subsec transitive lie algebroids}

As in \cite{LazzMass12a,FourLazzMass13a}, we use an algebraic characterization of Lie algebroids well adapted to gauge field theories.

\begin{definition}
\label{def lie algebroid algebraic}
A Lie algebroid $\lieA$ over $\manM$ is a finite projective module over $C^\infty(\manM)$ equipped with a Lie bracket $[-,-]$ and a $C^\infty(\manM)$-linear Lie morphism, the anchor, $\rho : \lieA \to \Gamma(T\manM)$ such that $[\kX, f \kY] = f [\kX, \kY] + (\rho(\kX)\cdotaction f) \kY$ for any $\kX, \kY \in \lieA$ and $f \in C^\infty(\manM)$.
\end{definition}

\begin{definition}
\label{def transitive lie algebroid algebraic}
A Lie algebroid $\lieA \xrightarrow{\rho} \Gamma(T\manM)$ is transitive if $\rho$ is surjective.
\end{definition}

For a transitive Lie algebroid, the kernel $\lieL = \ker \rho$ is a Lie algebroid (with null anchor) on $\manM$, and there is a locally trivial vector bundle in Lie algebras $\manL$ such that $\lieL = \Gamma(\manL)$. Since $\manM$ is connected, we denote by $\kg$ the Lie algebra which is the typical fiber of $\manL$ (on a disconnected manifold, the typical fiber is constant on each connected component).

Such a Lie algebroid defines a short exact sequence of Lie algebras and $C^\infty(\manM)$-modules
\begin{equation}
\label{eq sec transitive lie algebroid}
\begin{tikzcd}
\algzero \arrow[r]
& \lieL \arrow[r, "\iota"]
& \lieA \arrow[r, "\rho"]
& \Gamma(T\manM) \arrow[r]
& \algzero
\end{tikzcd}
\end{equation}

The kernel $\lieL$ will often be referred to as the “inner” part of $\lieA$, and structures defined on $\lieL$ as “inner” objects. This terminology is inspired by the physical applications we have in mind, where $\Gamma(T\manM)$ will refer to (infinitesimal) symmetries on space-time (“outer” symmetries) and $\lieL$ to (infinitesimal) inner symmetries \textsl{i.e.} infinitesimal gauge symmetries.

Let us use the compact notation $(\lieA, \manM, \rho)$, or $(\lieA, \manM)$ when $\rho$ is clearly defined, for a Lie algebroid $\rho : \lieA \to \Gamma(T\manM)$. For a transitive Lie algebroid, we will use the notations  $(\lieA, \lieL, \manM, \rho, \iota)$, or $(\lieA, \lieL, \manM)$, or even $(\lieA, \lieL)$, according to the context.

\bigskip
It will be convenient to use local descriptions of a transitive Lie algebroid $\lieA$ in terms of trivial Lie algebroids. A trivial Lie algebroid over $\manM$ is constructed using a Lie algebra $\kg$ and is defined as the space $\tla(\manM, \kg) \defeq \Gamma(T\manM \oplus (\manM \times \kg))$. Any $\kX \in \tla(\manM, \kg)$ can be written in a unique way as $\kX = X \oplus \gamma$ with $X \in \Gamma(T\manM)$ and $\gamma : \manM \to \kg$. The anchor is $\rho(X \oplus \gamma) = X$ and the Lie bracket is 
\begin{equation} \label{eq:LBTLA}
[X \oplus \gamma, Y \oplus \eta] = [X,Y] \oplus (X \cdotaction \eta - Y \cdotaction \gamma + [\gamma,\eta])
\end{equation}
with obvious notations. The kernel of $\tla(\manM, \kg)$ is $\lieL = \Gamma(\manM \times \kg) \simeq C^\infty(\manM) \otimes \kg$.

A local trivial description of $\lieA$ over an open subset $\manU \subset \manM$ consists in identifying $\lieA_\manU$ with a trivial Lie algebroid $\tla(\manU, \kg)$, where $\lieA_\manU \defeq C^\infty(\manU) \otimes_{C^\infty(\manM)} \lieA$ is the restriction of $\lieA$ to $\manU$. Such a local trivial description is given by a triple $(\manU, \Psi, \nabla^0)$ where $\Psi : \Gamma(\manU \times \kg) \xrightarrow{\simeq} \lieL_\manU$ is an isomorphism of Lie algebras and $C^\infty(\manU)$-modules and $\nabla^0 :  \Gamma(T\manU) \rightarrow \lieA_\manU$ is an injective morphism of Lie algebras and $C^\infty(\manU)$-modules compatible with the anchor.\footnote{That is, $\nabla^0$ satisfies $[\nabla^0_X, \nabla^0_Y] = \nabla^0_{[X,Y]}$, $\nabla^0_{fX} = f \nabla^0_X$ and $\rho(\nabla^0_X) = X$ for any $X, Y \in \Gamma(T\manU)$ and $f \in C^\infty(\manU)$.} $\Psi$ and $\nabla^0$ are subjected to the compatibility condition $[\nabla^0_X, \iota \circ \Psi(\gamma) ] = \iota \circ \Psi(X \cdotaction \gamma)$ for any $X \in \Gamma(T\manU)$ and any $\gamma \in \Gamma(\manU \times \kg)$.  Such a triple defines then an isomorphism of Lie algebroids $S : \tla(\manU, \kg) \xrightarrow{\simeq} \lieA_\manU$ given by $S(X \oplus \gamma) = \nabla^0_X + \iota \circ \Psi(\gamma)$. In other words, $\Psi$ takes care of the kernel of $\lieA_\manU$ while $\nabla^0_X$ lifts $\Gamma(T\manU)$ into $\lieA_\manU$. We will use the notation $\kX \locto X \oplus \gamma$ to denote the trivialization of $\kX \in \lieA$ with $X \in \Gamma(T\manU)$ and $\gamma \in \Gamma(\manU \times \kg)$.

A Lie algebroid atlas for $\lieA$ is a family of triples $\{(\manU_i, \Psi_i, \nabla^{0,i})\}_{i \in I}$ such that $\bigcup_{i \in I} \manU_i = \manM$ and each triple $(\manU_i, \Psi_i, \nabla^{0,i})$ is a local trivialization of $\lieA$.

\subsection{Representation and Matter}
\label{subsec representation and matter}

Let $\manE$ be a vector bundle over the manifold $\manM$. Denote by $\algA(\manE) \defeq \Gamma(\End(\manE)) = \Hom_{C^\infty(\manM)}( \Gamma(\manE), \Gamma(\manE))$ the associative algebra of smooth sections of the fiber bundle of endomorphisms $\End(\manE)$ of $\manE$. Consider the space of first-order differential operators on $\manE$:
\begin{multline*}
\Diff^1(\manE) \defeq \{
D : \Gamma(\manE) \to \Gamma(\manE) \mid
D \text{ linear map such that }
\\
\forall f, g \in C^\infty(\manM), s \in \Gamma(\manE), D(f g s) - f D(g s) = g ( D(f s) - f D(s))
\}
\end{multline*}
Notice that $\Gamma(\End(\manE)) \subset \Diff^1(\manE)$. Then define the symbol map $\sigma_\manE : \Diff^1(\manE) \to \Hom_{C^\infty(\manM)} ( \Gamma(T^\ast \manM), \Gamma(\End(\manE)) )$ as
\begin{align*}
\sigma_\manE (D) (f \dd g) (s) &\defeq
f (D(gs) - g D(s)) = f [D, g] s
\quad\text{ for any $f, g \in C^\infty(\manM)$ and $s \in \Gamma(\manE)$}
\end{align*}
Notice that $\Hom_{C^\infty(\manM)} ( \Gamma(T^\ast \manM), \Gamma(\End(\manE)) ) \simeq \Gamma( T \manM \otimes \End(\manE))$, so that (for $\operatorname{rank}(\manE) \geq 1$) $\Gamma(T \manM) \simeq \Gamma( T \manM \otimes \bbC \Id_\manE )$ is naturally included in $\Hom_{C^\infty(\manM)} ( \Gamma(T^\ast \manM), \Gamma(\End(\manE)) )$. We define the space of first-order differential operators on $\manE$ with scalar symbols as the inverse image
\begin{align*}
\kD(\manE) \defeq \sigma_\manE^{-1} ( \Gamma(T \manM) ).
\end{align*}
Then 
\begin{equation*}
\begin{tikzcd}
\algzero \arrow[r]
& \algA(\manE) \arrow[r, "\iota_\manE"]
& \kD(\manE) \arrow[r, "\sigma_\manE"]
& \Gamma(T\manM) \arrow[r]
& \algzero
\end{tikzcd}
\end{equation*}
is the transitive Lie algebroid of derivations of $\manE$. Here $\iota_\manE$ is the natural identification of $\algA(\manE)$ with $\sigma_\manE^{-1} ( \{ 0 \} )$.

A representation of a transitive Lie algebroid $\lieA \xrightarrow{\rho} \Gamma(T\manM)$ on a vector bundle $\manE \rightarrow \manM$ is a morphism of transitive Lie algebroids $\psi \defeq (\hpsi, \tpsi) : (\lieA, \lieL, \manM, \rho, \iota) \to (\kD(\manE), \algA(\manE), \manM, \sigma_\manE, \iota_\manE)$, where $\hpsi : \lieA \rightarrow \kD(\manE)$ is a morphism of Lie algebroids and $\tpsi : \lieL \rightarrow \algA(\manE)$ a $C^\infty(\manM)$-linear morphism of Lie algebras (see \cite{Mack05a} and also \cite{LazzMass12a} for current notations) such that the following diagram is commutative.
\begin{equation}
\label{eq diagram representation}
\begin{tikzcd}
\algzero \arrow[r]
& \lieL \arrow[r, "\iota"] \arrow[d, "\tpsi"]
& \lieA \arrow[r, "\rho"] \arrow[d, "\hpsi"]
& \Gamma(T\manM) \arrow[r] \arrow[d, equal]
& \algzero
\\
\algzero \arrow[r]
& \algA(\manE) \arrow[r, "\iota_\manE"]
& \kD(\manE) \arrow[r, "\sigma_\manE"]
& \Gamma(T\manM) \arrow[r]
& \algzero
\end{tikzcd}
\end{equation}

Let us briefly summarize the local structure of a representation $\psi = (\hpsi, \tpsi)$ of $\lieA$ on a vector bundle $\manE \to \manM$ of rank $n$ (with typical fiber $\bbC^n$). We refer to Appendix~\ref{subsec local description of representations} for full details. Given a local trivialization $(\manU, \Psi, \nabla^0)$ of $\lieA$, the map $X \mapsto \hpsi(\nabla^0_X)$ defines a flat connection on $\manE_\manU$. Let us restrict to a connected and simply connected open subset $\manU$. Then one can choose an adapted local trivialization $\Psi_\manE : \Gamma(\manU \times \bbC^n) \xrightarrow{\simeq} \Gamma(\manE)_\manU$ in which this flat connection is trivial. In the resulting common trivialization $(\manU, \Psi, \nabla^0, \Psi_\manE)$, the local expression of $\psi$ takes the form
\begin{equation*}
    \hpsi(\kX)\sigma
    = \Psi_\manE\big(X \cdotaction s + \lambda(a)s\big)
    \locto X \cdotaction s + \lambda(a)s
\end{equation*}
for any $\kX = \nabla^0_X + \iota \circ \Psi(a) \locto X \oplus a$ and $\sigma = \Psi_\manE(s)$, where $\lambda : \kg \to M_n(\bbC)$ is an ordinary (point-independent) Lie algebra representation of $\kg$ on $\bbC^n$. This coincides with the natural representation of the trivial Lie algebroid $\tla(\manU, \kg)$ associated with $\lambda$ (see \cite[Section~4.1]{LazzMass12a}), and an adapted atlas of such common trivializations reconstructs $\psi$ globally.

\smallskip
From a physical point of view, representations of transitive Lie algebroids provide the natural framework for describing matter fields and their coupling to gauge fields. Sections $\sigma \in \Gamma(\manE)$ represent matter fields, while the kernel morphism $\tpsi : \lieL \to \algA(\manE)$ encodes the infinitesimal action of inner (gauge) symmetries on them. In an adapted local trivialization as above, matter fields appear as $\bbC^n$-valued multiplets transforming under the representation $\lambda$ of $\kg$. Given an ordinary connection $\nabla : \Gamma(T\manM) \to \lieA$ on $\lieA$ (see Section~\ref{subsec formulation of gauge theories}), the representation $\hpsi$ induces a covariant derivative on $\manE$ defined by $\nabla^\manE_X \sigma \defeq \hpsi(\nabla_X)\sigma$, which reproduces the standard minimal coupling prescription of gauge field theories (and extends directly to generalized connections in Section~\ref{subsec formulation of gauge theories} to include couplings to scalar Higgs fields).

\subsection{Differential Calculus}
\label{subsec differential calculus}

Given a representation $\psi = (\hpsi, \tpsi)$ of $\lieA$ on $\manE$, one can introduce a differential calculus of “forms on $\lieA$ with values in $\manE$” in the following generic way \cite{Mack05a, LazzMass12a}. Denote by $\Gamma(\manE)$ the space of smooth sections of $\manE$.

\begin{definition}
For any $p \in \bbN$, let $\Omega^p(\lieA, \manE)$ be the linear space of $C^\infty(\manM)$-multilinear antisymmetric maps from $\lieA^p$ to $\Gamma(\manE)$. For $p=0$ one defines $\Omega^0(\lieA, \manE) = \Gamma(\manE)$. The graded space $\Omega^\grast(\lieA, \manE) = \bigoplus_{p \geq 0} \Omega^p(\lieA, \manE)$ is equipped with the natural differential $\hd_\manE : \Omega^p(\lieA, \manE) \rightarrow \Omega^{p+1}(\lieA, \manE)$ defined on any $\omega \in \Omega^p(\lieA, \manE)$ by the Koszul formula
\begin{multline*}
(\hd_\manE \omega)(\kX_1, \dots, \kX_{p+1}) = \sum_{i=1}^{p+1} (-1)^{i+1} \hpsi(\kX_i)\cdotaction\omega(\kX_1, \dots \omi{i} \dots, \kX_{p+1})\\
+ \sum_{1 \leq i < j \leq p+1} (-1)^{i+j} \omega([\kX_i, \kX_j], \kX_1, \dots \omi{i} \dots \omi{j} \dots, \kX_{p+1})
\end{multline*}
where $\omi{i}$ means omission of the $i$th argument.
\end{definition}

In this definition, $\hpsi(\kX)\cdotaction s$ is the action of the first-order differential operator $\hpsi(\kX)$ on a section $s \in \Gamma(\manE)$. Because $\hpsi$ is a morphism of Lie algebras, one has $\hd_\manE^2 = 0$.

In the following, we are interested in three particular differential calculi constructed for three specific representations of $\lieA$, more precisely $\manE = \manM \times \bbC$, $\manE = \manL$ and $\manE$ a vector bundle which supports a representation $\psi$ of $\lieA$.

For $\manE = \manM \times \bbC$, one has $\algA(\manE) \simeq C^\infty(\manM)$ and $\kD(\manE) \simeq \Gamma(T\manM) \oplus C^\infty(\manM)$, which contains $\Gamma(T\manM)$ as the Lie subalgebroid of derivations (operators annihilating constants). The natural representation we consider is given by the anchor map $\hpsi = \rho : \lieA \to \Gamma(T\manM) \hookrightarrow \kD(\manM \times \bbC)$ with $\tpsi = 0$.

\begin{definition}
\label{def forms values functions}
$(\Omega^\grast(\lieA), \hd_\lieA)$ is the graded-commutative associative differential algebra of forms on $\lieA$ with values in $C^\infty(\manM) = \Gamma(\manM \times \bbC)$ associated to the previous representation.
\end{definition}

The anchor induces the map $\rho^\ast : \Omega^\grast(\manM) \to \Omega^\grast(\lieA)$. Especially, for $\rho^\ast : \Omega^p(\manM) \to \Omega^p(\lieA)$ one has 
\begin{equation}
\label{eq def anchor induces map}
(\rho^\ast \omega)(\kX_1, \dots, \kX_p) \defeq \omega(\rho(\kX_1), \dots, \rho(\kX_p))
\end{equation}
for any $p \geq 0$, any $\omega \in \Omega^p(\manM)$, and any $\kX_1, \dots, \kX_p \in \lieA$. $\rho^\ast$ is a morphism of graded-commutative associative differential algebras.

This space of forms is the one usually considered in the theory of Lie algebroids \cite{AriaCrai11a, Crai03a, CraiFern06a, CraiFern09a, Fern03a,Mack05a}. It has been also used to define cohomologies on Lie algebroids. We will not enter into this subject here, and we refer to the aforementioned references for details.

Let $\manE = \manL$ be the vector bundle for which $\lieL = \Gamma(\manL)$. There is a natural representation of $\lieA$ on $\manL$, called the adjoint representation. It is defined as follows. For any $\kX \in \lieA$ and any $\gamma \in \lieL$, let $\ad_\kX(\gamma) = [\kX, \gamma]$ be the unique element in $\lieL$ such that $\iota([\kX, \gamma]) = [\kX, \iota(\gamma)]$, see \cite{Mack05a, LazzMass12a} for instance. Then $\kX \mapsto \ad_\kX$ is a representation of $\lieA$ on $\manL$, called the \emph{adjoint} representation.

\begin{definition}
\label{def forms values kernel}
$(\Omega^\grast(\lieA, \lieL), \hd)$ is the graded differential Lie algebra of forms on $\lieA$ with values in the kernel $\lieL$ associated to the adjoint representation.
\end{definition}

It is easy to check that this differential space is naturally a graded differential module on the graded commutative differential algebra $\Omega^\grast(\lieA)$.

Let $\manE$ be a vector bundle which supports a representation $\psi$ of $\lieA$. Then there is a natural induced representation $\Psi$ of $\lieA$ on the vector bundle $\End(\manE)$ defined by $\Psi(\kX) \cdotaction a = [\hpsi(\kX), a]$ for any $\kX \in \lieA$ and any $a \in \algA(\manE) = \Gamma(\End(\manE))$.

\begin{definition}
\label{def forms values kernel representation}
$(\Omega^\grast(\lieA, \algA(\manE)), \hd_{\algA(\manE)})$ is a graded differential algebra of forms on $\lieA$ with values in the associative algebra $\algA(\manE)$ for the previously defined representation.
\end{definition}

Notice that $(\Omega^\grast(\lieA, \manE), \hd_\manE)$ is a graded differential module on $(\Omega^\grast(\lieA), \hd_\lieA)$ and $(\Omega^\grast(\lieA, \algA(\manE)), \hd_{\algA(\manE)})$. To be explicit, for $\alpha \in \Omega^p(\lieA)$ and $\omega \in \Omega^q(\lieA, \manE)$, and any $\kX_1, \dots, \kX_{p+q} \in \lieA$, one has
\begin{align*}
(\alpha \omega)(\kX_1, \dots, \kX_{p+q})
&= \frac{1}{p! q!} \sum_{\sigma \in \kS_{p+q}} \sign(\sigma)\, \alpha( \kX_{\sigma(1)}, \dots, \kX_{\sigma(p)} ) \omega( \kX_{\sigma(p+1)}, \dots, \kX_{\sigma(p+q)} )
\end{align*}
where $\kS_{p+q}$ is the permutation group of $p+q$ elements. A similar relation holds for $\alpha \in \Omega^p(\lieA, \algA(\manE))$.

\smallskip
All these differential calculi support a Cartan operation of $\lieL$, where the inner product $i_{\gamma}$, for any $\gamma \in \lieL$, is the natural inner product $i_{\iota(\gamma)}$.

\bigskip
Using a local trivial description $(\manU, \Psi, \nabla^0)$ of $\lieA$, one can trivialize these differential calculi as follows. The graded commutative differential algebra $(\Omega^\grast(\lieA), \hd_\lieA)$ identifies locally with the total complex of the bigraded commutative algebra\footnote{In this paper, all the tensor products of graded vector spaces are anticommutative tensor products (also called skew tensor products) \cite{Greu78a}.} $\Omega^\grast_\tla(\manU) \defeq \Omega^\grast(\manU) \otimes \exter^\grast \kg^\ast$ equipped with the two differential operators
\begin{align*}
\dd : \Omega^\grast(\manU) \otimes \exter^\grast \kg^\ast &\rightarrow \Omega^{\grast+1}(\manU) \otimes \exter^\grast \kg^\ast\\
\ds : \Omega^\grast(\manU) \otimes \exter^\grast \kg^\ast &\rightarrow \Omega^\grast(\manU) \otimes \exter^{\grast+1} \kg^\ast
\end{align*}
where $\dd$ is the de~Rham differential on $\Omega^\grast(\manU)$ and $\ds$ is the Chevalley-Eilenberg differential on $\exter^\grast \kg^\ast$. Locally, one has $\hd_\lieA = \dd + \ds$.

In the same way, the graded differential Lie algebra $(\Omega^\grast(\lieA, \lieL), \hd)$ identifies locally with the total complex of the bigraded Lie algebra $\Omega^\grast_\tla(\manU, \kg) \defeq \Omega^\grast(\manU) \otimes \exter^\grast \kg^\ast \otimes \kg$ equipped with the differential $\dd$ as before and the Chevalley-Eilenberg  differential $\ds'$ on $\exter^\grast \kg^\ast \otimes \kg$ for the adjoint representation of $\kg$ on itself. Locally, one has $\hd = \dd + \ds'$. It is convenient to use the compact notation $(\Omega^\grast_\tla(\manU,\kg), \hd_\tla)$ for this graded differential Lie algebra.

We refer to \cite[Sect.~1.2]{FourLazzMass13a} for further details, in particular concerning the gluing relations between local trivializations of forms.

\smallskip
In the following, we will denote by $\{ E_a \}_{1 \leq a \leq n}$ a fixed basis for $\kg$ and by $\{ \theta^a \}_{1 \leq a \leq n}$ the dual basis for $\kg^\ast$. Denote by $\theta = \theta^a \otimes E_a \in \kg^\ast \otimes \kg$ the Maurer--Cartan $1$-form.

\subsection{Hypotheses and Induced Maps between Differential Calculi}
\label{subsec hypotheses and induced maps differential calculi}

It will be convenient for further developments to get at hand some general results connecting differential calculi on different Lie algebroids. These results will be introduced step-by-step according to the kind of relations they describe.

Let $(\lieAlgdSrc, \lieKerSrc, \manMSrc, \ancSrc, \incSrc)$ and $(\lieAlgdTgt, \lieKerTgt, \manMTgt, \ancTgt, \incTgt)$ be two transitive Lie algebroids (“$\source$” for source and “$\target$” for target) with $\lieKerSrc = \Gamma(\manLSrc)$ and $\lieKerTgt = \Gamma(\manLTgt)$, and let $\repSrc : \lieAlgdSrc \rightarrow \kD(\manESrc)$ and $\repTgt : \lieAlgdTgt \rightarrow \kD(\manETgt)$ be two representations of $\lieAlgdSrc$ and $\lieAlgdTgt$. 

Two situations will be important. Firstly, for $\manESrc = \manMSrc \times \bbC$ one has $\Gamma(\manESrc) = C^\infty(\manMSrc)$ and the representation is the anchor $\ancSrc$ of $\lieAlgdSrc$: $\repSrc(\kX) \cdotaction f = \ancSrc(\kX) \cdotaction f$ for any $f \in  C^\infty(\manMSrc)$ and $\kX \in \lieAlgdSrc$. Similarly, for $\manETgt = \manMTgt \times \bbC$ one has $\Gamma(\manETgt) = C^\infty(\manMTgt)$ and the representation is the anchor $\ancTgt$ of $\lieAlgdTgt$. Secondly, for $\manESrc = \manLSrc$ one has $\Gamma(\manESrc) = \Gamma(\manLSrc) = \lieKerSrc$ and the representation is $\repSrc(\kX) = \ad_\kX$. In the same way, for $\manETgt = \manLTgt$ one has $\Gamma(\manETgt) = \Gamma(\manLTgt) = \lieKerTgt$ and the representation is $\repTgt(\kY) = \ad_\kY$.

\begin{hypothesis}\label{hyp diff calculi 1}
There is a linear map $\mapAlgdTS : \lieAlgdTgt \to \lieAlgdSrc$, a linear map $\mapRepST : \Gamma(\manESrc) \to \Gamma(\manETgt)$, and a morphism of associative algebras $\mapFunTS : C^\infty(\manMTgt) \to C^\infty(\manMSrc)$ such that $\mapAlgdTS(g \kY) = \mapFunTS(g) \mapAlgdTS(\kY)$ and $\mapRepST( \mapFunTS(g) s ) = g \mapRepST(s)$ for any $g  \in C^\infty(\manMTgt)$, $\kY \in \lieAlgdTgt$ and $s \in \Gamma(\manESrc)$.

For $\manESrc = \manMSrc \times \bbC$ and $\manETgt = \manMTgt \times \bbC$, denote by $\mapInftyST : C^\infty(\manMSrc) \to C^\infty(\manMTgt)$ the corresponding map $\mapRepST$, with $\mapInftyST( \mapFunTS(g) f ) = g \mapInftyST(f)$.

For $\manESrc = \manLSrc$ and $\manETgt = \manLTgt$, denote by $\mapKernelST : \lieKerSrc \to \lieKerTgt$ the corresponding map $\mapRepST$, with $\mapKernelST( \mapFunTS(g) \gamma ) = g \mapKernelST(\gamma)$.
\end{hypothesis}

\begin{lemma}\label{lemma Phi map}
Suppose Hyp.~\ref{hyp diff calculi 1} holds. Then there is a well-defined morphism of graded vector spaces $\PhiST : \Omega^\grast(\lieAlgdSrc, \manESrc) \to \Omega^\grast(\lieAlgdTgt, \manETgt)$ given by
\begin{equation}
\label{eq def Phi}
\PhiST(\omega)(\kY_1, \dots, \kY_p) \defeq \mapRepST \circ \omega( \mapAlgdTS(\kY_1), \dots, \mapAlgdTS(\kY_p))
\end{equation}
for any $p \geq 0$, any $\omega \in \Omega^p(\lieAlgdSrc, \manESrc)$, and any $\kY_1, \dots, \kY_p \in \lieAlgdTgt$.

For $\manESrc = \manMSrc \times \bbC$ and $\manETgt = \manMTgt \times \bbC$, denote by $\PhiST^\infty : \Omega^\grast(\lieAlgdSrc) \to \Omega^\grast(\lieAlgdTgt)$ this morphism. 

For $\manESrc = \manLSrc$ and $\manETgt = \manLTgt$, denote by $\PhiST^\lieKernel : \Omega^\grast(\lieAlgdSrc, \lieKerSrc) \to \Omega^\grast(\lieAlgdTgt, \lieKerTgt)$  this morphism.
\end{lemma}

\begin{proof}
It is sufficient to prove that $\PhiST(\omega)$ is $C^\infty(\manMTgt)$-multilinear. For $g \in C^\infty(\manMTgt)$ and any $\kY_1, \dots, \kY_p \in \lieAlgdTgt$, one has 
\begin{align*}
\PhiST(\omega)(g \kY_1, \dots, \kY_p) 
&= \mapRepST \circ \omega( \mapAlgdTS(g \kY_1), \dots, \mapAlgdTS(\kY_p)) 
= \mapRepST \circ \omega( \mapFunTS(g) \mapAlgdTS(\kY_1), \dots, \mapAlgdTS(\kY_p))
\\
&= \mapRepST \left( \mapFunTS(g) \omega( \mapAlgdTS(\kY_1), \dots, \mapAlgdTS(\kY_p)) \right) 
= g \mapRepST \circ \omega( \mapAlgdTS(\kY_1), \dots, \mapAlgdTS(\kY_p)) 
\\
&= g \PhiST(\omega)(\kY_1, \dots, \kY_p)
\end{align*}
By antisymmetry, one gets the result for all arguments.
\end{proof}

\begin{hypothesis}\label{hyp diff calculi 2}
Suppose Hyp.~\ref{hyp diff calculi 1} holds, and moreover that $\mapAlgdTS$ is a morphism of Lie algebras and $\repTgt(\kY) \cdotaction \mapRepST(s) = \mapRepST( \repSrc \circ \mapAlgdTS(\kY) \cdotaction s )$ for any $s \in \Gamma(\manESrc)$ and $\kY  \in \lieAlgdTgt$.

For $\manESrc = \manMSrc \times \bbC$ and $\manETgt = \manMTgt \times \bbC$, one has $\ancTgt(\kY) \cdotaction \mapInftyST(f) = \mapInftyST( \ancSrc \circ \mapAlgdTS(\kY) \cdotaction f)$.

For $\manESrc = \manLSrc$ and $\manETgt = \manLTgt$, one has $\ad_\kY \mapKernelST(\gamma) = \mapKernelST ( \ad_{\mapAlgdTS(\kY)} \gamma)$.
\end{hypothesis}

\begin{lemma}[$\PhiST$ and differential structures]
\label{lemma Phi differential structures}
Suppose Hyp.~\ref{hyp diff calculi 2} holds. Then the map $\PhiST : (\Omega^\grast(\lieAlgdSrc, \manESrc), \hd_{\manESrc}) \to (\Omega^\grast(\lieAlgdTgt, \manETgt), \hd_{\manETgt})$ is a morphism of graded differential vector spaces.
\end{lemma}

\begin{proof}
We present the computation for a $1$-form $\omega \in \Omega^1(\lieAlgdSrc, \manESrc)$, since it is illustrative of the general situation. For any $\kY_1, \kY_2 \in \lieAlgdTgt$, one has
\begin{align*}
\hd_{\manETgt} \PhiST(\omega) (\kY_1, \kY_2) 
&= \repTgt(\kY_1) \cdotaction \mapRepST \circ \omega (\mapAlgdTS(\kY_2)) - \repTgt(\kY_2) \cdotaction \mapRepST \circ \omega (\mapAlgdTS(\kY_1)) - \mapRepST \circ \omega \circ \mapAlgdTS([\kY_1, \kY_2])
\\
&= 
\begin{multlined}[t]
\mapRepST\left( \repSrc \circ \mapAlgdTS(\kY_1) \cdotaction \omega (\mapAlgdTS(\kY_2)) \right) 
- \mapRepST\left( \repSrc \circ \mapAlgdTS(\kY_2) \cdotaction \omega (\mapAlgdTS(\kY_1)) \right) \\
- \mapRepST\left( \omega([\mapAlgdTS(\kY_1), \mapAlgdTS(\kY_2)])  \right)
\end{multlined}
\\
&= \mapRepST\left( (\hd_{\manESrc} \omega) (\mapAlgdTS(\kY_1), \mapAlgdTS(\kY_2)) \right)
= \PhiST(\hd_{\manESrc} \omega) (\kY_1, \kY_2) 
\end{align*}
\end{proof}

\begin{hypothesis}\label{hyp diff calculi 3}
Suppose Hyp.~\ref{hyp diff calculi 1} holds. 

(a) For $\manESrc = \manMSrc \times \bbC$ and $\manETgt = \manMTgt \times \bbC$, suppose that $\mapInftyST : C^\infty(\manMSrc) \to C^\infty(\manMTgt)$ is a morphism of associative algebras. 

(b) For $\manESrc = \manLSrc$ and $\manETgt = \manLTgt$, suppose that $\mapKernelST : \lieKerSrc \to \lieKerTgt$ is a morphism of Lie algebras. 

(c) Considering (a) and (b) with the same maps $\mapAlgdTS$ and $\mapFunTS$, suppose that $\mapKernelST(f \gamma) = \mapInftyST(f) \mapKernelST(\gamma)$ for any $f \in C^\infty(\manMSrc)$ and $\gamma \in \lieKerSrc$.
\end{hypothesis}

\begin{lemma}[$\PhiST$ and algebraic structures]
\label{lemma Phi algebraic structures}
\phantom{A}

Suppose Hyp.~\ref{hyp diff calculi 3}(a) holds. Then the map $\PhiST^\infty : \Omega^\grast(\lieAlgdSrc) \to \Omega^\grast(\lieAlgdTgt)$ is a morphism of graded-commutative associative algebras.

Suppose Hyp.~\ref{hyp diff calculi 3}(b) holds. Then the map $\PhiST^\lieKernel : \Omega^\grast(\lieAlgdSrc, \lieKerSrc) \to \Omega^\grast(\lieAlgdTgt, \lieKerTgt)$ is a morphism of graded Lie algebras.

Suppose Hyp.~\ref{hyp diff calculi 3}(c) holds. Then the maps $\PhiST^\infty$ and $\PhiST^\lieKernel$ are compatible with the structures of graded modules of $\Omega^\grast(\lieAlgdSrc, \lieKerSrc)$ over $\Omega^\grast(\lieAlgdSrc)$ and $\Omega^\grast(\lieAlgdTgt, \lieKerTgt)$ over $\Omega^\grast(\lieAlgdTgt)$, that is $\PhiST^\lieKernel(\alpha \omega) = \PhiST^\infty(\alpha) \PhiST^\lieKernel(\omega)$ for any $\alpha \in \Omega^p(\lieAlgdSrc)$ and $\omega \in \Omega^q(\lieAlgdSrc, \lieKerSrc)$.
\end{lemma}

\begin{proof}
The relations to prove concern only algebraic properties on the target spaces of the differential forms. We have required through the hypothesis the exact algebraic conditions needed for these relations to be satisfied.
\end{proof}

\begin{remark}
In degree $p = 0$, where $\Omega^0(\lieAlgdSrc) = C^\infty(\manMSrc)$ and $\Omega^0(\lieAlgdTgt) = C^\infty(\manMTgt)$, the graded module structures in Lemma~\ref{lemma Phi algebraic structures} reduce to the usual module structures over smooth functions, and $\PhiST^\infty$ reduces to $\mapInftyST : C^\infty(\manMSrc) \to C^\infty(\manMTgt)$. Accordingly, $\PhiST^\lieKernel(f \omega) = \mapInftyST(f) \PhiST^\lieKernel(\omega)$ for any $f \in C^\infty(\manMSrc)$ and $\omega \in \Omega^q(\lieAlgdSrc, \lieKerSrc)$.
\end{remark}

\begin{corollary}\label{corollary Phi differential structures}
Suppose Hyp.~\ref{hyp diff calculi 2} and Hyp.~\ref{hyp diff calculi 3}(a) hold. Then the map $\PhiST^\infty : (\Omega^\grast(\lieAlgdSrc), \hd_{\lieAlgdSrc}) \to (\Omega^\grast(\lieAlgdTgt), \hd_{\lieAlgdTgt})$ is a morphism of graded-commutative associative differential algebras.

Suppose Hyp.~\ref{hyp diff calculi 2} and Hyp.~\ref{hyp diff calculi 3}(b) hold. Then the map $\PhiST^\lieKernel : (\Omega^\grast(\lieAlgdSrc, \lieKerSrc), \hd_\source) \to (\Omega^\grast(\lieAlgdTgt, \lieKerTgt), \hd_\target)$ is a morphism of graded differential Lie algebras.
\end{corollary}

\begin{proof}
We combine Lemma~\ref{lemma Phi differential structures} and Lemma~\ref{lemma Phi algebraic structures}.
\end{proof}

Let us consider a third transitive Lie algebroid $(\lieAlgdItmd, \lieKerItmd, \manMItmd, \ancItmd, \incItmd)$ (“$\intermediate$” for intermediate) with $\lieKerItmd = \Gamma(\manLItmd)$ and let $\repItmd : \lieAlgdItmd \rightarrow \kD(\manEItmd)$ be a representation of $\lieAlgdItmd$. We will use the short notation $\source\shortDash\intermediate$ to refer to all the objects defined by the couple source and intermediate : $\mapAlgdIS : \lieAlgdItmd \to \lieAlgdSrc$, $\mapRepSI : \Gamma(\manESrc) \to \Gamma(\manEItmd)$, and $\mapFunIS : C^\infty(\manMItmd) \to C^\infty(\manMSrc)$. In the same way, we use the short notation $\intermediate\shortDash\target$ to mention $\mapAlgdTI$, $\mapRepIT$ and $\mapFunTI$, and $\source\shortDash\target$ to mention $\mapAlgdTS$, $\mapRepST$, and $\mapFunTS$.

The induced maps behave functorially under composition, as stated in the following lemma.

\begin{lemma}\label{lemma Phi map commutative approach by construction}

(a) Suppose Hyp.~\ref{hyp diff calculi 1} holds for $\source\shortDash\intermediate$ and $\intermediate\shortDash\target$, then Hyp.~\ref{hyp diff calculi 1} holds for the maps $\mapAlgdTS \defeq \mapAlgdIS \circ \mapAlgdTI : \lieAlgdTgt \to \lieAlgdSrc$, $\mapRepST \defeq \mapRepIT \circ \mapRepSI : \Gamma(\manESrc) \to \Gamma(\manETgt)$, and $\mapFunTS \defeq \mapFunIS \circ \mapFunTI : C^\infty(\manMTgt) \to C^\infty(\manMSrc)$. The induced map $\PhiST : \Omega^\grast(\lieAlgdSrc, \manESrc) \to \Omega^\grast(\lieAlgdTgt, \manETgt)$ of Lemma~\ref{lemma Phi map} is then $\PhiST = \PhiIT \circ \PhiSI$.

\begin{equation}
\label{eq diagram commutativity}
\begin{tikzcd}[column sep=45pt,  row sep=35pt]
\Omega^\grast(\lieAlgdSrc, \manESrc)
\arrow[r, "\PhiSI"]
\arrow[rr, bend right=15, "\PhiST"']
&
\Omega^\grast(\lieAlgdItmd, \manEItmd)
\arrow[r, "\PhiIT"]
&
\Omega^\grast(\lieAlgdTgt, \manETgt)
\end{tikzcd}
\end{equation}

(b) Suppose Hyp.~\ref{hyp diff calculi 2} or parts of Hyp.~\ref{hyp diff calculi 3} hold for $\source\shortDash\intermediate$ and $\intermediate\shortDash\target$, then the same hypotheses hold for $\source\shortDash\target$, together with their subsequent Lemmas ~\ref{lemma Phi differential structures}, ~\ref{lemma Phi algebraic structures} and Corollary ~\ref{corollary Phi differential structures}.
\end{lemma}

\begin{proof}
(a) For any $g  \in C^\infty(\manMTgt)$, $\kY \in \lieAlgdTgt$, and $s \in \Gamma(\manESrc)$, one has $\mapAlgdTS(g \kY) = \mapAlgdIS \circ \mapAlgdTI(g \kY) = \mapAlgdIS ( \mapFunTI(g) \mapAlgdTI(\kY) ) = \mapFunIS \circ \mapFunTI(g) \mapAlgdIS \circ \mapAlgdTI(\kY) = \mapFunTS(g) \mapAlgdTS(\kY)$ and $\mapRepST( \mapFunTS(g) s ) = \mapRepIT \circ \mapRepSI( \mapFunIS \circ \mapFunTI(g) s ) = \mapRepIT ( \mapFunTI(g) \mapRepSI( s ) ) = g \mapRepIT \circ \mapRepSI(s) = g \mapRepST(s)$, so that Hyp.~\ref{hyp diff calculi 1} holds for $\source\shortDash\target$. $\PhiST = \PhiIT \circ \PhiSI$ is then a direct consequence of \eqref{eq def Phi}.

(b) If Hyp.~\ref{hyp diff calculi 2} holds for $\source\shortDash\intermediate$ and $\intermediate\shortDash\target$, then $\mapAlgdTS = \mapAlgdIS \circ \mapAlgdTI$ is a morphism of Lie algebras as a composition of Lie algebra morphisms, and for any $\kY \in \lieAlgdTgt$ and $s \in \Gamma(\manESrc)$, one has $\repTgt(\kY) \cdotaction \mapRepST(s) = \repTgt(\kY) \cdotaction \mapRepIT \circ \mapRepSI(s) = \mapRepIT(\repItmd (\mapAlgdTI(\kY)) \cdotaction \mapRepSI(s)) = \mapRepIT \circ \mapRepSI((\repSrc \circ \mapAlgdIS \circ \mapAlgdTI(\kY)) \cdotaction s) = \mapRepST( \repSrc \circ \mapAlgdTS(\kY) \cdotaction s )$ so that Hyp.~\ref{hyp diff calculi 2} holds for $\source\shortDash\target$.

If Hyp.~\ref{hyp diff calculi 3} holds for $\source\shortDash\intermediate$ and $\intermediate\shortDash\target$, then compositions of morphisms preserve the required relations.
\end{proof}

\begin{remark}
Notice that $\PhiST = \PhiIT \circ \PhiSI$ implies directly the consequences of Lemmas~\ref{lemma Phi differential structures} and \ref{lemma Phi algebraic structures} as composition of morphisms in the right categories. Here we have proved the hypothesis that implies these results in the present situation. 
\end{remark}

In what follows, we will encounter situations where the maps for $\source\shortDash\intermediate$, $\intermediate\shortDash\target$, and $\source\shortDash\target$ are given independently, and we will need to check whether the relation $\PhiST = \PhiIT \circ \PhiSI$ holds.

\begin{hypothesis}\label{hyp diff calculi 4}
Suppose Hyp.~\ref{hyp diff calculi 1} holds for $\source\shortDash\intermediate$ and $\intermediate\shortDash\target$, and suppose that $\mapAlgdTS = \mapAlgdIS \circ \mapAlgdTI : \lieAlgdTgt \to \lieAlgdSrc$, $\mapRepST = \mapRepIT \circ \mapRepSI : \Gamma(\manESrc) \to \Gamma(\manETgt)$, and $\mapFunTS = \mapFunIS \circ \mapFunTI : C^\infty(\manMTgt) \to C^\infty(\manMSrc)$.
\end{hypothesis}

\begin{lemma}\label{lemma Phi map commutative}
Suppose Hyp.~\ref{hyp diff calculi 4} holds, then Hyp.~\ref{hyp diff calculi 1} holds for $\source\shortDash\target$, and $\PhiST = \PhiIT \circ \PhiSI : \Omega^\grast(\lieAlgdSrc, \manESrc) \to \Omega^\grast(\lieAlgdTgt, \manETgt)$ the induced map of Lemma~\ref{lemma Phi map}.
\end{lemma}

\begin{proof}
Using the proof of Lemma~\ref{lemma Phi map commutative approach by construction}(a).
\end{proof}

\begin{corollary}
Suppose Hyp.~\ref{hyp diff calculi 4} holds. Suppose Hyp.~\ref{hyp diff calculi 2} or parts of Hyp.~\ref{hyp diff calculi 3} hold for $\source\shortDash\intermediate$ and $\intermediate\shortDash\target$, then the same hypotheses hold for $\source\shortDash\target$, together with their subsequent Lemmas ~\ref{lemma Phi differential structures}, ~\ref{lemma Phi algebraic structures} and Corollary ~\ref{corollary Phi differential structures}.
\end{corollary}

\begin{proof}
Direct consequence of Lemma~\ref{lemma Phi map commutative approach by construction}(b).
\end{proof}

Let's have now some kind of visual representations of the hypotheses. For the general case, one has
\begin{equation}
\label{eq diagram hypothesis general case}
\left\{
\begin{tikzcd}[column sep=25pt, row sep=7pt]
\lieAlgdSrc
& \lieAlgdItmd  \arrow[l, "\mapAlgdIS"']
& \lieAlgdTgt  \arrow[l, "\mapAlgdTI"']
\\
\Gamma(\manESrc) \arrow[r, "\mapRepSI"]
& \Gamma(\manEItmd) \arrow[r, "\mapRepIT"]
& \Gamma(\manETgt)
& \Omega^\grast(\lieAlgdSrc, \manESrc) \arrow[r, "\PhiSI"]
& \Omega^\grast(\lieAlgdItmd, \manEItmd) \arrow[r, "\PhiIT"]
& \Omega^\grast(\lieAlgdTgt, \manETgt)
\\
C^\infty(\manMSrc)
& C^\infty(\manMItmd) \arrow[l, "\mapFunIS"']
& C^\infty(\manMTgt)  \arrow[l, "\mapFunTI"']
\end{tikzcd}
\right.
\end{equation}
In particular, for $\manESrc = \manMSrc \times \bbC$, $\manEItmd = \manMItmd \times \bbC$ and $\manETgt = \manMTgt \times \bbC$, one has
\begin{equation}
\label{eq diagram hypothesis with functions}
\left\{
\begin{tikzcd}[column sep=25pt, row sep=1pt]
\lieAlgdSrc
& \lieAlgdItmd  \arrow[l, "\mapAlgdIS"']
& \lieAlgdTgt  \arrow[l, "\mapAlgdTI"']
\\[-3pt]
\phantom{X} & \phantom{X} & \phantom{X}
& |[xshift=15pt]| \Omega^\grast(\lieAlgdSrc) \arrow[r, "\PhiSI^\infty"]
& \Omega^\grast(\lieAlgdItmd) \arrow[r, "\PhiIT^\infty"]
& \Omega^\grast(\lieAlgdTgt)
\\[-3pt]
C^\infty(\manMSrc) \arrow[r, "\mapInftySI"', shift right=0.5ex]
& C^\infty(\manMItmd) \arrow[r, "\mapInftyIT"', shift right=0.5ex] \arrow[l, "\mapFunIS"', shift right=0.5ex]
& C^\infty(\manMTgt)  \arrow[l, "\mapFunTI"', shift right=0.5ex]
\end{tikzcd}
\right.
\end{equation}
In particular, for $\manESrc = \manLSrc$, $\manEItmd = \manLItmd$ and $\manETgt = \manLTgt$, one has
\begin{equation}
\label{eq diagram hypothesis with ker}
\begin{tikzcd}
\algzero \arrow[r]
& \lieKerSrc \arrow[r, "\iota_\source"] \arrow[d, "\mapKernelSI"]
& \lieAlgdSrc \arrow[r, "\rho_\source"]
& \Gamma(T\manMSrc) \arrow[r]
& \algzero
& & & \Omega^\grast(\lieAlgdSrc, \lieKerSrc) \arrow[d, "\PhiSI^\lieKernel"]
\\
\algzero \arrow[r]
& \lieKerItmd \arrow[r, "\iota_\intermediate"] \arrow[d, "\mapKernelIT"]
& \lieAlgdItmd \arrow[r, "\rho_\intermediate"] \arrow[u, "\mapAlgdIS"]
& \Gamma(T\manMItmd) \arrow[r]
& \algzero
& & & \Omega^\grast(\lieAlgdItmd, \lieKerItmd) \arrow[d, "\PhiIT^\lieKernel"]
\\
\algzero \arrow[r]
& \lieKerTgt \arrow[r, "\iota_\target"]
& \lieAlgdTgt \arrow[r, "\rho_\target"] \arrow[u, "\mapAlgdTI"]
& \Gamma(T\manMTgt) \arrow[r]
& \algzero
& & & \Omega^\grast(\lieAlgdTgt, \lieKerTgt)
\end{tikzcd}
\end{equation}

\section{Formulation of gauge theories on transitive Lie algebroids}
\label{subsec formulation of gauge theories}

In this section we only consider transitive Lie algebroids. More details can be found in \cite{FourLazzMass13a}.

\subsection{Ordinary Connections}

\begin{definition}
A connection $\nabla$ on $\lieA$ is a splitting $\nabla : \Gamma(T\manM) \to \lieA$ as $C^\infty(\manM)$-modules of the short exact sequence
\begin{equation}
\label{eq sec transitive lie algebroid split nabla}
\begin{tikzcd}
\algzero \arrow[r]
& \lieL \arrow[r, "\iota"']
& \lieA \arrow[r, "\rho"', shift right=0ex]
& \Gamma(T\manM) \arrow[r] \arrow[l, "\nabla"', shift right=1ex]
& \algzero
\end{tikzcd}
\end{equation}
The curvature of $\nabla$ is defined to be the obstruction of being a morphism of Lie algebras:
\begin{equation*}
R(X,Y) = [\nabla_X, \nabla_Y] - \nabla_{[X,Y]}
\end{equation*}
\end{definition}

To any connection $\nabla$, one can associate in a unique way a $1$-form $\omega \in \Omega^1(\lieA, \lieL)$ as follows. For any $\kX \in \lieA$, let $X = \rho(\kX)$. Then $\kX - \nabla_X \in \ker \rho$, so that there is a unique element $\omega(\kX) \in \lieL$ such that
\begin{equation}
\label{eq def connection one form}
\kX = \nabla_X - \iota \circ \omega(\kX)
\end{equation}
The map $\omega : \lieA \rightarrow \lieL$ is a morphism of $C^\infty(\manM)$-modules, so that it is a $1$-form. One can check that:

\begin{proposition}[\cite{LazzMass12a}]
$\omega$ is normalized on $\iota$ as
\begin{equation}
\label{eq normalization connection one form}
\omega \circ \iota(\gamma) = -\gamma
\end{equation}
for any $\gamma \in \lieL$. Every $1$-form in $\Omega^1(\lieA, \lieL)$ satisfying this normalization defines a unique connection $\nabla$ by \eqref{eq def connection one form}.

The $2$-form $\Omega = \hd \omega + \frac{1}{2} [\omega, \omega]$ is horizontal for the Cartan operation of $\lieL$ on $(\Omega^\grast(\lieA, \lieL), \hd)$. With obvious notations, one has 
\begin{equation*}
\iota\circ \Omega(\kX, \kY) = \iota \left( (\hd \omega)(\kX, \kY) + [\omega(\kX), \omega(\kY)]\right) = R(X,Y)
\end{equation*}
$\Omega \in \Omega^2(\lieA, \lieL)$ is called the curvature $2$-form of $\nabla$. It satisfies the Bianchi identity $\hd \Omega + [\omega, \Omega] = 0$.
\end{proposition}

In a local trivial description $(\manU, \Psi, \nabla^0)$ of $\lieA$, the connection $1$-form $\omega$ can be written as $\omega_\loc = A - \theta$, where $A \in \Omega^1(\manU) \otimes \kg$ plays the role of the local connection $1$-form associated to $\omega$ and $\theta$ is the Maurer--Cartan form on $\kg$. The presence of $\theta$ assures the normalization condition \eqref{eq normalization connection one form}.

\smallskip
Working with algebraic structures as differential forms allows us to (re)write in the present setting some common constructions usually introduced in gauge field theories. But it also allows us to generalize the notion of connection in the following way.

\subsection{Generalized Connections}

\begin{definition}[\cite{LazzMass12a}]
A generalized connection $1$-form on $\lieA$ is a $1$-form $\homega \in \Omega^1(\lieA, \lieL)$.
Its curvature is the $2$-form $\hOmega = \hd \homega + \frac{1}{2}[\homega, \homega] \in \Omega^2(\lieA, \lieL)$.
\end{definition}

This definition generalizes the notion of ordinary connection $\nabla$ on $\lieA$, in the sense that it forgets about the normalization condition \eqref{eq normalization connection one form}, so that one gets new degrees of freedom in $\homega$. These new degrees of freedom are naturally associated to scalar fields usually introduced by hand to produce the Spontaneous Symmetry Breaking Mechanism \cite{LazzMass12a, FourLazzMass13a}. The splitting \eqref{eq sec transitive lie algebroid split nabla} no longer holds and one has now:
\begin{equation}
\label{eq sec transitive lie algebroid split generalized connection}
\begin{tikzcd}
\algzero \arrow[r]
& \lieL \arrow[r, "\iota"', shift right=0ex]
& \lieA \arrow[r, "\rho"']  \arrow[l, bend right, "\homega"', dashed] 
& \Gamma(T\manM) \arrow[r]
& \algzero
\end{tikzcd}
\end{equation}
Be aware of the fact that for a generalized connection $\homega$, there is no associated map $\Gamma(T\manM) \to \lieA$ because \eqref{eq sec transitive lie algebroid split generalized connection} \emph{is not a splitting} of the short exact sequence \eqref{eq sec transitive lie algebroid}.

In a local trivial description $(\manU, \Psi, \nabla^0)$ of $\lieA$, the connection $1$-form $\homega$ can be written as $\homega_\loc = \hA - \theta + \tau_\loc$, where $\hA \in \Omega^1(\manU) \otimes \kg$ is the spatial component (as in Section~\ref{subsec yang-mills-higgs actions}), and $\tau_\loc \in C^\infty(\manU) \otimes \kg^\ast \otimes \kg$ contains new degrees of freedom “in the algebraic directions”.

\subsection{Metrics}

\begin{definition}
\label{metric def}
A metric $\hg$ on $\lieA$ is a symmetric $C^\infty(\manM)$-linear map $\hg : \lieA \otimes_{C^\infty(\manM)} \lieA \rightarrow C^\infty(\manM)$. This definition does not require $\lieA$ to be transitive. On a transitive Lie algebroid, $\hg$ is said to be inner non-degenerate if its associated metric $h \defeq \iota^\ast \hg$ on $\lieL$ is non-degenerate.
\end{definition}

Recall that, using an adaptation of the Riesz representation theorem, in order to show that $h$ is non-degenerate we have to show that for any $C^\infty(\manM)$-linear map $\alpha : \lieL \to C^\infty(\manM)$, there is a unique $\gamma \in \lieL$ such that $\alpha(\eta) = h(\gamma, \eta)$ for any $\eta \in \lieL$. We will use this characterization later.

\begin{proposition}[{\cite[Prop.~2.7]{FourLazzMass13a}}]
\label{prop inner non-degenerate decomposition}
Let $\hg$  be an inner non-degenerate metric on the transitive Lie algebroid $\lieA$. Then there exists a unique connection $\nabla^{\hg}$ on $\lieA$ such that, for any $X \in \Gamma(T\manM)$ and any $\gamma \in \lieL$, 
\begin{equation}
\label{eq def connection metric}
\hg(\nabla^\hg_X, \iota(\gamma)) = 0
\end{equation}
The metric $\hg$ can then be expressed as a triple $\hg = (g, h, \omega^{\hg})$ where $g : \Gamma (T\manM) \otimes_{C^\infty(\manM)} \Gamma (T\manM) \rightarrow C^\infty(\manM) $ is a metric on $\manM$, $h : \lieL \otimes_{C^\infty(\manM)} \lieL \rightarrow C^\infty(\manM)$ is a metric on $\lieL$ (inner product on $\manL$), and $\omega^{\hg} \in \Omega^1(\lieA, \lieL)$ is the connection $1$-form associated to the connection $\nabla^{\hg}$ satisfying \eqref{eq def connection metric}. For any $\kX, \kY \in \lieA$, one has
\begin{equation}
\label{eq hg g h omegadot}
\hg(\kX, \kY) = g(\rho(\kX), \rho(\kY)) + h( \omega^{\hg}(\kX), \omega^{\hg}(\kY))
\end{equation}
\end{proposition}

In the following, it will be convenient to fix $\hg$ once and for all. It will then be convenient to use the short notations $\mromega \defeq \omega^{\hg}$ and $\mrnabla = \nabla^{\hg}$, since then the connection $\mromega$ (or $\mrnabla$) will be considered as a background object which, in terms of gauge theories, is fixed once and for all.

Recall that $\mromega$ (and so $\mrnabla$ by \eqref{eq def connection one form}) is uniquely defined by
\begin{equation}
\label{eq def omega metric}
\hg(\kX, \iota(\gamma)) = - h( \mromega(\kX), \gamma)
\end{equation}
for any $\kX \in \lieA$ and $\gamma \in \lieL$.

In a local trivial description $(\manU, \Psi, \nabla^0)$ of $\lieA$, one has $\mromega_\loc = (\mrA^a - \theta^a) E_a$ with $\mrA \in \Omega^1(\manU) \otimes \kg$. The metric $g$ can be written in the usual way as $g = (g_{\mu\nu})$ when we suppose that $\manU$ is also the open subset of a chart of $\manM$. With $h_{ab} \defeq h_\loc(E_a, E_b)$, $h$ is locally presented as the matrix $(h_{ab})$.

It will be convenient to use the short notation $\mcf \defeq  \mrA - \theta = (\mrA^a - \theta^a) E_a \in \Omega^1_\tla(\manU,\kg)$ in place of $\mromega_\loc$. Then \eqref{eq hg g h omegadot} can be written locally as
\begin{equation*}
\hg_\loc = g_{\mu\nu} \dd x^\mu \dd x^\nu + h_{ab} \mcf^a \mcf^b
\end{equation*}
This orthogonal decomposition shows the advantage of replacing the local basis $\{ \dd x^\mu, \theta^a \}$ of $1$-forms by the local basis $\{ \dd x^\mu, \mcf^a \}$. The latter is called the \emph{mixed basis}.  This basis is convenient to introduce the Hodge star operator associated to $\hg$.

\subsection{Hodge Star Operators and Integration}

Assuming that the metric $\hg = (g, h, \mromega)$ is non-degenerate (so that both $g$ and $h$ are non-degenerate), it defines a Hodge star operator on $\Omega^\grast(\lieA)$ and $\Omega^\grast(\lieA, \lieL)$ that we describe in a local trivial description $(\manU, \Psi, \nabla^0)$ of $\lieA$. The definition is close to and generalizes the usual definition of the Hodge star operator in Riemannian geometry. See \cite{FourLazzMass13a} for details.

Let $\omega \in \Omega^p(\lieA, \lieL)$ and denote by $\omega_{\loc} \in \Omega^p_\tla(\manU,\kg)$ its trivialization over $\manU$. Following the factorial convention for each component of bidegree $(r,s)$, one has
\begin{equation*}
\omega_{\loc} = \sum_{r+s=p} \frac{1}{r! s!}\; \omega^{\theta}_{\mu_1 \ldots \mu_r a_1 \ldots a_s} \dd x^{\mu_1} \ordwedge \cdots \ordwedge \dd x^{\mu_r} \ordwedge \theta^{a_1} \ordwedge \cdots \ordwedge \theta^{a_s}
\end{equation*}
with $\omega^{\theta}_{\mu_1 \ldots \mu_r a_1 \ldots a_s} : \manU \rightarrow \kg$ totally antisymmetric separately with respect to the spatial indices $(\mu_1, \dots, \mu_r)$ and the algebraic indices $(a_1, \dots, a_s)$. Using $\theta^a = \mrA^a - \mcf^a$ (see previous section), this expression can be written in the mixed basis as
\begin{equation}
\label{eq omegaloc in mixed basis}
\omega_{\loc} = \sum_{r+s=p} \frac{1}{r! s!}\; \omega_{\mu_1 \ldots \mu_r a_1 \ldots a_s} \dd x^{\mu_1} \ordwedge \cdots \ordwedge \dd x^{\mu_r} \ordwedge \mcf^{a_1} \ordwedge \cdots \ordwedge \mcf^{a_s}
\end{equation}
for some new totally antisymmetric components $\omega_{\mu_1 \ldots \mu_r a_1 \ldots a_s} : \manU \rightarrow \kg$ which are polynomials in the $\mrA^a_\mu$'s for $\mrA^a = \mrA^a_\mu \dd x^{\mu}$. The same decomposition applies to scalar forms $\omega \in \Omega^p(\lieA)$ with components in $C^\infty(\manU)$.

We suppose that the vector bundle $\manL$ is orientable, in the sense that its structure group can be reduced to a subgroup of $GL^+_n(\bbR)$. Then $\lieA$ will be said to be inner orientable. Assuming that $\manM$ is also oriented, we define the base volume form, the inner volume form, and the total volume form on $\lieA$ by
\begin{align}
\label{eq def volume forms}
\dvol_\manM &\defeq \sqrt{|g|}\; \dd x^1 \ordwedge \cdots \ordwedge \dd x^m \in \Omega^m(\manM), \nonumber \\
\omega_{\vol}^\lieL &\defeq (-1)^n \sqrt{|h_\loc|}\; \mcf^1 \ordwedge \cdots \ordwedge \mcf^n \in \Omega^n(\lieA), \\
\omega_{\vol} &\defeq \dvol_\manM \ordwedge \omega_{\vol}^\lieL \in \Omega^{m+n}(\lieA), \nonumber
\end{align}
where $|g| = |\det(g_{\mu\nu})|$ and $|h_\loc| = |\det(h_{ab})|$. Since $\mcf^a = \mrA^a_\mu \dd x^\mu - \theta^a$, the sign factor $(-1)^n$ in $\omega_{\vol}^\lieL$ ensures that $(-1)^n \mcf^1 \ordwedge \cdots \ordwedge \mcf^n = \theta^1 \ordwedge \cdots \ordwedge \theta^n + (\text{terms containing } \dd x^\mu)$, so that $\omega_{\vol}^\lieL(E_1, \dots, E_n) = +\sqrt{|h_\loc|} > 0$ on the positively oriented basis $(E_1, \dots, E_n)$ of $\kg$, and $\omega_{\vol} = \sqrt{|g|} \sqrt{|h_\loc|}\; \dd x^1 \ordwedge \cdots \ordwedge \dd x^m \ordwedge \theta^1 \ordwedge \cdots \ordwedge \theta^n$.

The Hodge star operator applied to $\omega$ is defined locally as the form in $\Omega^{m+n-p}_\tla(\manU,\kg)$ (or $\Omega^{m+n-p}_\tla(\manU)$ for scalar forms) given by
\begin{multline}
\label{eq hodge star local}
\hodgeast \omega_{\loc} = \sum_{r+s=p} (-1)^{n + s(m-r)}\; \frac{1}{r! (m-r)! s! (n-s)!}\; \sqrt{|h_\loc|} \sqrt{|g|}\; \omega_{\mu_1 \ldots \mu_r a_1 \ldots a_s}\; \epsilon_{\nu_1 \ldots \nu_m}\; \epsilon_{b_1 \ldots b_n} \\
\times g^{\mu_1 \nu_1} \cdots g^{\mu_r \nu_r}\; h^{a_1 b_1} \cdots h^{a_s b_s}\; \dd x^{\nu_{r+1}} \ordwedge \cdots \ordwedge \dd x^{\nu_m} \ordwedge \mcf^{b_{s+1}} \ordwedge \cdots \ordwedge \mcf^{b_n}
\end{multline}
where $\epsilon_{\nu_1 \ldots \nu_m}$ and $\epsilon_{b_1 \ldots b_n}$ are the totally antisymmetric Levi-Civita symbols normalized by $\epsilon_{1 \ldots m} = +1$ and $\epsilon_{1 \ldots n} = +1$, and where $(g^{\mu \nu})$ and $(h^{a b})$ are the inverse matrices of $(g_{\mu \nu})$ and $(h_{a b})$. The phase factor $(-1)^{n + s(m-r)}$ combines the Koszul braiding sign $(-1)^{s(m-r)}$ determined in Lemma~\ref{lem hodge star decomposition} with the inner orientation sign $(-1)^n$ from \eqref{eq def volume forms}, ensuring that for any two scalar forms $\omega, \eta \in \Omega^p(\lieA)$ of bidegree $(r,s)$,
\begin{equation}
\label{eq hodge defining relation}
\omega_\loc^{(r,s)} \ordwedge \hodgeast \eta_\loc^{(r,s)} = \langle \omega_\loc^{(r,s)}, \eta_\loc^{(r,s)} \rangle_{\hg} \, \dvol_\manM \ordwedge \omega_{\vol}^\lieL,
\end{equation}
with the pointwise inner product
\begin{equation}
\label{eq pointwise inner product}
\langle \omega_\loc^{(r,s)}, \eta_\loc^{(r,s)} \rangle_{\hg} = \frac{1}{r! s!}\; g^{\mu_1 \nu_1} \cdots g^{\mu_r \nu_r} h^{a_1 b_1} \cdots h^{a_s b_s}\; \omega_{\mu_1 \ldots \mu_r a_1 \ldots a_s} \eta_{\nu_1 \ldots \nu_r b_1 \ldots b_s},
\end{equation}
and in particular $\hodgeast 1 = \dvol_\manM \ordwedge \omega_{\vol}^\lieL = \omega_{\vol}$.

Any form $\omega \in \Omega^p(\lieA, \lieL)$ can be written, in any local trivial description $(\manU, \Psi, \nabla^0)$ of $\lieA$, as
\begin{equation}
\label{eq def maxinner}
\omega_\loc = \omega^\maxinner_{\loc} \ordwedge \omega_{\vol}^\lieL + \omega^R = (-1)^n \sqrt{|h_\loc|}\; \omega^\maxinner_{\loc} \ordwedge \mcf^{1} \ordwedge \cdots \ordwedge \mcf^{n} + \omega^R
\end{equation}
where $\omega^R$ contains only terms of lower degrees in the $\mcf^a$'s and $\omega^\maxinner_{\loc} \in \Omega^{p-n}(\manU) \otimes \kg$ (“$\maxinner$” stands for “maximum inner”, with $\omega^\maxinner_{\loc} = 0$ if $p < n$). Then it is shown in \cite[Sect.~2.3]{FourLazzMass13a} that there is a well-defined $C^\infty(\manM)$-linear map, the inner integration,
\begin{align}
\label{eq def inner integration}
\int_\inner : \Omega^\grast(\lieA,\lieL) &\rightarrow \Omega^{\grast-n}(\manM, \manL)
&
\omega &\mapsto \omega^\maxinner
\end{align}
where $\Omega^{\grast}(\manM, \manL)$ is the space of differential forms on $\manM$ with values in $\manL$. This definition does not depend on $\mromega$ used to define the local mixed basis. A similar inner integration is defined on scalar forms as $\int_\inner : \Omega^\grast(\lieA) \rightarrow \Omega^{\grast-n}(\manM)$, satisfying in particular $\int_\inner (\dvol_\manM \ordwedge \omega_{\vol}^\lieL) = \dvol_\manM$.

We can then combine the inner integration with the ordinary integration on $\manM$. For any $\omega \in \Omega^\grast(\lieA)$, we define the full integration along $\lieA$ as
\begin{equation*}
\int_\lieA \omega = \int_\manM \int_\inner \omega \in \bbC
\end{equation*}
when the second integration converges.

Extending the pointwise pairing $\langle \omega, \eta \rangle_\hg$ bilinearly to all of $\Omega^\grast(\lieA)$ by orthogonality across distinct degrees and bidegrees, we define a symmetric $\bbC$-bilinear pairing on compactly supported forms (or on $\Omega^\grast(\lieA)$ when $\manM$ is compact) by $(\omega, \eta) = \int_\lieA \omega \ordwedge \hodgeast \eta = \int_\manM \langle \omega, \eta \rangle_{\hg} \, \dvol_\manM \in \bbC$ (which defines a genuine inner product on real forms when $\hg$ is Riemannian).

\subsection{Yang--Mills--Higgs Actions}
\label{subsec yang-mills-higgs actions}

In this section, we assume that $\manM$ is oriented, that $\lieA$ is inner orientable, and we fix a non-degenerate metric $\hg = (g, h, \mromega)$ on $\lieA$ (so that both $g$ and $h$ are non-degenerate), assuming throughout that the space-time integrals converge.

In the general setting of transitive Lie algebroids, we can (only) define infinitesimal gauge transformations as the action of $\lieL$ \cite{LazzMass12a}. The action of $\xi \in \lieL$ on a generalized connection $1$-form $\homega$ is defined as the $1$-form $\homega^\xi = \homega + (\hd \xi + [\homega, \xi]) + O(\xi^2)$. An expression written in terms of $\homega$ is infinitesimally gauge invariant if its variation under $\homega \mapsto \homega + (\hd \xi + [\homega, \xi])$ vanishes to first order in $\xi$ (that is, up to $O(\xi^2)$). For Atiyah Lie algebroids (Sect.~\ref{sec atiyah lie algebroids}), finite (non infinitesimal) gauge actions can be defined.

In order to construct gauge invariant expressions, we suppose from now on that $h$ is a Killing metric on $\lieL$, that is, $h([\xi, \gamma], \eta) + h(\gamma, [\xi, \eta]) = 0$ for any $\gamma, \eta, \xi \in \lieL$.

The inner metric $h$ naturally extends to a graded bilinear map on $\lieL$-valued differential forms, combining the metric contraction on $\lieL$ with the exterior product of forms. Recall that for two scalar forms $\omega \in \Omega^p(\lieA)$ and $\eta \in \Omega^q(\lieA)$, their graded-commutative exterior product $\omega \ordwedge \eta = (-1)^{p q} \eta \ordwedge \omega \in \Omega^{p+q}(\lieA)$ is defined by
\begin{equation}
\label{eq def wedge eval}
(\omega \ordwedge \eta)(\kX_1, \dots, \kX_{p+q}) = \frac{1}{p! q!}\; \epsilon^{i_1 \dots i_{p+q}}\; \omega(\kX_{i_1}, \dots, \kX_{i_p}) \cdotaction \eta(\kX_{i_{p+1}}, \dots, \kX_{i_{p+q}})
\end{equation}
for any $\kX_1, \dots, \kX_{p+q} \in \lieA$, where $\epsilon^{1 2 \dots (p+q)} = +1$. Incorporating the inner metric $h$, for any $\omega \in \Omega^p(\lieA, \lieL)$ and $\eta \in \Omega^q(\lieA, \lieL)$, we define the $(p+q)$-form $h(\omega, \eta) \in \Omega^{p+q}(\lieA)$ by
\begin{equation}
\label{eq hforms}
h(\omega, \eta)(\kX_1, \dots, \kX_{p+q}) \defeq \frac{1}{p! q!}\; \epsilon^{i_1 \dots i_{p+q}}\; h\big(\omega(\kX_{i_1}, \dots, \kX_{i_p}), \eta(\kX_{i_{p+1}}, \dots, \kX_{i_{p+q}})\big),
\end{equation}
which satisfies $h(\omega, \eta) = (-1)^{p q} h(\eta, \omega)$. In a local trivialization where $\omega_\loc = \omega^a \otimes E_a$ and $\eta_\loc = \eta^b \otimes E_b$ with $\omega^a \in \Omega^p_\tla(\manU)$ and $\eta^b \in \Omega^q_\tla(\manU)$, comparing \eqref{eq hforms} with \eqref{eq def wedge eval} yields
\begin{equation}
\label{eq h wedge comp}
h(\omega, \eta)_\loc = h_{ab}\, (\omega^a \ordwedge \eta^b) \in \Omega^{p+q}_\tla(\manU).
\end{equation}

Let $\homega \in \Omega^1(\lieA,\lieL)$ be a generalized connection on $\lieA$, with curvature $2$-form $\hOmega$. We define the action functional
\begin{equation}
\label{eq action functional}
\Act_\text{Gauge}[\homega] = \int_\lieA h(\hOmega,\hodgeast \hOmega) = \int_\manM \left(\int_\inner h(\hOmega, \hodgeast \hOmega)\right).
\end{equation}
Then $\Act_\text{Gauge}[\homega]$ is invariant under infinitesimal gauge transformations.

\medskip
Let us consider now a representation $\hpsi : \lieA \rightarrow \kD(\manE)$. Elements in $\Gamma(\manE)$ will play the role of matter fields and we denote by $\varphi \mapsto  \varphi^\xi = \varphi - \tpsi(\xi)\varphi + O(\xi^2)$ an infinitesimal gauge transformation performed on $\varphi \in \Gamma(\manE)$ by $\xi \in \lieL$.

A generalized connection $\homega$ on $\lieA$ defines a covariant derivative $\hnabla^\manE$ on $\Gamma(\manE)$ in the following way: $\hnabla^\manE_\kX \varphi \defeq \hpsi(\kX) \cdotaction \varphi + \tpsi \circ \homega(\kX) \varphi$ for any $\varphi \in \Gamma(\manE)$ and $\kX \in \lieA$. One can also look at $\hnabla^\manE$ as a linear map $\Gamma(\manE) \to \Omega^1(\lieA, \manE)$ such that $\hnabla^\manE (f \varphi) = \rho^\ast(\dd f) \varphi + f \hnabla^\manE \varphi$ for any $f \in C^\infty(\manM)$.

Suppose that $\manE$ is equipped with a (symmetric $\bbC$-bilinear or Hermitian) fiber metric $h^\manE$ which is $\tpsi$-invariant in the sense that $h^\manE( \tpsi(\xi) \varphi_1, \varphi_2) + h^\manE( \varphi_1, \tpsi(\xi) \varphi_2) = 0$ for any $\xi \in \lieL$ and $\varphi_1, \varphi_2 \in \Gamma(\manE)$ (for real sections $\xi$ in the Hermitian case). Extending $\hodgeast$ and $h^\manE$ to $\Omega^\grast(\lieA, \manE)$ in the same way as for $\Omega^\grast(\lieA, \lieL)$ (with sesquilinearity in the Hermitian case), we define the action functional mimicking minimal coupling with $\homega$ as
\begin{equation*}
\Act_\text{Matter}[\varphi, \homega] = \int_\lieA h^\manE(\hnabla^\manE \varphi, \hodgeast \hnabla^\manE \varphi)
\end{equation*}
This action functional is gauge invariant under infinitesimal gauge transformations in $\lieL$.

The computation of $\Act_\text{Gauge}[\homega]$ requires writing $\homega_\loc$ in the mixed-basis as in \eqref{eq omegaloc in mixed basis}. It is shown in \cite{FourLazzMass13a, Four13a} that it is possible to decompose $\homega$ (at the global level) so that each component is already naturally expressed in the mixed basis. First, let us consider the $C^\infty(\manM)$-linear map $\tau : \lieL \to \lieL$ (the reduced kernel homomorphism) defined by
\begin{align*}
\tau(\gamma) \defeq \homega \circ \iota (\gamma) + \gamma
\end{align*}
for any $\gamma \in \lieL$. Then define $\omega \in \Omega^1(\lieA, \lieL)$ as
\begin{align*}
\omega(\kX) \defeq \homega(\kX) + \tau \circ \mromega(\kX)
\end{align*}
for any $\kX \in \lieA$. Then $\omega$ is an ordinary connection on $\lieA$, that is $\omega \circ \iota(\gamma) = -\gamma$ for any $\gamma \in \lieL$. We denote by $\nabla$ its associated map $\Gamma(T \manM) \to \lieA$. In the same way, let $\mrnabla$ be the associated map to $\mromega$. Denote by $\hOmega$, $\Omega$ and $\mrOmega$ the curvatures of $\homega$, $\omega$ and $\mromega$. 

For any $\kX \in \lieA$ and $\gamma \in \lieL$, let $(L_\kX \tau)(\gamma) = \kX \cdotaction \tau(\gamma) - \tau( \kX \cdotaction \gamma)$. $L_\kX \tau$ is a $C^\infty(\manM)$-linear map $\lieL \to \lieL$. For any $X \in \Gamma(T\manM)$ and any any $\kX \in \lieA$ with $\rho(\kX) = X$, define $(D_X \tau)(\gamma) = (L_\kX \tau)(\gamma) + [\omega(\kX), \tau(\gamma)] - \tau( [\mromega(\kX), \gamma]) = \nabla_X \cdotaction \tau(\gamma) - \tau( \mrnabla_X \cdotaction \gamma)$. By construction, $D_X \tau$ is $C^\infty(\manM)$-linear. Finally, define
\begin{align*}
R_\tau(\gamma, \eta) &\defeq [\tau(\gamma), \tau(\eta)] - \tau( [\gamma, \eta] ).
\end{align*}

Then one has
\begin{align*}
\hOmega & = 
\Omega - \tau \circ \mrOmega
- (\rho^\ast D \tau)\circ \mromega
+ \mromega^\ast R_\tau
\end{align*}
that is, $\hOmega(\kX, \kY) = \Omega(\kX, \kY) - \tau \circ \mrOmega(\kX, \kY) - (D_{\rho(\kX)} \tau)( \mromega(\kY))  + (D_{\rho(\kY)} \tau)( \mromega(\kX)) + R_\tau( \mromega(\kX), \mromega(\kY) )$ for any $\kX, \kY \in \lieA$. 

In a local trivialization, let $\homega_\loc( X \oplus \gamma) = \hA(X) + B(\gamma) - \gamma$, $\omega_\loc(X \oplus \gamma) = A(X) - \gamma$ and $\mcf(X \oplus \gamma) = \mrA(X) - \gamma$ and accordingly $(\nabla \circ \rho)_\loc (X \oplus \gamma) = X \oplus A(X)$ (similar expression for the background connection). Then $\tau_\loc(\gamma) = B(\gamma)$, $A(X) = \hA(X) + B \circ \mrA(X)$ and $(D_X \tau)_\loc(\gamma) = (X \cdotaction B)(\gamma) + [A(X), B(\gamma)] - B([\mrA(X), \gamma])$ by direct use of \eqref{eq:LBTLA}. Upon setting $\Omega_\loc(X \oplus \gamma, Y \oplus \eta) = F(X,Y)$ and $\mrOmega_\loc(X \oplus \gamma, Y \oplus \eta) = \mrF(X,Y)$, one has
\begin{align*}
\hOmega_\loc(X \oplus \gamma, Y \oplus \eta)
&= \begin{multlined}[t]
F(X,Y) - \tau_\loc \circ \mrF(X,Y)
- (D_X \tau)_\loc\circ \mcf(Y \oplus \eta) + (D_Y \tau)_\loc \circ \mcf(X \oplus \gamma)
\\
+ R_{\tau,\loc}(  \mcf(X \oplus \gamma), \mcf(Y \oplus \eta) )
\end{multlined}
\end{align*}
where as before $\mcf(X \oplus \gamma) = \mrA(X) - \gamma$ defines the mixed basis. In this expression, all the occurrences of $\gamma$ and $\eta$ are factorized through $\mcf$. Expanded in the mixed local basis $\{ \dd x^\mu, \mcf^a \}$ according to the factorial convention \eqref{eq omegaloc in mixed basis}, the curvature $\hOmega_\loc$ reads
\begin{equation}
\label{eq hOmegaloc mixed expansion}
\hOmega_\loc = \frac{1}{2!}\; \hOmega_{\mu\nu}^b\, \dd x^\mu \ordwedge \dd x^\nu \otimes E_b + \hOmega_{\mu a}^b\, \dd x^\mu \ordwedge \mcf^a \otimes E_b + \frac{1}{2!}\; \hOmega_{a_1 a_2}^b\, \mcf^{a_1} \ordwedge \mcf^{a_2} \otimes E_b,
\end{equation}
with the explicit antisymmetric tensor components (for $[E_{a_1}, E_{a_2}] = C_{a_1 a_2}^{a_3} E_{a_3}$ and $B(E_a) = B_a^b E_b$):
\begin{align}
\label{eq hOmegaloc components single}
\hOmega_{\mu\nu}^b &= \left(\partial_\mu A_\nu^b - \partial_\nu A_\mu^b + C_{b_1 b_2}^b A_\mu^{b_1} A_\nu^{b_2}\right) - B_a^b \left(\partial_\mu \mrA_\nu^a - \partial_\nu \mrA_\mu^a + C_{a_1 a_2}^a \mrA_\mu^{a_1} \mrA_\nu^{a_2}\right), \nonumber \\
\hOmega_{\mu a}^b &= -(D_\mu B)_a^b = -\left(\partial_\mu B_a^b + A_\mu^{b_1} B_a^{b_2} C_{b_1 b_2}^b - \mrA_\mu^{a_1} B_{a_2}^b C_{a_1 a}^{a_2}\right), \\
\hOmega_{a_1 a_2}^b &= (R_\tau)_{a_1 a_2}^b = B_{a_1}^{b_1} B_{a_2}^{b_2} C_{b_1 b_2}^b - B_{a_3}^b C_{a_1 a_2}^{a_3}. \nonumber
\end{align}
Applying the Hodge star operator \eqref{eq hodge star local} and the inner integral \eqref{eq def inner integration} then yields the YMH gauge action
\begin{equation}
\label{eq YMH action single}
\Act_\text{Gauge}[\homega] = \int_\manM \left( \frac{1}{2}\, g^{\mu_1 \mu_2} g^{\nu_1 \nu_2} h_{b_1 b_2} \hOmega_{\mu_1 \nu_1}^{b_1} \hOmega_{\mu_2 \nu_2}^{b_2} + g^{\mu_1 \mu_2} h^{a_1 a_2} h_{b_1 b_2} (D_{\mu_1} B)_{a_1}^{b_1} (D_{\mu_2} B)_{a_2}^{b_2} + \frac{1}{2}\, h_{b_1 b_2} h^{a_1 a'_1} h^{a_2 a'_2} \hOmega_{a_1 a_2}^{b_1} \hOmega_{a'_1 a'_2}^{b_2} \right) \dvol_\manM.
\end{equation}

\section{Direct sum over the disjoint union of base manifolds}
\label{sec direct sums lie algebroids}

Let $\manM_1, \cdots, \manM_r$ be $r$ manifolds. In this section we will consider $r$ Lie algebroids $(\lieA_k, \manM_k, \rho_k)$ on these manifolds, as well as $r$ transitive Lie algebroids $(\lieA_k, \lieL_k, \manM_k, \rho_k, \iota_k)$ with $\ad^k$ the adjoint representation of $\lieA_k$ on $\lieL_k$. Here $\lieL_k$ is the space of smooth sections of a vector bundle $\manL_k$ over $\manM_k$ with fiber $\kg_k$, a Lie algebra of dimension $n_k$.

We will consider direct sums of these (transitive) Lie algebroids and study the structure of gauge field theories one can construct on these direct sums. 

In this section, for clarity, we will have to use different notations for the direct sum of vector spaces and the direct sum of modules. Two modules $\modM$ and $\modN$ over the same algebra $\algA$ can be composed using either the direct sum of vector spaces, as $\modM \vsoplus \modN$, or composed using the direct sum of modules (over the same algebra), as $\modM \oplus \modN$. As vector spaces, they are the same spaces, but as modules, $\modM \vsoplus \modN$ inherits a module structure over $\algA \oplus \algA$ (this module structure is not given in the definition of $\vsoplus$, it requires an extra proof) and $\modM \oplus \modN$ is a module over $\algA$ (by definition of $\oplus$ in the category of $\algA$-modules).

\subsection{Direct Sums}
\label{subsec direct sums}

Let $\manMsqc \defeq \sqcup_{k=1}^{r} \manM_k = \manM_1 \sqcup \cdots \sqcup \manM_r$ be the disjoint union of the $r$ manifolds $\manM_k$, which is a smooth manifold of possibly non-constant dimension ($\dim \manM_k = m_k$ on each summand $\manM_k$). Let us recall some elementary facts about this disjoint union.

As an associative algebra, $C^\infty(\manMsqc) = \vsoplus_{k=1}^{r} C^\infty(\manM_k)$, where the identification is given as follows. Let $\fsqc \in C^\infty(\manMsqc)$. Define $f_k \in C^\infty(\manM_k)$ as the restriction of $\fsqc$ to $\manM_k \subset \manMsqc$. Conversely, a family $f_k$ of smooth functions $f_k \in C^\infty(\manM_k)$, for $k = 1, \ldots, r$, defines a unique $\fsqc \in C^\infty(\manMsqc)$: since any $x \in \manMsqc$ is an element of one, and only one, $\manM_k$, one defines $\fsqc(x) \defeq f_k(x)$ for $x \in \manM_k$. We will use the notation $\fsqc = \vsoplus_{k=1}^{r} f_k$ in the following. The product  in the associative algebra $C^\infty(\manMsqc)$ corresponds then to the individual products on the $f_k$'s, which is the algebra structure on the direct sum $\vsoplus_{k=1}^{r} C^\infty(\manM_k)$. 

We will also use the fact that $\Gamma(T\manMsqc) = \vsoplus_{k=1}^{r} \Gamma(T\manM_k)$ as a direct sum of Lie algebras and as a $\vsoplus_{k=1}^{r} C^\infty(\manM_k)$-module for the natural induced module structure. Indeed, let $x \in \manMsqc$ be in $\manM_k$. Then a smooth curve $t \mapsto \gamma(t) \in \manMsqc$ such that $\gamma(0) = x$ is necessarily a curve $t \mapsto \gamma(t) \in \manM_k$. This shows that the tangent vector $\dot{\gamma}(0) \in T_x \manMsqc$ belongs to $T_x \manM_k$, so that $T \manMsqc = \sqcup_{k=1}^{r} T \manM_k$. Then, a smooth section $\Xsqc : \manMsqc \to T \manMsqc$ restricts to sections $X_k : \manM_k \to T \manM_k$. Conversely, a collection of $X_k \in \Gamma(T\manM_k)$ defines a unique $\Xsqc \in \Gamma(T\manMsqc)$. It is easy to check that the direct sum of Lie algebras $\vsoplus_{k=1}^{r} \Gamma(T\manM_k)$ identifies with the Lie algebra structure on $\Gamma(T\manMsqc)$, and the same for the module structures. Finally, it is easy to show, with the same kind of reasoning, that as differential algebras, one has $\Omega^\grast(\manMsqc) = \vsoplus_{k=1}^{r} \Omega^\grast(\manM_k)$ (de~Rham forms).

In the present framework of disjoint unions of manifolds, it is convenient to consider fiber bundles on $\manMsqc$ with constant fibers only on the $\manM_k$. That is, a fiber bundle $\manFsqc$ on $\manMsqc$ is the disjoint union $\manFsqc = \sqcup_{k=1}^r \manF_k$ of ordinary fiber bundles $\manF_k$ over $\manM_k$. The typical fiber $F_k$ of $\manF_k$ need not be the same as the typical fiber $F_\ell$ of $\manF_\ell$ for $k \neq \ell$.

In particular, let $\manEsqc$ be a vector bundle over $\manMsqc$, that decomposes as $\manEsqc = \sqcup_{k=1}^r \manE_k$, where $\manE_k$ is a vector bundle on $\manM_k$. As an example, we have previously considered the vector bundle $T \manMsqc = \sqcup_{k=1}^{r} T \manM_k$. The same line of reasoning as for $T \manMsqc$ shows that the space of smooth sections of $\manEsqc$ decomposes as $\Gamma(\manEsqc) = \vsoplus_{k=1}^{r} \Gamma(\manE_k)$. To any $\ssqc \in \Gamma(\manEsqc)$ we associate the restrictions $s_k \defeq \ssqc_{\mid \manM_k} \in \Gamma(\manE_k)$. In the other direction, from a family of $s_k \in \Gamma(\manE_k)$ we define $\ssqc \in \Gamma(\manEsqc)$ as $\ssqc(x) = s_k(x)$ when $x \in \manM_k$. This decomposition will be useful in several occasions. Let us mention $\Gamma(\End(\manEsqc)) = \vsoplus_{k=1}^{r} \Gamma(\End(\manE_k))$ where $\End(\manE) \defeq \manE \otimes \manE^\ast$ is the vector bundle of endomorphisms associated to a vector bundle $\manE$. The decomposition of $\Gamma(\End(\manEsqc))$ is compatible with the decomposition of $\Gamma(\manEsqc)$ in the sense that the natural evaluation map $\Gamma(\End(\manEsqc)) \times \Gamma(\manEsqc) \ni (\asqc, \ssqc) \mapsto \asqc(\ssqc) \in \Gamma(\manEsqc)$ decomposes along the maps $\Gamma(\End(\manE_k)) \times \Gamma(\manE_k) \to  \Gamma(\manE_k)$. The corresponding structures of $C^\infty(\manMsqc)$-modules and $C^\infty(\manM_k)$-modules of these spaces are also compatible.

In the following, we will use the following technical lemma:
\begin{lemma}
\label{lem decomposition maps direct sums}
Let $p \geq 1$, and let $V_i = \vsoplus_{k=1}^{r} V_{i,k}$ for $i=1, \dots, p$ and $W = \vsoplus_{k=1}^{r} W_k$ be $C^\infty(\manMsqc)$-modules, where $V_{i,k}$ and $W_k$ are $C^\infty(\manM_k)$-modules. We suppose that the $C^\infty(\manMsqc)$-module structure on $V_i$ (resp. $W$) is inherited from the $C^\infty(\manM_k)$-module structure on the $V_{i,k}$'s (resp. the $W_k$'s). Let $\alpha : V_1 \times \cdots \times V_p \to W$ be a multi-$C^\infty(\manMsqc)$-linear map. Then $\alpha$ decomposes uniquely as $\alpha = \vsoplus_{k=1}^{r} \alpha_k$ where $\alpha_k : V_{1, k} \times \cdots \times V_{p, k} \to W_k$ are multi-$C^\infty(\manM_k)$-linear maps, and conversely any family of such maps defines a multi-$C^\infty(\manMsqc)$-linear map $\alpha = \vsoplus_{k=1}^{r} \alpha_k$. This implies:
\begin{align*}
\Hom_{C^\infty(\manMsqc)}( V_1 \otimes_{C^\infty(\manMsqc)} \cdots \otimes_{C^\infty(\manMsqc)} V_p, W) 
&\simeq 
\vsoplus_{k=1}^{r} \Hom_{C^\infty(\manM_k)}(V_{1, k} \otimes_{C^\infty(\manM_k)} \cdots \otimes_{C^\infty(\manM_k)} V_{p, k}, W_k).
\end{align*}
Moreover, when $V_1 = \cdots = V_p$, $\alpha$ is symmetric (resp. antisymmetric) if and only if every $\alpha_k$ is symmetric (resp. antisymmetric).
\end{lemma}

\begin{proof}
Let $\pi^{V_i}_k : V_i \to V_{i, k}$ and $\pi^{W}_k : W \to W_{k}$ be the canonical projections, and $i^{V_i}_k : V_{i, k} \to V_i$ and $i^W_k : W_k \to W$ the canonical inclusions. Then, for any $\fsqc = \vsoplus_{k=1}^{r} f_k \in C^\infty(\manMsqc)$ , any $v_{i, k} \in V_{i, k}$, and any $w \in W$, one has
\begin{align}
\label{eq hf iV v piW w}
\fsqc i^{V_i}_k(v_{i, k}) &= i^{V_i}_k (f_{k} v_{i, k}),
&
\pi^W_k (\fsqc w) &= f_{k} \pi^W_k (w).
\end{align}
Let us decompose $\alpha$ along maps $\alpha^{k}_{k_1, \dots, k_p} : V_{1, k_1} \times \cdots \times V_{p, k_p} \to W_k$ defined by 
\begin{equation}
\label{eq alpha decomposition}
\alpha^{k}_{k_1, \dots, k_p}(v_{1, k_1}, \dots, v_{p, k_p}) = \pi^{W}_k \circ \alpha( i^{V_1}_{k_1}(v_{1, k_1}), \dots, i^{V_p}_{k_p}(v_{p, k_p}))
\end{equation}
for any $v_{i, \ell} \in V_{i, \ell}$. By construction, $\alpha$ can be reconstructed from the family $(\alpha^k_{k_1, \ldots, k_p})_{k, k_1, \dots, k_p}$ as 
\begin{equation}
\label{eq alpha reconstruction}
\alpha(v_1, \dots, v_p) = \vsoplus_{k=1}^{r} {\textstyle \sum_{k_1, \dots, k_p = 1}^{r}} \alpha^k_{k_1, \ldots, k_p}(\pi^{V_1}_{k_1}(v_{1}), \dots, \pi^{V_p}_{k_p}(v_{p}))
\end{equation}
for any $v_\ell \in V_\ell$, so that $\alpha \mapsto (\alpha^k_{k_1, \ldots, k_p})_{k, k_1, \dots, k_p}$ is a one-to-one correspondence.

For $i=1, \ldots, p$, let $\fsqc_i = \vsoplus_{\ell=1}^{r} f_{i, \ell} \in C^\infty(\manMsqc)$ and $v_i = \vsoplus_{\ell=1}^{r} v_{i, \ell} \in V_i$. Then, using \eqref{eq alpha decomposition}, and the multi-$C^\infty(\manMsqc)$-linearity of $\alpha$, one has 
\begin{align*}
\alpha^{k}_{k_1, \dots, k_p}(f_{1, k_1} v_{1, k_1}, \ldots, f_{p, k_p} v_{p, k_p}) = f_{1, k} \cdots f_{p, k} \alpha^k_{k_1, \ldots, k_p}(v_{1, k_1}, \ldots, v_{p, k_p})
\end{align*}
We can choose the $\fsqc_i$'s with $f_{i, \ell} = \delta_{k_i, \ell} \bbbone$, so that these relations reduce to  
\begin{align*}
\alpha^k_{k_1, \ldots, k_p}( v_{1, k_1}, \ldots, v_{p, k_p}) = \delta_{k_1,k} \cdots \delta_{k_p,k} \alpha^k_{k_1, \ldots, k_p}(v_{1, k_1}, \ldots, v_{p, k_p})
\end{align*}
This implies that $\alpha^k_{k_1, \ldots, k_p} = 0$ unless $k_1 = \cdots = k_p = k$. The only non zero maps $\alpha_k \defeq \alpha^k_{k, \ldots, k} : V_{1, k} \times \cdots \times V_{p, k} \to W_k$ are multi-$C^\infty(\manM_k)$-linear maps and \eqref{eq alpha reconstruction} reduces to $\alpha = \vsoplus_{k=1}^{r} \alpha_k$. Conversely, any family of multi-$C^\infty(\manM_k)$-linear maps $\alpha_k$ directly defines a multi-$C^\infty(\manMsqc)$-linear map $\alpha(v_1, \dots, v_p) \defeq \vsoplus_{k=1}^{r} \alpha_k(\pi^{V_1}_k(v_1), \dots, \pi^{V_p}_k(v_p))$, and symmetry or antisymmetry clearly holds for $\alpha$ if and only if it holds for each $\alpha_k$.
\end{proof}

In case one has $\manM_1 = \dots = \manM_r = \manM$, the distinction between the direct sum of vector spaces and modules is important to help us remember that $\Gamma(T\manMsqc) = \vsoplus_{k=1}^{r} \Gamma(T\manM_k)$, $\Omega^\grast(\manMsqc) = \vsoplus_{k=1}^{r} \Omega^\grast(\manM_k)$, and $\Gamma(\manEsqc) = \vsoplus_{k=1}^{r} \Gamma(\manE_k)$ are considered here as modules over $C^\infty(\manMsqc) = \vsoplus_{k=1}^{r} C^\infty(\manM_k)$ but not as modules over $C^\infty(\manM)$.

\begin{proposition}[Direct sum Lie algebroids]
\label{prop direct sum lie algebroids}
Let $(\lieA_k, \manM_k, \rho_k)$, for $k=1, \ldots, r$, be $r$ Lie algebroids. Then $\lieAsqc \defeq \vsoplus_{k=1}^{r} \lieA_k$, equipped with the componentwise Lie bracket $[\vsoplus_{k=1}^{r} \kX_k, \vsoplus_{k=1}^{r} \kY_k] \defeq \vsoplus_{k=1}^{r} [\kX_k, \kY_k]$, is a Lie algebroid over $\manMsqc \defeq \sqcup_{k=1}^{r} \manM_k$ with anchor map $\rhosqc \defeq  \vsoplus_{k=1}^{r} \rho_k$ along the direct sums.

Let $(\lieA_k, \lieL_k, \manM_k, \rho_k, \iota_k)$, for $k=1, \ldots, r$, be $r$ transitive Lie algebroids. Then $\lieAsqc \defeq \vsoplus_{k=1}^{r} \lieA_k$ is a transitive Lie algebroid over $\manMsqc \defeq \sqcup_{k=1}^{r} \manM_k$ with anchor map $\rhosqc \defeq  \vsoplus_{k=1}^{r} \rho_k$, with kernel $\lieLsqc \defeq \vsoplus_{k=1}^{r} \lieL_k$, and with inclusion $\iotasqc \defeq \vsoplus_{k=1}^{r} \iota_k$ along the direct sums.

The adjoint representation $\adsqc$ of $\lieAsqc$ on $\lieLsqc$ is given component-wise: $\adsqc_{\kXsqc} (\gammasqc) = \vsoplus_{k=1}^{r} \ad^k_{\kX_k} (\gamma_k)$ for any $\kXsqc = \vsoplus_{k=1}^{r} \kX_k \in \lieAsqc$ and $\gammasqc = \vsoplus_{k=1}^{r} \gamma_k \in \lieLsqc$.
\end{proposition}

Before we enter into the proof, notice here an important point about the definition of $\lieLsqc$. The direct sum for the construction of $\lieLsqc$ is \emph{the direct sum of vector spaces},  as the use of the symbol $\vsoplus$ emphasizes, where every vector space $\lieL_k$ is also a $C^\infty(\manM_k)$-module. Then this direct sum inherits a natural module structure over $C^\infty(\manMsqc)$. As modules, one has $\lieL_k = \Gamma(\manL_k)$ where $\manL_k$ is a vector bundle over $\manM_k$ with fiber $\kg_k$. One has $\lieLsqc = \Gamma(\manLsqc)$ where $\manLsqc = \sqcup_{k=1}^r \manL_k$ is a vector bundle over $\manMsqc$ with non-constant fibers, and the fiber of $\manL_k$ is a Lie algebra $\kg_k$. 

\begin{proof}
Since each $\lieA_k$ is a finite projective $C^\infty(\manM_k)$-module, there exist $C^\infty(\manM_k)$-modules $Q_k$ and integers $N_k \in \bbN$ such that $\lieA_k \oplus Q_k \simeq C^\infty(\manM_k)^{N_k}$. Setting $N \defeq \max_{1 \leq k \leq r} N_k$ and $Q'_k \defeq Q_k \oplus C^\infty(\manM_k)^{N - N_k}$ gives $\lieAsqc \oplus (\vsoplus_{k=1}^{r} Q'_k) \simeq C^\infty(\manMsqc)^N$, so $\lieAsqc$ is a finite projective $C^\infty(\manMsqc)$-module. The anchor map $\rhosqc : \lieAsqc \to \Gamma(T\manMsqc)$ defined by $\rhosqc \defeq  \vsoplus_{k=1}^{r} \rho_k$ is by construction compatible with the module structures over the algebra $C^\infty(\manMsqc) = \vsoplus_{k=1}^{r} C^\infty(\manM_k)$. Since the Lie brackets on the spaces $\lieAsqc$ and $\Gamma(T\manMsqc)$ are inherited from the direct sums, $\rhosqc$ is also a morphism of Lie algebras. Finally, for any $\kXsqc, \kYsqc \in \lieAsqc$ and $\fsqc \in C^\infty(\manMsqc)$, the computation of $[\kXsqc, \fsqc \kYsqc]$ decomposes along the direct sums (for $\kXsqc$, $\kYsqc$ and $\fsqc$) and gives the Leibniz rule.

For transitive Lie algebroids, the surjectivity of $\rhosqc$ is a direct consequence of the surjectivity of all the $\rho_k$. The kernel of $\rhosqc$ decomposes along the kernels of the $\rho_k$'s, the direct sum (of vector spaces) defining $\lieLsqc$ collects these kernels, and the proposed morphism $\iotasqc$ injects $\lieLsqc$ into $\lieAsqc$. Finally, the componentwise formula for $\adsqc$ follows immediately from $\iotasqc(\vsoplus_{k=1}^{r} \ad^k_{\kX_k}(\gamma_k)) = \vsoplus_{k=1}^{r} [\kX_k, \iota_k(\gamma_k)] = [\kXsqc, \iotasqc(\gammasqc)]$.
\end{proof}

\subsection{Differential Calculi}
\label{subsec differential calculi direct sums}

Let us introduce the following useful maps. Let $\pi^{\infty}_k : C^\infty(\manMsqc) \to C^\infty(\manM_k)$, $\pi^\lieAlgd_k : \lieAsqc \to \lieA_k$ and $\pi^\lieKernel_k : \lieLsqc \to \lieL_k$ be the projections on the $k$-th direct summand.  Let $i^{\infty}_k : C^\infty(\manM_k) \to C^\infty(\manMsqc)$, $i^\lieAlgd_k : \lieA_k \to \lieAsqc$, and $i^\lieKernel_k : \lieL_k \to \lieLsqc$ be the natural injective maps defined by the direct sums, which associate to $a_k$ the element $0 \vsoplus \cdots \vsoplus 0 \vsoplus a_k \vsoplus 0 \vsoplus \cdots \vsoplus 0$ where $a_k$ is at the $k$-th position. It is easy to check that $\pi^{\infty}_k$ and $i^{\infty}_k$ are morphisms of associative algebras (with $i^\infty_k$ non-unital for $r \geq 2$), and that $\pi^\lieAlgd_k$, $i^\lieAlgd_k$, $\pi^\lieKernel_k$, and $i^\lieKernel_k$ are morphisms of Lie algebras. These morphisms can be combined in different ways. In particular, one has $\pi^{\infty}_k \circ i^{\infty}_\ell = \delta_{k \ell} \Id_{C^\infty(\manM_k)}$, $\pi^\lieAlgd_k \circ i^\lieAlgd_\ell = \delta_{k \ell} \Id_{\lieA_k}$, and $\pi^\lieKernel_k \circ i^\lieKernel_\ell = \delta_{k \ell} \Id_{\lieL_k}$. In the following, we will use the obvious notations $\fsqc = \vsoplus_{k=1}^{r} f_k, \gsqc = \vsoplus_{k=1}^{r} g_k \in C^\infty(\manMsqc)$, $\kXsqc = \vsoplus_{k=1}^{r} \kX_k, \kYsqc = \vsoplus_{k=1}^{r} \kY_k \in \lieAsqc$, and $\gammasqc = \vsoplus_{k=1}^{r} \gamma_k \in \lieLsqc$.

\medskip
For any $k$, let us define $\Pi^\infty_{\vsoplus,k} : \vsoplus_{\ell=1}^{r} \Omega^\grast(\lieA_\ell) \to \Omega^\grast(\lieA_k)$ and $\Pi^\lieKernel_{\vsoplus,k} : \vsoplus_{\ell=1}^{r} \Omega^\grast(\lieA_\ell, \lieL_\ell) \to \Omega^\grast(\lieA_k, \lieL_k)$ as the natural projections along the direct summation. In the same way, let us define $I^\infty_{k,\vsoplus} : \Omega^\grast(\lieA_k) \to \vsoplus_{\ell=1}^{r} \Omega^\grast(\lieA_\ell)$ and $I^\lieKernel_{k,\vsoplus} : \Omega^\grast(\lieA_k, \lieL_k) \to \vsoplus_{\ell=1}^{r} \Omega^\grast(\lieA_\ell, \lieL_\ell)$ as the natural inclusions. By construction, these natural projections are surjective and these natural inclusions are injective.

\begin{proposition}\label{prop Pi-infinity-sqcup-k Pi-kernel-sqcup-k I-infinity-k-sqcup I-kernel-k-sqcup}
(i) The maps $\Pi^\infty_{\vsoplus,k}$ and $I^\infty_{k,\vsoplus}$ are morphisms of graded commutative differential algebras. The maps $\Pi^\lieKernel_{\vsoplus,k}$ and $I^\lieKernel_{k,\vsoplus}$ are morphisms of graded differential Lie algebras.

(ii) For any $\omega \in \vsoplus_{\ell=1}^{r} \Omega^\grast(\lieA_\ell, \lieL_\ell)$ and any $\alpha \in \vsoplus_{\ell=1}^{r} \Omega^\grast(\lieA_\ell)$, one has $\Pi^\lieKernel_{\vsoplus,k}(\alpha \omega) = \Pi^\infty_{\vsoplus,k}(\alpha) \Pi^\lieKernel_{\vsoplus,k}(\omega)$. For any $\omega_k \in \Omega^\grast(\lieA_k, \lieL_k)$ and $\alpha_k \in \Omega^\grast(\lieA_k)$, one has $I^\lieKernel_{k,\vsoplus}(\alpha_k \omega_k) = I^\infty_{k,\vsoplus}(\alpha_k) I^\lieKernel_{k,\vsoplus}(\omega_k)$.
\end{proposition}

\begin{proof}
This is a direct consequence of the definitions of these canonical maps.
\end{proof}

\begin{proposition}\label{prop Pi-infinity-sqcup-k Pi-kernel-sqcup-k}
Let 
$(\lieAlgdSrc, \lieKerSrc, \manMSrc, \ancSrc) = (\lieAsqc, \lieLsqc, \manMsqc, \rhosqc)$, 
$(\lieAlgdTgt, \lieKerTgt, \manMTgt, \ancTgt) = (\lieA_k, \lieL_k, \manM_k, \rho_k)$, 
$\mapAlgdTS = i^\lieAlgd_k : \lieA_k \to \lieAsqc$, 
$\mapInftyST = \pi^{\infty}_k : C^\infty(\manMsqc) \to C^\infty(\manM_k)$,  
$\mapKernelST = \pi^\lieKernel_k : \lieLsqc \to \lieL_k$, and 
$\mapFunTS = i^{\infty}_k : C^\infty(\manM_k) \to C^\infty(\manMsqc)$. 

(i) Then Hyp.~\ref{hyp diff calculi 1}, Hyp.~\ref{hyp diff calculi 2}, and Hyp.~\ref{hyp diff calculi 3} hold:
\begin{gather*}
\begin{aligned}
&\text{(Hyp.~\ref{hyp diff calculi 1})}
&
i^\lieAlgd_k (g_k \kY_k) &= i^{\infty}_k(g_k) i^\lieAlgd_k(\kY_k),
&
\pi^{\infty}_k( i^{\infty}_k(g_k) \fsqc) &= g_k \pi^{\infty}_k(\fsqc),
&
\pi^\lieKernel_k( i^{\infty}_k(g_k) \gammasqc) &= g_k \pi^\lieKernel_k( \gammasqc),
\end{aligned}
\\
\begin{aligned}
&\text{(Hyp.~\ref{hyp diff calculi 2})}
&
\rho_k(\kY_k) \cdotaction \pi^{\infty}_k(\fsqc) &= \pi^{\infty}_k( \rhosqc \circ i^\lieAlgd_k(\kY_k) \cdotaction \fsqc),
&
\ad^k_{\kY_k} \pi^\lieKernel_k(\gammasqc) &= \pi^\lieKernel_k( \adsqc_{i^\lieAlgd_k(\kY_k)} \gammasqc),
\end{aligned}
\\
\begin{aligned}
&\text{(Hyp.~\ref{hyp diff calculi 3} (c))}
&
\pi^\lieKernel_k(\fsqc \gammasqc) = \pi^{\infty}_k(\fsqc) \pi^\lieKernel_k(\gammasqc),
\end{aligned}
\end{gather*}
$i^{\infty}_k$ (Hyp.~\ref{hyp diff calculi 1}) and $\pi^{\infty}_k$ (Hyp.~\ref{hyp diff calculi 3} (a)) are morphisms of associative algebras, and $i^\lieAlgd_k$ (Hyp.~\ref{hyp diff calculi 2}) and $\pi^\lieKernel_k$ (Hyp.~\ref{hyp diff calculi 3} (b)) are morphisms of Lie algebras.

(ii) We denote by $\Pi^\infty_{\sqcup,k} : (\Omega^\grast(\lieAsqc), \hd_{\lieAsqc}) \to (\Omega^\grast(\lieA_k), \hd_{\lieA_k})$ and $\Pi^\lieKernel_{\sqcup,k} : (\Omega^\grast(\lieAsqc, \lieLsqc), \hd_\sqcup) \to (\Omega^\grast(\lieA_k, \lieL_k), \hd_k)$ the corresponding maps of Lemma~\ref{lemma Phi map}, given by 
\begin{align*}
\Pi^\infty_{\sqcup,k}(\alphasqc)(\kY_{k,1}, \dots, \kY_{k,p}) &\defeq \pi^{\infty}_k \circ \alphasqc( i^\lieAlgd_k(\kY_{k,1}), \dots, i^\lieAlgd_k(\kY_{k,p}))
\\
\Pi^\lieKernel_{\sqcup,k}(\omegasqc)(\kY_{k,1}, \dots, \kY_{k,q}) &\defeq \pi^{\lieKernel}_k \circ \omegasqc( i^\lieAlgd_k(\kY_{k,1}), \dots, i^\lieAlgd_k(\kY_{k,q}))
\end{align*}
for any $p, q \geq 0$, any $\alphasqc \in \Omega^p(\lieAsqc)$, any $\omegasqc \in \Omega^q(\lieAsqc, \lieLsqc)$, and any $\kY_{k,\ell} \in \lieA_k$.
By Corollary ~\ref{corollary Phi differential structures}, $\Pi^\infty_{\sqcup,k}$ is a morphism of graded-commutative associative differential algebras, and $\Pi^\lieKernel_{\sqcup,k}$ is a morphism of graded differential Lie algebras. Using Lemma ~\ref{lemma Phi algebraic structures}, one has $\Pi^\lieKernel_{\sqcup,k}(\alphasqc \omegasqc) = \Pi^\infty_{\sqcup,k}(\alphasqc) \Pi^\lieKernel_{\sqcup,k}(\omegasqc)$ for any $\alphasqc \in \Omega^p(\lieAsqc)$ and $\omegasqc \in \Omega^q(\lieAsqc, \lieLsqc)$.

(iii) The maps $\Pi^\infty_{\sqcup,k}$ and $\Pi^\lieKernel_{\sqcup,k}$ are surjective.
\end{proposition}

\begin{proof}
It is straightforward to check all the relations in (i). Then (ii) is a direct consequence. For (iii), let us show that $\Pi^\lieKernel_{\sqcup,k}$ is surjective. For any $\omega_k \in \Omega^p(\lieA_k, \lieL_k)$ and any $\kXsqc_1, \dots, \kXsqc_p \in \lieAsqc$, let us define $\omegasqc( \kXsqc_1, \dots, \kXsqc_p) = i^\lieKernel_k \circ \omega_k(\pi^\lieAlgd_k(\kXsqc_1), \dots, \pi^\lieAlgd_k(\kXsqc_p))$. Then $\omegasqc \in \Omega^p(\lieAsqc, \lieLsqc)$ and  $\Pi^\lieKernel_{\sqcup,k}(\omegasqc) = \omega_k$. A similar construction shows that $\Pi^\infty_{\sqcup,k}$ is surjective.
\end{proof}

\begin{proposition}\label{prop I-infinity-k I-kernel-k-sqcup}
Let 
$(\lieAlgdSrc, \lieKerSrc, \manMSrc, \ancSrc) = (\lieA_k, \lieL_k, \manM_k, \rho_k)$, 
$(\lieAlgdTgt, \lieKerTgt, \manMTgt, \ancTgt) = (\lieAsqc, \lieLsqc, \manMsqc, \rhosqc)$, 
$\mapAlgdTS = \pi^\lieAlgd_k : \lieAsqc \to \lieA_k$, 
$\mapInftyST = i^{\infty}_k : C^\infty(\manM_k) \to C^\infty(\manMsqc)$,  
$\mapKernelST = i^\lieKernel_k : \lieL_k \to \lieLsqc$, and 
$\mapFunTS = \pi^{\infty}_k : C^\infty(\manMsqc) \to C^\infty(\manM_k)$. 

(i) Then Hyp.~\ref{hyp diff calculi 1}, Hyp.~\ref{hyp diff calculi 2}, and Hyp.~\ref{hyp diff calculi 3} hold:
\begin{gather*}
\begin{aligned}
&\text{(Hyp.~\ref{hyp diff calculi 1})}
&
\pi^\lieAlgd_k (\gsqc \kYsqc) &= \pi^{\infty}_k(\gsqc) \pi^\lieAlgd_k(\kYsqc),
&
i^{\infty}_k( \pi^{\infty}_k(\gsqc) f_k) &= \gsqc i^{\infty}_k(f_k),
&
i^\lieKernel_k( \pi^{\infty}_k(\gsqc) \gamma_k) &= \gsqc i^\lieKernel_k( \gamma_k),
\end{aligned}
\\
\begin{aligned}
&\text{(Hyp.~\ref{hyp diff calculi 2})}
&
\rhosqc(\kYsqc) \cdotaction i^{\infty}_k(f_k) &= i^{\infty}_k( \rho_k \circ \pi^\lieAlgd_k(\kYsqc) \cdotaction f_k),
&
\adsqc_{\kYsqc} i^\lieKernel_k(\gamma_k) &= i^\lieKernel_k( \ad^k_{\pi^\lieAlgd_k(\kYsqc)} \gamma_k),
\end{aligned}
\\
\begin{aligned}
&\text{(Hyp.~\ref{hyp diff calculi 3} (c))}
&
i^\lieKernel_k(f_k \gamma_k) = i^{\infty}_k(f_k) i^\lieKernel_k(\gamma_k),
\end{aligned}
\end{gather*}
$\pi^{\infty}_k$ (Hyp.~\ref{hyp diff calculi 1}) and $i^{\infty}_k$ (Hyp.~\ref{hyp diff calculi 3} (a)) are morphisms of associative algebras, and $\pi^\lieAlgd_k$ (Hyp.~\ref{hyp diff calculi 2}) and $i^\lieKernel_k$ (Hyp.~\ref{hyp diff calculi 3} (b)) are morphisms of Lie algebras.

(ii) We denote by $I^\infty_{k,\sqcup} : (\Omega^\grast(\lieA_k), \hd_{\lieA_k}) \to (\Omega^\grast(\lieAsqc), \hd_{\lieAsqc})$ and $I^\lieKernel_{k,\sqcup} : (\Omega^\grast(\lieA_k, \lieL_k), \hd_k) \to (\Omega^\grast(\lieAsqc, \lieLsqc), \hd_\sqcup)$ the corresponding maps of Lemma~\ref{lemma Phi map}, given by
\begin{align*}
I^\infty_{k,\sqcup}(\alpha_k)(\kYsqc_{1}, \dots, \kYsqc_{p}) &\defeq i^{\infty}_k \circ \alpha_k( \pi^\lieAlgd_k(\kYsqc_{1}), \dots, \pi^\lieAlgd_k(\kYsqc_{p}))
\\
I^\lieKernel_{k,\sqcup}(\omega_k)(\kYsqc_{1}, \dots, \kYsqc_{q}) &\defeq i^{\lieKernel}_k \circ \omega_k( \pi^\lieAlgd_k(\kYsqc_{1}), \dots, \pi^\lieAlgd_k(\kYsqc_{q}))
\end{align*}
for any $p, q \geq 0$, any $\alpha_k \in \Omega^p(\lieA_k)$, any $\omega_k \in \Omega^q(\lieA_k, \lieL_k)$, and any $\kYsqc_{\ell} \in \lieAsqc$.
By Corollary ~\ref{corollary Phi differential structures}, $I^\infty_{k,\sqcup}$ is a morphism of graded-commutative associative differential algebras, and $I^\lieKernel_{k,\sqcup}$ is a morphism of graded differential Lie algebras. Using Lemma ~\ref{lemma Phi algebraic structures}, one has $I^\lieKernel_{k,\sqcup}(\alpha_k \omega_k) = I^\infty_{k,\sqcup}(\alpha_k) I^\lieKernel_{k,\sqcup}(\omega_k)$ for any $\alpha_k \in \Omega^p(\lieA_k)$ and $\omega_k \in \Omega^q(\lieA_k, \lieL_k)$.

(iii) The maps $I^\infty_{k,\sqcup}$ and $I^\lieKernel_{k,\sqcup}$ are injective.
\end{proposition}

\begin{proof}
It is straightforward to check all the relations in (i). Then (ii) is a direct consequence. For (iii), let us show that $I^\lieKernel_{k,\sqcup}$ is injective. For any $\omega_k \in \Omega^p(\lieA_k, \lieL_k)$ and any $\kYsqc_1, \dots, \kYsqc_p \in \lieAsqc$, one has $I^\lieKernel_{k,\sqcup}(\omega_k)(\kYsqc_1, \dots, \kYsqc_p) = i^\lieKernel_k \circ \omega_k (\pi^\lieAlgd_k(\kYsqc_1), \dots, \pi^\lieAlgd_k(\kYsqc_p))$. Then $I^\lieKernel_{k,\sqcup}$ is injective since $i^\lieKernel_k$ is injective and $\pi^\lieAlgd_k$ is surjective. A similar construction shows that $I^\infty_{k,\sqcup}$ is injective.
\end{proof}

Let us consider the maps 
\begin{align}
\label{eq Pi-infinity Pi-kernel-sqcup-vsoplus}
\Pi^\infty_{\sqcup,\vsoplus} \defeq \vsoplus_{k=1}^{r} \Pi^\infty_{\sqcup,k} : \Omega^\grast(\lieAsqc) 
&\to \vsoplus_{k=1}^{r} \Omega^\grast(\lieA_k),
&
\Pi^\lieKernel_{\sqcup,\vsoplus} \defeq \vsoplus_{k=1}^{r} \Pi^\lieKernel_{\sqcup,k} : \Omega^\grast(\lieAsqc, \lieLsqc) 
&\to \vsoplus_{k=1}^{r} \Omega^\grast(\lieA_k, \lieL_k),
\end{align}
where $(\vsoplus_{k=1}^{r} \Pi^\infty_{\sqcup,k})(\omegasqc) = \vsoplus_{k=1}^{r} \Pi^\infty_{\sqcup,k}(\omegasqc)$ and $(\vsoplus_{k=1}^{r} \Pi^\lieKernel_{\sqcup,k})(\omegasqc) = \vsoplus_{k=1}^{r} \Pi^\lieKernel_{\sqcup,k}(\omegasqc)$. In the same way, let us consider the maps 
\begin{align}
\label{eq I-infinity I-kernel-vsoplus-sqcup}
I^\infty_{\vsoplus,\sqcup} \defeq \vsoplus_{k=1}^{r} I^\infty_{k,\sqcup} : \vsoplus_{k=1}^{r} \Omega^\grast(\lieA_k) 
&\to \Omega^\grast(\lieAsqc), 
&
I^\lieKernel_{\vsoplus,\sqcup} \defeq \vsoplus_{k=1}^{r} I^\lieKernel_{k,\sqcup} : \vsoplus_{k=1}^{r} \Omega^\grast(\lieA_k, \lieL_k) 
&\to \Omega^\grast(\lieAsqc, \lieLsqc),
\end{align}
where $(\vsoplus_{k=1}^{r} I^\infty_{k,\sqcup})(\vsoplus_{k=1}^{r} \omega_k) = \sum_{k=1}^{r} I^\infty_{k,\sqcup}(\omega_k)$ and $(\vsoplus_{k=1}^{r} I^\lieKernel_{k,\sqcup})(\vsoplus_{k=1}^{r} \omega_k) = \sum_{k=1}^{r} I^\lieKernel_{k,\sqcup}(\omega_k)$.

\begin{proposition}\label{prop Pi-infinity-sqcup-vsoplus Pi-kernel-sqcup-vsoplus I-infinity-vsoplus-sqcup I-kernel-vsoplus-sqcup}
(i) One has $\Pi^\infty_{\sqcup,k} \circ I^\infty_{\ell,\sqcup} = \delta_{k \ell} \Id_{\Omega^\grast(\lieA_k)}$ and $\Pi^\lieKernel_{\sqcup,k} \circ I^\lieKernel_{\ell,\sqcup} = \delta_{k \ell} \Id_{\Omega^\grast(\lieA_k, \lieL_k)}$, so that $\Pi^\infty_{\sqcup,\vsoplus} \circ I^\infty_{\vsoplus,\sqcup} = \Id_{\vsoplus_{k=1}^{r} \Omega^\grast(\lieA_k)}$ and $\Pi^\lieKernel_{\sqcup,\vsoplus} \circ I^\lieKernel_{\vsoplus,\sqcup} = \Id_{\vsoplus_{k=1}^{r} \Omega^\grast(\lieA_k, \lieL_k)}$.

(ii) For any $\alphasqc \in \Omega^\grast(\lieAsqc)$ and $\omegasqc \in \Omega^\grast(\lieAsqc, \lieLsqc)$, one has $\Pi^\lieKernel_{\sqcup,\vsoplus}(\alphasqc \omegasqc) = \Pi^\infty_{\sqcup,\vsoplus}(\alphasqc) \Pi^\lieKernel_{\sqcup,\vsoplus}(\omegasqc)$.

(iii) For any $\alpha = \vsoplus_{k=1}^{r} \alpha_k \in \vsoplus_{k=1}^{r} \Omega^\grast(\lieA_k)$ and $\omega = \vsoplus_{k=1}^{r} \omega_k \in \vsoplus_{k=1}^{r} \Omega^\grast(\lieA_k, \lieL_k)$, one has $I^\lieKernel_{\vsoplus,\sqcup}(\alpha \omega) = I^\infty_{\vsoplus,\sqcup}(\alpha) I^\lieKernel_{\vsoplus,\sqcup}(\omega)$.
\end{proposition}

\begin{proof}
(i) is a direct consequence of $\pi^\lieAlgd_k \circ i^\lieAlgd_\ell = \delta_{k \ell} \Id_{\lieA_k}$, $\pi^{\infty}_k \circ i^{\infty}_\ell = \delta_{k \ell} \Id_{C^\infty(\manM_k)}$, and $\pi^\lieKernel_k \circ i^\lieKernel_\ell = \delta_{k \ell} \Id_{\lieL_k}$.

For (ii), it is straightforward to check starting from the relation in Prop.~\ref{prop Pi-infinity-sqcup-k Pi-kernel-sqcup-k}~(ii): $\Pi^\lieKernel_{\sqcup,k}(\alphasqc \omegasqc) = \Pi^\infty_{\sqcup,k}(\alphasqc) \Pi^\lieKernel_{\sqcup,k}(\omegasqc)$ for any $\alphasqc \in \Omega^p(\lieAsqc)$ and $\omegasqc \in \Omega^q(\lieAsqc, \lieLsqc)$. For (iii), expanding the right-hand side gives $I^\infty_{\vsoplus,\sqcup}(\alpha) I^\lieKernel_{\vsoplus,\sqcup}(\omega) = \sum_{k=1}^{r} I^\infty_{k,\sqcup}(\alpha_k) I^\lieKernel_{k,\sqcup}(\omega_k) + \sum_{k \neq \ell} I^\infty_{k,\sqcup}(\alpha_k) I^\lieKernel_{\ell,\sqcup}(\omega_\ell)$. By Prop.~\ref{prop I-infinity-k I-kernel-k-sqcup}~(ii), the diagonal sum equals $\sum_{k=1}^{r} I^\lieKernel_{k,\sqcup}(\alpha_k \omega_k) = I^\lieKernel_{\vsoplus,\sqcup}(\alpha \omega)$. Moreover, every off-diagonal term with $k \neq \ell$ vanishes because in the shuffle product formula each summand contains a product of the form $i^\infty_k(f_k)\, i^\lieKernel_\ell(\gamma_\ell) = 0$ (as the two factors lie in distinct direct summands).
\end{proof}

\begin{proposition}
\label{prop direct sum form decomposition global}
Let $(\lieA_k, \lieL_k, \manM_k, \rho_k, \iota_k)$, for $k=1, \ldots, r$, be $r$ transitive Lie algebroids, $\lieAsqc \defeq \vsoplus_{k=1}^{r} \lieA_k$ and $\lieLsqc \defeq \vsoplus_{k=1}^{r} \lieL_k$ as in Prop.~\ref{prop direct sum lie algebroids}.

(i) As graded-commutative associative differential algebras and $C^\infty(\manMsqc)$-bimodules, $\Pi^\infty_{\sqcup,\vsoplus}$ realizes an isomorphism with inverse $I^\infty_{\vsoplus,\sqcup}$
\begin{align*}
(\Omega^\grast(\lieAsqc), \hd_{\lieAsqc}) \simeq (\vsoplus_{k=1}^{r} \Omega^\grast(\lieA_k), \vsoplus_{k=1}^{r} \hd_{\lieA_k})
\end{align*}

(ii) As graded differential Lie algebras and $\Omega^\grast(\lieAsqc)$ graded modules, $\Pi^\lieKernel_{\sqcup,\vsoplus}$ realizes an isomorphism with inverse $I^\lieKernel_{\vsoplus,\sqcup}$
\begin{align*}
(\Omega^\grast(\lieAsqc, \lieLsqc), \hd_\sqcup) \simeq (\vsoplus_{k=1}^{r} \Omega^\grast(\lieA_k, \lieL_k), \vsoplus_{k=1}^{r} \hd_k) 
\end{align*}
\end{proposition}

\begin{proof}
In degree $p = 0$, $\Omega^0(\lieAsqc) = C^\infty(\manMsqc) = \vsoplus_{k=1}^{r} C^\infty(\manM_k)$ and $\Omega^0(\lieAsqc, \lieLsqc) = \lieLsqc = \vsoplus_{k=1}^{r} \lieL_k$, on which $\Pi^\infty_{\sqcup,\vsoplus}$ and $\Pi^\lieKernel_{\sqcup,\vsoplus}$ are the canonical identifications with inverses $I^\infty_{\vsoplus,\sqcup}$ and $I^\lieKernel_{\vsoplus,\sqcup}$. For any $p \geq 1$, applying Lemma~\ref{lem decomposition maps direct sums} (including preservation of antisymmetry) to $\alphasqc \in \Omega^p(\lieAsqc)$ yields the unique decomposition $\alphasqc = \vsoplus_{k=1}^{r} \alpha_k$ with $\alpha_k \in \Omega^p(\lieA_k)$. By \eqref{eq alpha decomposition} and \eqref{eq alpha reconstruction}, one has $\alpha_k = \Pi^\infty_{\sqcup,k}(\alphasqc)$ and $\alphasqc = \sum_{k=1}^{r} I^\infty_{k,\sqcup}(\alpha_k) = I^\infty_{\vsoplus,\sqcup}(\Pi^\infty_{\sqcup,\vsoplus}(\alphasqc))$. Combined with Prop.~\ref{prop Pi-infinity-sqcup-vsoplus Pi-kernel-sqcup-vsoplus I-infinity-vsoplus-sqcup I-kernel-vsoplus-sqcup}~(i), this proves that $\Pi^\infty_{\sqcup,\vsoplus}$ is a linear isomorphism with inverse $I^\infty_{\vsoplus,\sqcup}$. The exact same argument applies to $\Pi^\lieKernel_{\sqcup,\vsoplus}$ and $I^\lieKernel_{\vsoplus,\sqcup}$.

Because each component $\Pi^\infty_{\sqcup,k}$ is a morphism of graded-commutative associative algebras and each $\Pi^\lieKernel_{\sqcup,k}$ is a morphism of graded Lie algebras (Prop.~\ref{prop Pi-infinity-sqcup-k Pi-kernel-sqcup-k}~(ii)), and the product and bracket on the direct sums $\vsoplus_{k=1}^{r}$ are defined componentwise, $\Pi^\infty_{\sqcup,\vsoplus}$ is a morphism of graded-commutative associative algebras (and in particular of $C^\infty(\manMsqc)$-bimodules, by restricting to degree $0$) and $\Pi^\lieKernel_{\sqcup,\vsoplus}$ is a morphism of graded Lie algebras. Compatibility with the graded module structures follows from Prop.~\ref{prop Pi-infinity-sqcup-vsoplus Pi-kernel-sqcup-vsoplus I-infinity-vsoplus-sqcup I-kernel-vsoplus-sqcup}~(ii)--(iii).

Compatibility with the differentials follows directly from the componentwise relations established in Prop.~\ref{prop Pi-infinity-sqcup-k Pi-kernel-sqcup-k}~(ii) (via Hyp.~\ref{hyp diff calculi 2} and Corollary~\ref{corollary Phi differential structures}), namely $\Pi^\infty_{\sqcup,k} \circ \hd_{\lieAsqc} = \hd_{\lieA_k} \circ \Pi^\infty_{\sqcup,k}$ and $\Pi^\lieKernel_{\sqcup,k} \circ \hd_\sqcup = \hd_k \circ \Pi^\lieKernel_{\sqcup,k}$ for every $k = 1, \dots, r$. Summing over $k$, we obtain, for any $\alphasqc \in \Omega^\grast(\lieAsqc)$ and $\omegasqc \in \Omega^\grast(\lieAsqc, \lieLsqc)$,
\begin{align*}
\Pi^\infty_{\sqcup,\vsoplus}(\hd_{\lieAsqc} \alphasqc)
&= \vsoplus_{k=1}^{r} \Pi^\infty_{\sqcup,k}(\hd_{\lieAsqc} \alphasqc)
= \vsoplus_{k=1}^{r} \hd_{\lieA_k}\big(\Pi^\infty_{\sqcup,k}(\alphasqc)\big)
= \Big(\vsoplus_{k=1}^{r} \hd_{\lieA_k}\Big)\big(\Pi^\infty_{\sqcup,\vsoplus}(\alphasqc)\big),
\\
\Pi^\lieKernel_{\sqcup,\vsoplus}(\hd_\sqcup \omegasqc)
&= \vsoplus_{k=1}^{r} \Pi^\lieKernel_{\sqcup,k}(\hd_\sqcup \omegasqc)
= \vsoplus_{k=1}^{r} \hd_k\big(\Pi^\lieKernel_{\sqcup,k}(\omegasqc)\big)
= \Big(\vsoplus_{k=1}^{r} \hd_k\Big)\big(\Pi^\lieKernel_{\sqcup,\vsoplus}(\omegasqc)\big).
\end{align*}
Compatibility of the inverse maps $I^\infty_{\vsoplus,\sqcup}$ and $I^\lieKernel_{\vsoplus,\sqcup}$ with the differentials follows immediately (and also directly by linearity from Prop.~\ref{prop I-infinity-k I-kernel-k-sqcup}~(ii)).
\end{proof}

Prop.~\ref{prop direct sum form decomposition global} should be compared with \cite[Prop.~11]{MassNieu21a}, where a completely analogous decomposition of the derivation-based differential calculus, $\Omega^\grast_\der(\algA) = \oplus_{k=1}^{r} \Omega^\grast_\der(\algA_k)$ with $\dd \omega = \oplus_{k=1}^{r} \dd_k \omega_k$, is established for a direct sum of unital associative algebras $\algA = \oplus_{k=1}^{r} \algA_k$. The underlying mechanism is identical in both settings: in \cite{MassNieu21a}, the center $Z(\algA) = \oplus_{k=1}^{r} Z(\algA_k)$ supplies the orthogonal unit elements used with $Z(\algA)$-multilinearity to cancel all cross-terms between distinct summands of $\der(\algA) = \oplus_{k=1}^{r} \der(\algA_k)$, whereas here $C^\infty(\manMsqc) = \vsoplus_{k=1}^{r} C^\infty(\manM_k)$ plays the exact same role via Lemma~\ref{lem decomposition maps direct sums} for $\lieAsqc = \vsoplus_{k=1}^{r} \lieA_k$. The main structural difference is that, in the transitive Lie algebroid framework, the single derivation-based calculus $\Omega^\grast_\der(\algA)$ splits into the two coupled differential calculi $(\Omega^\grast(\lieAsqc), \hd_{\lieAsqc})$ and $(\Omega^\grast(\lieAsqc, \lieLsqc), \hd_\sqcup)$, both of which decompose completely along the summands. However, this construction is not satisfactory from the point of view of gauge field theories, since it requires separate copies of the base manifold.

\subsection{Connections}
\label{subsec connections direct sums}

Let us consider connections on $\lieAsqc$.

\begin{proposition}
Let $\lieAsqc = \vsoplus_{k=1}^{r} \lieA_k$ be the direct sum of $r$ transitive Lie algebroids, and let $\nablasqc : \Gamma(T\manMsqc) \to \lieAsqc$ be a connection on $\lieAsqc$. Then it decomposes along connections $\nabla^k : \Gamma(T\manM_k) \to \lieA_k$ as $\nablasqc_{\Xsqc} = \vsoplus_{k=1}^{r} \nabla^k_{X_k}$ for any $\Xsqc = \vsoplus_{k=1}^{r} X_k \in \Gamma(T\manMsqc) = \vsoplus_{k=1}^{r} \Gamma(T\manM_k)$. Vice versa, a collection of connections $\nabla^k$ on the $\lieA_k$'s defines a connection $\nablasqc$ on $\lieAsqc$ by this relation.

The connection $1$-form $\omegasqc \in \Omega^1(\lieAsqc, \lieLsqc)$ decomposes along the connection $1$-forms $\omega_k \in \Omega^1(\lieA_k, \lieL_k)$ as $\omegasqc = \vsoplus_{k=1}^{r} \omega_k$. The same holds for the curvature $2$-forms.
\end{proposition}

\begin{proof}
$\nablasqc$ is a $C^\infty(\manMsqc)$-linear map, so that by Lemma~\ref{lem decomposition maps direct sums} it decomposes along $C^\infty(\manM_k)$-linear maps $\nabla^k : \Gamma(T\manM_k) \to \lieA_k$ as in the proposed relation. These maps are obviously connections. In the other direction, it is straightforward to check that $\nablasqc$ defined by the proposed relation is indeed a connection on $\lieAsqc$. 

The connection $1$-form $\omegasqc$ is defined by $\iotasqc \circ \omegasqc(\kXsqc) = \nablasqc_{\rhosqc(\kXsqc)} - \kXsqc$ for any $\kXsqc = \vsoplus_{k=1}^{r} \kX_k \in \lieAsqc$. As an element in $\Omega^1(\lieAsqc, \lieLsqc)$, one can write $\omegasqc = \vsoplus_{k=1}^{r} \omega_k \in \vsoplus_{k=1}^{r} \Omega^1(\lieA_k, \lieL_k)$. On the one hand, one has $\iotasqc \circ \omegasqc(\kXsqc) = \vsoplus_{k=1}^{r} [ \iota_k \circ \omega_k(\kX_k)]$. On the other hand, one has $\nablasqc_{\rhosqc(\kXsqc)} - \kXsqc = \vsoplus_{k=1}^{r} [ \nabla^k_{\rho_k(\kX_k)} - \kX_k ]$, so that $\iota_k \circ \omega_k(\kX_k) = \nabla^k_{\rho_k(\kX_k)} - \kX_k$. This establishes the relations between connection $1$-forms. The relation between curvatures is then a consequence of the fact that the isomorphism in Prop.~\ref{prop direct sum form decomposition global} is between graded differential Lie algebras, and so is compatible with the operations that define the curvature $2$-forms in terms of the connection $1$-forms.
\end{proof}

As a direct consequence of Prop.~\ref{prop direct sum form decomposition global}, one has:
\begin{proposition}
Let $\homegasqc \in \Omega^1(\lieAsqc, \lieLsqc)$ be a generalized connection on the transitive Lie algebroid $\lieAsqc$. Then it decomposes as $\homegasqc = \vsoplus_{k=1}^{r}  \homega_k$ where the $\homega_k \in \Omega^1(\lieA_k, \lieL_k)$ are generalized connections on the Lie algebroids $\lieA_k$. The curvature $\hOmegasqc$ of $\homegasqc$ decomposes in the same way as $\hOmegasqc = \vsoplus_{k=1}^{r}  \hOmega_k$ where $\hOmega_k$ is the curvature of $\homega_k$.
\end{proposition}

\subsection{Metrics}
\label{subsec metrics direct sums}

Let us now consider metrics on $\lieAsqc$.

\begin{proposition}
As a $C^\infty(\manMsqc)$-linear map $\hgsqc: \lieAsqc \otimes_{C^\infty(\manMsqc)} \lieAsqc \rightarrow C^\infty(\manMsqc)$, a metric $\hgsqc$ on $\lieAsqc$ decomposes along $C^\infty(\manM_k)$-linear maps $\hg_k : \lieA_k \otimes_{C^\infty(\manM_k)} \lieA_k \rightarrow C^\infty(\manM_k)$ (metrics on $\lieA_k$) as
\begin{equation}
\label{eq decomposition hgsqc along hgk}
\hgsqc(\kXsqc, \kYsqc) = \vsoplus_{k=1}^{r} \hg_k(\kX_k, \kY_k)
\end{equation}
for any $\kXsqc = \vsoplus_{k=1}^{r} \kX_k, \kYsqc = \vsoplus_{k=1}^{r} \kY_k \in \lieAsqc$.

In the situation of transitive Lie algebroids, $\hgsqc$ is inner non-degenerate if and only if all the metrics $\hg_k$ are inner non-degenerate.

In the inner non-degenerate situation, the elements in the unique triple $\hgsqc = (\gsqc, \hsqc, \mromegasqc)$ (see Prop.~\ref{prop inner non-degenerate decomposition}) decompose along the elements in the unique triples $\hg_k = (g_k, h_k, \mromega_k)$ as $\gsqc = \vsoplus_{k=1}^{r} g_k$, $\hsqc = \vsoplus_{k=1}^{r} h_k$ and $\mromegasqc = \vsoplus_{k=1}^{r} \mromega_k$.
\end{proposition}

We will write $\hgsqc = (\gsqc, \hsqc, \mromegasqc) = \vsoplus_{k=1}^{r} \hg_k = \vsoplus_{k=1}^{r} (g_k, h_k, \mromega_k)$ in the following.

\begin{proof}
The proposed decomposition \eqref{eq decomposition hgsqc along hgk} is a direct consequence of Lemma~\ref{lem decomposition maps direct sums}.

Let $\hsqc \defeq {\iotasqc}^\ast \hgsqc$ be the induced inner metric on $\lieLsqc$ and $h_k = \iota_k^\ast \hg_k$ the induced inner metrics on $\lieL_k$. By Lemma~\ref{lem decomposition maps direct sums} (or directly from \eqref{eq decomposition hgsqc along hgk}), one can write $\hsqc = \vsoplus_{k=1}^{r} h_k$.

To show equivalence of inner non-degeneracies, we use the characterization given after Def.~\ref{metric def}. Suppose first that $\hsqc$ is non-degenerate, and fix $k \in \{1, \dots, r\}$ and any $C^\infty(\manM_k)$-linear map $\alpha_k : \lieL_k \to C^\infty(\manM_k)$. Extending $\alpha_k$ by zero on the remaining summands yields a $C^\infty(\manMsqc)$-linear map $\alpha : \lieLsqc \to C^\infty(\manMsqc)$, for which there is a unique $\gammasqc = \vsoplus_{\ell=1}^{r} \gamma_\ell \in \lieLsqc$ satisfying $\alpha(\etasqc) = \hsqc(\gammasqc, \etasqc)$ for all $\etasqc = \vsoplus_{\ell=1}^{r} \eta_\ell \in \lieLsqc$. Restricting to the $k$-th summand gives $\alpha_k(\eta_k) = h_k(\gamma_k, \eta_k)$ for all $\eta_k \in \lieL_k$. Moreover, $\gamma_k$ is unique: if $\gamma'_k \in \lieL_k$ also satisfies $h_k(\gamma'_k, \eta_k) = \alpha_k(\eta_k)$ for all $\eta_k \in \lieL_k$, then $i^\lieKernel_k(\gamma_k)$ and $i^\lieKernel_k(\gamma'_k)$ both represent $\alpha$ under $\hsqc$, so $i^\lieKernel_k(\gamma_k) = i^\lieKernel_k(\gamma'_k)$ and hence $\gamma_k = \gamma'_k$. Thus $h_k$ is non-degenerate. Conversely, suppose all $h_k$'s are non-degenerate, and let $\alpha = \vsoplus_{k=1}^{r} \alpha_k : \lieLsqc \to C^\infty(\manMsqc)$ be $C^\infty(\manMsqc)$-linear (by Lemma~\ref{lem decomposition maps direct sums}). For each $k$, there is a unique $\gamma_k \in \lieL_k$ such that $\alpha_k(\eta_k) = h_k(\gamma_k, \eta_k)$ for all $\eta_k \in \lieL_k$. Setting $\gammasqc \defeq \vsoplus_{k=1}^{r} \gamma_k$, we obtain $\hsqc(\gammasqc, \etasqc) = \vsoplus_{k=1}^{r} h_k(\gamma_k, \eta_k) = \vsoplus_{k=1}^{r} \alpha_k(\eta_k) = \alpha(\etasqc)$ for all $\etasqc \in \lieLsqc$, and if ${\gammasqc}' = \vsoplus_{k=1}^{r} \gamma'_k$ satisfies the same identity, then $h_k(\gamma'_k, \eta_k) = \alpha_k(\eta_k)$ for every $k$ and $\eta_k$, forcing $\gamma'_k = \gamma_k$ and hence ${\gammasqc}' = \gammasqc$. Thus $\hsqc$ is non-degenerate.

For any $k$, let $\mromega_k$ be the solution of \eqref{eq def omega metric} for the metric $\hg_k$, and define $\mromegasqc = \vsoplus_{k=1}^{r} \mromega_k$. Then, for any $\kXsqc = \vsoplus_{k=1}^{r} \kX_k \in \lieAsqc$ and any $\gammasqc = \vsoplus_{k=1}^{r} \gamma_k \in \lieLsqc$, one has $\hgsqc( \kXsqc, \iotasqc(\gammasqc)) = \vsoplus_{k=1}^{r} \hg_k ( \kX_k, \iota_k(\gamma_k)) = - \vsoplus_{k=1}^{r} h_k( \mromega_k(\kX_k), \gamma_k) = - \hsqc( \mromegasqc(\kXsqc), \gammasqc)$. This proves that $\mromegasqc$ is the solution of \eqref{eq def omega metric} for the metric $\hgsqc$.

For any $\Xsqc = \vsoplus_{k=1}^{r} X_k, \Ysqc = \vsoplus_{k=1}^{r} Y_k \in \Gamma(T\manMsqc)$, let $\kXsqc = \vsoplus_{k=1}^{r} \kX_k, \kYsqc = \vsoplus_{k=1}^{r} \kY_k \in \lieAsqc$ be such that $\rhosqc(\kXsqc) = \Xsqc$ and $\rhosqc(\kYsqc) = \Ysqc$. Then, by \eqref{eq hg g h omegadot} and previous results, one has $\gsqc(\Xsqc, \Ysqc) = \hgsqc(\kXsqc, \kYsqc) - \hsqc( \mromegasqc(\kXsqc), \mromegasqc(\kYsqc)) = \vsoplus_{k=1}^{r} \left(  \hg_k(\kX_k, \kY_k) - h_k( \mromega_k(\kX_k), \mromega_k(\kY_k) ) \right) = \vsoplus_{k=1}^{r} g_k( X_k, Y_k)$ since $X_k = \rho_k(\kX_k)$ and $Y_k = \rho_k(\kY_k)$. This proves $\gsqc = \vsoplus_{k=1}^{r} g_k$.
\end{proof}

\subsection{Representations}
\label{subsec representations direct sums}

\begin{proposition}
Let $\manEsqc = \sqcup_{k=1}^{r} \manE_k$ be a representation space for $\lieAsqc$ (with each $\manE_k$ a vector bundle of positive rank over $\manM_k$). Then $\kD(\manEsqc)$ decomposes as
\begin{align*}
\kD(\manEsqc) = \vsoplus_{k=1}^{r} \kD(\manE_k)
\end{align*}
where $\manE_k$ is a representation space for $\lieA_k$, so that the representation $\hpsisqc : \lieAsqc \to \kD(\manEsqc)$ decomposes along representations $\hpsi_k : \lieA_k \to \kD(\manE_k)$.
\end{proposition}

\begin{proof}
Let us first decompose $\Diff^1(\manEsqc)$. As elements in $\Diff^1(\manEsqc)$ are only $\bbC$-linear maps $\Dsqc : \Gamma(\manEsqc) \to \Gamma(\manEsqc)$, we cannot use Lemma~\ref{lem decomposition maps direct sums} here. From $\Gamma(\manEsqc) = \vsoplus_{k=1}^{r} \Gamma(\manE_k)$, we decompose $\Dsqc$ into $\bbC$-linear maps $D_k^\ell : \Gamma(\manE_k) \to \Gamma(\manE_\ell)$, so that, for any $\ssqc = \vsoplus_{k=1}^{r} s_k$, one has $\Dsqc(\ssqc) = \vsoplus_{\ell=1}^{r} \sum_{k=1}^{r} D_k^\ell(s_k)$. Let $\fsqc = \vsoplus_{k=1}^{r} f_k, \gsqc = \vsoplus_{k=1}^{r} g_k \in C^\infty(\manMsqc)$, then the constraint relation for $\Dsqc$ belonging to $\Diff^1(\manEsqc)$ is $ \Dsqc(\fsqc \gsqc \ssqc) - \fsqc \Dsqc(\gsqc \ssqc) - \gsqc \Dsqc(\fsqc \ssqc) + \fsqc \gsqc \Dsqc(\ssqc) = 0$. It implies, for any $\ell = 1, \dots, r$, 
\begin{align*}
\textstyle\sum_{k=1}^{r} \left( D_k^\ell (f_k g_k s_k) - f_\ell D_k^\ell(g_k s_k) - g_\ell D_k^\ell(f_k s_k) + f_\ell g_\ell D_k^\ell(s_k) \right) = 0
\end{align*}
Let us suppose $s_k \neq 0$ only for $k=k_1$, $f_k \neq 0$ only for $k=k_2$ and $g_k \neq 0$ only for $k=k_3$, then
\begin{align*}
\textstyle\sum_{k=1}^{r} \left( 
\delta_{k k_1} \delta_{k k_2} \delta_{k k_3} D_k^\ell (f_k g_k s_k) 
- \delta_{k k_1} \delta_{k k_3}  \delta_{\ell k_2} f_\ell D_k^\ell(g_k s_k) 
- \delta_{k k_1} \delta_{k k_2} \delta_{\ell k_3}  g_\ell D_k^\ell(f_k s_k) 
+ \delta_{k k_1}  \delta_{\ell k_2}  \delta_{\ell k_3} f_\ell g_\ell D_k^\ell(s_k) \right) = 0
\end{align*}
Setting $k_1 = k_2 = k_3$ (and writing $k = k_1$ for the surviving term in the sum), one gets $D_k^\ell (f_k g_k s_k) - \delta_{\ell k} f_k D_k^\ell(g_k s_k) - \delta_{\ell k} g_k D_k^\ell(f_k s_k) + \delta_{\ell k} f_k g_k D_k^\ell(s_k) = 0$. For $k \neq \ell$, choosing $f_k = g_k = \bbbone_{\manM_k}$ implies $D_k^\ell(s_k) = 0$, so that $D_k^\ell = 0$ for $k \neq \ell$. For $k=\ell$, this implies $D_k^k(f_k g_k s_k) - f_k D_k^k(g_k s_k) - g_k D_k^k(f_k s_k) + f_k g_k D_k^k(s_k) = 0$, so that $D_k \defeq D_k^k : \Gamma(\manE_k) \to \Gamma(\manE_k)$ is in $\Diff^1(\manE_k)$. Conversely, any $\vsoplus_{k=1}^{r} D_k$ with $D_k \in \Diff^1(\manE_k)$ clearly belongs to $\Diff^1(\manEsqc)$, which proves
\begin{align*}
\Diff^1(\manEsqc) = \vsoplus_{k=1}^{r} \Diff^1(\manE_k)
\end{align*}
Let us now consider the associated symbol map $\sigmasqc$. With the previous notations, one has $\sigmasqc(\Dsqc)(\fsqc \dd \gsqc) (\ssqc) = \vsoplus_{k=1}^{r} f_k ( D_k ( g_k s_k ) - g_k D_k(s_k) ) = \vsoplus_{k=1}^{r} \sigma_k(D_k) (f_k \dd g_k) (s_k)$ where $\sigma_k$ is the symbol on $\Diff^1(\manE_k)$. Since by Lemma~\ref{lem decomposition maps direct sums} one has $\Hom_{C^\infty(\manMsqc)} ( \Gamma(T^\ast \manMsqc), \Gamma(\End(\manEsqc)) ) = \vsoplus_{k=1}^{r} \Hom_{C^\infty(\manM_k)} ( \Gamma(T^\ast \manM_k), \Gamma(\End(\manE_k)) )$ and the decomposition $\sigmasqc = \vsoplus_{k=1}^{r} \sigma_k$ is compatible with this latter decomposition, with the one for $\Diff^1(\manEsqc)$, and the one for $\Gamma(T \manMsqc)$, we get $\Diff^1(\manEsqc) \supset \kD(\manEsqc) = {\sigmasqc}^{-1}( \Gamma(T \manMsqc) ) = \vsoplus_{k=1}^{r} \sigma_k^{-1} ( \Gamma(T \manM_k) ) = \vsoplus_{k=1}^{r} \kD(\manE_k) \subset \vsoplus_{k=1}^{r} \Diff^1(\manE_k)$.

By Lemma~\ref{lem decomposition maps direct sums}, the $C^\infty(\manMsqc)$-linear map $\hpsisqc : \lieAsqc \to \kD(\manEsqc)$ decomposes as $\hpsisqc = \vsoplus_{k=1}^{r} \hpsi_k$ with $C^\infty(\manM_k)$-linear maps $\hpsi_k : \lieA_k \to \kD(\manE_k)$. Because the Lie brackets on $\lieAsqc$ and $\kD(\manEsqc)$ are componentwise and $\hpsisqc$ is a morphism of Lie algebras, each $\hpsi_k$ is a morphism of Lie algebras. Moreover, $\vsoplus_{k=1}^{r} (\sigma_k \circ \hpsi_k) = \sigmasqc \circ \hpsisqc = \rhosqc = \vsoplus_{k=1}^{r} \rho_k$ implies $\sigma_k \circ \hpsi_k = \rho_k$ for every $k$, so each $\hpsi_k$ is a representation of $\lieA_k$ on $\manE_k$ (and the induced kernel morphism decomposes as $\tpsi^\sqcup = \vsoplus_{k=1}^{r} \tpsi_k$).
\end{proof}

\subsection{Local Trivializations}
\label{subsec local trivializations direct sums}

An open subset $\manUsqc$ of $\manMsqc = \sqcup_{k=1}^{r} \manM_k$ can be written as $\manUsqc = \sqcup_{k=1}^{r} \manU_k$ where each $\manU_k$ is an open subset of $\manM_k$. Let us consider local trivializations $(\manU_k, \Psi_k, \nabla^{0,k})$ of the transitive Lie algebroids $(\lieA_k, \lieL_k, \manM_k, \rho_k, \iota_k)$, where $\manU_k \subset \manM_k$, $\Psi_k : \Gamma(\manU_k \times \kg_k) \to (\lieL_k)_{\manU_k}$, and $\nabla^{0,k} : \Gamma(T\manU_k) \to (\lieA_k)_{\manU_k}$.

Then $\manUsqc \defeq \sqcup_{k=1}^{r} \manU_k$ is an open subset of $\manMsqc$. Let $\Psisqc \defeq \vsoplus_{k=1}^{r} \Psi_k : \vsoplus_{k=1}^{r} \Gamma(\manU_k \times \kg_k) \to (\lieLsqc)_{\manUsqc} = \vsoplus_{k=1}^{r} (\lieL_k)_{\manU_k}$ be defined by $\Psisqc(\vsoplus_{k=1}^{r} \gamma_k) \defeq \vsoplus_{k=1}^{r} \Psi_k(\gamma_k)$ for any $\gamma_k \in \Gamma(\manU_k \times \kg_k)$, and let $\nabla^{0,\sqcup} \defeq \vsoplus_{k=1}^{r} \nabla^{0,k} : \Gamma(T\manUsqc) = \vsoplus_{k=1}^{r} \Gamma(T \manU_k) \to (\lieAsqc)_{\manUsqc} = \vsoplus_{k=1}^{r} (\lieA_k)_{\manU_k}$ be defined by $\vsoplus_{k=1}^{r} X_k \mapsto \vsoplus_{k=1}^{r} \nabla^{0,k}_{X_k}$ for any $X_k \in \Gamma(T \manU_k)$.

\begin{proposition}
$(\manUsqc, \Psisqc, \nabla^{0,\sqcup})$ is a local trivialization of $(\lieAsqc, \lieLsqc, \manMsqc, \rhosqc, \iotasqc)$. Any element $\kXsqc = \vsoplus_{k=1}^{r} \kX_k \in \lieAsqc$ identifies locally over $\manUsqc$ as $\vsoplus_{k=1}^{r} (X_k \oplus \gamma_k)$ for $X_k = \rho_k(\kX_k)|_{\manU_k} \in \Gamma(T \manU_k)$ and $\gamma_k : \manU_k \to \kg_k$.
\end{proposition}

\begin{proof}
The proof is a straightforward verification using the properties of the local trivializations $(\manU_k, \Psi_k, \nabla^{0,k})$ and the fact that the restriction to $\manUsqc$ of the fiber bundle $\manLsqc = \sqcup_{k=1}^r \manL_k$ identifies with $\sqcup_{k=1}^r (\manU_k \times \kg_k)$ so that the space of sections of $\manLsqc$ over $\manUsqc$ identifies with $\vsoplus_{k=1}^{r} \Gamma(\manU_k \times \kg_k)$.
\end{proof}

Notice that $\vsoplus_{k=1}^{r} \Gamma(\manU_k \times \kg_k)$ is the space of sections of the non-constant rank vector bundle $\sqcup_{k=1}^r (\manU_k \times \kg_k)$ over $\manUsqc$, which is the local model of $\manLsqc = \sqcup_{k=1}^r \manL_k$ defined in Sec.~\ref{subsec direct sums}.

\begin{proposition}
\label{prop local description diff calculus lieAsqc}
The differential graded algebra of forms $(\Omega^\grast(\lieAsqc), \hd_{\lieAsqc})$ has locally as model the total differential graded algebra of the bigraded differential algebra $(\vsoplus_{k=1}^{r} [\Omega^\grast(\manU_k) \otimes \exter^\grast \kg_k^\ast], \vsoplus_{k=1}^{r} \dd_k, \vsoplus_{k=1}^{r} \ds_k)$ where $\dd_k$ is the de~Rham differential on $\Omega^\grast(\manU_k)$ and $\ds_k$ is the Chevalley-Eilenberg differential on $\exter^\grast \kg_k^\ast$.

In the same way, the graded differential Lie algebra of forms $(\Omega^\grast(\lieAsqc, \lieLsqc), \hd_\sqcup)$ has locally as model the total graded differential Lie algebra of the bigraded differential Lie algebra $(\vsoplus_{k=1}^{r} [\Omega^\grast(\manU_k) \otimes \exter^\grast \kg_k^\ast \otimes \kg_k], \vsoplus_{k=1}^{r} \dd_k, \vsoplus_{k=1}^{r} \ds'_k)$ where $\ds'_k$ is the Chevalley-Eilenberg differential on $\exter^\grast \kg_k^\ast \otimes \kg_k$ for the adjoint representation of $\kg_k$ on itself.
\end{proposition}

\begin{proof}
On the one hand, it is a direct consequence of the identification of any element $\kXsqc = \vsoplus_{k=1}^{r} \kX_k \in \lieAsqc$ as $\vsoplus_{k=1}^{r} (X_k \oplus \gamma_k)$, from which it is easy to reconstruct the proposed local descriptions of $(\Omega^\grast(\lieAsqc), \hd_{\lieAsqc})$ and $(\Omega^\grast(\lieAsqc, \lieLsqc), \hd_\sqcup)$. On the other hand, this is also a direct consequence of Prop.~\ref{prop direct sum form decomposition global}.
\end{proof}

Using the local trivializations $(\manU_k, \Psi_k, \nabla^{0,k})$, we get in a straightforward way the local trivialization of $\vsoplus_{k=1}^{r} \Omega^\grast(\lieA_k, \lieL_k)$ as $\vsoplus_{k=1}^{r} [\Omega^\grast(\manU_k) \otimes \exter^\grast \kg_k^\ast \otimes \kg_k]$, so that the local description of the map $\Pi^\lieKernel_{\sqcup,\vsoplus} : \Omega^\grast(\lieAsqc, \lieLsqc) \to \vsoplus_{k=1}^{r} \Omega^\grast(\lieA_k, \lieL_k)$ is the identity map (and so for its inverse $I^\lieKernel_{\vsoplus,\sqcup}$).

\medskip
Suppose now that each $\manM_k$ is oriented, each $\lieA_k$ is inner orientable, each $\manU_k$ is also a coordinate chart open subset with local coordinates $x_k^\mu$ (with $m_k = \dim \manM_k$ and $n_k = \dim \kg_k$), and $\hgsqc = (\gsqc, \hsqc, \mromegasqc) = \vsoplus_{k=1}^{r} \hg_k = \vsoplus_{k=1}^{r} (g_k, h_k, \mromega_k)$ is a non-degenerate metric on $\lieAsqc$ (so that every $g_k$ and every $h_k$ is non-degenerate). Along these local trivializations, $\hgsqc_\loc = \vsoplus_{k=1}^{r} ( g_{k, \mu\nu} \dd x_k^\mu \dd x_k^\nu + h_{k, ab} \mcf_k^a \mcf_k^b )$ where $\mcf_k$ is the local trivialization of $\mromega_k$.

We define the Hodge star operator $\hodgeastsqc$ componentwise on $\Omega^\grast(\lieAsqc, \lieLsqc) = \vsoplus_{k=1}^{r} \Omega^\grast(\lieA_k, \lieL_k)$ (and similarly on $\Omega^\grast(\lieAsqc)$) by $\hodgeastsqc \defeq \vsoplus_{k=1}^{r} \hodgeast[k]$, where $\hodgeast[k]$ is the Hodge star operator associated to $\hg_k$. Note that when $m_k + n_k$ varies with $k$, $\hodgeastsqc$ maps a homogeneous $p$-form $\omegasqc = \vsoplus_{k=1}^{r} \omega_k \in \Omega^p(\lieAsqc, \lieLsqc)$ into the possibly inhomogeneous form $\hodgeastsqc \omegasqc \in \vsoplus_{k=1}^{r} \Omega^{m_k + n_k - p}(\lieA_k, \lieL_k) \subset \Omega^\grast(\lieAsqc, \lieLsqc)$. Explicitly, writing
\begin{align*}
\omegasqc_{\loc} 
& = \vsoplus_{k=1}^{r} \omega_{k, \loc}
= \vsoplus_{k=1}^{r} \sum_{p_0+s=p} \frac{1}{p_0! s!} \omega_{k, \mu_1 \ldots \mu_{p_0} a_1 \ldots a_s} \dd x_k^{\mu_1} \ordwedge \cdots \ordwedge \dd x_k^{\mu_{p_0}} \ordwedge \mcf_k^{a_1} \ordwedge \cdots \ordwedge \mcf_k^{a_s},
\end{align*}
one obtains
\begin{align*}
\hodgeastsqc \omegasqc_{\loc} 
&= \begin{multlined}[t]
\vsoplus_{k=1}^{r} \sum_{p_0+s=p} (-1)^{n_k + s(m_k-p_0)}\; \frac{1}{p_0! (m_k-p_0)! s! (n_k-s)!}\; \sqrt{|h_{k,\loc}|} \sqrt{|g_k|}\; \omega_{k, \mu_1 \ldots \mu_{p_0} a_1 \ldots a_s}\; \epsilon_{\nu_1 \ldots \nu_{m_k}}\; \epsilon_{b_1 \ldots b_{n_k}} \\
\times g_k^{\mu_1 \nu_1} \cdots g_k^{\mu_{p_0} \nu_{p_0}}\; h_k^{a_1 b_1} \cdots h_k^{a_s b_s}\; \dd x_k^{\nu_{p_0+1}} \ordwedge \cdots \ordwedge \dd x_k^{\nu_{m_k}} \ordwedge \mcf_k^{b_{s+1}} \ordwedge \cdots \ordwedge \mcf_k^{b_{n_k}}
\end{multlined}
\\
&= \vsoplus_{k=1}^{r} \hodgeast[k] \omega_{k, \loc}.
\end{align*}

Similarly, we define the inner integration componentwise on general (possibly inhomogeneous) forms $\omegasqc = \vsoplus_{k=1}^{r} \omega_k$ with $\omega_k \in \Omega^{p_k}(\lieA_k, \lieL_k)$ by $\int_\inner \omegasqc \defeq \vsoplus_{k=1}^{r} \int_{\inner, k} \omega_k \in \vsoplus_{k=1}^{r} \Omega^{p_k - n_k}(\manM_k, \manL_k)$ (where $\int_{\inner, k} \omega_k = 0$ whenever $p_k < n_k$). Locally, writing $\omega_{k,\loc} = (-1)^{n_k} \omega^\maxinner_{k, \loc} \sqrt{|h_{k,\loc}|} \ordwedge \mcf_k^{1} \ordwedge \cdots \ordwedge \mcf_k^{n_k} + \omega_k^R$ with $\omega_k^R$ of lower degree in the $\mcf_k^a$'s, this gives $\int_\inner \omegasqc = \vsoplus_{k=1}^{r} \omega^\maxinner_{k}$. The same componentwise definition applies to scalar forms, and we define the space-time and full integrals on $\manMsqc$ and $\lieAsqc$ by
\begin{align*}
\int_{\manMsqc} \Big(\vsoplus_{k=1}^{r} \beta_k\Big) &\defeq \sum_{k=1}^{r} \int_{\manM_k} \beta_k,
&
\int_{\lieAsqc} \Big(\vsoplus_{k=1}^{r} \alpha_k\Big) &\defeq \int_{\manMsqc} \int_\inner \Big(\vsoplus_{k=1}^{r} \alpha_k\Big) = \sum_{k=1}^{r} \int_{\lieA_k} \alpha_k,
\end{align*}
for $\beta_k \in \Omega^{m_k}(\manM_k)$ and $\alpha_k \in \Omega^{m_k+n_k}(\lieA_k)$ (assuming convergence of the integrals).

\subsection{Gauge Theories}
\label{subsec gauge theories direct sums}

Under the hypotheses above, assume further that $\hsqc$ is a Killing metric on $\lieLsqc$ (equivalently, each $h_k$ is a Killing metric on $\lieL_k$), and extend the pairing $\hsqc(-, -)$ of \eqref{eq hforms} bilinearly to inhomogeneous forms in $\Omega^\grast(\lieAsqc, \lieLsqc)$, so that $\hsqc(\vsoplus_{k=1}^{r} \omega_k, \vsoplus_{k=1}^{r} \eta_k) = \vsoplus_{k=1}^{r} h_k(\omega_k, \eta_k)$. Let $\homegasqc = \vsoplus_{k=1}^{r} \homega_k \in \Omega^1(\lieAsqc, \lieLsqc)$ be a generalized connection $1$-form and $\hOmegasqc = \vsoplus_{k=1}^{r} \hOmega_k \in \Omega^2(\lieAsqc, \lieLsqc)$ its curvature $2$-form. Then $\hsqc(\hOmegasqc, \hodgeastsqc \hOmegasqc) = \vsoplus_{k=1}^{r} h_k(\hOmega_k, \hodgeast[k] \hOmega_k) \in \vsoplus_{k=1}^{r} \Omega^{m_k+n_k}(\lieA_k)$, and the associated action functional \eqref{eq action functional} decomposes as
\begin{align*}
\Act_\text{Gauge}[\homegasqc] 
&= \int_{\lieAsqc} \hsqc(\hOmegasqc,\hodgeastsqc \hOmegasqc)
= \sum_{k=1}^{r} \int_{\lieA_k} h_k(\hOmega_k,\hodgeast[k] \hOmega_k) = \sum_{k=1}^{r} \Act_\text{Gauge}[\homega_k].
\end{align*}

This result is very similar to the one obtained in \cite{MassNieu21a}. There is nevertheless a very strong difference. In \cite{MassNieu21a}, the direct sum was implemented at the level of the “algebraic” part (direct sum of matrix algebras) of the differential structure, and then combined with a “geometric” part (manifold) in a trivial way, using a tensor product. This was possible since at the end the equivalent structure to the fiber bundle underlying this mixing between geometry and algebra is trivial. In the present approach, we cannot separate the algebraic from the geometric parts, since the fiber bundle structures underlying the $\lieA_k$'s are non trivial. This is why we are forced to implement the direct sum at the global level.

From the point of view of physics, this situation is far from satisfactory because it requires working on a manifold $\manMsqc$ that is a disjoint union. In the next section we will propose another way to deal with direct sums.

\section{Direct sum along the anchors over a single base manifold}
\label{sec pull-back module along the anchors}

We suppose now that $\manM_1 = \ldots = \manM_r \rdefeq \manM$ with $\dim \manM = m$. As before, consider $\lieAsqc \defeq \vsoplus_{k=1}^{r} \lieA_k$.

\subsection{Direct Sum along the Anchors}
\label{subsec direct sum anchors}

To obtain a single transitive Lie algebroid over the common base manifold $\manM$ while preserving the Leibniz rule, we restrict $\lieAsqc$ to tuples sharing the same anchor image. In this subsection, we introduce $\lieArho$, establish its transitive Lie algebroid structure, and clarify its embedding into $\lieAsqc$.

\begin{definition}
\label{def Arho}
Let 
\begin{align*}
\lieArho \defeq \{ \kX_1 \vsoplus \cdots \vsoplus \kX_r \in \lieAsqc \mid \rho_1(\kX_1) = \ldots = \rho_r(\kX_r)  \}
\end{align*}
$\lieArho$ is called the pull-back along the morphisms $\rho_k$.
\end{definition}

Denote by $i_{\lieArho} : \lieArho \to \lieAsqc$ the natural inclusion of vector spaces, which is a morphism of Lie algebras. We will denote by $\kX = \oplus_{k=1}^r \kX_k$ the elements in $\lieArho$, to emphasize the $C^\infty(\manM)$-module structure $f \kX \defeq \oplus_{k=1}^r f \kX_k$ for any $f \in C^\infty(\manM)$, while $\vsoplus_{k=1}^r \kX_k$ will remain an element in a $C^\infty(\manMsqc)$-module, with $(\vsoplus_{k=1}^r f_k)(\vsoplus_{k=1}^r \kX_k) = \vsoplus_{k=1}^r f_k \kX_k$ for any $f_k \in C^\infty(\manM_k) = C^\infty(\manM)$. In short, we can write $i_{\lieArho}(\oplus_{k=1}^r \kX_k) = \vsoplus_{k=1}^r \kX_k$. Let $\Delta^\infty : C^\infty(\manM) \to C^\infty(\manMsqc)$ be the diagonal map $\Delta^\infty(f) \defeq \vsoplus_{k=1}^{r} f = f \vsoplus \cdots \vsoplus f$. This is a morphism of associative algebras. Then, with current notations, the two module structures are related by
\begin{equation}\label{eq iArho Delta}
i_{\lieArho}(f \kX) = \Delta^\infty(f) i_{\lieArho}(\kX)
\end{equation}

\begin{proposition}
\label{prop pull back lie algebroids}
Let $(\lieA_k, \lieL_k, \manM, \rho_k, \iota_k)$, for $k=1, \ldots, r$, be $r$ transitive Lie algebroids over $\manM$. Then $\lieArho$ is a transitive Lie algebroid over $\manM$ for the anchor map $\rho(\kX_1 \oplus \cdots \oplus \kX_r) \defeq \rho_1(\kX_1) = \ldots = \rho_r(\kX_r) \in \Gamma(T\manM)$, with kernel $\lieLrho \defeq \oplus_{k=1}^{r} \lieL_k$ and inclusion $\iotarho \defeq \oplus_{k=1}^{r} \iota_k$ along the direct sums. The associated adjoint representation is given by $\adrho_\kX \gamma = \oplus_{k=1}^r \ad^k_{\kX_k} \gamma_k$ for $\kX = \oplus_{k=1}^r \kX_k \in \lieArho$ and $\gamma = \oplus_{k=1}^r \gamma_k \in \lieLrho$. 
\end{proposition}

For non-transitive Lie algebroids $\lieA_k$, the algebraic structure of a $C^\infty(\manM)$-module and Lie algebra with anchor $\rho$ for $\lieArho$  are still valid. But $\lieArho$ is a finite projective $C^\infty(\manM)$-module (hence a Lie algebroid in our approach) only under an additional transversality or constant-rank assumption on the anchors $\rho_k$.

Here, the direct sum defining $\lieLrho \defeq \oplus_{k=1}^{r} \lieL_k$ is the direct sum in the category of $C^\infty(\manM)$-modules and as a geometric structure, one has $\lieLrho = \Gamma(\oplus_{k=1}^r \manL_k)$. Here $\oplus_{k=1}^r \manL_k$ is a vector bundle over $\manM$ with fiber $\kg \defeq \oplus_{k=1}^r \kg_k$.

Since $\manM_1 = \ldots = \manM_r = \manM$, one has a canonical isomorphism $\kerisocup_\lieL : \lieLsqc \xrightarrow{\simeq} \lieLrho$ as vector spaces and Lie algebras, but their module structures are different. Let us be more precise about this isomorphism that will be used in the following. To $\gammasqc = \vsoplus_{k=1}^{r} \gamma_k \in \lieLsqc$, we associate the section $\kerisocup_\lieL(\gammasqc) \in \Gamma(\oplus_{k=1}^r \manL_k)$ defined by $ \manM \ni x \mapsto \oplus_{k=1}^r \gamma_k(x) \in (\oplus_{k=1}^r \manL_k)_x = \oplus_{k=1}^r \manL_{k, x}$. It will be convenient to look at this map as $\kerisocup_\lieL(\vsoplus_{k=1}^r \gamma_k) = \oplus_{k=1}^r \gamma_k$.  The inverse  map $\kerisoplus_\lieL : \lieLrho \xrightarrow{\simeq} \lieLsqc$ associates to any section $\gamma \in \Gamma(\oplus_{k=1}^r \manL_k)$ the element $\kerisoplus_\lieL(\gamma) = \vsoplus_{k=1}^{r} \gamma_k$ where $\gamma_k(x)$ is the projection of $\gamma(x)$ onto the summand $\manL_{k, x}$ of $\oplus_{k=1}^r \manL_{k, x}$ for any $x \in \manM$. We can write $\kerisoplus_\lieL(\oplus_{k=1}^r \gamma_k) = \vsoplus_{k=1}^r \gamma_k$. It is straightforward to check that the $C^\infty(\manMsqc)$-module $\lieLsqc $ and the $C^\infty(\manM)$-module $\lieLrho$ are in correspondence along these maps, for instance one has
\begin{equation}\label{eq kerisocup Delta}
\kerisocup_\lieL(\Delta^\infty(f) \gammasqc) = f \kerisocup_\lieL(\gammasqc)
\end{equation}

\begin{proof}
$\lieArho$ is naturally a $C^\infty(\manM)$-module since the $\rho_k$'s are morphisms of modules over this algebra. It is also a Lie algebra for the Lie bracket induced by the one in $\lieAsqc$ since, again, the $\rho_k$'s are morphisms of Lie algebras. By construction of $\lieArho$, the map $\rho$ is well-defined, and it inherits the morphism properties of the $\rho_k$'s as well as the Leibniz rule.

Since the $\lieA_k$'s are transitive, the surjectivity of $\rho$ is a consequence of the surjectivity of all the $\rho_k$'s: for any $X \in \Gamma(T\manM)$, there exist $\kX_k \in \lieA_k$ such that $\rho_k(\kX_k) = X$, and by construction $\kX_1 \oplus \cdots \oplus \kX_r \in \lieArho$ is mapped to $X$ by $\rho$. Moreover, $\kX_1 \oplus \cdots \oplus \kX_r \in \lieArho$ belongs to $\ker \rho$ if and only if $\rho_k(\kX_k) = 0$ for all $k=1, \ldots, r$, so that $\kX_k \in \ker \rho_k = \lieL_k$. This proves that $\ker \rho = \lieLrho$. Because $\Gamma(T\manM)$ is a finite projective $C^\infty(\manM)$-module, the resulting short exact sequence $0 \to \lieLrho \xrightarrow{\iotarho} \lieArho \xrightarrow{\rho} \Gamma(T\manM) \to 0$ splits as $C^\infty(\manM)$-modules, so $\lieArho \simeq \Gamma(T\manM) \oplus \bigoplus_{k=1}^{r} \lieL_k$ is a finite projective $C^\infty(\manM)$-module, proving that $\lieArho$ is a transitive Lie algebroid.

The expression for the adjoint representation is a direct consequence of the relation $[\kX, \iotarho(\gamma)] = \oplus_{k=1}^r [\kX_k, \iota_k(\gamma_k)]$.
\end{proof}

It is clear that this algebraic construction reproduces the usual direct sum of vector bundles. 

\medskip
Assuming from now on that all $(\lieA_k, \lieL_k, \manM, \rho_k, \iota_k)$ are transitive Lie algebroids over $\manM$, let us introduce for each $k = 1, \dots, r$ a fixed connection $\nabla^k : \Gamma(T \manM) \to \lieA_k$. Then consider the linear map $\nabla^{k,\rho} : \lieA_k \to \lieArho$ defined by 
\begin{equation}
\label{eq def bphikrho}
\nabla^{k,\rho} (\kX_k) \defeq \nabla^1_{\rho_k(\kX_k)} \oplus \cdots \oplus \nabla^{k-1}_{\rho_k(\kX_k)} \oplus \kX_k \oplus \nabla^{k+1}_{\rho_k(\kX_k)} \oplus \cdots \oplus \nabla^r_{\rho_k(\kX_k)}
\end{equation}

\begin{proposition}
\label{prop module image}
When all $\lieA_k$ ($k = 1, \dots, r$) are transitive, the $C^\infty(\manMsqc)$-module generated by $\im i_{\lieArho}$ is $\lieAsqc$.
\end{proposition}

\begin{proof}
Any $\kXsqc = \vsoplus_{k=1}^r \kX_k \in \lieAsqc$ can be written as the sum $\sum_{k=1}^r 0 \vsoplus \cdots \vsoplus 0 \vsoplus \kX_k \vsoplus 0 \vsoplus \cdots \vsoplus 0$ where $\kX_k \in \lieA_k$ is at the $k$-th slot. Then $i_{\lieArho} \circ \nabla^{k,\rho} (\kX_k) = \nabla^1_{\rho_k(\kX_k)} \vsoplus \cdots \vsoplus \nabla^{k-1}_{\rho_k(\kX_k)} \vsoplus \kX_k \vsoplus \nabla^{k+1}_{\rho_k(\kX_k)} \vsoplus \cdots \vsoplus \nabla^r_{\rho_k(\kX_k)} \in \im i_{\lieArho}$. Multiplying this element by $f_k \defeq 0 \vsoplus \cdots \vsoplus 0 \vsoplus \bbbone \vsoplus 0 \vsoplus \cdots \vsoplus 0 \in C^\infty(\manMsqc)$, where the function $\bbbone(x) = 1$ is at the $k$-th slot, one gets $f_k i_{\lieArho} \circ \nabla^{k,\rho} (\kX_k) = 0 \vsoplus \cdots \vsoplus 0 \vsoplus \kX_k \vsoplus 0 \vsoplus \cdots \vsoplus 0$. Then a summation over $k$ gives $\kXsqc$.
\end{proof}

\subsection{Differential Calculi}
\label{subsec differential calculi direct sum anchors}

We denote by $(\Omega^\grast(\lieArho), \hd_{\lieArho})$ and $(\Omega^\grast(\lieArho, \lieLrho), \hd_\rho)$ the differential calculi on $\lieArho$.

Let $\pi^\lieAlgd_{\rho,k} : \lieArho \to \lieA_k$ and $\pi^\lieKernel_{\rho,k} : \lieLrho \to \lieL_k$ be the projections on the $k$-th direct summand. Let $i^\lieKernel_{k,\rho} : \lieL_k \to \lieLrho$ be the inclusion at the $k$-th summand. These maps are morphisms of Lie algebras and $C^\infty(\manM)$-modules.

For any $k=1, \dots, r$, the $\adrho$ representation of $\lieArho$ on $\lieLrho$ induces a natural representation $\ad^{\rho,k}$ of $\lieArho$ on $\lieL_k$: $\ad^{\rho,k}_\kX (\gamma_k) \defeq \ad^k_{\kX_k} (\gamma_k)$ with $\kX = \oplus_{\ell=1}^r \kX_\ell$.

\begin{proposition}
Let 
$(\lieAlgdSrc, \manESrc, \manMSrc, \ancSrc) = (\lieArho, \oplus_{\ell=1}^r \manL_\ell, \manM, \rho)$, 
$(\lieAlgdTgt, \manETgt, \manMTgt, \ancTgt) = (\lieArho, \manL_k, \manM, \rho)$, 
$\mapAlgdTS = \Id_{\lieArho} : \lieArho \to \lieArho$, 
$\mapKernelST = \pi^\lieKernel_{\rho,k} : \lieLrho \to \lieL_k$,  and 
$\mapFunTS = \Id_{C^\infty(\manM)} : C^\infty(\manM) \to C^\infty(\manM)$.

(i) Then Hyp.~\ref{hyp diff calculi 1}, Hyp.~\ref{hyp diff calculi 2}, and Hyp.~\ref{hyp diff calculi 3} hold (with $\mapInftyST = \Id_{C^\infty(\manM)}$).
\begin{gather*}
\begin{aligned}
&\text{(Hyp.~\ref{hyp diff calculi 1})}
&
\Id_{\lieArho} (g \kYrho) &= \Id_{C^\infty(\manM)}(g) \Id_{\lieArho}(\kYrho),
&
\pi^\lieKernel_{\rho,k}( \Id_{C^\infty(\manM)}(g) \gammarho) &= g \pi^\lieKernel_{\rho,k}( \gammarho),
\end{aligned}
\\
\begin{aligned}
&\text{(Hyp.~\ref{hyp diff calculi 2})}
&
\ad^{\rho,k}_{\kYrho} \pi^\lieKernel_{\rho,k}(\gammarho) &= \pi^\lieKernel_{\rho,k}( \adrho_{\Id_{\lieArho}(\kYrho)} \gammarho),
\end{aligned}
\\
\begin{aligned}
&\text{(Hyp.~\ref{hyp diff calculi 3} (c))}
&
\pi^\lieKernel_{\rho,k}(f \gammarho) = \Id_{C^\infty(\manM)}(f) \pi^\lieKernel_{\rho,k}(\gammarho),
\end{aligned}
\end{gather*}
$\Id_{C^\infty(\manM)}$ (Hyp.~\ref{hyp diff calculi 1} and Hyp.~\ref{hyp diff calculi 3} (a)) is a morphism of associative algebras, and $\Id_{\lieArho}$ (Hyp.~\ref{hyp diff calculi 2}) and $\pi^\lieKernel_{\rho,k}$ (Hyp.~\ref{hyp diff calculi 3} (b)) are morphisms of Lie algebras.

(ii) We denote by $\Pi^\lieKernel_{\rho,k} : \Omega^\grast(\lieArho, \lieLrho) \to \Omega^\grast(\lieArho, \lieL_k)$ the corresponding map of Lemma~\ref{lemma Phi map}, given by 
\begin{align*}
\Pi^\lieKernel_{\rho,k}(\omegarho)(\kYrho_{1}, \dots, \kYrho_{p}) &\defeq \pi^\lieKernel_{\rho,k} \circ \omegarho( \Id_{\lieArho}(\kYrho_{1}), \dots, \Id_{\lieArho}(\kYrho_{p}))
\end{align*}
for any $p \geq 0$, any $\omegarho \in \Omega^p(\lieArho, \lieLrho)$, and any $\kYrho_{\ell} \in \lieArho$.
By Corollary ~\ref{corollary Phi differential structures}, $\Pi^\lieKernel_{\rho,k}$ is a morphism of graded differential Lie algebras. Using Lemma ~\ref{lemma Phi algebraic structures}, one has $\Pi^\lieKernel_{\rho,k}(\alpharho \omegarho) = \alpharho \Pi^\lieKernel_{\rho,k}(\omegarho)$ for any $\alpharho \in \Omega^p(\lieArho)$ and $\omegarho \in \Omega^q(\lieArho, \lieLrho)$.

(iii) The map $\Pi^\lieKernel_{\rho,k}$ is surjective.
\end{proposition}

Notice that \eqref{eq def Phi} reduces here to the simple relation $\Pi^\lieKernel_{\rho,k}(\omega)(\kX_1, \dots, \kX_p) \defeq \pi^\lieKernel_{\rho,k} \circ \omega(\kX_1, \dots, \kX_p)$, and that $\Pi^\infty_{\rho,k}$ reduces to the identity.

\begin{proof}
For (i), the existence and morphism properties of $\Pi^\lieKernel_{\rho,k}$ are direct consequences of the properties of $\pi^\lieKernel_{\rho,k}$, $\adrho$, and $\ad^{\rho,k}$ already given. Then (ii) is a direct consequence. To prove surjectivity (iii), let $\omega_k \in \Omega^p(\lieArho, \lieL_k)$. Then $\omega = i^\lieKernel_{k,\rho} \circ \omega_k$ is an element in $\Omega^p(\lieArho, \lieLrho)$ such that $\Pi^\lieKernel_{\rho,k}(\omega) = \omega_k$.
\end{proof}

\begin{proposition}
$\Pi^\lieKernel_{\rho, \oplus} \defeq \oplus_{k=1}^r \Pi^\lieKernel_{\rho,k} : \Omega^\grast(\lieArho, \lieLrho) \to \oplus_{k=1}^r \Omega^\grast(\lieArho, \lieL_k)$ is an isomorphism of graded differential Lie algebras and graded $\Omega^\grast(\lieArho)$-modules.
\end{proposition}

\begin{proof}
Since $\sum_{k=1}^{r} i^\lieKernel_{k,\rho} \circ \pi^\lieKernel_{\rho,k} = \Id_{\lieLrho}$ and $\pi^\lieKernel_{\rho,k} \circ i^\lieKernel_{\ell,\rho} = \delta_{k\ell} \Id_{\lieL_k}$, the map $\Pi^\lieKernel_{\rho,\oplus}$ is bijective with explicit inverse $\oplus_{k=1}^{r} \omega_k \mapsto \sum_{k=1}^{r} i^\lieKernel_{k,\rho} \circ \omega_k$. Because each $\Pi^\lieKernel_{\rho,k}$ is a morphism of graded differential Lie algebras and satisfies $\Pi^\lieKernel_{\rho,k}(\alpha \omega) = \alpha \Pi^\lieKernel_{\rho,k}(\omega)$ for any $\alpha \in \Omega^\grast(\lieArho)$ (by $C^\infty(\manM)$-linearity of $\pi^\lieKernel_{\rho,k}$ and Lemma~\ref{lemma Phi algebraic structures}), $\Pi^\lieKernel_{\rho,\oplus}$ is an isomorphism of graded differential Lie algebras and graded $\Omega^\grast(\lieArho)$-modules.
\end{proof}

\begin{proposition}
\label{prop Phi-ker-sqcup-rho}
Let 
$(\lieAlgdSrc, \lieKerSrc, \manMSrc, \ancSrc) = (\lieAsqc, \lieLsqc, \manMsqc, \rhosqc)$, 
$(\lieAlgdTgt, \lieKerTgt, \manMTgt, \ancTgt) = (\lieArho, \lieLrho, \manM, \rho)$, 
$\mapAlgdTS = i_{\lieArho} : \lieArho \to \lieAsqc$, 
$\mapKernelST = \kerisocup_\lieL : \lieLsqc \to \lieLrho$,  and 
$\mapFunTS = \Delta^\infty : C^\infty(\manM) \to C^\infty(\manMsqc)$. 

(i) Then Hyp.~\ref{hyp diff calculi 1}, Hyp.~\ref{hyp diff calculi 2}, and Hyp.~\ref{hyp diff calculi 3}(b) hold.
\begin{gather*}
\begin{aligned}
&\text{(Hyp.~\ref{hyp diff calculi 1})}
&
i_{\lieArho} (g \kYrho) &= \Delta^\infty(g) i_{\lieArho}(\kYrho),
&
\kerisocup_\lieL( \Delta^\infty(g) \gammasqc) &= g \kerisocup_\lieL( \gammasqc),
\end{aligned}
\\
\begin{aligned}
&\text{(Hyp.~\ref{hyp diff calculi 2})}
&
\adrho_{\kYrho} \kerisocup_\lieL(\gammasqc) &= \kerisocup_\lieL( \adsqc_{i_{\lieArho}(\kYrho)} \gammasqc),
\end{aligned}
\end{gather*}
$\Delta^\infty$ (Hyp.~\ref{hyp diff calculi 1}) is a morphism of associative algebras, and $i_{\lieArho}$ (Hyp.~\ref{hyp diff calculi 2}) and $\kerisocup_\lieL$ (Hyp.~\ref{hyp diff calculi 3} (b)) are morphisms of Lie algebras.

(ii) We denote by $\Phi^\lieKernel_{\sqcup,\rho} : (\Omega^\grast(\lieAsqc, \lieLsqc), \hd_\sqcup) \to (\Omega^\grast(\lieArho, \lieLrho), \hd_\rho)$ the corresponding map of Lemma~\ref{lemma Phi map}, given by 
\begin{align*}
\Phi^\lieKernel_{\sqcup,\rho}(\omegasqc)(\kYrho_{1}, \dots, \kYrho_{p}) &\defeq \kerisocup_\lieL \circ \omegasqc( i_{\lieArho}(\kYrho_{1}), \dots, i_{\lieArho}(\kYrho_{p}))
\end{align*}
for any $p \geq 0$, any $\omegasqc \in \Omega^p(\lieAsqc, \lieLsqc)$, and any $\kYrho_{\ell} \in \lieArho$.
By Corollary ~\ref{corollary Phi differential structures}, $\Phi^\lieKernel_{\sqcup,\rho}$ is a morphism of graded differential Lie algebras.

(iii) The map $\Phi^\lieKernel_{\sqcup,\rho}$ is injective.
\end{proposition}

Notice that for $r \geq 2$ there is no canonical algebra morphism $\mapInftyST : C^\infty(\manMsqc) \to C^\infty(\manM)$ compatible with $\kerisocup_\lieL$ in the sense of Hyp.~\ref{hyp diff calculi 3}(c), although each individual factor projection $\pi^\infty_k : C^\infty(\manMsqc) \to C^\infty(\manM)$ satisfies Hyp.~\ref{hyp diff calculi 1}, Hyp.~\ref{hyp diff calculi 2}, and Hyp.~\ref{hyp diff calculi 3}(a).

\begin{proof}
For (i), the two relations to check in Hyp.~\ref{hyp diff calculi 1} are \eqref{eq iArho Delta} and \eqref{eq kerisocup Delta}. For Hyp.~\ref{hyp diff calculi 2}, by construction $i_{\lieArho}$ is a morphism of Lie algebras and the relation to check  is a direct consequence of the explicit expression of the $\adrho$ representation given in Prop.~\ref{prop pull back lie algebroids}. For Hyp.~\ref{hyp diff calculi 3}(b), we have already noticed that $\kerisocup_\lieL$ is a morphism of Lie algebras. Then (ii) is a direct consequence.

In order to prove (iii), let $\omegasqc \in \Omega^p(\lieAsqc, \lieLsqc)$ be such that $\Phi^\lieKernel_{\sqcup,\rho}(\omegasqc) = 0$. Then $\kerisocup_\lieL \circ \omegasqc( i_{\lieArho}(\kX_1), \dots, i_{\lieArho}(\kX_p)) = 0$ for any $\kX_1, \dots, \kX_p \in \lieArho$. Since $\kerisocup_\lieL$ is an isomorphism, this implies $\omegasqc( i_{\lieArho}(\kX_1), \dots, i_{\lieArho}(\kX_p)) = 0$, so that $\omegasqc$ is zero on $\im i_{\lieArho}$. By $C^\infty(\manMsqc)$-multilinearity and Prop.~\ref{prop module image}, this implies that $\omegasqc$ is zero on $\lieAsqc$. This proves injectivity.
\end{proof}

\begin{proposition}
\label{prop Phi-infinity-k-rho Phi-ker-k-rho Phi-ker-oplus-rho}
Let $(\lieAlgdSrc, \lieKerSrc, \manMSrc, \ancSrc) = (\lieA_k, \lieL_k, \manM_k = \manM, \rho_k)$, 
$(\lieAlgdTgt, \lieKerTgt, \manMTgt, \ancTgt) = (\lieArho, \lieLrho, \manM, \rho)$, 
$\mapAlgdTS = \pi^\lieAlgd_{\rho,k} : \lieArho \to \lieA_k$, 
$\mapInftyST = \Id_{C^\infty(\manM)} : C^\infty(\manM_k) \to C^\infty(\manM)$, 
$\mapKernelST = i^\lieKernel_{k,\rho} : \lieL_k \to \lieLrho$,  and 
$\mapFunTS = \Id_{C^\infty(\manM)} : C^\infty(\manM) \to C^\infty(\manM_k)$. 

(i) Then Hyp.~\ref{hyp diff calculi 1}, Hyp.~\ref{hyp diff calculi 2}, and Hyp.~\ref{hyp diff calculi 3} hold:
\begin{gather*}
\begin{aligned}
&\text{(Hyp.~\ref{hyp diff calculi 1})}
&
\pi^\lieAlgd_{\rho,k} (g \kYrho) 
&= \Id_{C^\infty(\manM)}(g) \pi^\lieAlgd_{\rho,k}(\kYrho),
&
\Id_{C^\infty(\manM)}( \Id_{C^\infty(\manM)}(g) f) 
&= g \Id_{C^\infty(\manM)}(f),
\\
& & & & i^\lieKernel_{k,\rho}( \Id_{C^\infty(\manM)}(g) \gamma_k) 
&= g i^\lieKernel_{k,\rho}( \gamma_k),
\end{aligned}
\\
\begin{aligned}
&\text{(Hyp.~\ref{hyp diff calculi 2})}
&
\rho(\kYrho) \cdotaction \Id_{C^\infty(\manM)}(f) &= \Id_{C^\infty(\manM)}( \rho_k \circ \pi^\lieAlgd_{\rho,k}(\kYrho) \cdotaction f),
&
\adrho_{\kYrho} i^\lieKernel_{k,\rho}(\gamma_k) &= i^\lieKernel_{k,\rho}( \ad^k_{\pi^\lieAlgd_{\rho,k}(\kYrho)} \gamma_k),
\end{aligned}
\\
\begin{aligned}
&\text{(Hyp.~\ref{hyp diff calculi 3} (c))}
&
i^\lieKernel_{k,\rho}(f \gamma_k) = \Id_{C^\infty(\manM)}(f) i^\lieKernel_{k,\rho}(\gamma_k),
\end{aligned}
\end{gather*}
$\Id_{C^\infty(\manM)}$ (Hyp.~\ref{hyp diff calculi 1} and Hyp.~\ref{hyp diff calculi 3} (a)) is a morphism of associative algebras, and $\pi^\lieAlgd_{\rho,k}$ (Hyp.~\ref{hyp diff calculi 2}) and $i^\lieKernel_{k,\rho}$ (Hyp.~\ref{hyp diff calculi 3} (b)) are morphisms of Lie algebras.

(ii) We denote by $\Phi^\infty_{k,\rho} : (\Omega^\grast(\lieA_k), \hd_{\lieA_k}) \to (\Omega^\grast(\lieArho), \hd_{\lieArho})$ and $\Phi^\lieKernel_{k,\rho} : (\Omega^\grast(\lieA_k, \lieL_k), \hd_k) \to (\Omega^\grast(\lieArho, \lieLrho), \hd_\rho)$ the corresponding maps of Lemma~\ref{lemma Phi map}, given by 
\begin{align*}
\Phi^\infty_{k,\rho}(\alpha_k)(\kYrho_{1}, \dots, \kYrho_{p}) &\defeq \Id_{C^\infty(\manM)} \circ \alpha_k( \pi^\lieAlgd_{\rho,k}(\kYrho_{1}), \dots, \pi^\lieAlgd_{\rho,k}(\kYrho_{p}))
\\
\Phi^\lieKernel_{k,\rho}(\omega_k)(\kYrho_{1}, \dots, \kYrho_{q}) &\defeq i^\lieKernel_{k,\rho} \circ \omega_k( \pi^\lieAlgd_{\rho,k}(\kYrho_{1}), \dots, \pi^\lieAlgd_{\rho,k}(\kYrho_{q}))
\end{align*}
for any $p, q \geq 0$, any $\alpha_k \in \Omega^p(\lieA_k)$, any $\omega_k \in \Omega^q(\lieA_k, \lieL_k)$, and any $\kYrho_{\ell} \in \lieArho$.
By Corollary ~\ref{corollary Phi differential structures}, $\Phi^\infty_{k,\rho}$ is a morphism of graded-commutative associative differential algebras, and $\Phi^\lieKernel_{k,\rho}$ is a morphism of graded differential Lie algebras. Using Lemma ~\ref{lemma Phi algebraic structures}, one has $\Phi^\lieKernel_{k,\rho}(\alpha_k \omega_k) = \Phi^\infty_{k,\rho}(\alpha_k) \Phi^\lieKernel_{k,\rho}(\omega_k)$ for any $\alpha_k \in \Omega^p(\lieA_k)$ and $\omega_k \in \Omega^q(\lieA_k, \lieL_k)$.

(iii) The maps $\Phi^\infty_{k,\rho}$ and $\Phi^\lieKernel_{k,\rho}$ are injective.
\end{proposition}

Because we have chosen $\manM_k = \manM$ we can choose $\mapInftyST = \mapFunTS = \Id_{C^\infty(\manM)}$.

\begin{proof}
For (i), Hyp.~\ref{hyp diff calculi 1} and Hyp.~\ref{hyp diff calculi 3} hold since $\pi^\lieAlgd_{\rho,k}$ and $i^\lieKernel_{k,\rho}$ are morphisms of Lie algebras and $C^\infty(\manM)$-modules, and $\mapInftyST$ and $\mapFunTS$ are the identity map. Hyp.~\ref{hyp diff calculi 2} holds since $\rho = \rho_k \circ \pi^\lieAlgd_{\rho,k}$ and $\adrho_\kX (i^\lieKernel_{k,\rho}(\gamma_k)) = i^\lieKernel_{k,\rho} ( \ad^k_{\kX_k} \gamma_k)$ for any $\kX = \oplus_{\ell=1}^r \kX_\ell \in \lieArho$ and $\gamma_k \in \lieL_k$. Then (ii) is a direct consequence.

For (iii), suppose $\Phi^\infty_{k,\rho}(\omega) = 0$ for $\omega \in \Omega^p(\lieA_k)$. Because $\pi^\lieAlgd_{\rho,k} : \lieArho \to \lieA_k$ is surjective (as all $\lieA_\ell$'s are transitive, e.g. $\pi^\lieAlgd_{\rho,k} \circ \nabla^{k,\rho} = \Id_{\lieA_k}$), \eqref{eq def Phi} implies $\omega(\kX_{k,1}, \dots, \kX_{k,p}) = 0$ for any $\kX_{k,i} \in \lieA_k$, so that $\omega = 0$. The same line of reasoning applies to $\Phi^\lieKernel_{k,\rho}$ since $i^\lieKernel_{k,\rho}$ is injective.
\end{proof}

\begin{proposition}\label{prop Phi-infty-oplus-rho Phi-lieKernel-oplus-rho}
Let $\Phi^\infty_{\oplus,\rho} : \oplus_{k=1}^{r} \Omega^\grast(\lieA_k) \to \Omega^\grast(\lieArho)$ be defined by $\Phi^\infty_{\oplus,\rho}( \oplus_{k=1}^{r} \alpha_k) \defeq \sum_{k=1}^{r} \Phi^\infty_{k,\rho}(\alpha_k)$. Then $\Phi^\infty_{\oplus,\rho}$ is a morphism of graded differential $C^\infty(\manM)$-modules (it is neither an algebra morphism nor injective for $r \geq 2$).

In the same way, let $\Phi^\lieKernel_{\oplus,\rho} : \oplus_{k=1}^{r} \Omega^\grast(\lieA_k, \lieL_k) \to \Omega^\grast(\lieArho, \lieLrho)$ be defined by $\Phi^\lieKernel_{\oplus,\rho}( \oplus_{k=1}^{r} \omega_k) \defeq \sum_{k=1}^{r} \Phi^\lieKernel_{k,\rho}(\omega_k)$. Then $\Phi^\lieKernel_{\oplus,\rho}$ is an injective morphism of graded differential Lie algebras and $C^\infty(\manM)$-modules. 
\end{proposition}

A useful formula for $\Phi^\lieKernel_{\oplus,\rho}$ is
\begin{equation}
\label{eq Phiker-oplus-rho-formula}
\Phi^\lieKernel_{\oplus,\rho}( \oplus_{k=1}^{r} \omega_k) (\kX_1, \dots, \kX_p)
= \oplus_{k=1}^{r} \omega_k( \pi^\lieAlgd_{\rho,k}(\kX_1), \dots, \pi^\lieAlgd_{\rho,k}(\kX_p) )
\end{equation}
for any $\omega_k \in \Omega^p(\lieA_k, \lieL_k)$ and any $\kX_1, \dots, \kX_p \in \lieArho$.

\begin{proof}
Since each $\Phi^\infty_{k,\rho}$ commutes with the differentials and is $C^\infty(\manM)$-linear, their sum $\Phi^\infty_{\oplus,\rho}$ is a morphism of graded differential $C^\infty(\manM)$-modules. For $r \geq 2$, however, $\Phi^\infty_{\oplus,\rho}$ does not preserve the exterior product (for instance, in degree $0$, $(\bbbone \oplus 0 \oplus \cdots)(0 \oplus \bbbone \oplus \cdots) = 0$ maps to $0$, whereas $\Phi^\infty_{1,\rho}(\bbbone)\Phi^\infty_{2,\rho}(\bbbone) = \bbbone \neq 0$) and is not injective (since $\bbbone \oplus (-\bbbone) \oplus 0 \cdots \in \ker \Phi^\infty_{\oplus,\rho}$). By contrast, for $\Phi^\lieKernel_{\oplus,\rho}$, the images of $\Phi^\lieKernel_{k,\rho}$ and $\Phi^\lieKernel_{\ell,\rho}$ for $k \neq \ell$ take values in distinct summands $i^\lieKernel_{k,\rho}(\lieL_k)$ and $i^\lieKernel_{\ell,\rho}(\lieL_\ell)$ whose Lie bracket vanishes in $\lieLrho$, so all cross-brackets $[\Phi^\lieKernel_{k,\rho}(\omega_k), \Phi^\lieKernel_{\ell,\rho}(\eta_\ell)]$ vanish for $k \neq \ell$. Combined with the properties of each $\Phi^\lieKernel_{k,\rho}$, this shows that $\Phi^\lieKernel_{\oplus,\rho}$ is a morphism of graded differential Lie algebras. Injectivity of $\Phi^\lieKernel_{\oplus,\rho}$ follows directly from \eqref{eq Phiker-oplus-rho-formula} and the injectivity of each $\Phi^\lieKernel_{k,\rho}$.

$\Phi^\infty_{\oplus,\rho}$ and $\Phi^\lieKernel_{\oplus,\rho}$ inherit the $C^\infty(\manM)$-module morphism property from $\Phi^\infty_{k,\rho}$ and $\Phi^\lieKernel_{k,\rho}$.
\end{proof}

\begin{remark}
Beware that, for $r \geq 2$ (as soon as at least one kernel $\lieL_\ell$ is non-zero), the maps $\Phi^\infty_{\oplus,\rho}$ and $\Phi^\lieKernel_{\oplus,\rho}$ are \emph{not} compatible with the module product between scalar-valued and kernel-valued forms. More precisely, although each component satisfies $\Phi^\lieKernel_{k,\rho}(\alpha_k \omega_k) = \Phi^\infty_{k,\rho}(\alpha_k)\Phi^\lieKernel_{k,\rho}(\omega_k)$, one has in general
\begin{equation*}
\Phi^\lieKernel_{\oplus,\rho}\!\left(\oplus_{k=1}^{r} \alpha_k \omega_k\right)
= \sum_{k=1}^{r} \Phi^\infty_{k,\rho}(\alpha_k) \Phi^\lieKernel_{k,\rho}(\omega_k)
\neq \Phi^\infty_{\oplus,\rho}\!\left(\oplus_{k=1}^{r} \alpha_k\right) \Phi^\lieKernel_{\oplus,\rho}\!\left(\oplus_{\ell=1}^{r} \omega_\ell\right),
\end{equation*}
because the right-hand side contains the additional cross-terms $\sum_{k \neq \ell} \Phi^\infty_{k,\rho}(\alpha_k) \Phi^\lieKernel_{\ell,\rho}(\omega_\ell)$, which do not vanish in general. Indeed, unlike the Lie bracket on $\lieLrho$ (where distinct summands $i^\lieKernel_{k,\rho}(\lieL_k)$ and $i^\lieKernel_{\ell,\rho}(\lieL_\ell)$ commute), all scalar-valued forms $\Phi^\infty_{k,\rho}(\alpha_k)$ take values in the same algebra $C^\infty(\manM)$, which acts on every summand $\lieL_\ell$ of $\lieLrho$. For instance, in degree $0$ with $\lieL_2 \neq 0$, taking $\alpha = \bbbone \oplus 0 \oplus \cdots \oplus 0 \in \oplus_{k=1}^{r} \Omega^0(\lieA_k)$ and $\omega = 0 \oplus \gamma_2 \oplus 0 \oplus \cdots \oplus 0 \in \oplus_{k=1}^{r} \Omega^0(\lieA_k, \lieL_k)$ with $\gamma_2 \neq 0$ yields $\alpha \omega = 0$, so that $\Phi^\lieKernel_{\oplus,\rho}(\alpha \omega) = 0$, whereas $\Phi^\infty_{\oplus,\rho}(\alpha)\Phi^\lieKernel_{\oplus,\rho}(\omega) = \bbbone \cdotaction i^\lieKernel_{2,\rho}(\gamma_2) = i^\lieKernel_{2,\rho}(\gamma_2) \neq 0$. The same failure occurs in positive degrees as well (for example, in degree $(1,1)$, taking $\alpha_1 \in \Omega^1(\lieA_1)$ and $\omega_2 \in \Omega^1(\lieA_2, \lieL_2)$ non-vanishing on $\iota_1(\lieL_1)$ and $\iota_2(\lieL_2)$ respectively). Note that compatibility does hold when restricting to the diagonal action of basic forms $\beta \in \Omega^\grast(\manM)$, namely $\Phi^\lieKernel_{\oplus,\rho}(\oplus_{k=1}^{r} \rho_k^\ast(\beta) \omega_k) = \rho^\ast(\beta) \Phi^\lieKernel_{\oplus,\rho}(\oplus_{k=1}^{r} \omega_k)$, which reduces to $C^\infty(\manM)$-linearity in degree $0$.
\end{remark}

\begin{definition}[Decomposable forms]
\label{def decomposable forms}\phantom{A}\\
A form $\omegarho \in \Omega^\grast(\lieArho, \lieLrho)$ is said to be decomposable if it belongs to $\Phi^\lieKernel_{\oplus,\rho} (\oplus_{k=1}^{r} \Omega^\grast(\lieA_k, \lieL_k))$.
\end{definition}

By Prop.~\ref{prop Phi-infty-oplus-rho Phi-lieKernel-oplus-rho}, the space of decomposable forms constitute a graded differential Lie subalgebra (and $C^\infty(\manM)$-submodule) of $\Omega^\grast(\lieArho, \lieLrho)$.

\begin{proposition}
We use the maps defined in \eqref{eq def bphikrho}. Let $(\lieAlgdSrc, \lieKerSrc, \manMSrc, \ancSrc) = (\lieArho, \lieLrho, \manM, \rho)$, 
$(\lieAlgdTgt, \lieKerTgt, \manMTgt, \ancTgt) = (\lieA_k, \lieL_k, \manM_k = \manM, \rho_k)$, 
$\mapAlgdTS = \nabla^{k,\rho} : \lieA_k \to \lieArho$, 
$\mapInftyST = \Id_{C^\infty(\manM)} : C^\infty(\manM) \to C^\infty(\manM_k)$, 
$\mapKernelST = \pi^\lieKernel_{\rho,k} : \lieLrho \to \lieL_k$,  and 
$\mapFunTS = \Id_{C^\infty(\manM)} : C^\infty(\manM_k) \to C^\infty(\manM)$.

(i) Then Hyp.~\ref{hyp diff calculi 1} and Hyp.~\ref{hyp diff calculi 3} hold:
\begin{gather*}
\begin{aligned}
&\text{(Hyp.~\ref{hyp diff calculi 1})}
&
\nabla^{k,\rho}(g \kY_k) 
&= \Id_{C^\infty(\manM)}(g) \nabla^{k,\rho}(\kY_k),
&
\Id_{C^\infty(\manM)}( \Id_{C^\infty(\manM)}(g) f) &= g \Id_{C^\infty(\manM)}(f),
\\
& & & & 
\pi^\lieKernel_{\rho,k}( \Id_{C^\infty(\manM)}(g) \gammarho) 
&= g \pi^\lieKernel_{\rho,k}( \gammarho),
\end{aligned}
\\
\begin{aligned}
&\text{(Hyp.~\ref{hyp diff calculi 3} (c))}
&
\pi^\lieKernel_{\rho,k}(f \gammarho) = \Id_{C^\infty(\manM)}(f) \pi^\lieKernel_{\rho,k}(\gammarho),
\end{aligned}
\end{gather*}
$\Id_{C^\infty(\manM)}$ (Hyp.~\ref{hyp diff calculi 1} and Hyp.~\ref{hyp diff calculi 3} (a)) is a morphism of associative algebras, and $\pi^\lieKernel_{\rho,k}$ (Hyp.~\ref{hyp diff calculi 3} (b)) is a morphism of Lie algebras.

(ii) We denote by $\boldnabla^{\infty, k} : \Omega^\grast(\lieArho) \to \Omega^\grast(\lieA_k)$ and $\boldnabla^{\lieKernel, k} : \Omega^\grast(\lieArho, \lieLrho) \to \Omega^\grast(\lieA_k, \lieL_k)$ the corresponding maps of Lemma~\ref{lemma Phi map}, given by 
\begin{align*}
\boldnabla^{\infty, k}(\alpharho)(\kY_{k,1}, \dots, \kY_{k,p}) &\defeq \Id_{C^\infty(\manM)} \circ \alpharho( \nabla^{k,\rho}(\kY_{k,1}), \dots, \nabla^{k,\rho}(\kY_{k,p}))
\\
\boldnabla^{\lieKernel, k}(\omegarho)(\kY_{k,1}, \dots, \kY_{k,q}) &\defeq \pi^\lieKernel_{\rho,k} \circ \omegarho( \nabla^{k,\rho}(\kY_{k,1}), \dots, \nabla^{k,\rho}(\kY_{k,q}))
\end{align*}
for any $p, q \geq 0$, any $\alpharho \in \Omega^p(\lieArho)$, any $\omegarho \in \Omega^q(\lieArho, \lieLrho)$, and any $\kY_{k,\ell} \in \lieA_k$. By Lemma ~\ref{lemma Phi algebraic structures}, $\boldnabla^{\infty, k}$ is a morphism of graded-commutative associative algebras, and $\boldnabla^{\lieKernel, k}$ is a morphism of graded Lie algebras. One has $\boldnabla^{\lieKernel, k}(\alpharho \omegarho) = \boldnabla^{\infty, k}(\alpharho) \boldnabla^{\lieKernel, k}(\omegarho)$ for any $\alpharho \in \Omega^p(\lieArho)$ and $\omegarho \in \Omega^q(\lieArho, \lieLrho)$.

(iii) The maps $\boldnabla^{\infty, k}$ and $\boldnabla^{\lieKernel, k}$ are surjective.
\end{proposition}

Since $\nabla^{k,\rho}$ is not a morphism of Lie algebras in general (unless all auxiliary connections $\nabla^\ell$ for $\ell \neq k$ are flat), Hyp.~\ref{hyp diff calculi 2} does not hold in general, so that these maps are not compatible with the differentials in general. As a result, Lemma \ref{lemma Phi differential structures} and Corollary \ref{corollary Phi differential structures} do not hold. 

\begin{proof}
For (i), one has $\nabla^{k,\rho} (f \kX_k) = \nabla^1_{\rho_k(f \kX_k)} \oplus \cdots \oplus f \kX_k \oplus \cdots \oplus \nabla^r_{\rho_k(f \kX_k)} = f \nabla^1_{\rho_k(\kX_k)} \oplus \cdots \oplus f \kX_k \oplus \cdots \oplus f \nabla^r_{\rho_k(\kX_k)} = f \nabla^{k,\rho} (\kX_k)$ for any $\kX_k \in \lieA_k$ and $f \in C^\infty(\manM)$. Moreover,  since  $\mapInftyST$ is the identity map and $\pi^\lieKernel_{\rho,k}$ is a morphism of $C^\infty(\manM)$-modules and Lie algebras, the second relation in Hyp.~\ref{hyp diff calculi 1} holds and Hyp.~\ref{hyp diff calculi 3} hold. This also implies that $\boldnabla^{\infty, k}$ and $\boldnabla^{\lieKernel, k}$ are morphisms of $C^\infty(\manM)$-modules. Then (ii) is a direct consequence. For (iii), the definition \eqref{eq def bphikrho} of $\nabla^{k,\rho}$ implies $\pi^\lieAlgd_{\rho,k} \circ \nabla^{k,\rho} = \Id_{\lieA_k}$, and one also has $\pi^\lieKernel_{\rho,k} \circ i^\lieKernel_{k,\rho} = \Id_{\lieL_k}$. Using the maps $\Phi^\infty_{k,\rho}$ and $\Phi^\lieKernel_{k,\rho}$ introduced above, we obtain, for any $\alpha_k \in \Omega^p(\lieA_k)$, any $\omega_k \in \Omega^q(\lieA_k, \lieL_k)$, and any $\kY_{k,\ell} \in \lieA_k$,
\begin{align*}
\big(\boldnabla^{\infty, k} \circ \Phi^\infty_{k,\rho}\big)(\alpha_k)(\kY_{k,1}, \dots, \kY_{k,p})
&= \alpha_k\big(\pi^\lieAlgd_{\rho,k}(\nabla^{k,\rho}(\kY_{k,1})), \dots, \pi^\lieAlgd_{\rho,k}(\nabla^{k,\rho}(\kY_{k,p}))\big)
= \alpha_k(\kY_{k,1}, \dots, \kY_{k,p}),
\\
\big(\boldnabla^{\lieKernel, k} \circ \Phi^\lieKernel_{k,\rho}\big)(\omega_k)(\kY_{k,1}, \dots, \kY_{k,q})
&= (\pi^\lieKernel_{\rho,k} \circ i^\lieKernel_{k,\rho}) \circ \omega_k\big(\pi^\lieAlgd_{\rho,k}(\nabla^{k,\rho}(\kY_{k,1})), \dots, \pi^\lieAlgd_{\rho,k}(\nabla^{k,\rho}(\kY_{k,q}))\big)
\\
&= \omega_k(\kY_{k,1}, \dots, \kY_{k,q}).
\end{align*}
Hence $\boldnabla^{\infty, k} \circ \Phi^\infty_{k,\rho} = \Id_{\Omega^\grast(\lieA_k)}$ and $\boldnabla^{\lieKernel, k} \circ \Phi^\lieKernel_{k,\rho} = \Id_{\Omega^\grast(\lieA_k, \lieL_k)}$, so that $\boldnabla^{\infty, k}$ and $\boldnabla^{\lieKernel, k}$ admit right inverses and are therefore surjective.
\end{proof}

\subsection{Connections}
\label{subsec connections direct sum anchors}

\begin{proposition}
\label{prop decomposable ordinary connection}
Any connection $\nablarho : \Gamma(T\manM) \to \lieArho$ decomposes along connections $\nabla^k : \Gamma(T \manM) \to \lieA_k$ as $\nablarho_X = \oplus_{k=1}^{r} \nabla^k_X$.

Let $\omegarho \in \Omega^1(\lieArho, \lieLrho)$ be the connection $1$-form associated to $\nablarho$. Then $\omegarho = \Phi^\lieKernel_{\oplus,\rho}(\oplus_{k=1}^{r} \omega_k)$ where $\omega_k \in \Omega^1(\lieA_k, \lieL_k)$ is the connection $1$-form associated to $\nabla^k$.
\end{proposition}

\begin{proof}
For any $X \in  \Gamma(T\manM)$, one has $\nablarho_X = \oplus_{k=1}^{r} \pi^\lieAlgd_{\rho,k} \circ \nablarho_X$. For every $k$, the map $X \mapsto \pi^\lieAlgd_{\rho,k} \circ \nablarho_X$ satisfies $\rho_k \circ \pi^\lieAlgd_{\rho,k} \circ \nablarho_X = \rho \circ \nablarho_X = X$, so that $\nabla^k \defeq \pi^\lieAlgd_{\rho,k} \circ \nablarho$ is a connection on $\lieA_k$. This shows the decomposition.

For any $\kX \in \lieArho$ with $X = \rho(\kX)$, let $\kX_k = \pi^\lieAlgd_{\rho,k}(\kX)$. On the one hand, applying $\pi^\lieAlgd_{\rho,k}$ on $\kX = \nablarho_X - \iotarho \circ \omegarho(\kX)$, one gets $\kX_k = \nabla^k_X - \iota_k \circ \pi^\lieKernel_{\rho,k} \circ \omegarho(\kX)$. On the other hand, one has $\kX_k = \nabla^k_X - \iota_k \circ \omega_k(\kX_k)$. These two relations imply $\omega_k \circ \pi^\lieAlgd_{\rho,k}(\kX) = \pi^\lieKernel_{\rho,k} \circ \omegarho(\kX)$ for any $\kX \in \lieArho$. Then, using \eqref{eq Phiker-oplus-rho-formula},
\begin{align*}
\Phi^\lieKernel_{\oplus,\rho}(\oplus_{k=1}^{r} \omega_k)(\kX) 
&
= \oplus_{k=1}^{r} \omega_k \circ \pi^\lieAlgd_{\rho,k}(\kX)
= \oplus_{k=1}^{r} \pi^\lieKernel_{\rho,k} \circ \omegarho(\kX)
= \omegarho(\kX)
\end{align*}
\end{proof}

\begin{definition}[Decomposable generalized connections]
A generalized connection $\homegarho$ is said to be decomposable if it is a decomposable $1$-form in the sense of Def.~\ref{def decomposable forms}, that is, if it belongs to $\Phi^\lieKernel_{\oplus,\rho} (\oplus_{k=1}^{r} \Omega^1(\lieA_k, \lieL_k))$.
\end{definition}

In other words, a decomposable generalized connection is defined by a collection of generalized connections $\homega_k$ on the $\lieA_k$'s as $\homegarho = \Phi^\lieKernel_{\oplus,\rho}( \oplus_{k=1}^{r} \homega_k )$. Since $\Phi^\lieKernel_{\oplus,\rho}$ is a morphism of graded differential Lie algebras (Prop.~\ref{prop Phi-infty-oplus-rho Phi-lieKernel-oplus-rho}), the curvature $\hOmegarho$ of $\homegarho$ decomposes along the curvatures $\hOmega_k$ of the $\homega_k$'s:  $\hOmegarho = \Phi^\lieKernel_{\oplus,\rho}( \oplus_{k=1}^{r} \hOmega_k )$. 

This restricted notion of generalized connection is the convenient one to avoid algebraic mixing along the $\kg_k$'s for different $k$ in the algebraic part of the connection $1$-form. The space of decomposable generalized connections contains the space of ordinary connections, as shown in Prop.~\ref{prop decomposable ordinary connection}. 

This definition is close to the noncommutative situation considered in \cite{MassNieu21a}.

\subsection{Metrics}
\label{subsec metrics direct sum anchors}

\begin{definition}[Decomposable inner metric on $\lieLrho$]
An inner metric $h^\rho$ on $\lieLrho$ is said to be decomposable if it makes the direct sum $\lieLrho \defeq \oplus_{k=1}^{r} \lieL_k$ orthogonal. 

A metric $\hgrho$ on $\lieArho$ is said to be inner decomposable if its associated inner metric is decomposable.
\end{definition}

If $h^\rho$ is a decomposable inner metric, then it decomposes along inner metrics $h_k$ on the $\lieL_k$'s: for any $\gamma = \oplus_{k=1}^{r} \gamma_k, \eta = \oplus_{k=1}^{r} \eta_k \in \lieLrho$, $h^\rho(\gamma, \eta) = \sum_{k=1}^{r} h_k(\gamma_k, \eta_k)$. Contrary to the case of the direct sum, we need to require this assumption here since it is impossible to get such a decomposition only from Lemma~\ref{lem decomposition maps direct sums}.

\begin{proposition}
\label{prop decomposition hgrho along hgk}
Let $\hgrho = (g, h^\rho, \nablarho)$ be an inner non-degenerate and inner decomposable metric on $\lieArho$. Then it can be decomposed along the inner non-degenerate metrics $\hg_k = (\tfrac{1}{r} g, h_k, \nabla^k)$ on the $\lieA_k$'s as
\begin{equation}
\label{eq decomposition hgrho along hgk}
\hgrho(\kX, \kY) = \textstyle\sum_{k=1}^{r} \hg_k(\kX_k, \kY_k)
\end{equation}
for any $\kX = \oplus_{k=1}^{r} \kX_k, \kY = \oplus_{k=1}^{r} \kY_k \in \lieArho$, where the inner metrics $h_k$ decompose $h^\rho$ and the connections $\nabla^k$'s decompose $\nablarho$ as seen before.
\end{proposition}

\begin{proof}
Let $\mromegarho$ be the connection $1$-form associated to $\nablarho$. By Prop.~\ref{prop decomposable ordinary connection} it decomposes as $\mromegarho = \Phi^\lieKernel_{\oplus,\rho}(\oplus_{k=1}^{r} \mromega_k)$ where $\mromega_k$ is the connection $1$-form associated to the connection $\nabla^k$ on $\lieA_k$. We then have $\mromegarho(\kX) = \oplus_{k=1}^{r} \mromega_k(\kX_k)$ with $\kX_k = \pi^\lieAlgd_{\rho,k}(\kX)$. 

To show that $h_k$ is non-degenerate for any fixed $k$, we use the characterization given after Def.~\ref{metric def}. Let $\alpha_k : \lieL_k \to C^\infty(\manM)$ be a $C^\infty(\manM)$-linear map. Define $\halpha_k : \lieLrho \to C^\infty(\manM)$ by $\halpha_k( \oplus_{\ell=1}^{r} \eta_\ell) = \alpha_k(\eta_k)$ for any $\eta = \oplus_{\ell=1}^{r} \eta_\ell \in \lieLrho$. Then $\halpha_k$ is $C^\infty(\manM)$-linear, and by non-degeneracy of $h^\rho$ there is a unique $\gamma = \oplus_{\ell=1}^{r} \gamma_\ell \in \lieLrho$ such that $\halpha_k(\eta) = h^\rho(\gamma, \eta) = \sum_{\ell=1}^{r} h_\ell(\gamma_\ell, \eta_\ell)$. Taking $\eta = i^\lieKernel_{k,\rho}(\eta_k)$ yields $\alpha_k(\eta_k) = h_k(\gamma_k, \eta_k)$ for all $\eta_k \in \lieL_k$. Moreover, $\gamma_k$ is unique: if $h_k(\gamma'_k, \eta_k) = 0$ for all $\eta_k \in \lieL_k$, then $h^\rho(i^\lieKernel_{k,\rho}(\gamma'_k), \eta) = h_k(\gamma'_k, \eta_k) = 0$ for all $\eta \in \lieLrho$, so $i^\lieKernel_{k,\rho}(\gamma'_k) = 0$ by non-degeneracy of $h^\rho$, hence $\gamma'_k = 0$. This proves that $h_k$ is non-degenerate.

Since $\hgrho$ is inner non-degenerate, from \eqref{eq hg g h omegadot}, one has
\begin{align*}
\hgrho(\kX, \kY) 
&= g( \rho(\kX), \rho(\kY)) + h^\rho ( \mromegarho(\kX), \mromegarho(\kY) )
= g( \rho(\kX), \rho(\kY)) + \textstyle\sum_{k=1}^{r} h_k ( \mromega_k(\kX_k), \mromega_k(\kY_k) ).
\end{align*}
From this relation we define $\hg_k(\kX_k, \kY_k) \defeq \tfrac{1}{r} g( \rho_k(\kX_k), \rho_k(\kY_k)) + h_k ( \mromega_k(\kX_k), \mromega_k(\kY_k) )$ for any $\kX_k, \kY_k \in \lieA_k$. This implies that $h_k = \iota_k^\ast \hg_k$ so that $\hg_k$ is inner non-degenerate. Now, for any $\gamma_k \in \lieL_k$, one gets $\hg_k(\kX_k, \iota_k(\gamma_k)) = h_k ( \mromega_k(\kX_k), \mromega_k \circ  \iota_k(\gamma_k)) = -  h_k ( \mromega_k(\kX_k), \gamma_k)$, so that \eqref{eq def omega metric} is satisfied. This implies that the connection $\nabla^k$ is the one associated to the inner non-degenerate metric $\hg_k$. This proves that $\hg_k = (\tfrac{1}{r} g, h_k, \nabla^k)$ and $\hgrho(\kX, \kY) = \textstyle\sum_{k=1}^{r} \hg_k(\kX_k, \kY_k)$ by construction.
\end{proof}

Notice that it is possible to use any strictly positive convex combination for the induced metrics on $\manM$ instead of the $\frac{1}{r}$ global factor.

\subsection{Representations}
\label{subsec representations direct sum anchors}

Let $\hpsi_k : \lieA_k \to \kD(\manE_k)$ be a family of representations of the Lie algebroids $\lieA_k$ on vector bundles $\manE_k$. There are two ways to define a representation of $\lieArho$ from these data. These representations correspond to the usual external direct sum and the external tensor representations of a family of Lie algebras.

Let $\manE_\oplus \defeq \oplus_{k=1}^{r} \manE_k$. For any $\kX = \oplus_{k=1}^{r} \kX_k \in \lieArho$ and any $s = \oplus_{k=1}^{r} s_k \in \Gamma(\manE_\oplus) = \oplus_{k=1}^{r} \Gamma(\manE_k)$ define
\begin{align*}
\hpsirho_\oplus(\kX) s 
& \defeq
\oplus_{k=1}^{r} \hpsi_k(\kX_k) s_k
\end{align*}
This is the external direct sum representation. Here the direct sum is in the category of $C^\infty(\manM)$-modules.

Let $\manE_\otimes \defeq \otimes_{k=1}^{r} \manE_k$. For any  $\kX = \oplus_{k=1}^{r} \kX_k \in \lieArho$ and $s = s_1 \otimes \cdots \otimes s_r \in \Gamma(\manE_\otimes) = \Gamma(\manE_1) \otimes_{C^\infty(\manM)} \cdots \otimes_{C^\infty(\manM)} \Gamma(\manE_r)$, define
\begin{align*}
\hpsirho_\otimes(\kX) s 
& \defeq
\textstyle\sum_{k=1}^{r} s_1 \otimes \cdots \otimes s_{k-1} \otimes \hpsi_k(\kX_k) s_k \otimes s_{k+1} \otimes \cdots \otimes s_r
\end{align*}
This is the external tensor product representation.

\medskip
Let $\manE$ be the space of a representation $\hpsirho : \lieArho \to \kD(\manE)$ and let $\tpsirho : \lieLrho \to \algA(\manE)$ be the induced morphism on the kernel.

\begin{definition}[Inner decomposable representations]
The representation $\hpsirho$ is said to be inner decomposable if there exists a family of vector bundles $\manE_k$ with $\manE = \oplus_{k=1}^{r} \manE_k$ such that $\tpsirho$ decomposes along $C^\infty(\manM)$-linear morphisms of Lie algebras $\tpsi_k : \lieL_k \to \algA(\manE_k)$ as $\tpsirho(\oplus_{k=1}^{r} \gamma_k) = \oplus_{k=1}^{r} \tpsi_k(\gamma_k) \in \oplus_{k=1}^{r} \algA(\manE_k) \subset \algA(\manE)$.
\end{definition}

Recall that when $\manE = \oplus_{k=1}^{r} \manE_k$, elements in $\algA(\manE)$ are $r \times r$ matrices of $C^\infty(\manM)$-linear maps $\Gamma(\manE_k) \to \Gamma(\manE_\ell)$. The inclusion $\oplus_{k=1}^{r} \algA(\manE_k) \subset \algA(\manE)$ is then along the diagonal.

\begin{definition}[Inner factorizable representations]
The representation $\hpsirho$ is said to be inner factorizable if there exists a family of vector bundles $\manE_k$ and a vector bundle $\manF$ with $\manE = (\otimes_{k=1}^{r} \manE_k) \otimes \manF$ such that $\tpsirho$ decomposes along $C^\infty(\manM)$-linear morphisms of Lie algebras $\tpsi_k : \lieL_k \to \algA(\manE_k)$ as $\tpsirho(\oplus_{k=1}^{r} \gamma_k) = \sum_{k=1}^{r} (\bbbone_{\manE_1} \otimes \cdots \otimes \bbbone_{\manE_{k-1}} \otimes \tpsi_k(\gamma_k) \otimes \bbbone_{\manE_{k+1}} \otimes \cdots \otimes \bbbone_{\manE_{r}} \otimes \bbbone_{\manF} ) \in \algA(\manE)$.
\end{definition}

\subsection{Local Trivializations}
\label{subsec local trivializations direct sum anchors}

Let $\{ E_{k, a} \mid k=1, \dots, r \text{ and } a = 1, \dots, n_k = \dim \kg_k \}$ be a basis of $\kg$ adapted to the direct sum decomposition $\kg = \oplus_{k=1}^{r} \kg_k$, in the sense that $\{ E_{k, a} \}_{a = 1, \dots, n_k}$ is a basis of $\kg_k$. In the same way, let $\{ \theta_{k}^{a} \mid k=1, \dots, r \text{ and } a = 1, \dots, n_k \}$ be its dual basis.

Let $(\manU, \Psirho, \nablanotrho)$ be a local trivialization of $\lieArho$. Since $\lieArho$ is a transitive Lie algebroid constructed on the Lie algebra $\kg = \oplus_{k=1}^{r} \kg_k$, any element $\kX \in \lieArho$ identifies locally as $X \oplus [\oplus_{k=1}^{r} \gamma_k ]$ for $X \in \Gamma(T \manU)$ and $\gamma_k : \manU \to \kg_k$. In the same way, using the well-known decomposition property of the exterior algebra of a direct sum \cite{Greu78a}, the local trivialization of $\Omega^\grast(\lieArho, \lieLrho)$ is $\Omega^\grast(\manU) \otimes \exter^\grast \kg^\ast \otimes \kg = \Omega^\grast(\manU) \otimes [ \otimes_{k=1}^{r} \exter^\grast \kg_k^\ast ] \otimes [ \oplus_{\ell=1}^{r} \kg_\ell]$. 

\begin{proposition}
\label{prop local trivialization decomposition direct sum anchors}
Let $(\manU, \Psi_k, \nabla^{0,k})$ be local trivializations of the transitive Lie algebroids $(\lieA_k, \lieL_k, \manM)$. Let $\Psirho \defeq \oplus_{k=1}^{r} \Psi_k : \oplus_{k=1}^{r} \Gamma(\manU \times \kg_k) \to \lieLrho_\manU = \oplus_{k=1}^{r} (\lieL_k)_\manU$ be defined by $\Psirho(\oplus_{k=1}^{r} \gamma_k) \defeq \oplus_{k=1}^{r} \Psi_k(\gamma_k)$ for any $\gamma_k \in \Gamma(\manU \times \kg_k)$ and let $\nablanotrho \defeq \oplus_{k=1}^{r} \nabla^{0,k} : \Gamma(T\manU) \to \lieArho_\manU$ be defined by $\nablanotrho_X \defeq \oplus_{k=1}^{r} \nabla^{0,k}_X$ for any $X \in \Gamma(T \manU)$.

Then $(\manU, \Psirho, \nablanotrho)$ is a local trivialization of $(\lieArho, \lieLrho, \manM, \rho, \iotarho)$.
\end{proposition}

\begin{proof}
It is a straightforward verification using all the properties of the local trivializations $(\manU, \Psi_k, \nabla^{0,k})$ and the definition of $\lieArho$.
\end{proof}

\begin{proposition}
\label{prop local description diff calculus lieArho}
The graded-commutative associative differential algebra of forms $(\Omega^\grast(\lieArho), \hd_{\lieArho})$ has locally as model the total differential graded algebra of the bigraded differential algebra $(\Omega^\grast(\manU) \otimes [ \otimes_{k=1}^{r} \exter^\grast \kg_k^\ast], \dd, \sum_{k=1}^{r} \ds_k)$ where $\dd$ is the de~Rham differential on $\Omega^\grast(\manU)$ and $\ds_k$ is the Chevalley-Eilenberg differential on $\exter^\grast \kg_k^\ast$ (extended as a graded derivation to the tensor product).

In the same way, the graded differential Lie algebra of forms $(\Omega^\grast(\lieArho, \lieLrho), \hd_\rho)$ has locally as model the total graded differential Lie algebra of the bigraded differential Lie algebra $(\Omega^\grast(\manU) \otimes [ \otimes_{k=1}^{r} \exter^\grast \kg_k^\ast ] \otimes [ \oplus_{\ell=1}^{r} \kg_\ell], \dd, \sum_{k=1}^{r} \ds''_k)$ where $\ds''_k$ is the Chevalley-Eilenberg differential on $\exter^\grast \kg_k^\ast \otimes [ \oplus_{\ell=1}^{r} \kg_\ell]$ for the adjoint representation of $\kg_k$ on itself and the null action of $\kg_k$ on $\kg_\ell$ when $k \neq \ell$.
\end{proposition} 

\begin{proof}
This is a straightforward consequence of the definitions of the differentials when written with local expressions as given before. The action of $\kg_k$ on $\kg_\ell$ is deduced from the adjoint action of $\kg$ on itself.
\end{proof}

\begin{proposition}
The local trivialization of $\Omega^\grast(\lieArho, \lieL_\ell)$ is $\Omega^\grast(\manU) \otimes [ \otimes_{k=1}^{r} \exter^\grast \kg_k^\ast ]\otimes \kg_\ell$ and the local description of the map $\Pi^\lieKernel_{\rho, \oplus} : \Omega^\grast(\lieArho, \lieLrho) \to \oplus_{\ell=1}^r \Omega^\grast(\lieArho, \lieL_\ell)$ is the natural identification of the direct sum in the last tensor factor $\oplus_{\ell=1}^{r} \kg_\ell$.
\end{proposition}

\begin{proof}
The trivialization of $\Omega^\grast(\lieArho, \lieL_\ell)$ is a direct consequence of the trivialization of $\Omega^\grast(\lieArho, \lieLrho)$, the decomposition of $\lieLrho = \oplus_{\ell=1}^{r} \lieL_\ell$, and the trivialization of this decomposition. Then the map $\Pi^\lieKernel_{\rho, \oplus}$ is clearly the identification along the direct sum in the last factor of the tensor product.
\end{proof}

\begin{proposition}
\label{prop local description Phi-lieKernel-oplus-rho}
The local trivialization of the graded Lie algebra $\oplus_{k=1}^{r} \Omega^\grast(\lieA_k, \lieL_k)$ is $\oplus_{k=1}^{r} [ \Omega^\grast(\manU) \otimes \exter^\grast \kg_k^\ast \otimes \kg_k ] = \Omega^\grast(\manU) \otimes [ \oplus_{k=1}^{r} \exter^\grast \kg_k^\ast \otimes \kg_k]$. The differential $\oplus_{k=1}^{r} \hd_k$ is trivialized as $\dd + (\oplus_{k=1}^{r} \ds'_k)$ where $\ds'_k$ is the Chevalley-Eilenberg differential on $\exter^\grast \kg_k^\ast \otimes \kg_k$.

The inclusion $\Phi^\lieKernel_{\oplus,\rho} : \oplus_{k=1}^{r} \Omega^\grast(\lieA_k, \lieL_k) \to \Omega^\grast(\lieArho, \lieLrho)$ of Prop.~\ref{prop Phi-infinity-k-rho Phi-ker-k-rho Phi-ker-oplus-rho} is locally given by
\begin{align*}
\oplus_{k=1}^{r} \alpha_k \otimes \beta_k \otimes e_k 
&\mapsto 
\textstyle\sum_{k=1}^{r} \alpha_k \otimes [ 1 \otimes \cdots \otimes 1 \otimes \beta_k \otimes 1 \otimes \cdots \otimes 1 ] \otimes [ 0 \oplus \cdots \oplus 0 \oplus e_k \oplus 0 \oplus \cdots \oplus 0 ]
\end{align*}
for any $\alpha_k \in \Omega^\grast(\manU)$, $\beta_k \in \exter^\grast \kg_k^\ast$ and $e_k \in \kg_k$. Here the units $1 \in \bbC = \exter^0 \kg_\ell^\ast$ occupy the slots $\ell \neq k$.
\end{proposition}

\begin{proof}
The local identifications of the graded Lie algebras and the differentials are direct consequences of the individual local identifications of the $\Omega^\grast(\lieA_k, \lieL_k)$'s. From Prop.~\ref{prop Phi-infinity-k-rho Phi-ker-k-rho Phi-ker-oplus-rho}, the local expression for $\Phi^\lieKernel_{\oplus,\rho}$ can be computed using the local expressions for the maps $\Phi^\lieKernel_{k,\rho}$. The local expression of $\Phi^\lieKernel_{k,\rho}$ is a direct consequence of the local trivialization of the map $\pi^\lieAlgd_{\rho,k} : \lieArho \to \lieA_k$ as $X \oplus [\oplus_{\ell=1}^{r} \gamma_\ell] \mapsto X \oplus \gamma_k$ and the local trivialization of $i^\lieKernel_{k,\rho} : \lieL_k \to \lieLrho$ as $\gamma_k \mapsto 0 \oplus \cdots \oplus 0 \oplus \gamma_k \oplus 0 \oplus \cdots \oplus 0$.
\end{proof}

Let $\Phi^\lieKernel_{\vsoplus,\oplus} : \vsoplus_{k=1}^{r} \Omega^\grast(\lieA_k, \lieL_k) \xrightarrow{\simeq} \oplus_{k=1}^{r} \Omega^\grast(\lieA_k, \lieL_k)$ denote the canonical isomorphism of graded differential Lie algebras sending $\vsoplus_{k=1}^{r} \omega_k$ to $\oplus_{k=1}^{r} \omega_k$ (intertwining the $C^\infty(\manMsqc)$- and $C^\infty(\manM)$-module structures along $\Delta^\infty$, see also Section~\ref{subsec comparison direct sums}). Let us describe $\Phi^\lieKernel_{\vsoplus,\oplus}$ in local descriptions. First, we have to remark that the trivialization of $\vsoplus_{k=1}^{r} \Omega^\grast(\lieA_k, \lieL_k)$ as $\vsoplus_{k=1}^{r} [\Omega^\grast(\manU_k) \otimes \exter^\grast \kg_k^\ast \otimes \kg_k]$ is done using a collection of open subsets $\manU_k$ of $\manM$ (here $\manM_k = \manM$ for every $k$). Any $\omega^\vsoplus \in \vsoplus_{k=1}^{r} \Omega^\grast(\lieA_k, \lieL_k)$, can be reconstructed from all its local descriptions $\omega^\vsoplus_\loc \in \vsoplus_{k=1}^{r} [\Omega^\grast(\manU_k) \otimes \exter^\grast \kg_k^\ast \otimes \kg_k]$. But it is clear that the local information contained in these local descriptions can be reduced to the local descriptions over the open subsets $\manUsqc \defeq \sqcup_{k=1}^{r} \manU_k$ for which $\manU_k = \manU$ for any $k$, since by varying $\manU$ and selecting individual summands one by one, we can group them together into an object $\omega^\vsoplus_\loc$ defined in $\vsoplus_{k=1}^{r} [\Omega^\grast(\manU_k) \otimes \exter^\grast \kg_k^\ast \otimes \kg_k]$. This is possible because along the direct sum $\vsoplus$ all the trivializations are independent, they do not need to interfere to reconstruct global elements (which are also independent at the global level in $\vsoplus_{k=1}^{r} \Omega^\grast(\lieA_k, \lieL_k)$). In other words, the local degrees of freedom describing an element $\omega^\vsoplus \in \vsoplus_{k=1}^{r} \Omega^\grast(\lieA_k, \lieL_k)$ are concentrated into forms in $\vsoplus_{k=1}^{r} [\Omega^\grast(\manU) \otimes \exter^\grast \kg_k^\ast \otimes \kg_k] = \Omega^\grast(\manU) \otimes [ \vsoplus_{k=1}^{r} \exter^\grast \kg_k^\ast \otimes \kg_k]$. So, using this local characterization of $\omega^\vsoplus$, the map $\Phi^\lieKernel_{\vsoplus,\oplus}$ is locally the identity map of vector spaces $\Omega^\grast(\manU) \otimes [ \vsoplus_{k=1}^{r} \exter^\grast \kg_k^\ast \otimes \kg_k] \to \Omega^\grast(\manU) \otimes [ \oplus_{k=1}^{r} \exter^\grast \kg_k^\ast \otimes \kg_k]$.

\smallskip
The local identification of $(\oplus_{k=1}^{r} \Omega^\grast(\lieA_k, \lieL_k), \oplus_{k=1}^{r} \hd_k)$ in Prop.~\ref{prop local description Phi-lieKernel-oplus-rho} looks very much like the differential calculus described in \cite{MassNieu21a} in the context of the derivation-based differential calculus of algebras $C^\infty(\manM) \otimes [ \oplus_{k=1}^{r} M_{n_k} ]$ where $M_{n_k}$ is the algebra of $n_k \times n_k$ matrices. In that respect, the present notion of decomposable generalized connection (in the context of transitive Lie algebroids) is clearly the equivalent  of noncommutative connections on algebras $C^\infty(\manM) \otimes [ \oplus_{k=1}^{r} M_{n_k} ]$. Indeed, the local description of a generalized decomposable connection $1$-form $\homegarho$ is an element of degree one in $\Omega^\grast(\manU) \otimes [ \oplus_{k=1}^{r} \exter^\grast \kg_k^\ast \otimes \kg_k] $. We can then expect similar implications from a gauge field theoretical point of view. But the space of differential forms $\oplus_{k=1}^{r} \Omega^\grast(\lieA_k, \lieL_k)$ is not the differential calculus of a unique Lie algebroid.

On the contrary, $(\Omega^\grast(\lieArho, \lieLrho), \hd_\rho)$ is the differential calculus of a Lie algebroid. Its local identification reveals how it is larger than the one for $\oplus_{k=1}^{r} \Omega^\grast(\lieA_k, \lieL_k)$. In particular, in the algebraic part of forms, there is a mixing between the Lie algebras $\kg_k$ and $\kg_\ell$ when $k \neq \ell$ (there are forms on $\kg_k$ with values in $\kg_\ell$). In the following, we will look at the implication, in terms of gauge field theories, of these mixings.

\subsection{Hodge star operators and partial integrations}
\label{subsec hodge star direct sum anchors}

Let $(\manU, \Psirho, \nablanotrho)$ be a local trivialization of $\lieArho$ constructed from a collection of local trivializations $(\manU, \Psi_k, \nabla^{0,k})$ of $(\lieA_k, \lieL_k, \manM)$ as in Prop.~\ref{prop local trivialization decomposition direct sum anchors}. Let $\hgrho = (g, h^\rho, \mromegarho)$ be a fixed inner non-degenerate and inner decomposable metric on $\lieArho$ decomposed as in Prop.~\ref{prop decomposition hgrho along hgk} (Eq.~\eqref{eq decomposition hgrho along hgk}) along the inner non-degenerate metrics $\hg_k = (\tfrac{1}{r} g, h_k, \mromega_k)$ on the $\lieA_k$'s. Let $\mcf_k$ be the local trivialization of $\mromega_k$.

Then the local mixed basis defined by $\mromegarho$ can be decomposed along the families of $1$-forms $\mcf^a_k$, for $k=1, \dots, r$ and $a = 1, \dots, n_k$. Since the metric is inner decomposable, one has $h^\rho(\mcf_k, \mcf_\ell) = 0$ for $k \neq \ell$.

\smallskip
A local form $\omega_{\loc} \in \Omega^p(\manU) \otimes [ \otimes_{k=1}^{r} \exter^{p_k} \kg_k^\ast ]$ will be called (locally) $(p, p_1, \dots, p_r)$-homogeneous. Its total degree is $p + p_1 + \dots + p_r$. Such a form can be decomposed along forms $\alpha^\theta \ordwedge \beta^\theta_1 \ordwedge \cdots \ordwedge \beta^\theta_r$ with $\alpha^\theta \in \Omega^p(\manU)$ and $\beta^\theta_k \in \exter^{p_k} \kg_k^\ast$.

In the same way, a local form $\omega_{\loc}^\ell \in \Omega^p(\manU) \otimes [ \otimes_{k=1}^{r} \exter^{p_k} \kg_k^\ast ] \otimes \kg_\ell$ will be called $(p, p_1, \dots, p_r | \ell)$-homogeneous. Such a form can be decomposed along forms  $\alpha^\theta \ordwedge \beta^\theta_1 \ordwedge \cdots \ordwedge \beta^\theta_r \otimes e_\ell$ with $e_\ell \in \kg_\ell$. Here, the superscript $\theta$ is a label used to indicate that these forms are written using the dual basis $\{\theta^a_k\}$. This homogeneous decomposition can only be defined in local trivializations.

A decomposable form can be written locally as an element in $\oplus_{\ell=1}^{r} \Omega^p(\manU) \otimes  \exter^{p_\ell} \kg_\ell^\ast  \otimes \kg_\ell$, so that it decomposes along $(p, 0, \dots, 0, p_\ell, 0, \dots, 0 | \ell)$-homogeneous forms.

In order to get a global homogeneous decomposition, we adapt $(p, p_1, \dots, p_r)$-homogeneity to forms written (locally) in the mixed basis defined by the $1$-forms $\mcf^a_k$, for $k=1, \dots, r$ and $a = 1, \dots, n_k$. A mixed-$(p, p_1, \dots, p_r)$-homogeneous form can be written as
\begin{align}
\omega_\loc
&= \label{eq homogeneous form in components}
\tfrac{1}{p! p_1! \cdots p_r!}
\omega_{\mu_1 \dots \mu_p a_{1,1} \dots a_{1,p_1} \dots a_{r,1} \dots a_{r,p_r} }
\dd x^{\mu_1} \ordwedge \cdots \ordwedge \dd x^{\mu_p} \ordwedge \mcf_1^{a_{1,1}} \ordwedge \cdots \ordwedge \mcf_1^{a_{1,p_1}} \ordwedge \cdots \ordwedge \mcf_r^{a_{r,1}} \ordwedge \cdots \ordwedge \mcf_r^{a_{r,p_r}}
\\
&= \sum \alpha \ordwedge \beta_1 \ordwedge \cdots \ordwedge \beta_r \nonumber
\end{align}
where $\alpha \in \Omega^p(\manU)$ and $\beta_k \in \oplus_{s=0}^{p_k} \Omega^{p_k-s}(\manU) \otimes \exter^{s} \kg_k^\ast$ can be written as $\tfrac{1}{p_k!}\beta_{k, a_{k,1} \dots a_{k, p_k}} \mcf_k^{a_{k,1}} \ordwedge \cdots \ordwedge \mcf_k^{a_{k,p_k}}$. We will say that $\beta_k$ is of mix-degree $p_k$. The same applies to mixed-$(p, p_1, \dots, p_r | \ell)$-homogeneous forms. As shown in \cite{FourLazzMass13a}, the components of a form decomposed along the mixed basis have homogeneous gluing relations, so that this decomposition makes sense at the global level. So, it makes sense to speak about global $(p, p_1, \dots, p_r)$-homogeneous forms when such a form is written locally as a mixed-$(p, p_1, \dots, p_r)$-homogeneous form. The same applies to global $(p, p_1, \dots, p_r | \ell)$-homogeneous forms since the decomposition along $\ell$ is global from the very beginning.

\smallskip
Let us consider the transitive Lie algebroid $\lieA^{\rho, (\ell)}$ constructed as $\lieArho$ with the $\lieA_k$ except for $\lieA_\ell$, which is omitted from the construction. We denote by $\lieL^{\rho, (\ell)}$ its kernel. We generalize the construction to an $s$-tuple of indices $(\ell_1, \dots, \ell_s)$ : $\lieA^{\rho, (\ell_1, \dots, \ell_s)}$ is constructed with the $\lieA_k$ except for the $\lieA_\ell$'s with $\ell \in \{\ell_1, \dots, \ell_s\}$.

\begin{proposition}
\label{prop partial inner integration}
For any $\ell=1, \dots, r$, suppose that $\lieA_\ell$ is inner orientable. Then there is a well-defined $C^\infty(\manM)$-linear map of cohomological degree $-n_\ell$, the $\ell$-inner integration,
\begin{align}
\label{eq def ell inner integration}
\int_{\inner, \ell} : \Omega^\grast(\lieArho) &\to \Omega^{\grast - n_\ell}(\lieA^{\rho, (\ell)}),
\end{align}
which is left $\Omega^\grast(\lieA^{\rho,(\ell)})$-linear, i.e.\ $\int_{\inner, \ell}(\eta \ordwedge \Phi) = \eta \ordwedge \int_{\inner, \ell} \Phi$ for any $\eta \in \Omega^\grast(\lieA^{\rho,(\ell)})$ and $\Phi \in \Omega^\grast(\lieArho)$. Moreover, when $\kg_\ell$ is unimodular (in particular when $h_\ell$ is an $\ad$-invariant Killing metric) and $\dd \sqrt{|h_\ell|} = 0$ in adapted local trivializations, $\int_{\inner, \ell}$ commutes strictly with the exterior differentials: $\int_{\inner, \ell} \circ \hd_{\lieArho} = \hd_{\lieA^{\rho,(\ell)}} \circ \int_{\inner, \ell}$.

For distinct indices $1 \leq \ell_1 < \ell_2 \leq r$, partial inner integrations satisfy the graded Fubini relation
\begin{align}
\label{eq graded fubini rho}
\int_{\inner, \ell_2} \circ \int_{\inner, \ell_1} &= (-1)^{n_{\ell_1} n_{\ell_2}} \int_{\inner, \ell_1} \circ \int_{\inner, \ell_2}.
\end{align}
The composition $\int_{\inner, \ell_1} \cdots \int_{\inner, \ell_s}$ defines a $C^\infty(\manM)$-linear map $\Omega^\grast(\lieArho) \to \Omega^{\grast - n_{\ell_1} - \cdots - n_{\ell_s}}(\lieA^{\rho, (\ell_1, \dots, \ell_s)})$. The (full) inner integration is the ordered composition $\int_\inner \defeq \int_{\inner, 1} \cdots \int_{\inner,r} : \Omega^\grast(\lieArho) \to \Omega^{\grast - n}(\manM)$, where $n = \sum_{k=1}^{r} n_k$.
\end{proposition}

$\lieA_\ell$ is inner orientable if $\manL_\ell$ is orientable as a vector bundle \cite[Def.~2.8]{FourLazzMass13a}.

\begin{proof}
Let $\alpha \ordwedge \beta_1 \ordwedge \cdots \ordwedge \beta_r$ be a mixed-$(p, p_1, \dots, p_r)$-homogeneous form and suppose $p_\ell = n_\ell$, that is, $\beta_\ell$ is of maximal mix-degree $n_\ell$ in $\oplus_{s=0}^{n_\ell} \Omega^{n_\ell - s}(\manU) \otimes \exter^{s} \kg_\ell^\ast$. Then it can be written as 
\begin{equation*}
\beta_\ell 
= (-1)^{n_\ell} \sqrt{|h_\ell|}\; f_\ell \mcf_\ell^{1} \ordwedge \cdots \ordwedge \mcf_\ell^{n_\ell} + \beta_\ell^R
= f_\ell \omega_{h_\ell, \mcf_\ell} + \beta_\ell^R
\end{equation*}
where $\beta_\ell^R$ contains only terms of lower degrees in the $\mcf_\ell^a$'s, $f_\ell \in C^\infty(\manU)$, and
\begin{align*}
\omega_{h_\ell, \mcf_\ell} \defeq (-1)^{n_\ell} \sqrt{|h_\ell|}\; \mcf_\ell^{1} \ordwedge \cdots \ordwedge \mcf_\ell^{n_\ell} \in \oplus_{s=0}^{n_\ell} \Omega^{n_\ell - s}(\manU) \otimes \exter^{s} \kg_\ell^\ast
\end{align*}
is the volume form along the inner direction $\kg_\ell$.

Following \cite[Sect.~2.3]{FourLazzMass13a}, in direct generalization of \eqref{eq def maxinner}, any form $\Phi \in \Omega^\grast(\lieArho)$ admits a unique local decomposition placing the integrated inner volume form $\omega_{h_\ell, \mcf_\ell}$ on the extreme right:
\begin{equation*}
\Phi = \Phi^{\maxinner, \ell} \ordwedge \omega_{h_\ell, \mcf_\ell} + \Phi^{R,\ell},
\end{equation*}
where $\Phi^{\maxinner, \ell} \in \Omega^{\grast - n_\ell}(\lieA^{\rho,(\ell)})$ has degree $0$ in $\mcf_\ell^a$ and $\Phi^{R,\ell}$ has degree strictly less than $n_\ell$ in $\mcf_\ell^a$. We define intrinsically $\int_{\inner, \ell} \Phi \defeq \Phi^{\maxinner, \ell}$. On a canonically ordered mixed-$(p, p_1, \dots, p_r)$-homogeneous form $\alpha \ordwedge \beta_1 \ordwedge \cdots \ordwedge \beta_r$ with $p_\ell = n_\ell$ and $\beta_\ell = f_\ell \omega_{h_\ell, \mcf_\ell} + \beta_\ell^R$, moving $\beta_\ell$ (of degree $n_\ell$) past $\beta_{\ell+1} \ordwedge \cdots \ordwedge \beta_r$ (of total degree $\sum_{k=\ell+1}^{r} p_k$) yields the explicit local formula
\begin{align}
\label{eq def ell inner integration local}
\int_{\inner, \ell} \left(\alpha \ordwedge \beta_1 \ordwedge \cdots \ordwedge \beta_r\right)
\defeq (-1)^{n_\ell \sum_{k=\ell+1}^{r} p_k} f_\ell\, \alpha \ordwedge \beta_1 \ordwedge \cdots  \ordwedge \beta_{\ell-1} \ordwedge \beta_{\ell+1} \ordwedge \cdots \ordwedge \beta_r
\end{align}
(and $0$ for $p_\ell < n_\ell$). Let us verify the three structural properties directly from this definition:
\begin{enumerate}
\item For any $\eta \in \Omega^\grast(\lieA^{\rho,(\ell)})$, associativity of the exterior product gives $\eta \ordwedge \Phi = (\eta \ordwedge \Phi^{\maxinner,\ell}) \ordwedge \omega_{h_\ell, \mcf_\ell} + \eta \ordwedge \Phi^{R,\ell}$, hence $\int_{\inner, \ell}(\eta \ordwedge \Phi) = \eta \ordwedge \int_{\inner, \ell} \Phi$.
\item From $\mcf_\ell^a = \mrA_\mu^{\ell,a}\dd x^\mu - \theta_\ell^a$ and $\ds_\ell \theta_\ell^a = -\tfrac{1}{2} C(\ell)_{bc}^a \theta_\ell^b \ordwedge \theta_\ell^c$, one obtains $\hd_{\lieArho} \mcf_\ell^a = \mrF^{\ell,a} - C(\ell)_{bc}^a \mrA^{\ell,b} \ordwedge \mcf_\ell^c + \tfrac{1}{2} C(\ell)_{bc}^a \mcf_\ell^b \ordwedge \mcf_\ell^c$. When $\kg_\ell$ is unimodular ($\sum_{a=1}^{n_\ell} C(\ell)_{ba}^a = 0$) and $\dd\sqrt{|h_\ell|} = 0$, the coefficient of $\mcf_\ell^1 \ordwedge \cdots \ordwedge \mcf_\ell^{n_\ell}$ in both $\hd_{\lieArho} \omega_{h_\ell, \mcf_\ell}$ (coming from $-C(\ell)_{bc}^a \mrA^{\ell,b} \ordwedge \mcf_\ell^c$) and $\hd_{\lieArho} \Phi^{R,\ell}$ (coming from the quadratic term $\tfrac{1}{2} C(\ell)_{bc}^d \mcf_\ell^b \ordwedge \mcf_\ell^c$ acting on terms of $\mcf_\ell$-degree $n_\ell - 1$) is proportional to $\sum_{a=1}^{n_\ell} C(\ell)_{ba}^a = 0$. Hence the top $\mcf_\ell$-degree part of $\hd_{\lieArho} \Phi$ is purely $(\hd_{\lieA^{\rho,(\ell)}} \Phi^{\maxinner,\ell}) \ordwedge \omega_{h_\ell,\mcf_\ell}$, which proves $\int_{\inner, \ell} \circ \hd_{\lieArho} = \hd_{\lieA^{\rho,(\ell)}} \circ \int_{\inner, \ell}$.
\item For $1 \leq \ell_1 < \ell_2 \leq r$ and $p_{\ell_1} = n_{\ell_1}$, $p_{\ell_2} = n_{\ell_2}$, applying $\int_{\inner,\ell_2}$ first and then $\int_{\inner,\ell_1}$ yields the sign
\begin{equation*}
(-1)^{n_{\ell_2}\sum_{k>\ell_2} p_k + n_{\ell_1}\sum_{k>\ell_1,\, k\neq\ell_2} p_k},
\end{equation*}
whereas applying $\int_{\inner,\ell_1}$ first moves $\beta_{\ell_1}$ past $\beta_{\ell_2}$ (of degree $n_{\ell_2}$) as well, producing an additional factor $(-1)^{n_{\ell_1} n_{\ell_2}}$; this establishes \eqref{eq graded fubini rho}.
\end{enumerate}

Using the same arguments as in \cite{FourLazzMass13a} about the transition relations between local expressions over intersecting open subsets, we get a well-defined global map $\Omega^\grast(\lieArho) \to \Omega^{\grast - n_\ell}(\lieA^{\rho, (\ell)})$.

The composition of these inner partial integrations produces the proposed relations. In particular, with the full inner volume form $\omega_{\vol}^{\lieLrho} \defeq \omega_{h_1, \mcf_1} \ordwedge \cdots \ordwedge \omega_{h_r, \mcf_r} = (-1)^n (\prod_{k=1}^r \sqrt{|h_k|})\, \mcf_1^1 \ordwedge \cdots \ordwedge \mcf_1^{n_1} \ordwedge \cdots \ordwedge \mcf_r^1 \ordwedge \cdots \ordwedge \mcf_r^{n_r}$ (where $n = \sum_{k=1}^r n_k$), the full inner integration $\int_\inner = \int_{\inner, 1} \cdots \int_{\inner, r}$ satisfies $\int_\inner (\Phi^\maxinner \ordwedge \omega_{\vol}^{\lieLrho}) = \Phi^\maxinner$ for any $\Phi^\maxinner \in \Omega^\grast(\manM)$, and maps the total volume form $\omega_{\vol}^\rho \defeq \dvol_\manM \ordwedge \omega_{\vol}^{\lieLrho}$ to $+\dvol_\manM$.
\end{proof}

From Lemma~\ref{lem hodge star decomposition} applied to the $(r+1)$-fold orthogonal block decomposition $g \oplus h_1 \oplus \cdots \oplus h_r$, the Hodge star operator on a mixed-$(p, p_1, \dots, p_r)$-homogeneous form $\omega_\loc = \alpha \ordwedge \beta_1 \ordwedge \cdots \ordwedge \beta_r$ takes the factorized form
\begin{align}
\label{eq hodge star rho factorized}
\hodgeastrho (\alpha \ordwedge \beta_1 \ordwedge \cdots \ordwedge \beta_r) 
&= (-1)^\sigma (\hodgeast[g] \alpha) \ordwedge (\hodgeast[1] \beta_1) \ordwedge \cdots \ordwedge (\hodgeast[r] \beta_r) 
\end{align}
where $\hodgeast[g]$ is the Hodge star operator associated to the metric $g$ and volume form $\dvol_\manM$ on $\manM$, $\hodgeast[k]$ is the algebraic Hodge star operator associated to the inner metric $h_k$ and inner volume form $\omega_{h_k, \mcf_k} = (-1)^{n_k} \sqrt{|h_k|}\, \mcf_k^1 \ordwedge \cdots \ordwedge \mcf_k^{n_k}$ along $\kg_k$, and the Koszul braiding exponent is
\begin{align}
\label{eq sigma braiding rho}
\sigma = \sum_{k=1}^{r} p_k (m - p) + \sum_{1 \leq \ell < k \leq r} p_k(n_\ell - p_\ell).
\end{align}
Explicitly, for a mixed-$(p, p_1, \dots, p_r)$-homogeneous form $\omega_\loc$ expanded in components as in \eqref{eq homogeneous form in components}, $\hodgeastrho \omega_\loc$ is the mixed-$(m-p, n_1-p_1, \dots, n_r-p_r)$-homogeneous form given by
\begin{multline}
\label{eq hodge star rho components}
\hodgeastrho \omega_\loc = (-1)^{n + \sigma}\; \frac{\sqrt{|g|} \prod_{k=1}^{r} \sqrt{|h_k|}}{p! (m-p)! \prod_{k=1}^{r} p_k! (n_k - p_k)!}\; \omega_{\mu_1 \dots \mu_p a_{1,1} \dots a_{1,p_1} \dots a_{r,1} \dots a_{r,p_r}} \\
\times g^{\mu_1 \nu_1} \cdots g^{\mu_p \nu_p} \left(\textstyle\prod_{k=1}^{r} h_k^{a_{k,1} b_{k,1}} \cdots h_k^{a_{k,p_k} b_{k,p_k}}\right) \epsilon_{\nu_1 \dots \nu_m} \left(\textstyle\prod_{k=1}^{r} \epsilon_{b_{k,1} \dots b_{k,n_k}}\right) \\
\times \dd x^{\nu_{p+1}} \ordwedge \cdots \ordwedge \dd x^{\nu_m} \ordwedge \mcf_1^{b_{1,p_1+1}} \ordwedge \cdots \ordwedge \mcf_1^{b_{1,n_1}} \ordwedge \cdots \ordwedge \mcf_r^{b_{r,p_r+1}} \ordwedge \cdots \ordwedge \mcf_r^{b_{r,n_r}},
\end{multline}
where $n = \sum_{k=1}^{r} n_k$ accounts for the product of the inner orientation signs $\prod_{k=1}^{r} (-1)^{n_k} = (-1)^n$.

For the scalar product defined by $\hodgeastrho$, $\Omega^\grast(\lieArho) \ni \omega, \eta \mapsto (\omega, \eta) = \int_{\lieArho} \omega \ordwedge \hodgeastrho \eta$, a global $(p, p_1, \dots, p_r)$-homogeneous form is orthogonal to a global $(p', p'_1, \dots, p'_r)$-homogeneous form unless $p' = p$ and $p'_k = p_k$ for all $k = 1, \dots, r$. Writing two global $(p, p_1, \dots, p_r)$-homogeneous forms $\omega$ and $\eta$ as in \eqref{eq homogeneous form in components}, one has
\begin{align}
\label{eq scalar product homogeneous forms in components}
\omega_\loc \ordwedge \hodgeastrho \eta_\loc &= \langle \omega_\loc, \eta_\loc \rangle_{\hgrho}\, \dvol_\manM \ordwedge \omega_{\vol}^{\lieLrho}, \nonumber \\
\int_\inner (\omega_\loc \ordwedge \hodgeastrho \eta_\loc) &= \langle \omega_\loc, \eta_\loc \rangle_{\hgrho}\, \dvol_\manM = \tfrac{1}{p! p_1! \cdots p_r!}\; \omega_{\mu_1 \dots \mu_p a_{1,1} \dots a_{1,p_1} \dots a_{r,1} \dots a_{r,p_r} } \eta^{\mu_1 \dots \mu_p a_{1,1} \dots a_{1,p_1} \dots a_{r,1} \dots a_{r,p_r} }\, \dvol_\manM,
\end{align}
where indices are raised with the inverse metrics $g^{\mu\nu}$ and $h_k^{ab}$.

\subsection{Gauge theories}
\label{subsec gauge theories direct sums anchors}

Let $\homegarho \in \Omega^1(\lieArho, \lieLrho)$ be a generalized connection. In a local trivialization, we decompose this $1$-form as
\begin{align*}
\homegarho_\loc(X \oplus \oplus_{k=1}^{r} \gamma_k)  
&= 
\oplus_{\ell=1}^{r} [ \hA^\ell(X)  - \gamma_\ell + \textstyle\sum_{k=1}^{r} B_k^\ell(\gamma_k)]
\end{align*}
where $\hA^\ell \in \Omega^1(\manU) \otimes \kg_\ell$ and $B_k^\ell \in C^\infty(\manU) \otimes \kg_k^\ast \otimes \kg_\ell$. Its curvature $\hOmegarho$ is locally $\hOmegarho_\loc( X \oplus \oplus_{k=1}^{r} \gamma_k, Y \oplus \oplus_{k=1}^{r} \eta_k) = \oplus_{\ell=1}^{r} \hOmega^\ell_\loc( X \oplus \oplus_{k=1}^{r} \gamma_k, Y \oplus \oplus_{k=1}^{r} \eta_k)$ with
\begin{align*}
\hOmega^\ell_\loc( X \oplus \oplus_{k=1}^{r} \gamma_k, Y \oplus \oplus_{k=1}^{r} \eta_k)
&= \dd \hA^\ell (X, Y) + [ \hA^\ell(X), \hA^\ell(Y)]
\\
& \hspace{5mm} + \textstyle\sum_{k=1}^{r} \Big(
(L_X B^\ell_k)(\eta_k) + [\hA^\ell(X), B^\ell_k(\eta_k)]
- (L_Y B^\ell_k)(\gamma_k) - [\hA^\ell(Y), B^\ell_k(\gamma_k)]
\Big)
\\
&\hspace{5mm} + \textstyle\sum_{k=1}^{r} \Big(
[B^\ell_k(\gamma_k), B^\ell_k(\eta_k)] - B^\ell_k([\gamma_k, \eta_k])
\Big)
\\
&\hspace{5mm} + \textstyle\sum_{k \neq k'=1}^{r}
[ B^\ell_{k}(\gamma_{k}), B^\ell_{k'}(\eta_{k'}) ]
\end{align*}
Compared to usual results, in the last three summations there are new set of terms from the new degrees of freedom in $\homegarho_\loc$, the $B_k^\ell$'s with $k \neq \ell$.

As in Sec.~\ref{subsec yang-mills-higgs actions}, it is useful to introduce globally well-defined structures already adapted to produce local expressions in the mixed basis. Decompose $\tau(\gamma) \defeq \homegarho \circ \iotarho(\gamma) + \gamma$ along the direct sum in $\lieLrho = \oplus_{k=1}^{r} \lieL_k$ as $\tau^\ell_k = \pi^\lieKernel_{\rho,\ell} \circ \tau \circ i^\lieKernel_{k,\rho} : \lieL_k \to \lieL_\ell$. Then decompose $\omegarho(\kX) \defeq \homegarho(\kX) + \tau \circ \mromegarho(\kX)$ as $\omega^\ell \defeq \Pi^\lieKernel_{\rho,\ell} (\omegarho) = \pi^\lieKernel_{\rho,\ell} \circ \omegarho$.

Let us consider the corresponding objects in a local trivialization. As before, let $\{ E_{k, a} \}_{a = 1, \dots, n_k}$ be a basis of the Lie algebra $\kg_k$, $\{\theta_k^a\}_{a = 1, \dots, n_k}$ the dual basis of $\kg_k^\ast$, and $C(k)_{ab}^c$ the structure constants in this basis ($[E_{k,a}, E_{k,b}] = C(k)_{ab}^c E_{k,c}$). Then $\gamma \in \lieLrho$ can be written locally as $\gamma = \oplus_{k=1}^{r} \gamma_k = \oplus_{k=1}^{r} \gamma_k^{a} E_{k, a}$. With the previous notations, one has $\tau_\loc(\gamma) = \oplus_{\ell=1}^{r} \textstyle\sum_{k=1}^{r} B_k^\ell(\gamma_k)  = \oplus_{\ell=1}^{r} \textstyle\sum_{k=1}^{r} B_{k, a}^{\ell, b} \gamma_k^{a} E_{\ell, b}$, so that $\tau^\ell_{k, \loc} = B_k^\ell$. With $\omegarho_\loc(X \oplus \oplus_{k=1}^{r} \gamma_k) = \oplus_{\ell=1}^{r} [ A^\ell(X)  - \gamma_\ell]$ and $\mromegarho_\loc(X \oplus \oplus_{k=1}^{r} \gamma_k) = \oplus_{k=1}^{r} \mcf_k(X \oplus \gamma_k) = \oplus_{k=1}^{r} [ \mrA^k(X) - \gamma_k ]$, one gets $A^\ell = \hA^\ell + \textstyle\sum_{k=1}^{r} B_k^\ell \circ \mrA^k$, with $A(X) = \oplus_{\ell=1}^{r} X^\mu A_\mu^{\ell, b} E_{\ell, b}$, $\mrA(X) = \oplus_{k=1}^{r} X^\mu \mrA_\mu^{k, a} E_{k, a}$, and local mixed-basis $1$-forms $\mcf_k^a = \mrA_\mu^{k,a} \dd x^\mu - \theta_k^a$.

Expanded in the local mixed basis $\{ \dd x^\mu, \mcf_1^{a_1}, \dots, \mcf_r^{a_r} \}$ according to the factorial convention \eqref{eq homogeneous form in components}, the three global pieces of the curvature $\hOmegarho_\loc = \left( \Omegarho - \tau \circ \mrOmegarho - (\rho^\ast D\tau) \circ \mromegarho + (\mromegarho)^\ast R_\tau \right)_\loc$ read:
\begin{align*}
\big((\mromegarho)^\ast R_{\tau}\big)_\loc &= \frac{1}{2!} \oplus_{\ell=1}^{r}
\textstyle\sum_{k_1, k_2 = 1}^{r} B_{k_1, a_1}^{\ell, b_1} B_{k_2, a_2}^{\ell, b_2} C(\ell)_{b_1 b_2}^{b} 
\mcf_{k_1}^{a_1} \ordwedge \mcf_{k_2}^{a_2} \otimes E_{\ell, b}
- \frac{1}{2!} \oplus_{\ell=1}^{r} \textstyle\sum_{k = 1}^{r} B_{k, a_3}^{\ell, b} C(k)_{a_1 a_2}^{a_3} 
\mcf_{k}^{a_1} \ordwedge \mcf_{k}^{a_2} \otimes E_{\ell, b}
\\
&= \begin{multlined}[t]
\oplus_{\ell=1}^{r} \textstyle\sum_{k = 1}^{r} \frac{1}{2!} \left[
B_{k, a_1}^{\ell, b_1} B_{k, a_2}^{\ell, b_2} C(\ell)_{b_1 b_2}^{b}
- B_{k, a_3}^{\ell, b} C(k)_{a_1 a_2}^{a_3}
\right] \mcf_{k}^{a_1} \ordwedge \mcf_{k}^{a_2} \otimes E_{\ell, b}
\\
+ \oplus_{\ell=1}^{r} \textstyle\sum_{1 \leq k_1 < k_2 \leq r} B_{k_1, a_1}^{\ell, b_1} B_{k_2, a_2}^{\ell, b_2} C(\ell)_{b_1 b_2}^{b} 
\mcf_{k_1}^{a_1} \ordwedge \mcf_{k_2}^{a_2} \otimes E_{\ell, b},
\end{multlined}
\\
\big((\rho^\ast D \tau) \circ \mromegarho\big)_\loc &=
\oplus_{\ell=1}^{r} \textstyle\sum_{k = 1}^{r} \left[
 \partial_\mu B_{k, a}^{\ell, b}
+ A_\mu^{\ell, b_1} B_{k, a}^{\ell, b_2} C(\ell)_{b_1 b_2}^{b} 
- \mrA_\mu^{k, a_1} B_{k, a_2}^{\ell, b} C(k)_{a_1 a}^{a_2} 
\right]  \dd x^\mu \ordwedge \mcf_{k}^{a} \otimes E_{\ell, b},
\\
(F - \tau_\loc \circ \mrF) &= 
\begin{multlined}[t]
\oplus_{\ell=1}^{r} \frac{1}{2!} \Big[
\partial_\mu A_\nu^{\ell, b} - \partial_\nu A_\mu^{\ell, b} + C(\ell)_{b_1 b_2}^{b} A_\mu^{\ell, b_1}  A_\nu^{\ell, b_2}
\\
- \textstyle\sum_{k = 1}^{r} B_{k, a}^{\ell, b}  \left( \partial_\mu \mrA_\nu^{k, a} - \partial_\nu \mrA_\mu^{k, a} + C(k)_{a_1 a_2}^{a} \mrA_\mu^{k, a_1}  \mrA_\nu^{k, a_2}  \right)
\Big] \dd x^\mu \ordwedge \dd x^\nu \otimes E_{\ell, b}.
\end{multlined}
\end{align*}
In other words, for each $\ell = 1, \dots, r$, the $\kg_\ell$-valued curvature component $\hOmega^\ell_\loc$ decomposes into four types of mutually orthogonal mixed-homogeneous components:
\begin{enumerate}
\item The geometric $(2, 0, \dots, 0 | \ell)$-homogeneous component $\frac{1}{2!} \hOmega_{\mu\nu}^{\ell, b} \dd x^\mu \ordwedge \dd x^\nu \otimes E_{\ell, b}$ with
\begin{equation}
\label{eq hOmegarho comp 20}
\hOmega_{\mu\nu}^{\ell, b} = \left(\partial_\mu A_\nu^{\ell, b} - \partial_\nu A_\mu^{\ell, b} + C(\ell)_{b_1 b_2}^{b} A_\mu^{\ell, b_1}  A_\nu^{\ell, b_2}\right) - \textstyle\sum_{k = 1}^{r} B_{k, a}^{\ell, b}  \left( \partial_\mu \mrA_\nu^{k, a} - \partial_\nu \mrA_\mu^{k, a} + C(k)_{a_1 a_2}^{a} \mrA_\mu^{k, a_1}  \mrA_\nu^{k, a_2}  \right).
\end{equation}
\item The $r$ mixed $(1, 0, \dots, 1_k, \dots, 0 | \ell)$-homogeneous components $\hOmega_{\mu (k,a)}^{\ell, b} \dd x^\mu \ordwedge \mcf_k^a \otimes E_{\ell, b}$ ($k=1, \dots, r$) with
\begin{equation}
\label{eq hOmegarho comp 11}
\hOmega_{\mu (k,a)}^{\ell, b} = -(D_\mu B_k^\ell)_a^b = -\left( \partial_\mu B_{k, a}^{\ell, b} + A_\mu^{\ell, b_1} B_{k, a}^{\ell, b_2} C(\ell)_{b_1 b_2}^{b} - \mrA_\mu^{k, a_1} B_{k, a_2}^{\ell, b} C(k)_{a_1 a}^{a_2} \right).
\end{equation}
\item The $r$ diagonal algebraic $(0, 0, \dots, 2_k, \dots, 0 | \ell)$-homogeneous components $\frac{1}{2!} \hOmega_{(k,a_1)(k,a_2)}^{\ell, b} \mcf_k^{a_1} \ordwedge \mcf_k^{a_2} \otimes E_{\ell, b}$ ($k=1, \dots, r$) with
\begin{equation}
\label{eq hOmegarho comp 02 diag}
\hOmega_{(k,a_1)(k,a_2)}^{\ell, b} = B_{k, a_1}^{\ell, b_1} B_{k, a_2}^{\ell, b_2} C(\ell)_{b_1 b_2}^{b} - B_{k, a_3}^{\ell, b} C(k)_{a_1 a_2}^{a_3}.
\end{equation}
\item The $\binom{r}{2}$ off-diagonal algebraic $(0, \dots, 1_{k_1}, \dots, 1_{k_2}, \dots, 0 | \ell)$-homogeneous components $\hOmega_{(k_1,a_1)(k_2,a_2)}^{\ell, b} \mcf_{k_1}^{a_1} \ordwedge \mcf_{k_2}^{a_2} \otimes E_{\ell, b}$ ($1 \leq k_1 < k_2 \leq r$, with factorial prefactor $\frac{1}{1! 1!} = 1$) with
\begin{equation}
\label{eq hOmegarho comp 02 offdiag}
\hOmega_{(k_1,a_1)(k_2,a_2)}^{\ell, b} = B_{k_1, a_1}^{\ell, b_1} B_{k_2, a_2}^{\ell, b_2} C(\ell)_{b_1 b_2}^{b}.
\end{equation}
\end{enumerate}

When $\homegarho \in \Omega^1(\lieArho, \lieLrho)$ is a decomposable generalized connection, its local trivialization reduces to $\homegarho_\loc(X \oplus \oplus_{k=1}^{r} \gamma_k) = \oplus_{\ell=1}^{r} [ \hA^\ell(X)  - \gamma_\ell + B_\ell^\ell(\gamma_\ell)]$ (i.e.\ $B_k^\ell = 0$ for $k \neq \ell$). Defining $B(\ell) \defeq B_\ell^\ell$, the previous expressions reduce to
\begin{align*}
\big((\mromegarho)^\ast R_{\tau}\big)_\loc &= \oplus_{\ell=1}^{r} \frac{1}{2!} \left[
B(\ell)_{a_1}^{b_1} B(\ell)_{a_2}^{b_2} C(\ell)_{b_1 b_2}^{b} 
- B(\ell)_{a_3}^{b} C(\ell)_{a_1 a_2}^{a_3}
\right]  \mcf_{\ell}^{a_1} \ordwedge \mcf_{\ell}^{a_2} \otimes E_{\ell, b},
\\
\big((\rho^\ast D \tau) \circ \mromegarho\big)_\loc &=
\oplus_{\ell=1}^{r} \left[
 \partial_\mu B(\ell)_{a}^{b}
+ A_\mu^{\ell, b_1} B(\ell)_{a}^{b_2} C(\ell)_{b_1 b_2}^{b} 
- \mrA_\mu^{\ell, a_1} B(\ell)_{a_2}^{b} C(\ell)_{a_1 a}^{a_2} 
\right]  \dd x^\mu \ordwedge \mcf_{\ell}^{a} \otimes E_{\ell, b},
\\
(F - \tau_\loc \circ \mrF) &= 
\begin{multlined}[t]
\oplus_{\ell=1}^{r} \frac{1}{2!} \Big[ \partial_\mu A_\nu^{\ell, b} - \partial_\nu A_\mu^{\ell, b} + C(\ell)_{b_1 b_2}^{b} A_\mu^{\ell, b_1}  A_\nu^{\ell, b_2}
\\
- B(\ell)_{a}^{b} \left( \partial_\mu \mrA_\nu^{\ell, a} - \partial_\nu \mrA_\mu^{\ell, a} + C(\ell)_{a_1 a_2}^{a} \mrA_\mu^{\ell, a_1}  \mrA_\nu^{\ell, a_2} \right)
\Big] \dd x^\mu \ordwedge \dd x^\nu \otimes E_{\ell, b}.
\end{multlined}
\end{align*}

Let us now suppose that each inner metric $h_\ell$ is a Killing metric on $\lieL_\ell$. Extending the inner decomposable metric $h^\rho = \oplus_{\ell=1}^{r} h_\ell$ to $\lieLrho$-valued forms as in \eqref{eq hforms}--\eqref{eq h wedge comp}, for any $\omega \in \Omega^p(\lieArho, \lieLrho)$ and $\eta \in \Omega^q(\lieArho, \lieLrho)$ with projections $\omega^\ell = \Pi^\lieKernel_{\rho,\ell}(\omega)$ and $\eta^\ell = \Pi^\lieKernel_{\rho,\ell}(\eta)$, one has
\begin{equation}
\label{eq hrho wedge comp}
h^\rho(\omega, \eta) = \sum_{\ell=1}^{r} h_\ell(\omega^\ell, \eta^\ell) \in \Omega^{p+q}(\lieArho), \qquad
h^\rho(\omega, \eta)_\loc = \sum_{\ell=1}^{r} h_{\ell, b_1 b_2} (\omega^{\ell, b_1} \ordwedge \eta^{\ell, b_2}).
\end{equation}

The gauge action functional on $\lieArho$ is defined by
\begin{equation}
\label{eq action functional rho}
\Act_\text{Gauge}[\homegarho] = \int_{\lieArho} h^\rho(\hOmegarho, \hodgeastrho \hOmegarho) = \int_\manM \manL_\text{Gauge}[\homegarho]\, \dvol_\manM, \qquad \text{with}\quad \manL_\text{Gauge}[\homegarho]\, \dvol_\manM = \int_\inner h^\rho(\hOmegarho, \hodgeastrho \hOmegarho).
\end{equation}
Using the orthogonality of the decomposition $\lieLrho = \oplus_{\ell=1}^{r} \lieL_\ell$ for $h^\rho = \oplus_{\ell=1}^{r} h_\ell$ together with the inner product identity \eqref{eq scalar product homogeneous forms in components}, all cross terms between distinct target summands $\ell \neq \ell'$ and distinct multi-degrees $(p, p_1, \dots, p_r) \neq (p', p'_1, \dots, p'_r)$ vanish identically, and the Lagrangian density $\manL_\text{Gauge}[\homegarho]$ is the sum of the squares of the four homogeneous sectors \eqref{eq hOmegarho comp 20}--\eqref{eq hOmegarho comp 02 offdiag}:
\begin{align}
\label{eq lagrangian density rho general}
\manL_\text{Gauge}[\homegarho] &= \sum_{\ell=1}^{r} \Bigg[
\frac{1}{2}\, g^{\mu_1 \mu_2} g^{\nu_1 \nu_2} h_{\ell, b_1 b_2}\, \hOmega_{\mu_1 \nu_1}^{\ell, b_1} \hOmega_{\mu_2 \nu_2}^{\ell, b_2}
+ \sum_{k=1}^{r} g^{\mu_1 \mu_2} h_k^{a_1 a_2} h_{\ell, b_1 b_2}\, (D_{\mu_1} B_k^\ell)_{a_1}^{b_1} (D_{\mu_2} B_k^\ell)_{a_2}^{b_2} \nonumber \\
&\hspace{15mm} + \frac{1}{2} \sum_{k=1}^{r} h_{\ell, b_1 b_2} h_k^{a_1 a'_1} h_k^{a_2 a'_2}\, \hOmega_{(k,a_1)(k,a_2)}^{\ell, b_1} \hOmega_{(k,a'_1)(k,a'_2)}^{\ell, b_2} \nonumber \\
&\hspace{15mm} + \sum_{1 \leq k_1 < k_2 \leq r} h_{\ell, b_1 b_2} h_{k_1}^{a_1 a'_1} h_{k_2}^{a_2 a'_2}\, \hOmega_{(k_1,a_1)(k_2,a_2)}^{\ell, b_1} \hOmega_{(k_1,a'_1)(k_2,a'_2)}^{\ell, b_2}
\Bigg],
\end{align}
where the last sum over $1 \leq k_1 < k_2 \leq r$ with coefficient $1$ can equivalently be written as $\frac{1}{2} \sum_{k_1 \neq k_2 = 1}^{r}$. In the particular case of a decomposable generalized connection ($B_k^\ell = \delta_k^\ell B(\ell)$), the off-diagonal terms vanish and $\Act_\text{Gauge}[\homegarho] = \sum_{\ell=1}^{r} \Act_{\text{Gauge}, \ell}[\homega_\ell]$ decouples into the sum of the $r$ individual YMH actions \eqref{eq YMH action single} on the transitive Lie algebroids $\lieA_\ell$, where each $\Act_{\text{Gauge}, \ell}[\homega_\ell]$ is evaluated with the metric $(g, h_\ell, \mromega_\ell)$ sharing the unrescaled base metric $g$ (and not the rescaled metric $\hg_\ell = (\tfrac{1}{r} g, h_\ell, \mromega_\ell)$ of Prop.~\ref{prop decomposition hgrho along hgk}).

\begin{remark}[Normalization of the Yang--Mills sector and metric signature conventions]
\label{rem ym normalization rho}
In \eqref{eq lagrangian density rho general}, the combinatorial coefficient $\frac{1}{2}$ of the geometric Yang--Mills sector agrees identically with the standard differential geometric $L^2$-norm $\int_\manM h(F, \hodgeast[g] F) = \int_\manM \frac{1}{2!} g^{\mu_1 \mu_2} g^{\nu_1 \nu_2} h_{b_1 b_2} F_{\mu_1 \nu_1}^{b_1} F_{\mu_2 \nu_2}^{b_2}\, \dvol_\manM$ of a curvature $2$-form $F = \frac{1}{2!} F_{\mu\nu}^b \dd x^\mu \ordwedge \dd x^\nu \otimes E_b$ on a principal fiber bundle. Because the relative combinatorial ratios of the four sectors are $\frac{1}{2} : 1 : \frac{1}{2} : 1$, multiplying the full action by the single overall quadratic factor $\pm \frac{1}{2}$ (i.e.\ $\Act_\text{YMH}^{\text{phys}}[\homegarho] = \pm \frac{1}{2} \int_{\lieArho} h^\rho(\hOmegarho, \hodgeastrho \hOmegarho)$) simultaneously recovers the canonical field-theoretic normalizations $\frac{1}{4} F_{\mu\nu} F^{\mu\nu}$ for the gauge fields and $\frac{1}{2}(D_\mu B)(D^\mu B)$ for the scalar fields. Moreover, in Lorentzian signature, both standard conventions yield the exact physical kinetic-minus-potential signs: taking $-\frac{1}{2} \Act_\text{Gauge}[\homegarho]$ in mostly-plus signature $(-, +, \dots, +)$ with positive-definite $h_k$, or taking $+\frac{1}{2} \Act_\text{Gauge}[\homegarho]$ in mostly-minus signature $(+, -, \dots, -)$ with negative-definite Killing metrics $h_k$ (for compact Lie algebras).
\end{remark}

In order to understand the phenomenological content of these Lagrangians, let us first consider the situation where the background connection $\mromegarho$ is flat ($\mrOmegarho = 0$), so that in an adapted local trivialization $\mrA^k = 0$ (and hence $\mcf_k^a = -\theta_k^a$ and $\mrF^k = 0$).

Restricting the dynamics in the space of decomposable generalized connections, the purely algebraic term induced by $R_{\tau, \loc}$ can vanish even when $\tau$ is non zero. This happens when $B(\ell) : C^\infty(\manU) \otimes \kg_\ell \to C^\infty(\manU) \otimes \kg_\ell$ is a morphism of Lie algebras. If the components of $B(\ell)$ are constant, then the square of the mixed term $(D \tau)_\loc$ in the curvature produces a mass term for the $A_\mu^{\ell}$'s. This is the well-known result about the Spontaneous Symmetry Breaking Mechanism (SSBM) presented in \cite{Four13a, FourLazzMass13a}. Here this mechanism can be applied specifically to any value of $\ell$.

Let us consider now the dynamics on the full space of generalized connections (assuming definite inner metrics $h_k$ of a common sign, so that the algebraic potential vanishes if and only if each squared sector vanishes individually). In that case, the purely algebraic part in the curvature $R_{\tau, \loc}$ can vanish in some different circumstances. Notice that there are two contributions that produce each a squared term: the summation over $k$ and the summation over $k_1 \neq k_2$. Since they have different homogeneities, they do not mix in the scalar product. The first summation looks very much like the situation discussed before, except that here we have $B_{k}^{\ell} : C^\infty(\manU) \otimes \kg_k \to C^\infty(\manU) \otimes \kg_\ell$. This contribution in the Lagrangian can vanish when this map is a morphism of Lie algebras. This requires that we have a mixing between the different Lie algebras $\kg_k$'s. For the second term (summation over $k_1 \neq k_2$), its vanishing requires that the images by $B_{k_1}^{\ell}$ and $B_{k_2}^{\ell}$ commute in $\kg_\ell$. This is possible for instance if $\kg_\ell$ is large enough (it is automatic if $\kg_\ell$ is abelian, although in that case constant $B_k^\ell$'s produce no mass terms for $A_\mu^\ell$ since $[A_\mu^\ell, B_k^\ell(\gamma_k)] = 0$). For non-abelian $\kg_\ell$, such (constant) $B_{k}^{\ell}$'s produce mass terms for the $A_\mu^{\ell}$'s as in the SSBM.

\section{Atiyah Lie algebroids}
\label{sec atiyah lie algebroids}

Here we apply the general constructions described in the previous sections to Atiyah Lie algebroids. They are special cases of transitive Lie algebroids closely related to the usual geometrical approach of gauge field theories.

Let $\manP$ be a $G$-principal fiber bundle over $\manM$ with projection $\pi : \manP \to \manM$. Denote by $\raR_g : \manP \rightarrow \manP$, $\raR_g(p) = p \cdotaction g$, the right action of $G$ on $\manP$ and denote by $\kg$ the Lie algebra of the Lie group $G$.

The Lie algebroid is defined by the two spaces
\begin{align*}
\Gamma_G(T\manP) &= \{ \sfX \in \Gamma(T\manP) \, / \, \raR_{g\,\ast}\sfX = \sfX \text{ for all } g \in G \}
\\
\Gamma_G(\manP, \kg) &= \{ v : \manP \rightarrow \kg \, / \, v(p \cdotaction g) = \Ad_{g^{-1}} v(p) \text{ for all } g \in G \}
\end{align*}
They are Lie algebras: the Lie bracket on $\Gamma(T\manP)$ restricts to $\Gamma_G(T\manP)$ and the Lie bracket on $\Gamma(\manP, \kg)$ (smooth maps from $\manP$ to $\kg$), induced by the Lie bracket on $\kg$, restricts to $\Gamma_G(\manP, \kg)$. They are $C^\infty(\manM)$-modules if one maps $f \in C^\infty(\manM)$ to $\pi^\ast f \in C^\infty(\manP)$ and use multiplication of functions on vector fields or equivariant maps on $\manP$.

The first space defines vector fields on $\manP$ which are projectable to the base manifold. We denote by $\rho \defeq \pi_\ast : \Gamma_G(T\manP) \rightarrow \Gamma(T\manM)$ the well-defined morphism of Lie algebras and $C^\infty(\manM)$-modules. The second space $\Gamma_G(\manP, \kg)$ is the space of $(\raR, \Ad)$-equivariant maps $v : \manP \rightarrow \kg$, which is also the space of sections of the associated vector bundle $\manP \times_\Ad \kg$. For any $\xi \in \kg$ denote by $\xi^\manP$ the fundamental (vertical) vector field on $\manP$ associated to $\xi$ for the right action $\raR$ of $G$. The map $\iota : \Gamma_G(\manP, \kg) \rightarrow \Gamma_G(T\manP)$ defined by
\begin{equation*}
\iota(v)(p) = -v(p)^\manP_{|p} = \left( \frac{\dd}{\dd t} p \cdotaction e^{-t v(p)} \right)_{|t=0}
\end{equation*}
is an injective morphism of Lie algebras and it is $C^\infty(\manM)$-linear. The Atiyah Lie algebroid associated to $\manP$ is then characterized by the short exact sequence:
\begin{equation}
\label{eq ses Atiyah}
\begin{tikzcd}
\algzero
	\arrow[r]
& \Gamma_G(\manP, \kg)
	\arrow[r, "\iota"]
& \Gamma_G(T\manP)
	\arrow[r, "\rho"]
& \Gamma(T\manM)
	\arrow[r]
& \algzero
\end{tikzcd}
\end{equation}

\smallskip
Let us recall the following constructions on principal fiber bundles when $G = G_1 \times \cdots \times G_r$ for $G_k$ Lie groups. Define $\bG_k \subset G$ as the subgroup of elements $\bg_k \defeq (g_1, \dots, g_{k-1}, e, g_{k+1}, \dots, g_r)$ for $g_i \in G_i$. We identify $G_k$ as the subgroup $\hG_k \subset G$ of elements of the form $\hg_k \defeq (e, \dots, e, g_k, e, \dots, e)$ for $g_k \in G_k$. Inside $G$, the two subgroups $\bG_k$ and $\hG_k$ commute, $\bG_k \cap \hG_k = \{ e_G \}$, and any $g \in G$ can be written in a unique way $g = \bg_k \hg_k$ for $\bg_k \in \bG_k$ and $\hg_k \in \hG_k$. In the following, it will be convenient to associate to $g_k \in G_k$ its corresponding element $\hg_k \in \hG_k$ using the “hat” notation.

Let us fix $1 \leq k \leq r$. On $\manP$, define the equivalence relation $p \sim_k p'$ if there exists $\bg_k \in \bG_k$ such that $p = p' \cdotaction \bg_k$. Define $\manP_k \defeq \manP/ \sim_k$. Denote by $\chi_k(p) = [p]_k$ the equivalence class of $p \in \manP$ for $\sim_k$. We define a right action of $G_k$ on $\manP_k$ as $[p]_k \cdotaction g_k \defeq [p \cdotaction \hg_k]_k$. This map is well-defined since $\bG_k$ and $\hG_k$ commute.  We define $\pi_k : \manP_k \to \manM$ as $\pi_k([p]_k) \defeq \pi(p)$.

\begin{proposition}
$\manP_k$ is a $G_k$-principal fiber bundle over $\manM$ and the quotient map $\chi_k : \manP \to \manP_k$ promotes $\manP$ as a $\bG_k$-principal fiber bundle over $\manP_k$.
\end{proposition}

\begin{proof}
Suppose $[p]_k \cdotaction g_k = [p]_k \cdotaction g'_k$ for $g_k, g'_k \in G_k$. Then $p \cdotaction \hg_k \sim_k p \cdotaction \hg'_k$, so that there is a unique $\bg_k \in \bG_k$ such that $p \cdotaction \hg_k = p \cdotaction \hg'_k \bg_k$. On $\manP$, this implies $\hg_k = \hg'_k \bg_k$. Looking at the forms of these elements in $G$, the only solution for $\bg_k$ is $\bg_k = e_G$, so that $\hg_k = \hg'_k$. This implies that the right action of $G_k$ on $\manP_k$ is free. Let $[p]_k$ and $[p']_k$ be such that $\pi_k([p]_k) = \pi_k([p']_k)$, then $\pi(p) = \pi(p')$, so that there is a unique $g \in G$ such that $p' = p \cdotaction g$. Write $g = \bg_k \hg_k$. Then $[p']_k = [p \cdotaction \bg_k \hg_k]_k = [p \cdotaction \hg_k]_k = [p]_k \cdotaction g_k$. This proves that the right action is transitive.

Let $p, p' \in \chi_k^{-1}([p_k]_k)$. Then $[p]_k = [p']_k = [p_k]_k$, so that there are $\bg_k, \bg'_k \in \bG_k$ such that $p_k = p \cdotaction \bg_k = p' \cdotaction \bg'_k$. Then $p = p' \cdotaction (\bg'_k \bg_k^{-1})$ and it is easy to check that $\bg'_k \bg_k^{-1} \in \bG_k$ does not depend on the representative $p_k \in [p_k]_k$. This shows that the right action of $\bG_k$ on $\manP$ is transitive over $\manP_k$. Now, if $p \cdotaction \bg_k = p \cdotaction \bg'_k$ for $\bg_k, \bg'_k \in \bG_k$, then this relation holds in $\manP$ as a $G$-principal fiber bundle, so that $\bg_k = \bg'_k$. This shows that the action is free. Moreover, any local trivialization $\manP|_\manU \simeq \manU \times G \simeq \manU \times G_k \times \bG_k$ descends directly to local trivializations $\manP_k|_\manU \simeq \manU \times G_k$ and $\manP|_{\chi_k^{-1}(\manP_k|_\manU)} \simeq (\manU \times G_k) \times \bG_k$, endowing $\manP_k$ with its smooth manifold structure and proving local triviality of both principal fiber bundles.
\end{proof}

Let 
\begin{align*}
\tmanP \defeq \manP_1 \times_{\manM} \cdots \times_{\manM} \manP_r 
&\defeq \{ ([p_1]_1, \dots, [p_r]_r) \in \manP_1 \times \cdots \times \manP_r \mid \pi_1([p_1]_1) = \dots = \pi_r([p_r]_r) \}
\end{align*}
be the fibered product of the $\manP_k$'s, and define $\chi : \manP \to \tmanP$ as
\begin{align*}
\chi(p) \defeq ([p]_1, \dots, [p]_r) = (\chi_1(p), \dots, \chi_r(p))
\end{align*}
Then we have the well-known result:
\begin{proposition}
\label{prop chi isomorphism principal bundles}
$\chi$ is an isomorphism of $G$-principal fiber bundles.
\end{proposition}

\begin{proof}
Let us first show that $\tmanP$ is a $G$-principal fiber bundle. The right action of $G$ on $\tmanP$ is defined by
\begin{align*}
\tp \cdotaction g &\defeq ([p_1]_1 \cdotaction g_1, \dots, [p_r]_r \cdotaction g_r)
\end{align*}
for $\tp = ([p_1]_1, \dots, [p_r]_r)$ and $g = (g_1, \dots, g_r)$. Since the action of $G_k$ on $\manP_k$ is free and transitive, the action of $G$ on $\tmanP$ is also free and transitive.

For any $p \in \manP$ and $g = (g_1, \dots, g_r) \in G$, one has $\chi(p \cdotaction g) = ([p \cdotaction g]_1, \dots, [p \cdotaction g]_r) = ([p]_1 \cdotaction g_1, \dots, [p]_r \cdotaction g_r) = \chi(p) \cdotaction g$, so that $\chi$ is a morphism of $G$-principal fiber bundles.

Suppose $\chi(p) = \chi(p')$ for $p,p' \in \manP$. Then for any $k$, $[p]_k = [p']_k$, so that there are $\bg_k \in \bG_k$ such that $p = p' \cdotaction \bg_k$. In $\manP$, this implies $\bg_k = \bg_\ell$ for any $k, \ell$, so that $\bg_k \in \bigcap_{j=1}^{r} \bG_j = \{ e_G \}$ for any $k$ (and for $r = 1$, $\bG_1 = \{e_G\}$ directly). This implies $p=p'$ and so $\chi$ is injective.

Let  $\tp = ([p_1]_1, \dots, [p_r]_r) \in \tmanP$. Since, for any $k$, $\pi_1([p_1]_1) = \pi_k([p_k]_k)$, that is $\pi(p_1) = \pi(p_k)$, there are elements $g_k = (g_{1,k}, \dots, g_{r, k}) \in G$ such that $p_1 = p_k \cdotaction g_k$. This implies $p_1 \cdotaction (g_{1,1}, \dots, g_{r, 1}) = p_2 \cdotaction (g_{1,2}, \dots, g_{r, 2}) = \cdots = p_r \cdotaction (g_{1,r}, \dots, g_{r, r})$. Multiplying these equalities with the elements $(e, \dots, e, g_{k,k}^{-1}, e, \dots, e)$ for all $k$, they can be written as
\begin{align*}
p &\defeq
p_1 \cdotaction (e, g_{2,1} g_{2,2}^{-1}, \dots, g_{r,1} g_{r,r}^{-1})
= p_2 \cdotaction (g_{1,2} g_{1,1}^{-1}, e, \dots, g_{r,2} g_{r,r}^{-1})
= \cdots
= p_r \cdotaction (g_{1,r} g_{1,1}^{-1}, g_{2,r} g_{2,2}^{-1}, \dots, e)
\end{align*}
Then the group element acting on the $p_k$ belongs to $\bG_k$, so that $[p]_k = [p_k]_k$. This implies that $\chi(p) = \tp$ and so $\chi$ is surjective.
\end{proof}

Let us now consider the Atiyah Lie algebroids approach to this construction. Let 
\begin{equation}
\label{eq ses Atiyah k}
\begin{tikzcd}
\algzero
	\arrow[r]
& \Gamma_{G_k}(\manP_k, \kg_k)
	\arrow[r, "\iota_k"]
& \Gamma_{G_k}(T\manP_k)
	\arrow[r, "\rho_k"]
& \Gamma(T\manM)
	\arrow[r]
& \algzero
\end{tikzcd}
\end{equation}
be the Atiyah Lie algebroid of $\manP_k$.

Let $\kX \in \Gamma_G(T\manP)$ with flow $p \mapsto \phi_t(p)$. This flow satisfies $\phi_t(p \cdotaction g) = \phi_t(p) \cdotaction g$ for any $g \in G$. In particular, for $\bg_k \in \bG_k$, one has $\chi_k \circ \phi_t(p \cdotaction \bg_k) = \chi_k ( \phi_t(p) \cdotaction \bg_k ) = \chi_k ( \phi_t(p) )$ so that there is a natural flow $[p]_k \mapsto \phi^k_t([p]_k) \defeq \chi_k \circ \phi_t(p) = [ \phi_t(p) ]_k$ on $\manP_k$. It defines a unique vector field $\kX_k \in \Gamma(T\manP_k)$. For any $g_k \in G_k$, one has $\phi^k_t([p]_k \cdotaction g_k) = \phi^k_t([p \cdotaction \hg_k]_k) = \chi_k ( \phi_t(p \cdotaction \hg_k ) ) = \chi_k ( \phi_t(p) \cdotaction \hg_k ) = \chi_k (\phi_t(p)) \cdotaction g_k = \phi^k_t([p]_k) \cdotaction g_k$ so that $\kX_k \in \Gamma_{G_k}(T\manP_k)$. This defines a map $\tchi_k : \Gamma_G(T\manP) \to \Gamma_{G_k}(T\manP_k)$. 

Let $\pi^\kg_k : \kg \to \kg_k$ be the canonical projection on the factor $\kg_k$ in $\kg = \oplus_{k=1}^{r} \kg_k$. Let $v \in \Gamma_{G}(\manP, \kg)$. Then for any $p \in \manP$ and $\bg_k \in \bG_k$, one has $\pi^\kg_k(v(p \cdotaction \bg_k)) = \pi^\kg_k\big( \Ad_{\bg_k^{-1}} v(p) \big) = \pi^\kg_k(v(p))$ since $\bg_k$ does not act on $\kg_k$. For $g_k \in G_k$, one has $\pi^\kg_k(v(p \cdotaction \hg_k)) = \pi^\kg_k\big( \Ad_{\hg_k^{-1}} v(p) \big) = \Ad_{g_k^{-1}} \pi^\kg_k(v(p))$. These properties define a linear map $\tchi^\lieKernel_k : \Gamma_{G}(\manP, \kg) \to \Gamma_{G_k}(\manP_k, \kg_k)$ as $\tchi^\lieKernel_k(v)([p]_k) \defeq \pi^\kg_k(v(p))$ for any representative $p$ in $[p]_k$.

\begin{proposition}
\label{prop chik modules Lie algebras}
$(\tchi_k, \tchi^\lieKernel_k)$ is a morphism of transitive Lie algebroids
\begin{equation*}
\begin{tikzcd}
\algzero
	\arrow[r]
& \Gamma_G(\manP, \kg)
	\arrow[r, "\iota"] \arrow[d, "\tchi^\lieKernel_k"]
& \Gamma_G(T\manP)
	\arrow[r, "\rho"] \arrow[d, "\tchi_k"]
& \Gamma(T\manM)
	\arrow[r] \arrow[d, equal]
& \algzero
\\
\algzero
	\arrow[r]
& \Gamma_{G_k}(\manP_k, \kg_k)
	\arrow[r, "\iota_k"]
& \Gamma_{G_k}(T\manP_k)
	\arrow[r, "\rho_k"]
& \Gamma(T\manM)
	\arrow[r]
& \algzero
\end{tikzcd}
\end{equation*}
\end{proposition}

\begin{proof}
By definition of $\tchi_k$, every $\kX \in \Gamma_G(T\manP)$ is $\chi_k$-related to $\tchi_k(\kX) \in \Gamma_{G_k}(T\manP_k)$, that is, $T_p \chi_k(\kX_p) = \tchi_k(\kX)_{\chi_k(p)}$ for all $p \in \manP$. Since the Lie bracket of two $\chi_k$-related vector fields is $\chi_k$-related to the Lie bracket of their projections, $\tchi_k$ is a morphism of Lie algebras. Moreover, for any $f \in C^\infty(\manM)$ and $p \in \manP$, one has $T_p \chi_k((\pi^\ast f)(p)\,\kX_p) = f(\pi_k(\chi_k(p)))\,\tchi_k(\kX)_{\chi_k(p)}$, so $\tchi_k$ is a morphism of $C^\infty(\manM)$-modules. From $\pi_k \circ \phi^k_t([p]_k) = \pi_k \circ \chi_k \circ \phi_t(p) = \pi \circ \phi_t(p)$, one gets $\rho_k \circ \tchi_k = \rho$.

It is easy to check that $\tchi^\lieKernel_k$ is a morphism of $C^\infty(\manM)$-modules and Lie algebras by construction. Let us evaluate $\iota_k \circ \tchi^\lieKernel_k$. For any $v \in \Gamma_G(\manP, \kg)$ and any $p \in \manP$, one has $\iota_k \circ \tchi^\lieKernel_k(v)([p]_k) = \left( \frac{\dd}{\dd t} [p]_k \cdotaction e^{-t \tchi^\lieKernel_k(v)([p]_k)} \right)_{|t=0}$. Decomposing the exponential map on $G$ along the $G_k$, one has $[p]_k \cdotaction e^{-t \tchi^\lieKernel_k(v)([p]_k)} = [p]_k \cdotaction e^{-t \pi^\kg_k( v(p) )} = \left[ p \cdotaction e^{-t v(p)}\right]_k = \chi_k(p \cdotaction e^{-t v(p)})$ and $\left( \frac{\dd}{\dd t} \chi_k(p \cdotaction e^{-t v(p)}) \right)_{|t=0} = T_p \chi_k(\iota(v)(p)) = \tchi_k( \iota(v) )([p]_k)$ so that $\iota_k \circ \tchi^\lieKernel_k = \tchi_k \circ \iota$.
\end{proof}

Following Def.~\ref{def Arho}, let 
\begin{align*}
\widetilde{\Gamma_{G}(T\manP)}
&\defeq \Gamma_{G_1}(T\manP_1) \oplus_{\Gamma(T\manM)} \cdots \oplus_{\Gamma(T\manM)} \Gamma_{G_r}(T\manP_r) 
\\
&= \{ \kX_1 \oplus \cdots \oplus \kX_r \mid \rho_1(\kX_1) = \cdots = \rho_r(\kX_r) \in \Gamma(T\manM) \}
\end{align*}
and define $\tchi : \Gamma_G(T\manP) \to \widetilde{\Gamma_{G}(T\manP)}$ as $\tchi(\kX) \defeq \tchi_1(\kX) \oplus \cdots \oplus \tchi_r(\kX)$ for any $\kX \in \Gamma_G(T\manP)$. Then one defines the anchor map $\trho(\kX_1 \oplus \cdots \oplus \kX_r) \defeq \rho_1(\kX_1) = \cdots = \rho_r(\kX_r)$.

Following Prop.~\ref{prop pull back lie algebroids}, let
\begin{align*}
\widetilde{\Gamma_{G}(\manP, \kg)}
&\defeq \Gamma_{G_1}(\manP_1, \kg_1) \oplus \cdots \oplus \Gamma_{G_r}(\manP_r, \kg_r)
\end{align*}
and define $\tchi^\lieKernel : \Gamma_G(\manP, \kg) \to \widetilde{\Gamma_{G}(\manP, \kg)}$ as $\tchi^\lieKernel(v) \defeq \tchi^\lieKernel_1(v) \oplus \cdots \oplus \tchi^\lieKernel_r(v)$ for any $v \in \Gamma_G(\manP, \kg)$. Then define $\tiota : \widetilde{\Gamma_{G}(\manP, \kg)} \to \widetilde{\Gamma_{G}(T\manP)}$ as $\tiota(v_1 \oplus \cdots \oplus v_r) \defeq \iota_1(v_1) \oplus \cdots \oplus \iota_r(v_r)$.

\begin{proposition}
\label{prop Atiyah decomposition isomorphism}
$(\tchi, \tchi^\lieKernel)$ is an isomorphism of transitive Lie algebroids.
\begin{equation*}
\begin{tikzcd}
\algzero
	\arrow[r]
& \Gamma_G(\manP, \kg)
	\arrow[r, "\iota"] \arrow[d, "\tchi^\lieKernel"]
& \Gamma_G(T\manP)
	\arrow[r, "\rho"] \arrow[d, "\tchi"]
& \Gamma(T\manM)
	\arrow[r] \arrow[d, equal]
& \algzero
\\
\algzero
	\arrow[r]
& \widetilde{\Gamma_{G}(\manP, \kg)}
	\arrow[r, "\tiota"]
& \widetilde{\Gamma_{G}(T\manP)}
	\arrow[r, "\trho"]
& \Gamma(T\manM)
	\arrow[r]
& \algzero
\end{tikzcd}
\end{equation*}
\end{proposition}

This is the algebraic version of Prop.~\ref{prop chi isomorphism principal bundles}.

\begin{proof}
$\tchi$ is well-defined since $\rho_k \circ \tchi_k = \rho$. From Prop.~\ref{prop chik modules Lie algebras} and their definitions, $\tchi$ and $\tchi^\lieKernel$ are morphisms of $C^\infty(\manM)$-modules and Lie algebras and the diagram is commutative.

Let $v \in \Gamma_{G}(\manP, \kg)$ be such that $\tchi^\lieKernel(v) = 0$. This implies that for any $k$, $\tchi^\lieKernel_k(v)=0$, that is $\pi^\kg_k(v(p)) = 0$ for any $p \in \manP$. As a function $\manP \to \kg$, this implies that $v=0$, so that $\tchi^\lieKernel$ is injective.

Let $v_1 \oplus \cdots \oplus v_r \in \widetilde{\Gamma_{G}(\manP, \kg)}$ with $v_k \in \Gamma_{G_k}(\manP_k, \kg_k)$. For any $p \in \manP$, define $v(p) \defeq v_1([p]_1) \oplus \cdots \oplus v_r([p]_r) \in \kg = \oplus_{k=1}^{r} \kg_k$. For any $g = (g_1, \dots, g_r) \in G$, one has $v(p \cdotaction g) = v_1([p \cdotaction g]_1) \oplus \cdots \oplus v_r([p \cdotaction g]_r) = v_1([p]_1 \cdotaction g_1) \oplus \cdots \oplus v_r([p]_r \cdotaction g_r) = \Ad_{g_1^{-1}} v_1([p]_1) \oplus \cdots \oplus \Ad_{g_r^{-1}} v_r([p]_r) = \Ad_{g^{-1}} (v_1([p]_1) \oplus \cdots \oplus v_r([p]_r))$ so that $v \in \Gamma_{G}(\manP, \kg)$. By construction $\tchi^\lieKernel(v) = v_1 \oplus \cdots \oplus v_r $ so that $\tchi^\lieKernel$ is surjective. We have then that $\tchi^\lieKernel$ is an isomorphism.

By the short five lemma, this implies that $\tchi$ is also an isomorphism.
\end{proof}

From Prop.~\ref{prop Atiyah decomposition isomorphism}, we see that the results of Sec.~\ref{sec pull-back module along the anchors} can be applied for the geometric situation of the Atiyah Lie algebroid of a principal fiber bundle $\manP$ with structure group $G = G_1 \times \cdots \times G_r$. This situation is the geometric version of the algebraic approach described in Sec.~\ref{sec pull-back module along the anchors}. This is also the motivation for this algebraic approach. 

The present construction is quite natural in the context of gauge field theories, since it encapsulates the product of groups $U(1) \times SU(2) \times SU(3)$ of the Standard Model of Particle Physics. Usually, a bottom-up approach is preferred by collecting the groups. However, it does not seem that a top-down approach, as proposed here, has been applied so far: as described in Sec.~\ref{subsec gauge theories direct sums anchors}, the sector of the fields used for the SSBM is far richer when one first considers the full group than it can be by imposing a strict separation between the elementary groups (our “decomposable” property compared to the full space of generalized connections). See Sec.~\ref{subsec gauge theories direct sums anchors} for details.

\begin{remark}
Notice that one could also recover the algebraic version described in Sec.~\ref{sec direct sums lie algebroids} using a family of principal fiber bundles $\manP_k(\manM_k, G_k)$ and considering the fiber bundle (with non-constant fiber) $\sqcup_{k=1}^r \manP_k$. On top of that “principal” fiber bundle, one should have to adapt the construction of the Atiyah Lie algebroid to get a transitive Lie algebroid corresponding to the algebraic construction. This geometric construction does not seem to be related to any physical consideration about gauge field theories. We will not consider it further here.
\end{remark}

Let us consider now a representation $(\hpsi, \tpsi)$ of the transitive Lie algebroid $\Gamma_G(T\manP)$ on the vector bundle $\manE$. Denote by $\rho$ the representation of $G$ on the complex finite-dimensional vector space $V$ so that $\manE = \manP \times_G V = \manP \times_\rho V$.

In that situation, the sections in $\Gamma(\manE)$ are considered as equivariant maps $\phi \in \manF_G(\manP, V)$. Then the representation $\hpsi$  consists in applying the vector field $\kX \in \Gamma_{G}(T\manP)$ as a derivation on $\phi \in \manF_G(\manP, V)$. With $v \in \Gamma_G(\manP, \kg)$ considered as an equivariant map $v : \manP \to \kg$, one has $(\tpsi(v) \phi)(p) \defeq \lambda(v(p)) \phi(p)$ where $\lambda$ is the action of $\kg$ on $V$ induced by the action $\rho$ of $G$.

From now on, suppose that each $G_k$ is a compact Lie group. Then the representation $\rho$ decomposes as
\begin{align*}
V 
&= \oplus_{\alpha = (\alpha_1, \dots, \alpha_r)} V_{1, \alpha_1} \otimes \cdots \otimes V_{r, \alpha_r} \otimes W_\alpha
\\
&= \oplus_{\alpha} \oplus_{i=1}^{m_\alpha} V_{1, \alpha_1} \otimes \cdots \otimes V_{r, \alpha_r}
\end{align*}
where $\dim W_\alpha$ is the multiplicity $m_\alpha$ of the irreducible representation $\rho_\alpha$ of $G$ on $V_{1, \alpha_1} \otimes \cdots \otimes V_{r, \alpha_r}$ and $V_{k,\alpha_k}$ is the vector space of the  irreducible representation $\rho_{k, \alpha_k}$ of $G_k$ induced by $\rho_\alpha$. Then the action of $g = (g_1, \dots, g_r) \in G$ on $\nu = \oplus_{\alpha} \nu_{1, \alpha_1} \otimes \cdots \otimes \nu_{r, \alpha_r} \otimes \nu_\alpha$ takes the form $\rho(g) \nu = \oplus_{\alpha} \rho_{1, \alpha_1}(g_1) \nu_{1, \alpha_1} \otimes \cdots \otimes \rho_{r, \alpha_r}(g_r) \nu_{r, \alpha_r} \otimes \nu_\alpha$. We denote also by $\rho_{k, \alpha_k}$ the action of $G$ on $V_{k,\alpha_k}$. Let $\lambda_{k, \alpha_k}$ be the action of $\kg_k$ on $V_{k, \alpha_k}$ induced by $\rho_{k, \alpha_k}$. Then
\begin{align*}
\lambda(a) \nu
&= \oplus_{\alpha} {\textstyle\sum_{k=1}^{r}} \nu_{1, \alpha_1} \otimes \cdots \otimes \lambda_{k, \alpha_k} (a_k) \nu_{k, \alpha_k} \otimes \cdots \otimes \nu_{r, \alpha_r} \otimes \nu_\alpha
\end{align*}
for any $a = a_1 \oplus \cdots \oplus a_r \in \kg = \kg_1 \oplus \cdots \oplus \kg_r$.

It is then well-known that the decomposition of $V$ induces the decomposition of vector bundles 
\begin{align*}
\manE 
&= \oplus_{\alpha} \manE_{1, \alpha_1} \otimes \cdots \otimes \manE_{r, \alpha_r} \otimes \manF_\alpha  
\\
&= \oplus_{\alpha} \oplus_{i=1}^{m_\alpha} \manE_{1, \alpha_1} \otimes \cdots \otimes \manE_{r, \alpha_r}
\end{align*}
where $\manF_\alpha \defeq \manP \times_{e} W_\alpha$ and $\manE_{k, \alpha_k} \defeq \manP \times_{\rho_{k, \alpha_k}} V_{k,\alpha_k}$. Here $e$ is the trivial action $g \mapsto e$ on $W_\alpha$. At the level of smooth sections, this translates as
\begin{align}
\Gamma(\manE) 
&= \oplus_{\alpha} \Gamma(\manE_{1, \alpha_1}) \otimes_{C^\infty(\manM)} \cdots \otimes_{C^\infty(\manM)} \Gamma(\manE_{r, \alpha_r}) \otimes_{C^\infty(\manM)} \Gamma(\manF_\alpha)
\label{eq decomposition vector bundle irreps}
\\
&= \oplus_{\alpha} \oplus_{i=1}^{m_\alpha} \Gamma(\manE_{1, \alpha_1}) \otimes_{C^\infty(\manM)} \cdots \otimes_{C^\infty(\manM)} \Gamma(\manE_{r, \alpha_r})
\label{eq decomposition vector bundle irreps multiplicity}
\end{align}
where the direct sum is in the category of $C^\infty(\manM)$-modules. Let
\begin{align*}
\manF_{\rho_{k, \alpha_k}}(\manP, V_{k, \alpha_k}) 
&\defeq 
\{ \phi_{k, \alpha_k} : \manP \to V_{k, \alpha_k} \mid \phi_{k, \alpha_k}(p \cdotaction g) = \rho_{k, \alpha_k}(g_k)^{-1} \phi_{k, \alpha_k}(p), \forall p \in \manP, \forall g \in G \}
\\
\manF_{\inv}(\manP, W_{\alpha})
&\defeq \{ \phi_{\alpha} : \manP \to W_{\alpha} \mid \phi_{\alpha}(p \cdotaction g) = \phi_{\alpha}(p), \forall p \in \manP, \forall g \in G \},
\end{align*}
and let $\tmanE_{k, \alpha_k} \defeq \manP_k \times_{G_k} V_{k, \alpha_k} = \manP_k \times_{\rho_{k, \alpha_k}} V_{k, \alpha_k}$ and $\tmanF_\alpha \defeq \manM \times W_{\alpha}$. 

\begin{lemma}
\label{lemma isomorphisms partial equivariance}
One has
\begin{align*}
\manF_{\rho_{k, \alpha_k}}(\manP, V_{k, \alpha_k})
&\simeq \manF_{G_k}(\manP_k, V_{k, \alpha_k}) \simeq \Gamma(\tmanE_{k, \alpha_k}),
&
\manF_{\inv}(\manP, W_{\alpha})
&\simeq \manF(\manM, W_{\alpha}) \simeq \Gamma(\tmanF_\alpha).
\end{align*}
\end{lemma}

\begin{proof}
By definition, $\phi_{k, \alpha_k} \in \manF_{\rho_{k, \alpha_k}}(\manP, V_{k, \alpha_k})$ is constant along the orbits of the group $\bG_k$ in $\manP$ since the action $\rho_{k, \alpha_k}$ selects only $G_k$ to act on $V_{k, \alpha_k}$. This allows us to define $\tphi_{k, \alpha_k} : \manP_k \to V_{k, \alpha_k}$ as $\tphi_{k, \alpha_k}([p]_k) \defeq \phi_{k, \alpha_k}(p)$. This map satisfies $\tphi_{k, \alpha_k}([p]_k \cdotaction g_k) = \rho_{k, \alpha_k}(g_k)^{-1}\tphi_{k, \alpha_k}([p]_k)$ so that $\tphi_{k, \alpha_k} \in \manF_{G_k}(\manP_k, V_{k, \alpha_k})$. In the other direction, it is easy to check that for any $\tphi_{k, \alpha_k} \in \manF_{G_k}(\manP_k, V_{k, \alpha_k})$, the map $\phi_{k, \alpha_k} : p \mapsto \tphi_{k, \alpha_k}([p]_k)$ belongs to $\manF_{\rho_{k, \alpha_k}}(\manP, V_{k, \alpha_k})$.

The second isomorphism is a well-known result in fiber bundle theory. It consists in defining $\tphi_\alpha : \manM \to W_{\alpha}$ as $\tphi_\alpha(x) \defeq \phi_\alpha(p)$ for any $p \in \manP_x$, that is $\tphi_\alpha \circ \pi = \phi_\alpha$. 
\end{proof}

From \eqref{eq decomposition vector bundle irreps}, any element $\phi \in \manF_G(\manP, V)$ is a finite sum of pure tensors of the form $\oplus_{\alpha} \phi_{1, \alpha_1} \otimes \cdots \otimes \phi_{r, \alpha_r} \otimes \phi_\alpha$ with $\phi_{\alpha} \in \manF_{\inv}(\manP, W_{\alpha})$ and $\phi_{k, \alpha_k} \in \manF_{\rho_{k, \alpha_k}}(\manP, V_{k, \alpha_k})$.

Let $\hpsi_{k, \alpha_k}$ be the action of $\kX_k \in \Gamma_{G_k}(T\manP_k)$ on $\tmanE_{k, \alpha_k}$ defined in the usual way as $\kX_k \cdotaction \tphi_{k, \alpha_k}$ for $\tphi_{k, \alpha_k} \in \manF_{G_k}(\manP_k, V_{k, \alpha_k})$. The action $\lambda_{k, \alpha_k}$ of $\kg_k$ on $V_{k, \alpha_k}$ (induced by $\rho_{k, \alpha_k}$) defines the action $\tpsi_{k, \alpha_k}$ of $\Gamma_{G_k}(\manP_k, \kg_k)$ on $\tmanE_{k, \alpha_k}$ as 
\begin{align*}
(\tpsi_{k, \alpha_k}(\tv_{k, \alpha_k}) \tphi_{k, \alpha_k})([p]_k) 
&\defeq \lambda_{k, \alpha_k}(\tv_{k, \alpha_k}([p]_k)) \tphi_{k, \alpha_k}([p]_k)
\end{align*}
for any $\tv_{k, \alpha_k} \in \Gamma_{G_k}(\manP_k, \kg_k)$ and $[p]_k \in \manP_k$. One has $\iota_{k, \alpha_k} \circ \tpsi_{k, \alpha_k} = \hpsi_{k, \alpha_k} \circ \iota_k$ where $\iota_{k, \alpha_k} : \algA(\tmanE_{k, \alpha_k}) \to \kD(\tmanE_{k, \alpha_k})$ is the kernel inclusion.

Let us define
\begin{multline*}
\tchi^\manE : 
\Gamma(\manE)
=
\oplus_{\alpha} \Gamma(\manE_{1, \alpha_1}) \otimes_{C^\infty(\manM)} \cdots \otimes_{C^\infty(\manM)} \Gamma(\manE_{r, \alpha_r})\otimes_{C^\infty(\manM)} \Gamma(\manF_\alpha)\\
 \to
\widetilde{\Gamma(\manE)} \defeq \oplus_{\alpha} \Gamma(\tmanE_{1, \alpha_1}) \otimes_{C^\infty(\manM)} \cdots \otimes_{C^\infty(\manM)} \Gamma(\tmanE_{r, \alpha_r}) \otimes_{C^\infty(\manM)} \Gamma(\tmanF_\alpha)
\end{multline*}
as 
\begin{align*}
\tchi^\manE(\phi)
= \tchi^\manE( \oplus_{\alpha} \phi_{1, \alpha_1} \otimes \cdots \otimes \phi_{r, \alpha_r} \otimes \phi_{\alpha} )
&\defeq 
\oplus_{\alpha} \tphi_{1, \alpha_1} \otimes \cdots \otimes \tphi_{r, \alpha_r} \otimes \tphi_{\alpha}
\end{align*}
for any $\phi = \oplus_{\alpha} \phi_{1, \alpha_1} \otimes \cdots \otimes \phi_{r, \alpha_r} \otimes \phi_{\alpha} \in \Gamma(\manE)$, where we have used the notations in the proof of Lemma~\ref{lemma isomorphisms partial equivariance}. 

\begin{proposition}
$\tchi^\manE$ is an isomorphism of $C^\infty(\manM)$-modules. For any $\kX \in \Gamma_G(T\manP)$  and $\phi = \oplus_{\alpha} \phi_{1, \alpha_1} \otimes \cdots \otimes \phi_{r, \alpha_r} \otimes \phi_{\alpha} \in \Gamma(\manE)$, one has
\begin{align}
\label{eq representation tilde and non tilde}
\tchi^\manE( \hpsi(\kX) \phi )
&= 
\oplus_{\alpha} {\textstyle\sum_{k=1}^{r}} \tphi_{1, \alpha_1} \otimes \cdots \otimes \hpsi_{k, \alpha_k}(\tchi_k(\kX)) \tphi_{k, \alpha_k} \otimes \cdots \otimes \tphi_{r, \alpha_r} \otimes \tphi_{\alpha}
+ \oplus_{\alpha}  \tphi_{1, \alpha_1} \otimes \cdots \otimes \tphi_{r, \alpha_r} \otimes \rho(\kX) \cdotaction \tphi_{\alpha}
\end{align}
In the same way, for any $v \in \Gamma_G(\manP, \kg)$, one has
\begin{align*}
\tchi^\manE( \tpsi(v) \phi )
&= 
\oplus_{\alpha} {\textstyle\sum_{k=1}^{r}} \tphi_{1, \alpha_1} \otimes \cdots \otimes \tpsi_{k, \alpha_k}(\tchi^\lieKernel_k(v)) \tphi_{k, \alpha_k} \otimes \cdots \otimes \tphi_{r, \alpha_r} \otimes \tphi_{\alpha}
\end{align*}
\end{proposition}

\begin{proof}
By construction, $\tchi^\manE$ is the direct sum over $\alpha$ of tensor products (over $C^\infty(\manM)$) of the $C^\infty(\manM)$-module isomorphisms established in Lemma~\ref{lemma isomorphisms partial equivariance}, so $\tchi^\manE$ is an isomorphism of $C^\infty(\manM)$-modules. Notice that the right-hand side of \eqref{eq representation tilde and non tilde} is well-defined on tensor products over $C^\infty(\manM)$ because $\rho_k(\tchi_k(\kX)) = \rho(\kX)$ for every $k = 1, \dots, r$, so moving a factor $f \in C^\infty(\manM)$ between tensor slots produces the same Leibniz term $(\rho(\kX) \cdotaction f)\, \tphi_{1,\alpha_1} \otimes \cdots \otimes \tphi_{r,\alpha_r} \otimes \tphi_\alpha$. Since every element of $\Gamma(\manE)$ is a finite sum of pure tensors, it suffices by $\bbC$-linearity to verify \eqref{eq representation tilde and non tilde} and the kernel relation on pure tensors $\phi = \oplus_{\alpha} \phi_{1, \alpha_1} \otimes \cdots \otimes \phi_{r, \alpha_r} \otimes \phi_{\alpha}$.

To prove \eqref{eq representation tilde and non tilde}, apply $(\tchi^{\manE})^{-1}$ on both sides, so that we have to evaluate functions on $\manP$. Let $p \mapsto \Phi_t(p)$ be the flow of $\kX$ on $\manP$. Then, for the left-hand side, one has 
\begin{align*}
\hpsi(\kX) \phi(p) 
&= (\kX \cdotaction \phi)(p) 
= \left( \frac{\dd}{\dd t} \phi( \Phi_t(p)) \right)_{|t=0} 
\\
&= \left( \frac{\dd}{\dd t} \oplus_{\alpha} \phi_{1, \alpha_1}( \Phi_t(p)) \otimes \cdots \otimes \phi_{r, \alpha_r}( \Phi_t(p)) \otimes \phi_{\alpha}( \Phi_t(p)) \right)_{|t=0}
\\
&= 
\begin{multlined}[t]
\oplus_{\alpha} {\textstyle\sum_{k=1}^{r}}  \phi_{1, \alpha_1}(p) \otimes \cdots \otimes (\kX \cdotaction \phi_{k, \alpha_k})(p) \otimes \cdots \otimes \phi_{r, \alpha_r}(p) \otimes \phi_{\alpha}(p)
\\
+ \oplus_{\alpha} \phi_{1, \alpha_1}(p) \otimes \cdots \otimes \phi_{r, \alpha_r}(p) \otimes (\kX \cdotaction \phi_{\alpha})(p)
\end{multlined}
\end{align*}
Let us consider the right-hand side. Let $\kX_k = \tchi_k(\kX)$ with flow $\Phi^k_t : [p]_k \mapsto [\Phi_t(p)]_k$. Then, one has
\begin{align*}
\hpsi_{k, \alpha_k}(\tchi_k(\kX)) \tphi_{k, \alpha_k}([p]_k)
&= (\kX_k \cdotaction \tphi_{k, \alpha_k})([p]_k)
= \left( \tfrac{\dd}{\dd t} \tphi_{k, \alpha_k}([\Phi_t(p)]_k) \right)_{|t=0}
= \left( \tfrac{\dd}{\dd t} \phi_{k, \alpha_k}(\Phi_t(p)) \right)_{|t=0}
= (\kX \cdotaction \phi_{k, \alpha_k})(p)
\end{align*}
For the last factor in the tensor product, with $x = \pi(p)$, one has
\begin{align*}
\rho(\kX) \cdotaction \tphi_{\alpha}(x)
&= \left( \tfrac{\dd}{\dd t}  \tphi_{\alpha}( \pi \circ \Phi_t(p)) \right)_{|t=0}
= \left( \tfrac{\dd}{\dd t}  \phi_{\alpha}( \Phi_t(p)) \right)_{|t=0}
= (\kX \cdotaction \phi_{\alpha})(p)
\end{align*}
Using the definition of $\tchi^\manE$, and its inverse, this proves \eqref{eq representation tilde and non tilde}.

For the second relation, we use the same trick by applying $(\tchi^{\manE})^{-1}$ on both sides. By definition, with $v_k = \pi^\kg_k(v) : \manP \to \kg_k$,
\begin{align*}
(\tpsi(v) \phi)(p)
&= \lambda(v(p)) \phi(p)
= \oplus_{\alpha} {\textstyle\sum_{k=1}^{r}} \phi_{1, \alpha_1}(p) \otimes \cdots \otimes \lambda_{k, \alpha_k}(v_k(p)) \phi_{k, \alpha_k}(p) \otimes \cdots \otimes \phi_{r, \alpha_r}(p) \otimes \phi_{\alpha}(p)
\end{align*}
On the other hand, 
\begin{align*}
(\tpsi_{k, \alpha_k}(\tchi^\lieKernel_k(v)) \tphi_{k, \alpha_k})([p]_k)
&= \lambda_{k, \alpha_k} ( \tchi^\lieKernel_k(v)([p]_k) ) \tphi_{k, \alpha_k}([p]_k)
= \lambda_{k, \alpha_k} ( \pi^\kg_k(v(p)) ) \phi_{k, \alpha_k}(p)
= \lambda_{k, \alpha_k}(v_k(p)) \phi_{k, \alpha_k}(p)
\end{align*}
which proves the relation.
\end{proof}

\smallskip
Suppose given a $G$-invariant inner product $\langle \cdot , \cdot \rangle_V$ on $V$. Then it is well-known that it is possible to choose a basis in the $W_\alpha$ such that the (double) direct sum $V = \oplus_{\alpha} \oplus_{i=1}^{m_\alpha} V_{1, \alpha_1} \otimes \cdots \otimes V_{r, \alpha_r}$ is orthogonal. Denote by $\langle \cdot , \cdot \rangle_{V_{k, \alpha_k}}$ the inner product on $V_{k, \alpha_k}$. These (invariant) inner products on the vector spaces give Hermitian metrics on the corresponding vector bundles, and the decompositions $\Gamma(\manE)$ and $\widetilde{\Gamma(\manE)}$ given above are orthogonal decompositions.

\medskip
Let us now examine how the covariant derivative induced by a generalized connection on $\Gamma_G(T\manP)$ behaves under the decompositions of Proposition~\ref{prop Atiyah decomposition isomorphism} and \eqref{eq representation tilde and non tilde}. Let $\homega \in \Omega^1(\Gamma_G(T\manP), \Gamma_G(\manP, \kg))$ be a generalized connection on $\Gamma_G(T\manP)$. Through the isomorphism $(\tchi, \tchi^\lieKernel)$ of Proposition~\ref{prop Atiyah decomposition isomorphism}, $\homega$ corresponds uniquely to a generalized connection $\homegarho \in \Omega^1(\widetilde{\Gamma_G(T\manP)}, \widetilde{\Gamma_G(\manP, \kg)})$ defined by
\begin{equation*}
\homegarho(\tchi(\kX)) \defeq \tchi^\lieKernel(\homega(\kX)) = \oplus_{k=1}^{r} \tchi^\lieKernel_k(\homega(\kX))
\end{equation*}
for any $\kX \in \Gamma_G(T\manP)$. Following Section~\ref{subsec yang-mills-higgs actions}, $\homega$ induces a covariant derivative $\hnabla^\manE : \Gamma(\manE) \to \Omega^1(\Gamma_G(T\manP), \manE)$ given by
\begin{equation*}
\hnabla^\manE_\kX \phi \defeq \hpsi(\kX)\phi + \tpsi(\homega(\kX))\phi
\end{equation*}
for any $\kX \in \Gamma_G(T\manP)$ and $\phi \in \Gamma(\manE)$.

\begin{proposition}
\label{prop covariant derivative Atiyah decomposition}
For any $\kX \in \Gamma_G(T\manP)$ and any $\phi = \oplus_{\alpha} \phi_{1, \alpha_1} \otimes \cdots \otimes \phi_{r, \alpha_r} \otimes \phi_{\alpha} \in \Gamma(\manE)$ with $\tchi^\manE(\phi) = \oplus_{\alpha} \tphi_{1, \alpha_1} \otimes \cdots \otimes \tphi_{r, \alpha_r} \otimes \tphi_{\alpha} \in \widetilde{\Gamma(\manE)}$, the transported covariant derivative $\tchi^\manE(\hnabla^\manE_\kX \phi)$ takes the form
\begin{align}
\label{eq covariant derivative Atiyah general}
\tchi^\manE(\hnabla^\manE_\kX \phi)
&=
\begin{multlined}[t]
\oplus_{\alpha} {\textstyle\sum_{k=1}^{r}} \tphi_{1, \alpha_1} \otimes \cdots \otimes \Big( \hpsi_{k, \alpha_k}(\tchi_k(\kX)) + \tpsi_{k, \alpha_k}\big(\tchi^\lieKernel_k(\homega(\kX))\big) \Big) \tphi_{k, \alpha_k} \otimes \cdots \otimes \tphi_{r, \alpha_r} \otimes \tphi_{\alpha}
\\
+ \oplus_{\alpha} \tphi_{1, \alpha_1} \otimes \cdots \otimes \tphi_{r, \alpha_r} \otimes \big(\rho(\kX) \cdotaction \tphi_{\alpha}\big).
\end{multlined}
\end{align}
In particular, $\hnabla^\manE$ preserves each irreducible sector $\alpha$ of the decomposition \eqref{eq decomposition vector bundle irreps}.
\end{proposition}

\begin{proof}
This follows directly from the definition $\hnabla^\manE_\kX \phi = \hpsi(\kX)\phi + \tpsi(\homega(\kX))\phi$ by applying the two intertwining relations in \eqref{eq representation tilde and non tilde} and the equation immediately following it.
\end{proof}

Two regimes are of particular interest in \eqref{eq covariant derivative Atiyah general}, depending on whether $\homegarho$ is decomposable in the sense of Section~\ref{subsec connections direct sum anchors}.

Suppose $\homegarho$ is a decomposable generalized connection. Then $\homegarho = \Phi^\lieKernel_{\oplus,\rho}(\oplus_{k=1}^{r} \homega_k)$ and each component $\tchi^\lieKernel_k(\homega(\kX)) = \homega_k(\tchi_k(\kX))$ depends only on $\kX_k \defeq \tchi_k(\kX) \in \Gamma_{G_k}(T\manP_k)$. The operator acting on the $k$-th tensor factor in \eqref{eq covariant derivative Atiyah general} is then precisely the covariant derivative $\hnabla^{\tmanE_{k,\alpha_k}}_{\kX_k} \defeq \hpsi_{k,\alpha_k}(\kX_k) + \tpsi_{k,\alpha_k}(\homega_k(\kX_k))$ associated with $\homega_k$ on $\tmanE_{k,\alpha_k}$, and \eqref{eq covariant derivative Atiyah general} reduces to the standard tensor product covariant derivative
\begin{align*}
\tchi^\manE(\hnabla^\manE_\kX \phi)
&=
\oplus_{\alpha} {\textstyle\sum_{k=1}^{r}} \tphi_{1, \alpha_1} \otimes \cdots \otimes \hnabla^{\tmanE_{k,\alpha_k}}_{\tchi_k(\kX)} \tphi_{k, \alpha_k} \otimes \cdots \otimes \tphi_{r, \alpha_r} \otimes \tphi_{\alpha}
+ \oplus_{\alpha} \tphi_{1, \alpha_1} \otimes \cdots \otimes \tphi_{r, \alpha_r} \otimes \big(\rho(\kX) \cdotaction \tphi_{\alpha}\big).
\end{align*}
In particular, when $\homega = \omega$ is an ordinary connection, Proposition~\ref{prop decomposable ordinary connection} ensures that $\omega$ is automatically decomposable, and each $\nabla^{\tmanE_{k,\alpha_k}}_{\tchi_k(\kX)}$ is horizontal (depending only on $X = \rho(\kX)$). This recovers the usual minimal coupling of a matter multiplet in $V_{1,\alpha_1} \otimes \cdots \otimes V_{r,\alpha_r}$ to the independent gauge fields on $\manP_1, \dots, \manP_r$.

Suppose now the more general situation of a non-decomposable generalized connection. Following Section~\ref{subsec gauge theories direct sums anchors}, let us introduce an inner-decomposable metric $\hgrho = (g, h^\rho, \nablarho)$ with associated ordinary connection $1$-form $\mromegarho = \Phi^\lieKernel_{\oplus,\rho}(\oplus_{k=1}^{r} \mromega_k)$, and decompose $\homegarho = \omegarho - \tau \circ \mromegarho$, where $\omegarho = \Phi^\lieKernel_{\oplus,\rho}(\oplus_{k=1}^{r} \omega_k)$ is an ordinary connection and $\tau = (\tau^k_\ell)_{1 \leq k,\ell \leq r}$ has components $\tau^k_\ell : \Gamma_{G_\ell}(\manP_\ell, \kg_\ell) \to \Gamma_{G_k}(\manP_k, \kg_k)$. Then
\begin{equation*}
\tchi^\lieKernel_k(\homega(\kX)) = \omega_k(\tchi_k(\kX)) - \textstyle\sum_{\ell=1}^{r} \tau^k_\ell\big(\mromega_\ell(\tchi_\ell(\kX))\big),
\end{equation*}
so that \eqref{eq covariant derivative Atiyah general} splits into a horizontal part (depending only on $X = \rho(\kX)$) and an inner algebraic part:
\begin{align}
\label{eq covariant derivative Atiyah split}
\tchi^\manE(\hnabla^\manE_\kX \phi)
&= \nabla^{\tmanE}_X \big(\tchi^\manE(\phi)\big)
- \oplus_{\alpha} \textstyle\sum_{\ell=1}^{r} \textstyle\sum_{k=1}^{r} \tphi_{1, \alpha_1} \otimes \cdots \otimes \tpsi_{k, \alpha_k}\Big(\tau^k_\ell\big(\mromega_\ell(\tchi_\ell(\kX))\big)\Big) \tphi_{k, \alpha_k} \otimes \cdots \otimes \tphi_{r, \alpha_r} \otimes \tphi_{\alpha},
\end{align}
where $\nabla^{\tmanE}_X$ denotes the ordinary tensor product covariant derivative built from $\omega_1, \dots, \omega_r$ and the trivial derivative on~$\tmanF_\alpha$.

The splitting \eqref{eq covariant derivative Atiyah split} has a direct consequence for the matter action functional $\Act_\text{Matter}[\phi, \homega] = \int_{\Gamma_G(T\manP)} h^\manE(\hnabla^\manE \phi, \hodgeast \hnabla^\manE \phi)$ introduced in Section~\ref{subsec yang-mills-higgs actions}. Since the Hermitian metric $h^\manE$ makes the decomposition \eqref{eq decomposition vector bundle irreps multiplicity} orthogonal and $\hnabla^\manE$ preserves each summand $(\alpha, i)$, the matter action decomposes as a sum over all irreducible sectors $(\alpha, i)$. Furthermore, with respect to an inner-decomposable metric $\hgrho$, the horizontal component in \eqref{eq covariant derivative Atiyah split} and the $r$ inner components labeled by $\ell = 1, \dots, r$ are mutually orthogonal. The horizontal term yields the standard minimally coupled kinetic term for each matter multiplet, whereas the inner terms generate algebraic Higgs-matter interaction terms quadratic in the fields $\tau^k_\ell$. When $\homegarho$ is non-decomposable, the off-diagonal mixing fields $\tau^k_\ell$ ($k \neq \ell$) couple the $\ell$-th inner direction to the $k$-th representation factor $\tmanE_{k,\alpha_k}$, producing cross-terms between different representation factors $V_{k,\alpha_k}$ and $V_{k',\alpha_{k'}}$ within each sector $\alpha$.

\section{Comparison of the Constructions and Discussion}
\label{sec comments constructions}

\subsection{Remark on the Product Lie Algebroid}
\label{subsec product lie algebroid}

Beside the two direct-sum constructions studied in Sections~\ref{sec direct sums lie algebroids} and~\ref{sec pull-back module along the anchors}, one may ask whether the direct product Lie algebroid (see e.g.~\cite{Mack05a, Wald23a}) could serve as a third approach to gauge field theories in the present context. In this Section, we briefly explain how it bypasses the Leibniz-rule failure mentioned in the Introduction, why it is nevertheless not suited to our physical and algebraic purposes, and how it rather fits into a more categorical picture.

For a family of Lie algebroids $(\lieA_k, \manM_k, \rho_k)$ ($k=1, \dots, r$), the product Lie algebroid $\lieA^\times \defeq \lieA_1 \times \cdots \times \lieA_r$ is defined over the Cartesian product manifold $\manM^\times \defeq \manM_1 \times \cdots \times \manM_r$ in the following way. 

Let $\hotimes$ be the topological tensor product, that is the completion of the (algebraic) tensor product for the corresponding $C^\infty$ Fréchet topologies. Since each $C^\infty(\manM_k)$ is a nuclear Fréchet space, the projective and injective topological tensor products coincide, so the completion $\hotimes$ is unambiguous and $C^\infty(\manM^\times) \simeq C^\infty(\manM_1) \hotimes \cdots \hotimes C^\infty(\manM_r)$. One has also the well-known identification
\begin{align*}
\Gamma(T \manM^\times) &\simeq
\oplus_{k=1}^{r} 
C^\infty(\manM_1) \hotimes \cdots \hotimes C^\infty(\manM_{k-1}) \hotimes \Gamma(T \manM_k) \hotimes C^\infty(\manM_{k+1}) \hotimes \cdots \hotimes C^\infty(\manM_r).
\end{align*}
Under this identification, with obvious notations, consider two elementary vector fields $X = f_1 \otimes \cdots \otimes X_k \otimes \cdots \otimes f_r$ and $Y = g_1 \otimes \cdots \otimes Y_\ell \otimes \cdots \otimes g_r$. The action of $X$ as a derivation on an elementary function $h = h_1 \otimes \cdots \otimes h_r \in C^\infty(\manM^\times)$ is given by $X \cdotaction (h_1 \otimes \cdots \otimes h_r) = f_1 h_1 \otimes \cdots \otimes (X_k \cdotaction h_k) \otimes \cdots \otimes f_r h_r$. Evaluating the commutator $X \circ Y - Y \circ X$ yields the Lie bracket on $\Gamma(T\manM^\times)$. For $k = \ell$, one has
\begin{equation*}
[X, Y] = f_1 g_1 \otimes \cdots \otimes [X_k, Y_k] \otimes \cdots \otimes f_r g_r,
\end{equation*}
and for $k < \ell$ one has
\begin{equation*}
[X, Y] =  
f_1 g_1 \otimes \cdots \otimes (X_k \cdotaction g_k) \otimes \cdots \otimes f_\ell Y_\ell \otimes \cdots \otimes f_r g_r  
- f_1 g_1 \otimes \cdots \otimes g_k X_k \otimes \cdots \otimes (Y_\ell \cdotaction f_\ell) \otimes \cdots \otimes f_r g_r .
\end{equation*}
This Lie bracket extends uniquely by $\bbC$-bilinearity and continuity to all of $\Gamma(T\manM^\times)$.

A similar construction is at hand for the product Lie algebroid. Let 
\begin{align*}
\hlieA_k^\alg &\defeq 
C^\infty(\manM_1) \otimes \cdots \otimes C^\infty(\manM_{k-1}) \otimes \lieA_k \otimes C^\infty(\manM_{k+1}) \otimes \cdots \otimes C^\infty(\manM_r),
\\
\hlieA_k &\defeq 
C^\infty(\manM_1) \hotimes \cdots \hotimes C^\infty(\manM_{k-1}) \hotimes \lieA_k \hotimes C^\infty(\manM_{k+1}) \hotimes \cdots \hotimes C^\infty(\manM_r)
\end{align*}
Then $\hlieA_k^\alg$ and $\hlieA_k$ (the completion of  $\hlieA_k^\alg$) are naturally $C^\infty(\manM^\times)$-modules. They also support the following structure of Lie algebra. For any $U_k = f_1 \otimes \cdots \otimes \kX_k \otimes \cdots \otimes f_r$ and $V_k = g_1 \otimes \cdots \otimes \kY_k \otimes \cdots \otimes g_r$ in $\hlieA_k^\alg$, let
\begin{align*}
[U_k, V_k] &\defeq
f_1 g_1 \otimes \cdots \otimes [\kX_k, \kY_k] \otimes \cdots \otimes f_r g_r
\end{align*}
It is easy to check that this product is antisymmetric and satisfies the Jacobi identity. Since the bracket on $\lieA_k$ is jointly continuous, the previous bracket is also jointly continuous on $\hlieA_k^\alg \times \hlieA_k^\alg$ and then extends uniquely by density and continuity to a continuous $\bbC$-bilinear map $[-,-] : \hlieA_k \times \hlieA_k \to \hlieA_k$.

We equip $\hlieA_k$ with the anchor $\hrho_k : \hlieA_k \to \Gamma(T\manM^\times)$ defined on elementary tensors by $\hrho_k(f_1 \otimes \cdots \otimes \kX_k \otimes \cdots \otimes f_r) \defeq f_1 \otimes \cdots \otimes \rho_k(\kX_k) \otimes \cdots \otimes f_r$. One can check easily that $[U_k, h  V_k] = h  [U_k, V_k] + (\hrho_k(U_k) \cdotaction h) V_k$ for any $h \in C^\infty(\manM^\times)$ and $U_k, V_k \in \hlieA_k$, so that each $\hlieA_k$ is by itself a Lie algebroid over $\manM^\times$.

\smallskip
The product Lie algebroid is the $C^\infty(\manM^\times)$-module $\lieA^\times \defeq \oplus_{k=1}^{r} \hlieA_k$ equipped with the anchor 
\begin{align*}
\rho^\times(U) \defeq \textstyle\sum_{k=1}^{r} \hrho_k(U_k) \in \Gamma(T\manM^\times).
\end{align*} 
for any $U = \oplus_{k=1}^{r} U_k \in \lieA^\times$. Its Lie bracket restricts to the bracket above on each summand $\hlieA_k$, and, for $k < \ell$, the bracket between $U_k = f_1 \otimes \cdots \otimes \kX_k \otimes \cdots \otimes f_r \in \hlieA_k$ and $V_\ell = g_1 \otimes \cdots \otimes \kY_\ell \otimes \cdots \otimes g_r \in \hlieA_\ell$ takes the form
\begin{multline*}
[U_k, V_\ell] = f_1 g_1 \otimes \cdots \otimes (\rho_k(\kX_k) \cdotaction g_k) \otimes \cdots \otimes f_\ell \kY_\ell \otimes \cdots \otimes f_r g_r  \\
-  f_1 g_1 \otimes \cdots \otimes g_k \kX_k \otimes \cdots \otimes (\rho_\ell(\kY_\ell) \cdotaction f_\ell) \otimes \cdots \otimes f_r g_r  \in \hlieA_\ell \oplus \hlieA_k \subset \lieA^\times.
\end{multline*}
When each $\lieA_k$ is transitive with kernel $\lieL_k$, it is easy to show that $\lieA^\times$ is a transitive Lie algebroid with kernel $\lieL^\times = \oplus_{k=1}^{r} \hlieL_k$ where
\begin{align*}
\hlieL_k &\defeq 
C^\infty(\manM_1) \hotimes \cdots \hotimes C^\infty(\manM_{k-1}) \hotimes \lieL_k \hotimes C^\infty(\manM_{k+1}) \hotimes \cdots \hotimes C^\infty(\manM_r).
\end{align*}
 
The obstruction encountered in the naive direct sum over a single manifold $\manM$ can here be avoided by letting functions $f(x_1, \dots, x_r) \in C^\infty(\manM^\times)$ depend on $r$ independent base variables. Indeed, for any $U = \oplus_{k=1}^{r} U_k \in \lieA^\times$ with $U_k = f_{k,1} \otimes \cdots \otimes \kX_k \otimes \cdots \otimes f_{k,r} \in \hlieA_k$ (with $f_{k,\ell} \in C^\infty(\manM_\ell)$ for $\ell \neq k$ and $\kX_k \in \lieA_k$), the anchor image is given explicitly by
\begin{equation*}
\rho^\times(U)
= \sum_{k=1}^{r} f_{k,1} \otimes \cdots \otimes \rho_k(\kX_k) \otimes \cdots \otimes f_{k,r} \in \Gamma(T\manM^\times),
\end{equation*}
whose action on an elementary function $h = h_1 \otimes \cdots \otimes h_r \in C^\infty(\manM^\times)$ reads
\begin{equation*}
\rho^\times(U) \cdotaction h
= \sum_{k=1}^{r} f_{k,1} h_1 \otimes \cdots \otimes (\rho_k(\kX_k) \cdotaction h_k) \otimes \cdots \otimes f_{k,r} h_r.
\end{equation*}
Thus $\rho^\times(U)$ acts as a single vector field on $\manM^\times$ whose $k$-th summand differentiates along $x_k \in \manM_k$.

Although $\lieA^\times$ is rather natural in differential geometry, it differs from the previous constructions and has been discarded in the present paper because of the following facts.

Firstly, there is the problem for the dimension of the base manifold. Even when $\manM_1 = \cdots = \manM_r = \manM$ with $\dim \manM = m$, the base manifold of $\lieA^\times$ is $\manM^r$ of dimension $r m$. For instance, for $m = 4$ and $r = 3$, fields would live on a $12$-dimensional space-time, depend on $3$ distinct points $(x_1, x_2, x_3)$, and produce mixed curvature components along $\dd x_k^\mu \ordwedge \dd x_\ell^\nu$ ($k \neq \ell$), with no standard interpretation as \emph{local} gauge field theories on $\manM$.
 
 Secondly, this construction relies on tensor products and not on direct sums. Indeed, upon reproducing the approach used in the $AF$-algebra framework of \cite{MassNieu21a}, one is led to seek a Lie algebroid counterpart of the direct sum of algebras $\oplus_{k=1}^{r} M_{n_k}(\bbC)$, for which differential calculi add up ($\Omega^\grast(\algA_1 \oplus \algA_2) \simeq \Omega^\grast(\algA_1) \oplus \Omega^\grast(\algA_2)$). By contrast, the product Lie algebroid corresponds to a tensor product of function algebras, $C^\infty(\manM_1 \times \manM_2) \simeq C^\infty(\manM_1) \hotimes C^\infty(\manM_2)$, and to a tensor product of differential calculi, $\Omega^\grast(\lieA_1 \times \lieA_2) \simeq \Omega^\grast(\lieA_1) \hotimes \Omega^\grast(\lieA_2)$.
 
 Finally, in the case of  $G_k$-principal bundles $\manP_k \to \manM_k$, the product of their Atiyah Lie algebroids yields the Atiyah Lie algebroid of the product bundle $\manP_1 \times \cdots \times \manP_r \to \manM_1 \times \cdots \times \manM_r$, rather than the one of a principal fiber bundle with structure group $G_1 \times \cdots \times G_r$ over a single base manifold $\manM$.

\smallskip
From a categorical viewpoint, the product Lie algebroid allows one to complete the picture of these constructions. Indeed, $\lieAsqc \to \manMsqc$ is the \emph{coproduct} in the category of Lie algebroids over varying bases, $\lieA^\times \to \manM^\times$ is the \emph{product} in that same category, and when $\manM_1 = \cdots = \manM_r = \manM$, our direct sum along the anchors $\lieArho \to \manM$ is the \emph{product} in the category of Lie algebroids over the fixed base $\manM$.

When $\manM_1 = \cdots = \manM_r = \manM$ and each $\lieA_k$ is transitive, these constructions are not independent, as we have already seen for $\lieArho \subset \lieAsqc$. Concerning $\lieA^\times$, we have $\manM^\times = \manM^r$, and let $\Delta : \manM \hookrightarrow \manM^r$ be the diagonal map $x \mapsto (x, \dots, x)$. Since $\rho^\times$ is surjective (hence transverse to $\Delta_\ast$), the Higgins-Mackenzie pull-back Lie algebroid $\Delta^! \lieA^\times$ of $\lieA^\times$ over $\manM$ along $\Delta$ \cite{Mack05a} is well-defined and satisfies $\Delta^! \lieA^\times \simeq \lieArho$.

\subsection{Comparison between the two Direct Sums}
\label{subsec comparison direct sums}

When $\manM_1 = \cdots = \manM_r = \manM$, Sections~\ref{sec direct sums lie algebroids} and~\ref{sec pull-back module along the anchors} yield two direct-sum Lie algebroids, $\lieAsqc$ over $\manMsqc = \sqcup_{k=1}^{r} \manM$ and $\lieArho$ over $\manM$, together with a large family of morphisms relating their differential calculi to those of the individual factors $\lieA_k$. The purpose of this subsection is to gather all these maps in one place, and to render explicit a few canonical projections, inclusions, and identifications, which have been earlier left implicit. Some diagrams will summarize  the comparison. 

\medskip
Starting first with the kernel-valued differential calculi, we complete the morphisms already constructed in Sections~\ref{subsec differential calculi direct sums} and~\ref{subsec differential calculi direct sum anchors} by making explicit two pairs of canonical maps:

\begin{enumerate}[label=\emph{(\roman*)}]
\item \emph{The canonical direct-sum projections and inclusions:} $\Pi^\lieKernel_{\oplus,k}$ and $I^\lieKernel_{k,\oplus}$ for $\oplus_{k=1}^{r} \Omega^\grast(\lieA_k, \lieL_k) \rightleftarrows \Omega^\grast(\lieA_k, \lieL_k)$ (morphisms of graded differential Lie algebras and $C^\infty(\manM)$-modules), and $\Pi^{\rho, \lieKernel}_{\oplus,k}$ and $I^{\rho, \lieKernel}_{k,\oplus}$ for $\oplus_{k=1}^{r} \Omega^\grast(\lieArho, \lieL_k) \rightleftarrows \Omega^\grast(\lieArho, \lieL_k)$ (morphisms of graded differential $\Omega^\grast(\lieArho)$-modules).
\item \emph{The canonical identifications} $\Phi^\lieKernel_{\vsoplus,\oplus} : \vsoplus_{k=1}^{r} \Omega^\grast(\lieA_k, \lieL_k) \xrightarrow{\simeq} \oplus_{k=1}^{r} \Omega^\grast(\lieA_k, \lieL_k)$ \emph{and its inverse} $\Phi^\lieKernel_{\oplus,\vsoplus}$, sending $\vsoplus_{k=1}^{r} \omega_k$ to $\oplus_{k=1}^{r} \omega_k$ and conversely. They are isomorphisms of graded differential Lie algebras (and of vector spaces), but not of modules, since they intertwine the $C^\infty(\manMsqc)$- and $C^\infty(\manM)$-module structures along the diagonal embedding $\Delta^\infty : C^\infty(\manM) \to C^\infty(\manMsqc)$ via $\Phi^\lieKernel_{\vsoplus,\oplus}(\Delta^\infty(f)\,\omega) = f\,\Phi^\lieKernel_{\vsoplus,\oplus}(\omega)$.
\end{enumerate}

Table~\ref{tab maps kernel} collects all kernel-valued maps together with their main algebraic properties and the places where they are defined.

\begin{table}[ht]
\centering
\small
\begin{tabular}{@{}lll@{}}
\toprule
Map & Properties (graded Lie alg. / diff. / module) & Reference \\
\midrule
$\Pi^\lieKernel_{\vsoplus,k} : \vsoplus_{k=1}^{r} \Omega^\grast(\lieA_k, \lieL_k) \twoheadrightarrow \Omega^\grast(\lieA_k, \lieL_k)$ & surj. GDLA, mod. with $\Pi^\infty_{\vsoplus,k}$ & Prop.~\ref{prop Pi-infinity-sqcup-k Pi-kernel-sqcup-k I-infinity-k-sqcup I-kernel-k-sqcup} \\
$I^\lieKernel_{k,\vsoplus} : \Omega^\grast(\lieA_k, \lieL_k) \hookrightarrow \vsoplus_{k=1}^{r} \Omega^\grast(\lieA_k, \lieL_k)$ & inj. GDLA, mod. with $I^\infty_{k,\vsoplus}$ & Prop.~\ref{prop Pi-infinity-sqcup-k Pi-kernel-sqcup-k I-infinity-k-sqcup I-kernel-k-sqcup} \\
$\Pi^\lieKernel_{\sqcup,k} : \Omega^\grast(\lieAsqc, \lieLsqc) \twoheadrightarrow \Omega^\grast(\lieA_k, \lieL_k)$ & surj. GDLA, mod. with $\Pi^\infty_{\sqcup,k}$ & Prop.~\ref{prop Pi-infinity-sqcup-k Pi-kernel-sqcup-k} \\
$I^\lieKernel_{k,\sqcup} : \Omega^\grast(\lieA_k, \lieL_k) \hookrightarrow \Omega^\grast(\lieAsqc, \lieLsqc)$ & inj. GDLA, mod. with $I^\infty_{k,\sqcup}$ & Prop.~\ref{prop I-infinity-k I-kernel-k-sqcup} \\
$\Pi^\lieKernel_{\sqcup,\vsoplus} : \Omega^\grast(\lieAsqc, \lieLsqc) \xrightarrow{\simeq} \vsoplus_{k=1}^{r} \Omega^\grast(\lieA_k, \lieL_k)$ & iso. GDLA, mod. with $\Pi^\infty_{\sqcup,\vsoplus}$ & \eqref{eq Pi-infinity Pi-kernel-sqcup-vsoplus}, Prop.~\ref{prop direct sum form decomposition global} \\
$I^\lieKernel_{\vsoplus,\sqcup} : \vsoplus_{k=1}^{r} \Omega^\grast(\lieA_k, \lieL_k) \xrightarrow{\simeq} \Omega^\grast(\lieAsqc, \lieLsqc)$ & iso. GDLA, mod. with $I^\infty_{\vsoplus,\sqcup}$ & \eqref{eq I-infinity I-kernel-vsoplus-sqcup}, Prop.~\ref{prop direct sum form decomposition global} \\
\midrule
$\Pi^\lieKernel_{\rho,k} : \Omega^\grast(\lieArho, \lieLrho) \twoheadrightarrow \Omega^\grast(\lieArho, \lieL_k)$ & surj. GDLA, $\Omega^\grast(\lieArho)$-mod. & Sect.~\ref{subsec differential calculi direct sum anchors} \\
$\Pi^\lieKernel_{\rho,\oplus} : \Omega^\grast(\lieArho, \lieLrho) \xrightarrow{\simeq} \oplus_{k=1}^{r} \Omega^\grast(\lieArho, \lieL_k)$ & iso. GDLA, $\Omega^\grast(\lieArho)$-mod. & Sect.~\ref{subsec differential calculi direct sum anchors} \\
$\Pi^\lieKernel_{\oplus,k}$, $I^\lieKernel_{k,\oplus} : \oplus_{k=1}^{r} \Omega^\grast(\lieA_k, \lieL_k) \rightleftarrows \Omega^\grast(\lieA_k, \lieL_k)$ & canonical surj. / inj. GDLA, $C^\infty(\manM)$-mod. & above \\
$\Pi^{\rho, \lieKernel}_{\oplus,k}$, $I^{\rho, \lieKernel}_{k,\oplus} : \oplus_{k=1}^{r} \Omega^\grast(\lieArho, \lieL_k) \rightleftarrows \Omega^\grast(\lieArho, \lieL_k)$ & canonical surj. / inj. GDLA, $\Omega^\grast(\lieArho)$-mod. & above \\
$\Phi^\lieKernel_{\sqcup,\rho} : \Omega^\grast(\lieAsqc, \lieLsqc) \hookrightarrow \Omega^\grast(\lieArho, \lieLrho)$ & inj. GDLA & Prop.~\ref{prop Phi-ker-sqcup-rho} \\
$\Phi^\lieKernel_{k,\rho} : \Omega^\grast(\lieA_k, \lieL_k) \hookrightarrow \Omega^\grast(\lieArho, \lieLrho)$ & inj. GDLA, $C^\infty(\manM)$-mod., with $\Phi^\infty_{k,\rho}$ & Prop.~\ref{prop Phi-infinity-k-rho Phi-ker-k-rho Phi-ker-oplus-rho} \\
$\Phi^\lieKernel_{\oplus,\rho} : \oplus_{k=1}^{r} \Omega^\grast(\lieA_k, \lieL_k) \hookrightarrow \Omega^\grast(\lieArho, \lieLrho)$ & inj. GDLA, $C^\infty(\manM)$-mod. & Prop.~\ref{prop Phi-infty-oplus-rho Phi-lieKernel-oplus-rho} \\
$\boldnabla^{\lieKernel, k} : \Omega^\grast(\lieArho, \lieLrho) \twoheadrightarrow \Omega^\grast(\lieA_k, \lieL_k)$ & surj. GLA, mod. with $\boldnabla^{\infty, k}$ (not diff. in gen., $\nabla$-dep.) & Sect.~\ref{subsec differential calculi direct sum anchors} \\
$\Phi^\lieKernel_{\vsoplus,\oplus}$, $\Phi^\lieKernel_{\oplus,\vsoplus} : \vsoplus_{k=1}^{r} \Omega^\grast(\lieA_k, \lieL_k) \rightleftarrows \oplus_{k=1}^{r} \Omega^\grast(\lieA_k, \lieL_k)$ & iso. GDLA (intertwining mod. via $\Delta^\infty$) & above \\
\bottomrule
\end{tabular}
\caption{Summary of morphisms between kernel-valued differential calculi (GDLA: graded differential Lie algebra, GLA: graded Lie algebra).}
\label{tab maps kernel}
\end{table}

All these maps fit into the global diagram \eqref{eq diagram}, where the bottom-left part isolates the disjoint-union construction of Section~\ref{subsec differential calculi direct sums} and the top row displays the direct sum along the anchors of Section~\ref{subsec differential calculi direct sum anchors}.

\begin{equation}
\label{eq diagram}
\begin{tikzcd}[column sep=45pt,  row sep=35pt]
\oplus_{k=1}^{r} \Omega^\grast(\lieA_k, \lieL_k)
\arrow[dd, hook, two heads, "\Phi^\lieKernel_{\oplus,\vsoplus}", shift left=0.5ex]
\arrow[dr, two heads, "\Pi^\lieKernel_{\oplus,k}", shift left=0.5ex]
\arrow[rr, hook, "\Phi^\lieKernel_{\oplus,\rho}"]
&
&
\Omega^\grast(\lieArho, \lieLrho)
\arrow[r, hook, two heads, "\Pi^\lieKernel_{\rho, \oplus}"]
\arrow[rd, two heads, "\Pi^\lieKernel_{\rho,k}"']
\arrow[ld, two heads, "\boldnabla^{\lieKernel, k}", shift left=0.5ex]
&
\oplus_{k=1}^r \Omega^\grast(\lieArho, \lieL_k)
\arrow[d, two heads, "\Pi^{\rho, \lieKernel}_{\oplus,k}", shift left=0.5ex]
\\
&
\Omega^\grast(\lieA_k, \lieL_k)
\arrow[ul, hook, "I^\lieKernel_{k,\oplus}", shift left=0.5ex]
\arrow[dl, hook, "I^\lieKernel_{k,\vsoplus}", shift left=0.5ex]
\arrow[rd, hook, "I^\lieKernel_{k,\sqcup}"{xshift=-0.8ex}, shift left=0.5ex]
\arrow[ur, hook, "\Phi^\lieKernel_{k,\rho}", shift left=0.5ex]
&
&
\Omega^\grast(\lieArho, \lieL_k)
\arrow[u, hook, "I^{\rho, \lieKernel}_{k,\oplus}", shift left=0.5ex]
\\
\vsoplus_{k=1}^{r} \Omega^\grast(\lieA_k, \lieL_k)
\arrow[uu, hook, two heads, "\Phi^\lieKernel_{\vsoplus,\oplus}", shift left=0.5ex]
\arrow[ur, two heads, "\Pi^\lieKernel_{\vsoplus,k}", shift left=0.5ex]
\arrow[rr, hook, two heads, "I^\lieKernel_{\vsoplus,\sqcup}", shift left=0.5ex]
&
&
\Omega^\grast(\lieAsqc, \lieLsqc)
\arrow[lu, two heads, "\Pi^\lieKernel_{\sqcup,k}"{yshift=0.8ex}, shift left=0.5ex]
\arrow[ll, hook, two heads, "\Pi^\lieKernel_{\sqcup,\vsoplus}", shift left=0.5ex]
\arrow[uu, hook, "\Phi^\lieKernel_{\sqcup,\rho}"]
&
\end{tikzcd}
\end{equation}

The structural properties of diagram~\eqref{eq diagram} can be read off in four parts:
\begin{enumerate}[label=\emph{(\roman*)}]
\item \emph{The disjoint-union triangle:} Isolating the lower triangle of \eqref{eq diagram} gives
\begin{equation}
\label{eq small diagram}
\begin{tikzcd}[column sep=45pt, row sep=35pt]
&
\Omega^\grast(\lieA_k, \lieL_k)
\arrow[dl, hook, "I^\lieKernel_{k,\vsoplus}", shift left=0.5ex]
\arrow[rd, hook, "I^\lieKernel_{k,\sqcup}"{xshift=-0.8ex}, shift left=0.5ex]
&
\\
\vsoplus_{k=1}^{r} \Omega^\grast(\lieA_k, \lieL_k)
\arrow[ur, two heads, "\Pi^\lieKernel_{\vsoplus,k}", shift left=0.5ex]
\arrow[rr, hook, two heads, "I^\lieKernel_{\vsoplus,\sqcup}", shift left=0.5ex]
&
&
\Omega^\grast(\lieAsqc, \lieLsqc)
\arrow[lu, two heads, "\Pi^\lieKernel_{\sqcup,k}"{yshift=0.8ex}, shift left=0.5ex]
\arrow[ll, hook, two heads, "\Pi^\lieKernel_{\sqcup,\vsoplus}", shift left=0.5ex]
\end{tikzcd}
\end{equation}
This triangle commutes in both directions, namely $I^\lieKernel_{k,\sqcup} = I^\lieKernel_{\vsoplus,\sqcup} \circ I^\lieKernel_{k,\vsoplus}$ and $\Pi^\lieKernel_{\sqcup,k} = \Pi^\lieKernel_{\vsoplus,k} \circ \Pi^\lieKernel_{\sqcup,\vsoplus}$, with $\Pi^\lieKernel_{\sqcup,\vsoplus}$ and $I^\lieKernel_{\vsoplus,\sqcup}$ mutually inverse (Prop.~\ref{prop direct sum form decomposition global}) and $\Pi^\lieKernel_{\sqcup,k} \circ I^\lieKernel_{k,\sqcup} = \Pi^\lieKernel_{\vsoplus,k} \circ I^\lieKernel_{k,\vsoplus} = \Id_{\Omega^\grast(\lieA_k, \lieL_k)}$.

\item \emph{Commutativity of the central square:} The square formed by $\vsoplus_{k=1}^{r} \Omega^\grast(\lieA_k, \lieL_k)$, $\Omega^\grast(\lieAsqc, \lieLsqc)$, $\Omega^\grast(\lieArho, \lieLrho)$, and $\oplus_{k=1}^{r} \Omega^\grast(\lieA_k, \lieL_k)$ commutes strictly. Indeed, for any $\vsoplus_{k=1}^{r} \omega_k \in \vsoplus_{k=1}^{r} \Omega^p(\lieA_k, \lieL_k)$ and any $\kX_1, \dots, \kX_p \in \lieArho$, using $\pi^\lieAlgd_k \circ i_{\lieArho} = \pi^\lieAlgd_{\rho,k}$, the definition of $\kerisocup_\lieL$, and \eqref{eq Phiker-oplus-rho-formula}, both compositions $\Phi^\lieKernel_{\sqcup,\rho} \circ I^\lieKernel_{\vsoplus,\sqcup}$ and $\Phi^\lieKernel_{\oplus,\rho} \circ \Phi^\lieKernel_{\vsoplus,\oplus}$ evaluate to $\oplus_{k=1}^{r} \omega_k(\pi^\lieAlgd_{\rho,k}(\kX_1), \dots, \pi^\lieAlgd_{\rho,k}(\kX_p))$. Consequently, $\Phi^\lieKernel_{k,\rho} = \Phi^\lieKernel_{\oplus,\rho} \circ I^\lieKernel_{k,\oplus} = \Phi^\lieKernel_{\sqcup,\rho} \circ I^\lieKernel_{k,\sqcup}$ also commutes.

\item \emph{The right-hand splitting:} The isomorphism $\Pi^\lieKernel_{\rho,\oplus}$ decomposes $\Omega^\grast(\lieArho, \lieLrho)$ along the summands of $\lieLrho$, with $\Pi^\lieKernel_{\rho,k} = \Pi^{\rho, \lieKernel}_{\oplus,k} \circ \Pi^\lieKernel_{\rho,\oplus}$. Composing with $\Phi^\lieKernel_{k,\rho}$ yields $\Pi^\lieKernel_{\rho,\ell} \circ \Phi^\lieKernel_{k,\rho} = 0$ for $\ell \neq k$, while $\Pi^\lieKernel_{\rho,k} \circ \Phi^\lieKernel_{k,\rho} : \Omega^\grast(\lieA_k, \lieL_k) \to \Omega^\grast(\lieArho, \lieL_k)$ is simply the pull-back along $\pi^\lieAlgd_{\rho,k} : \lieArho \to \lieA_k$.

\item \emph{The connection-dependent return maps:} Because $\pi^\lieAlgd_{\rho,k} \circ \nabla^{k,\rho} = \Id_{\lieA_k}$ and $\pi^\lieKernel_{\rho,k} \circ i^\lieKernel_{\ell,\rho} = \delta_{k\ell} \Id_{\lieL_k}$, the map $\boldnabla^{\lieKernel, k}$ satisfies $\boldnabla^{\lieKernel, k} \circ \Phi^\lieKernel_{\ell,\rho} = \delta_{k\ell} \Id_{\Omega^\grast(\lieA_k, \lieL_k)}$ and hence $\boldnabla^{\lieKernel, k} \circ \Phi^\lieKernel_{\oplus,\rho} = \Pi^\lieKernel_{\oplus,k}$ independently of the auxiliary connections $\nabla^j$. On general forms in $\Omega^\grast(\lieArho, \lieLrho)$, however, $\boldnabla^{\lieKernel, k}$ depends on these connections and does not commute with the differentials.
\end{enumerate}

The commutativity of the central square in \eqref{eq diagram} directly clarifies the relation between the two direct-sum constructions at the level of forms. Since $\Phi^\lieKernel_{\sqcup,\rho} \circ I^\lieKernel_{\vsoplus,\sqcup} = \Phi^\lieKernel_{\oplus,\rho} \circ \Phi^\lieKernel_{\vsoplus,\oplus}$ and both $I^\lieKernel_{\vsoplus,\sqcup}$ and $\Phi^\lieKernel_{\vsoplus,\oplus}$ are isomorphisms, the subalgebra of decomposable forms (Def.~\ref{def decomposable forms}) coincides with $\im \Phi^\lieKernel_{\sqcup,\rho}$. In other words, $\Omega^\grast(\lieAsqc, \lieLsqc)$ embeds injectively into $\Omega^\grast(\lieArho, \lieLrho)$ precisely as the decomposable forms, whereas the failure of $\Phi^\lieKernel_{\sqcup,\rho}$ to be surjective accounts for the non-decomposable forms that carry the off-diagonal degrees of freedom (such as the mixing scalar fields $\tau_k^\ell$, $k \neq \ell$, of generalized connections on $\lieArho$).

\medskip
Secondly, for the scalar-valued differential calculi, the disjoint-union side is completely parallel to the kernel-valued case: the maps $\Pi^\infty_{\vsoplus,k}$, $I^\infty_{k,\vsoplus}$, $\Pi^\infty_{\sqcup,k}$, $I^\infty_{k,\sqcup}$, $\Pi^\infty_{\sqcup,\vsoplus}$, and $I^\infty_{\vsoplus,\sqcup}$ are all morphisms of graded-commutative associative differential algebras (Props.~\ref{prop Pi-infinity-sqcup-k Pi-kernel-sqcup-k I-infinity-k-sqcup I-kernel-k-sqcup}, \ref{prop Pi-infinity-sqcup-k Pi-kernel-sqcup-k}, \ref{prop I-infinity-k I-kernel-k-sqcup}, and~\ref{prop direct sum form decomposition global}), they satisfy the exact scalar-valued counterpart of the commutative triangle \eqref{eq small diagram}, and they intertwine the graded module structures of the corresponding kernel-valued maps. On the $\lieArho$ side, we have $\Phi^\infty_{k,\rho}$, $\Phi^\infty_{\oplus,\rho}$ (Props.~\ref{prop Phi-infinity-k-rho Phi-ker-k-rho Phi-ker-oplus-rho} and~\ref{prop Phi-infty-oplus-rho Phi-lieKernel-oplus-rho}), and $\boldnabla^{\infty,k}$ (Section~\ref{subsec differential calculi direct sum anchors}), together with the canonical direct-sum maps $\Pi^\infty_{\oplus,k}$, $I^\infty_{k,\oplus}$ on $\oplus_{k=1}^{r} \Omega^\grast(\lieA_k)$ and the canonical graded-commutative differential algebra isomorphisms $\Phi^\infty_{\vsoplus,\oplus} : \vsoplus_{k=1}^{r} \Omega^\grast(\lieA_k) \xrightarrow{\simeq} \oplus_{k=1}^{r} \Omega^\grast(\lieA_k)$ and $\Phi^\infty_{\oplus,\vsoplus}$ (intertwining the $C^\infty(\manMsqc)$- and $C^\infty(\manM)$-module structures along $\Delta^\infty$).

Three structural differences, however, prevent a full counterpart of diagram~\eqref{eq diagram} for scalar-valued forms:
\begin{enumerate}[label=\emph{(\roman*)}]
\item \emph{Absence of a GCDA morphism $\Phi^\infty_{\sqcup,\rho}$:} Unlike $\Phi^\lieKernel_{\sqcup,\rho}$ in Prop.~\ref{prop Phi-ker-sqcup-rho}, there is no canonical symmetric GCDA morphism $\Omega^\grast(\lieAsqc) \to \Omega^\grast(\lieArho)$ from Corollary~\ref{corollary Phi differential structures}, because no symmetric associative algebra morphism $C^\infty(\manMsqc) \to C^\infty(\manM)$ satisfies both Hyp.~\ref{hyp diff calculi 1} (with $\Delta^\infty$) and Hyp.~\ref{hyp diff calculi 3}(a). (Using the non-multiplicative summation map $\Sigma(\vsoplus_{k=1}^{r} f_k) = \sum_{k=1}^{r} f_k$ yields only the non-multiplicative differential map $\Phi^\infty_{\oplus,\rho} \circ \Phi^\infty_{\vsoplus,\oplus} \circ \Pi^\infty_{\sqcup,\vsoplus}$.)

\item \emph{Non-multiplicativity and non-injectivity of $\Phi^\infty_{\oplus,\rho}$:} Whereas each $\Phi^\infty_{k,\rho}$ is an injective GCDA morphism, their sum $\Phi^\infty_{\oplus,\rho}(\oplus_{k=1}^{r} \alpha_k) = \sum_{k=1}^{r} \Phi^\infty_{k,\rho}(\alpha_k)$ is only a morphism of graded differential $C^\infty(\manM)$-modules for $r \geq 2$ (it is neither an algebra morphism nor injective, already in degree $0$ where $\Phi^\infty_{\oplus,\rho}(\oplus_{k=1}^{r} f_k) = \sum_{k=1}^{r} f_k$). Moreover, unlike the kernel-valued case, the upper triangle of \eqref{eq diagram infty} does not commute since $\boldnabla^{\infty, k} \circ \Phi^\infty_{\oplus,\rho}(\oplus_{j=1}^{r} \alpha_j) = \alpha_k + \sum_{\ell \neq k} (\nabla^\ell \circ \rho_k)^\ast \alpha_\ell \neq \Pi^\infty_{\oplus,k}(\oplus_{j=1}^{r} \alpha_j)$ in general.

\item \emph{Absence of a right-hand splitting:} Unlike $\lieLrho = \oplus_{k=1}^{r} \lieL_k$, the target algebra $C^\infty(\manM)$ of $\Omega^\grast(\lieArho)$ does not decompose into a direct sum, so there are no scalar-valued counterparts of $\Pi^\lieKernel_{\rho,k}$, $\Pi^\lieKernel_{\rho,\oplus}$, or the right-hand arrows of \eqref{eq diagram}.
\end{enumerate}

Table~\ref{tab maps scalar} and diagram~\eqref{eq diagram infty} summarize the scalar-valued morphisms that do exist and highlight these differences.

\begin{table}[ht]
\centering
\small
\begin{tabular}{@{}lll@{}}
\toprule
Map & Properties (graded-comm. assoc. alg. / diff. / mod.) & Reference \\
\midrule
$\Pi^\infty_{\vsoplus,k} : \vsoplus_{k=1}^{r} \Omega^\grast(\lieA_k) \twoheadrightarrow \Omega^\grast(\lieA_k)$ & surj. GCDA & Prop.~\ref{prop Pi-infinity-sqcup-k Pi-kernel-sqcup-k I-infinity-k-sqcup I-kernel-k-sqcup} \\
$I^\infty_{k,\vsoplus} : \Omega^\grast(\lieA_k) \hookrightarrow \vsoplus_{k=1}^{r} \Omega^\grast(\lieA_k)$ & inj. GCDA & Prop.~\ref{prop Pi-infinity-sqcup-k Pi-kernel-sqcup-k I-infinity-k-sqcup I-kernel-k-sqcup} \\
$\Pi^\infty_{\sqcup,k} : \Omega^\grast(\lieAsqc) \twoheadrightarrow \Omega^\grast(\lieA_k)$ & surj. GCDA & Prop.~\ref{prop Pi-infinity-sqcup-k Pi-kernel-sqcup-k} \\
$I^\infty_{k,\sqcup} : \Omega^\grast(\lieA_k) \hookrightarrow \Omega^\grast(\lieAsqc)$ & inj. GCDA & Prop.~\ref{prop I-infinity-k I-kernel-k-sqcup} \\
$\Pi^\infty_{\sqcup,\vsoplus} : \Omega^\grast(\lieAsqc) \xrightarrow{\simeq} \vsoplus_{k=1}^{r} \Omega^\grast(\lieA_k)$ & iso. GCDA & \eqref{eq Pi-infinity Pi-kernel-sqcup-vsoplus}, Prop.~\ref{prop direct sum form decomposition global} \\
$I^\infty_{\vsoplus,\sqcup} : \vsoplus_{k=1}^{r} \Omega^\grast(\lieA_k) \xrightarrow{\simeq} \Omega^\grast(\lieAsqc)$ & iso. GCDA & \eqref{eq I-infinity I-kernel-vsoplus-sqcup}, Prop.~\ref{prop direct sum form decomposition global} \\
\midrule
$\Pi^\infty_{\oplus,k}$, $I^\infty_{k,\oplus} : \oplus_{k=1}^{r} \Omega^\grast(\lieA_k) \rightleftarrows \Omega^\grast(\lieA_k)$ & canonical surj. / inj. GCDA, $C^\infty(\manM)$-mod. & above \\
$\Phi^\infty_{k,\rho} : \Omega^\grast(\lieA_k) \hookrightarrow \Omega^\grast(\lieArho)$ & inj. GCDA, $C^\infty(\manM)$-mod. & Prop.~\ref{prop Phi-infinity-k-rho Phi-ker-k-rho Phi-ker-oplus-rho} \\
$\Phi^\infty_{\oplus,\rho} : \oplus_{k=1}^{r} \Omega^\grast(\lieA_k) \to \Omega^\grast(\lieArho)$ & graded diff. $C^\infty(\manM)$-mod. (not alg., not inj.) & Prop.~\ref{prop Phi-infty-oplus-rho Phi-lieKernel-oplus-rho} \\
$\boldnabla^{\infty, k} : \Omega^\grast(\lieArho) \twoheadrightarrow \Omega^\grast(\lieA_k)$ & surj. GCA, $C^\infty(\manM)$-mod. (not diff. in gen., $\nabla$-dep.) & Sect.~\ref{subsec differential calculi direct sum anchors} \\
$\Phi^\infty_{\vsoplus,\oplus}$, $\Phi^\infty_{\oplus,\vsoplus} : \vsoplus_{k=1}^{r} \Omega^\grast(\lieA_k) \rightleftarrows \oplus_{k=1}^{r} \Omega^\grast(\lieA_k)$ & iso. GCDA (intertwining mod. via $\Delta^\infty$) & above \\
\bottomrule
\end{tabular}
\caption{Summary of morphisms between scalar-valued differential calculi (GCDA: graded-commutative associative differential algebra, GCA: graded-commutative associative algebra).}
\label{tab maps scalar}
\end{table}

\begin{equation}
\label{eq diagram infty}
\begin{tikzcd}[column sep=45pt,  row sep=35pt]
\oplus_{k=1}^{r} \Omega^\grast(\lieA_k)
\arrow[dd, hook, two heads, "\Phi^\infty_{\oplus,\vsoplus}", shift left=0.5ex]
\arrow[dr, two heads, "\Pi^\infty_{\oplus,k}", shift left=0.5ex]
\arrow[rr, "\Phi^\infty_{\oplus,\rho}"]
&
&
\Omega^\grast(\lieArho)
\arrow[ld, two heads, "\boldnabla^{\infty, k}", shift left=0.5ex]
\\
&
\Omega^\grast(\lieA_k)
\arrow[ul, hook, "I^\infty_{k,\oplus}", shift left=0.5ex]
\arrow[dl, hook, "I^\infty_{k,\vsoplus}", shift left=0.5ex]
\arrow[rd, hook, "I^\infty_{k,\sqcup}"{xshift=-0.8ex}, shift left=0.5ex]
\arrow[ur, hook, "\Phi^\infty_{k,\rho}", shift left=0.5ex]
&
\\
\vsoplus_{k=1}^{r} \Omega^\grast(\lieA_k)
\arrow[uu, hook, two heads, "\Phi^\infty_{\vsoplus,\oplus}", shift left=0.5ex]
\arrow[ur, two heads, "\Pi^\infty_{\vsoplus,k}", shift left=0.5ex]
\arrow[rr, hook, two heads, "I^\infty_{\vsoplus,\sqcup}", shift left=0.5ex]
&
&
\Omega^\grast(\lieAsqc)
\arrow[lu, two heads, "\Pi^\infty_{\sqcup,k}"{yshift=0.8ex}, shift left=0.5ex]
\arrow[ll, hook, two heads, "\Pi^\infty_{\sqcup,\vsoplus}", shift left=0.5ex]
\end{tikzcd}
\end{equation}

\subsection{Link with Derivation-based NCG}
\label{subsec link derivation based ncg}

As explained in the Introduction, the present work initiates the Lie-algebroid counterpart of the direct-sum step in the derivation-based NCG program of \cite{MassNieu21a}. In the present section we compare the two frameworks. The direct sum decomposition of differential calculi in \cite[Prop.~11]{MassNieu21a} has already been compared with Prop.~\ref{prop direct sum form decomposition global} in Section~\ref{subsec differential calculi direct sums}. Comparing other elements of the constructions reveals that, beyond the freedom to choose arbitrary Lie algebras $\kg_k$ instead of matrix algebras, the two frameworks differ in both fundamental geometric and phenomenological ways.

\smallskip
These differences come from the order in which internal algebra and space-time geometry are combined. In derivation-based NCG \cite{MassNieu21a}, one first analyzes the purely algebraic direct sum $\algA = \oplus_{k=1}^{r} M_{n_k}(\bbC)$ and only afterwards incorporates space-time geometry by forming the almost-commutative algebra by the tensor product $C^\infty(\manM) \otimes \algA \simeq \oplus_{k=1}^{r} (C^\infty(\manM) \otimes M_{n_k}(\bbC))$. Because the tensor product distributes over the direct sum, the center splits into $r$ copies of $C^\infty(\manM)$, $Z(C^\infty(\manM) \otimes \algA) \simeq \oplus_{k=1}^{r} C^\infty(\manM) \simeq C^\infty(\manMsqc)$. This provides orthogonal central idempotents that force every algebraic and differential geometric structure to decouple along the summands. Consequently, the construction of \cite{MassNieu21a} is structurally the counterpart of our disjoint union direct sum $\lieAsqc$ (Section~\ref{sec direct sums lie algebroids}). On the contrary, in the transitive Lie algebroid framework, space-time geometry (encoded in the anchor $\rho$) and internal gauge symmetry (encoded in the kernel $\lieL$) are linked together from the very beginning within a single short exact sequence over $\manM$. Requiring a common space-time manifold $\manM$ for the definition of $\lieArho$ removes the orthogonal central idempotents and leaves a single function algebra $C^\infty(\manM)$, which prevents automatic decoupling and allows structures that have no counterpart in \cite{MassNieu21a}.

\smallskip
This structural discrepancy is also reflected in the Yang--Mills--Higgs Lagrangian, particularly in the scalar sector and its phenomenological implications. In \cite{MassNieu21a}, every noncommutative connection, its curvature, the metric, the Hodge star operator, and the resulting action functional split completely into independent contributions from each matrix summand (see \cite[Props.~12 and~13 and Eq.~(3.5)]{MassNieu21a}). In particular, the scalar Higgs fields remain strictly confined within each individual factor $M_{n_k}(\bbC)$, and no interaction term mixes distinct Lie algebra summands. In our direct sum along the anchors $\lieArho$, although every ordinary connection still decomposes along the $\lieA_k$'s, a generalized connection $\homegarho$ involves an arbitrary $C^\infty(\manM)$-linear endomorphism $\tau$ of $\lieLrho = \oplus_{k=1}^{r} \lieL_k$. Because $\lieLrho$ is a module over a single copy of $C^\infty(\manM)$ rather than $C^\infty(\manMsqc)$, the off-diagonal blocks $\tau_k^\ell : \lieL_k \to \lieL_\ell$ ($k \neq \ell$, locally represented by scalar fields $B_k^\ell$) are not forced to vanish. As shown in Section~\ref{subsec gauge theories direct sums anchors}, these off-diagonal Higgs type fields generate mixed covariant kinetic terms together with new commutator-type contributions to the quartic scalar potential, which leads to new possibilities for vacuum configurations and spontaneous symmetry breaking patterns that couple distinct gauge sectors directly at the direct sum level.

\smallskip
A further geometric difference concerns global topology. Forming the tensor product $C^\infty(\manM) \otimes \algA$ in \cite{MassNieu21a} corresponds geometrically to working with a trivial principal gauge bundle $\manM \times G$, and modules of the form $C^\infty(\manM) \otimes M$ induced from finite-dimensional $\algA$-modules $M$ correspond to globally trivial vector bundles $\manM \times \bbC^{n_k}$. Transitive Lie algebroids, and in particular Atiyah Lie algebroids (Section~\ref{sec atiyah lie algebroids}), naturally accommodate principal fiber bundles $\manP \to \manM$ and associated vector bundles $\manE \to \manM$ of arbitrary global topology, so that non-trivial transition functions and topological sectors are built directly into the formalism. Even if one replaces $C^\infty(\manM) \otimes M_{n_k}(\bbC)$ in derivation-based NCG by algebras of endomorphisms $\Gamma(\End(\manE_k))$ of non-trivial vector bundles as in \cite{Mass99a, LazzMass12a}, taking their direct sum still splits the center into $r$ copies of $C^\infty(\manM)$, so the decoupling mechanism of $\lieAsqc$ persists.

\smallskip
The two frameworks also differ in their treatment of matter fields and metrics. In \cite{MassNieu21a}, left modules over $\algA = \oplus_{k=1}^{r} M_{n_k}(\bbC)$ are necessarily direct sums $\oplus_{k=1}^{r} (\bbC^{n_k} \otimes \bbC^{\alpha_k})$ of fundamental representations, so matter fields decouple across the summands and cannot transform simultaneously under two distinct gauge factors. By contrast, representations of $\lieArho$ encompass both inner-decomposable bundles $\manE = \oplus_{k=1}^{r} \manE_k$ (the geometric counterpart of NCG modules) and inner-factorizable bundles $\manE = (\otimes_{k=1}^{r} \manE_k) \otimes \manF$ (Sections~\ref{subsec representations direct sum anchors} and~\ref{sec atiyah lie algebroids}), which directly describe matter multiplets charged under several gauge groups simultaneously, as needed in models of particle physics. Likewise, whereas the metric on $\der(\algA)$ in \cite{MassNieu21a} is fixed on each factor by the matrix trace, the inner-decomposable metrics $\hgrho$ on $\lieArho$ (Section~\ref{subsec metrics direct sum anchors}) allow flexible choices of inner metrics on arbitrary Lie algebras $\kg_k$, providing independent gauge coupling constants and relative normalizations for the scalar sectors. Finally, in \cite{MassNieu21a}, mixing between different summands of $\algA$ appears only at the second step of the program, when $\algA$ is embedded into a larger algebra $\algB$ via $\phi : \algA \hookrightarrow \algB$. Because mixing scalar degrees of freedom already arise in $\lieArho$ at the first step, extending $\phi$-compatibility to embeddings of transitive Lie algebroids will lead to richer relations between inherited and newly generated fields. This last point will be treated in a forthcoming paper.

\appendix

\section{Hodge Star Operators and Block Decomposition of the Metric}
\label{subsec hodge star operators and block decomposition of the metric}

Let $E$ be an oriented vector space of dimension $n$ equipped with a real non-degenerate symmetric bilinear form $h : E \times E \to \bbR$. Let $\{e_a\}_{a}$ be an oriented basis of $E$ and $\{\theta^a\}_{a}$ its dual basis in the dual vector space $E^\ast$. Let $(h_{ab})$ be the matrix of $h$ in this basis and $(h^{ab})$ its inverse matrix. Denote by $|h| \defeq |\det(h_{ab})|$ the absolute value of the determinant of $(h_{ab})$.

Let us consider the graded vector space $\exter^\grast E^\ast$. Let $\vol \defeq \sqrt{|h|} \theta^1 \ordwedge \cdots \ordwedge \theta^n$. We define a scalar product $\langle -, - \rangle$ on $\exter^\grast E^\ast$ as follows. Let $\alpha \in \exter^p E^\ast$ and $\beta \in \exter^q E^\ast$. Then $\langle \alpha, \beta \rangle \defeq 0$ when $p \neq q$. For $p=q$, write $\alpha = \tfrac{1}{p!} \alpha_{a_1 \dots a_p} \theta^{a_1} \ordwedge \cdots \ordwedge \theta^{a_p}$ and $\beta = \tfrac{1}{p!} \beta_{b_1 \dots b_p} \theta^{b_1} \ordwedge \cdots \ordwedge \theta^{b_p}$, and then let $\langle \alpha, \beta \rangle \defeq  \tfrac{1}{p!} h^{a_1 b_1} \cdots h^{a_p b_p} \alpha_{a_1 \dots a_p} \beta_{b_1 \dots b_p}$. We use the notation $|\alpha|^2 = \langle \alpha, \alpha \rangle$.

The Hodge star operator $\hodgeast : \exter^p E^\ast \to \exter^{n-p} E^\ast$ applied on $\beta \in \exter^p E^\ast$ is defined as the unique $\hodgeast \beta \in \exter^{n-p} E^\ast$ such that  $\alpha \ordwedge \hodgeast \beta = \langle \alpha, \beta \rangle \vol$ for any $\alpha \in \exter^p E^\ast$. One then has $\hodgeast \beta = \tfrac{\sqrt{|h|}}{p! (n-p)!} \beta^{b_1 \dots b_p} \epsilon_{b_1 \dots b_p b_{p+1} \dots b_n} \theta^{b_{p+1}} \ordwedge \cdots \ordwedge \theta^{b_n}$ with $\beta^{b_1 \dots b_p} = h^{a_1 b_1} \cdots h^{a_p b_p} \beta_{a_1 \dots a_p}$.

Suppose $E = \oplus_{k=1}^{r} E_k$ is an orthogonal decomposition with $\dim E_k = n_k$ (and so $n = \sum_{k=1}^{r} n_k$), where each $E_k$ is equipped with an orientation compatible with that of $E$. Then, for any $k$, $h$ induces a non-degenerate symmetric bilinear form $h_k$ on $E_k$, as a matrix, $(h^{ab})$ is block diagonal, and the graded vector space decomposes as $\exter^\grast E^\ast = \otimes_{k=1}^{r} \exter^\grast E_k^\ast$ \cite{Greu78a}. 

\begin{lemma}
\label{lem hodge star decomposition}
For any $\alpha = \otimes_{k=1}^{r} \alpha_k \in \exter^p E^\ast$ with $\alpha_k \in \exter^{p_k} E_k^\ast$ and $\sum_{k=1}^{r} p_k = p$, we have
\begin{align*}
\hodgeast \alpha 
&=
(-1)^\sigma (\hodgeast[1] \alpha_1) \ordwedge \cdots \ordwedge (\hodgeast[r] \alpha_r)
\end{align*}
with $\sigma \defeq \sum_{\ell < k} p_k(n_\ell - p_\ell)$, where $\hodgeast[k]$ is the Hodge star operator on $\exter^\grast E_k^\ast$ defined by $h_k$.
\end{lemma}

\begin{proof}
We use the defining relation for $\hodgeast$ and the $\hodgeast[k]$'s. First, notice that $\vol = \ordwedge_{k=1}^{r} \vol_k$ by the matrix decomposition of $(h^{ab})$, where $\vol_k$ is the volume form in $\exter^{n_k} E_k^\ast$. Second, for any $\alpha = \otimes_{k=1}^{r} \alpha_k, \beta = \otimes_{k=1}^{r} \beta_k \in \exter^p E^\ast$, $\langle \alpha, \beta \rangle = \prod_{k=1}^{r} \langle \alpha_k, \beta_k \rangle_k$ where $\langle -, - \rangle_k$ is the scalar product on $\exter^\grast E_k^\ast$ defined by $h_k$. With the same notation, one has
\begin{align*}
\alpha \ordwedge (\hodgeast[1] \beta_1) \ordwedge \cdots \ordwedge (\hodgeast[r] \beta_r)
&=
(\alpha_1 \ordwedge \cdots \ordwedge \alpha_r) \ordwedge (\hodgeast[1] \beta_1) \ordwedge \cdots \ordwedge (\hodgeast[r] \beta_r)
\\
&= (-1)^{p_r \sum_{k<r} (n_k - p_k)} \alpha_1 \ordwedge \cdots \ordwedge \alpha_{r-1} \ordwedge (\hodgeast[1] \beta_1) \ordwedge \cdots \ordwedge \alpha_r \ordwedge (\hodgeast[r] \beta_r)
\\
&= (-1)^{p_r \sum_{k<r} (n_k - p_k)} \langle \alpha_r, \beta_r \rangle_r \alpha_1 \ordwedge \cdots \ordwedge \alpha_{r-1} \ordwedge (\hodgeast[1] \beta_1) \ordwedge \cdots \ordwedge (\hodgeast[r-1] \beta_{r-1}) \ordwedge \vol_r
\end{align*}
We can repeat the displacement of the $\alpha_k$'s to the right, and we get
\begin{align*}
\alpha \ordwedge (\hodgeast[1] \beta_1) \ordwedge \cdots \ordwedge (\hodgeast[r] \beta_r)
&=
(-1)^\sigma (\textstyle\prod_{k=1}^{r} \langle \alpha_k, \beta_k \rangle_k) (\ordwedge_{k=1}^{r} \vol_k)
= (-1)^\sigma \langle \alpha, \beta \rangle \vol.
\end{align*}
Moreover, if $\alpha = \otimes_{k=1}^{r} \alpha_k \in \exter^p E^\ast$ has a distinct multi-degree $(q_1, \dots, q_r) \neq (p_1, \dots, p_r)$ with $\sum_{k=1}^{r} q_k = p = \sum_{k=1}^{r} p_k$, then $q_j > p_j$ for at least one index $j$, so $\alpha_j \ordwedge \hodgeast[j] \beta_j \in \exter^{n_j + q_j - p_j} E_j^\ast = \{0\}$ and $\langle \alpha, \beta \rangle = 0$, whence both sides vanish. By linearity, the defining identity holds for every $\alpha \in \exter^p E^\ast$, so that $(-1)^\sigma (\hodgeast[1] \beta_1) \ordwedge \cdots \ordwedge (\hodgeast[r] \beta_r) = \hodgeast \beta$.
\end{proof}

\begin{remark}
In the text, Lemma~\ref{lem hodge star decomposition} is applied in two main settings:
\begin{enumerate}
\item For a single transitive Lie algebroid $\lieA$ (Sec.~\ref{subsec formulation of gauge theories}), the orthogonal block decomposition has two summands $E_0 \oplus E_1$ of dimensions $n_0 = m = \dim \manM$ and $n_1 = n = \dim \kg$. For a form of bidegree $(p_0, p_1) = (r, s)$, the braiding exponent reduces to $\sigma = p_1(n_0 - p_0) = s(m - r)$. Combined with the inner volume form orientation $\omega_{\vol}^\lieL = (-1)^n \sqrt{|h_\loc|}\, \mcf^1 \ordwedge \cdots \ordwedge \mcf^n$ in the mixed basis (since $\mcf^a = \mrA^a - \theta^a$), this yields the total phase factor $(-1)^{n + s(m-r)}$ in \eqref{eq hodge star local}.
\item For the pull-back Lie algebroid $\lieArho$ along the anchors (Sec.~\ref{subsec hodge star direct sum anchors}), the orthogonal block decomposition has $r+1$ summands $E_0 \oplus E_1 \oplus \cdots \oplus E_r$ of dimensions $(n_0, n_1, \dots, n_r) = (m, n_1, \dots, n_r)$. For a mixed-$(p, p_1, \dots, p_r)$-homogeneous form (with $p_0 = p$), splitting the sum $\sigma = \sum_{0 \leq \ell < k \leq r} p_k(n_\ell - p_\ell)$ into $\ell = 0$ and $1 \leq \ell < k \leq r$ gives \eqref{eq sigma braiding rho}:
\begin{equation*}
\sigma = \sum_{k=1}^{r} p_k(m - p) + \sum_{1 \leq \ell < k \leq r} p_k(n_\ell - p_\ell).
\end{equation*}
Combined with the product of inner volume orientations $\prod_{k=1}^{r} (-1)^{n_k} = (-1)^n$ from $\omega_{h_k, \mcf_k} = (-1)^{n_k} \sqrt{|h_k|}\, \mcf_k^1 \ordwedge \cdots \ordwedge \mcf_k^{n_k}$ (where $n = \sum_{k=1}^{r} n_k$), this yields the total phase factor $(-1)^{n + \sigma}$ in \eqref{eq hodge star rho components}.
\end{enumerate}
\end{remark}

\section{Local description of representations}
\label{subsec local description of representations}

In this appendix, we establish the local description of a representation of a transitive Lie algebroid $\lieA$ on a vector bundle $\manE$, together with its behavior under changes of trivialization. We first treat the generic case using adapted common local trivializations of $\lieA$ and $\manE$, and then specialize the construction to the Atiyah Lie algebroid of a principal fiber bundle and its associated vector bundles. The mathematical developments presented here are not new but they have never been presented in a systematic way before in our algebraic approach to Lie algebroids.

\subsection{The generic situation}

Let $\psi \defeq (\hpsi, \tpsi) : (\lieA, \lieL, \manM, \rho, \iota) \to (\kD(\manE), \algA(\manE), \manM, \sigma_\manE, \iota_\manE)$ be a representation of the transitive Lie algebroid $\lieA$ on the vector bundle $\manE \rightarrow \manM$ with typical fiber $\bbC^n$. Consider a local trivialization $(\manU, \Psi, \nabla^0)$ of $\lieA$, with  $\lieA \ni \kX = S(X \oplus a) = \nabla^0_X + \iota \circ \Psi(a)$, that is $\kX \locto X \oplus a$. On the same open subset $\manU$, suppose that we have local trivialization $\Psi_\manE : \Gamma(\manU \times \bbC^n) \to \Gamma(\manE)_{\manU}$ of $\manE$, with $\Psi_\manE(s) = \sigma$.

For any $\gamma \in \lieL$, $\tpsi$ defines the map $\sigma \mapsto \tpsi(\gamma) \sigma$ on $\Gamma(\manE)$. For any $a : \manU \to \kg$ and $s : \manU \to \bbC^n$, let us define $\lambda(a) s \defeq \Psi_\manE^{-1} ( \tpsi \circ \Psi(a) \Psi_\manE(s) )$. Then $(a,s) \mapsto \lambda(a) s$ is $C^\infty(\manU)$-bilinear and is a Lie algebra morphism along $a$. This map depends on $\tpsi$, $\Psi$  and $\Psi_\manE$: it is the representation of the kernel in the given trivializations of $\lieA$ and $\manE$.

Now, the most general local expression for the representation $\hpsi$, with $\Psi_\manE(s) = \sigma$, is then 
\begin{align*}
\hpsi(\nabla^0_X + \iota \circ \Psi(a)) \sigma 
= \hpsi(\nabla^0_X) \sigma + \tpsi(\Psi(a)) \sigma 
&= 
\Psi_\manE( X \cdotaction s + \mrA(X) s + \lambda(a) s)
\end{align*}
where $\mrA$ is a $M_n(\bbC)$-valued $1$-form. The requirement $\hpsi([\kX, \kY]) = [ \hpsi(\kX), \hpsi(\kY) ]$ implies locally
\begin{align}
\label{eq local condition morphism lie algebra representation}
\mrF\ (X, Y) = \dd \mrA (X, Y) + [ \mrA(X), \mrA(Y) ] &= 0,
&
X \cdotaction \lambda(a) - \lambda( X \cdotaction a) + [ \mrA(X), \lambda(a) ] &= 0
\end{align}
for any $X, Y \in \Gamma(T \manU)$ and $a : \manU \to \kg$. In particular, this yields a locally flat background connection.

Consider now a second trivialization $\Psi'_\manE$ of $\manE$ for which $\Psi'_\manE(s') = \sigma$. There is then a smooth map $\tg : \manU \to \GL(n, \bbC)$ such that $s = \tg^{-1} s'$ (that is, $\Psi'_\manE(\tg s) = \Psi_\manE(s)$). One then has $\Psi_\manE( X \cdotaction s + \mrA(X) s + \lambda(a) s) = \Psi'_\manE( X \cdotaction s' + \mrA'(X) s' + \lambda'(a) s')$. The LHS is $\Psi'_\manE( \tg (X \cdotaction s) + \tg \mrA(X) s + \tg \lambda(a) s)$ and the RHS is $\Psi'_\manE( X \cdotaction (\tg s) + \mrA'(X) \tg s + \lambda'(a) \tg s)$, so that $\tg (X \cdotaction s) + \tg \mrA(X) s + \tg \lambda(a) s = X \cdotaction (\tg s) + \mrA'(X) \tg s + \lambda'(a) \tg s$ for any $X$, $a$ and $s$. This implies
\begin{align*}
\lambda'(a) &= \tg \lambda(a) \tg^{-1},
&
\mrA'(X) &= \tg \mrA(X) \tg^{-1} + \tg (X \cdotaction \tg^{-1}).
\end{align*}
Regarding the structure of $\manE$ as a rank-$n$ complex vector bundle, this implies that $\mrA$ is the local expression of a $M_n(\bbC)$-valued connection $1$-form on $\manE$. Its curvature is zero, which implies that there is, at least over a connected and simply connected open subset $\manU$, a smooth map $\tg : \manU \to \GL(n, \bbC)$ such that $\mrA(X) = \tg^{-1} (X \cdotaction \tg)$. Let us consider the trivialization $\Psi'_\manE$ as above, in which one gets $\mrA'(X) = \tg \tg^{-1} (X \cdotaction \tg) \tg^{-1} + \tg (X \cdotaction \tg^{-1}) = 0$. 

From now on, we will use this trivialization on $\manE$, which is then defined by $\hpsi$ and $\nabla^0$ over $\manU$. In that trivialization, the constraint $X \cdotaction \lambda(a) - \lambda( X \cdotaction a) + [ \mrA(X), \lambda(a) ] = 0$ reduces to the fact that the components of $\lambda$ (considered as functions on $\manU$) are constant: this implies that $\lambda$ is a representation of $\kg$ on $\bbC^n$ (no dependency on $x \in \manU$).

We denote by $(\manU, \Psi, \nabla^0, \Psi_\manE)$ the common trivializations of $\lieA$ and $\manE$ for which the local expression of $\psi \defeq (\hpsi, \tpsi)$  takes the form, with $\Psi_\manE(s) = \sigma$,
\begin{align}
\label{eq local hpsi in adapted trivialization}
\hpsi(\nabla^0_X + \iota \circ \Psi(a)) \sigma 
= \hpsi(\nabla^0_X) \sigma + \tpsi(\Psi(a)) \sigma 
= \Psi_\manE(X \cdotaction s + \lambda(a) s)
&\locto  X \cdotaction s + \lambda(a) s
\end{align}
where $\lambda$ is an ordinary representation of $\kg$ on $\bbC^n$.

\medskip
Let us consider a second trivialization $(\manU, \Psi', \nabla'^0)$ of $\lieA$, with $\lieA \ni \kX = S'(X \oplus a') = \nabla'^0_X + \iota \circ \Psi'(a')$, that is $\kX \locto X \oplus a'$. There are then maps $\alpha : \Gamma(\manU \times \kg) \to \Gamma(\manU \times \kg)$ and $\chi \in \Omega^1(\manU) \otimes \kg$ such that $\Psi(a) = \Psi' \circ \alpha(a)$ and $\nabla^0_X = \nabla'^0_X + \iota \circ \Psi' \circ \chi(X)$ (see \cite[Sect.~4.1]{LazzMass12a}). These maps satisfy 
\begin{align}
\label{eq relation alpha chi}
[\alpha(a), \alpha(b)] - \alpha([a,b]) &= 0, 
&
X \cdotaction \alpha(a) - \alpha(X \cdotaction a) + [\chi(X), \alpha(a)] &= 0, 
&
\dd \chi(X, Y) + [\chi(X), \chi(Y)] = 0.
\end{align}

We also have to change the trivialization of $\manE$ to $\Psi'_\manE$ in order to have $\hpsi(\nabla'^0_X + \iota \circ \Psi'(a')) \sigma = \hpsi(\nabla'^0_X) \sigma + \tpsi(\Psi'(a')) \sigma = \Psi'_\manE( X \cdotaction s' + \lambda'(a') s')$ with $\Psi'_\manE(s') = \sigma$ and $\lambda'$ a new constant representation of $\kg$ on $\bbC^n$. Writing $\Psi'_\manE(s') = \Psi_\manE(g s')$ for a smooth map $g : \manU \to \GL(n, \bbC)$ (so $s = g s'$), the relations $\hpsi(\nabla^0_X)\sigma = \hpsi(\nabla'^0_X)\sigma + \tpsi(\Psi'(\chi(X)))\sigma$ and $\tpsi(\Psi(a))\sigma = \tpsi(\Psi'(\alpha(a)))\sigma$ hold if and only if $(g, \lambda')$ solves the two equations
\begin{align*}
\lambda'( \chi(X) ) &= g^{-1} (X \cdotaction g),
&
\lambda'(\alpha(a)) &= g^{-1} \lambda(a) g.
\end{align*}
To construct $(g, \lambda')$ explicitly on a connected and simply connected open subset $\manU$, fix a basepoint $x_0 \in \manU$ and define the constant Lie algebra representation $\lambda' \defeq \lambda \circ \alpha(x_0)^{-1} : \kg \to M_n(\bbC)$. By constancy of $\lambda'$ and the third identity in \eqref{eq relation alpha chi}, the $M_n(\bbC)$-valued $1$-form $\lambda' \circ \chi$ is flat, $\dd(\lambda' \circ \chi) + \tfrac{1}{2} [\lambda' \circ \chi, \lambda' \circ \chi] = 0$. Since $\manU$ is connected and simply connected, there exists a unique smooth map $g : \manU \to \GL(n, \bbC)$ solving $g^{-1}(X \cdotaction g) = \lambda'(\chi(X))$ with $g(x_0) = \bbbone_n$. For any constant $a \in \kg$, differentiating $\phi(x) \defeq g(x) \lambda'(\alpha_x(a)) g(x)^{-1}$ along any $X \in \Gamma(T\manU)$ yields
\begin{equation*}
X \cdotaction \phi = g \big( [\lambda'(\chi(X)), \lambda'(\alpha(a))] + \lambda'(X \cdotaction \alpha(a)) \big) g^{-1} = g\, \lambda'\big([\chi(X), \alpha(a)] + X \cdotaction \alpha(a)\big)\, g^{-1} = 0
\end{equation*}
by the second identity in \eqref{eq relation alpha chi}. Because $\manU$ is connected and $\phi(x_0) = \lambda'(\alpha_{x_0}(a)) = \lambda(a)$, it follows that $\phi(x) = \lambda(a)$ everywhere on $\manU$, that is, $\lambda'(\alpha(a)) = g^{-1} \lambda(a) g$. Setting $\Psi'_\manE(s') \defeq \Psi_\manE(g s')$ therefore produces the desired adapted trivialization.

\medskip
Then, given the representation $\psi \defeq (\hpsi, \tpsi)$, we can consider an (adapted) atlas of common trivializations of $\lieA$ and $\manE$, $(\manU_i, \Psi_i, \nabla_i^0, \Psi_{\manE, i})_{i \in I}$ with $\cup_{i \in I} \manU_i = \manM$. The transition relations between two trivializations $(\manU_i, \Psi_i, \nabla_i^0, \Psi_{\manE, i})$ and $(\manU_j, \Psi_j, \nabla_j^0, \Psi_{\manE, j})$ are given by maps $\alpha_{ij}$ and $\chi_{ij}$ satisfying \eqref{eq relation alpha chi} and also by maps $g_{ij} : \manU_i \cap \manU_j \to \GL(n, \bbC)$ which depend on $\tpsi$ (through the representation $\lambda_j$ over $\manU_j$). We can collect all the transition relations:
\begin{align*}
\Psi_i(a) &= \Psi_j \circ \alpha_{ij}(a),
&
\nabla^0_{i,X} &= \nabla^0_{j,X} + \iota \circ \Psi_j \circ \chi_{ij}(X),
\\
\lambda_j \circ \chi_{ij}(X) &= g_{ij}^{-1} ( X \cdotaction g_{ij} ),
&
\lambda_j \circ \alpha_{ij}(a) &= g_{ij}^{-1} \lambda_i(a) g_{ij},
\\
\Psi_{\manE, i}(s) &= \Psi_{\manE, j}(g_{ij}^{-1} s).
&&
\end{align*}
Using \eqref{eq local hpsi in adapted trivialization} and a partition of unity adapted to the $\manU_i$'s, it is then straightforward to show that the data $(\manU_i, \Psi_i, \nabla_i^0, \Psi_{\manE, i}, \lambda_i)_{i \in I}$, subjected to the previous relations, defines globally the representation $\psi \defeq (\hpsi, \tpsi)$.

\subsection{Atiyah Lie algebroids}

In the case $\lieA$ is the Atiyah Lie algebroid of a principal fiber bundle  $\manP$ with structure group $G$, the representation spaces $\manE$ are vector bundles associated to $\manP$. Here, $\kg$ is the Lie algebra of $G$. It is then convenient to use trivializations for $\lieA$ and $\manE$ constructed from a trivialization of $\manP$. Such a trivialization is defined by a local section $s : \manU \to \manP_\manU$ with
\begin{align*}
\manU \times G & \to \manP_\manU \\
(x,g) &\mapsto s(x) \cdotaction g
\end{align*}
To any $X_x \in T_x \manU$ we associate $\hX_p \defeq T_{s(x)} \raR_g \circ T_x s (X_x) \in T_p \manP$ for $p = s(x) \cdotaction g$. Then $\hX_{p \cdotaction g} = T_p \raR_g (\hX_p)$ for any $g \in G$. Let $\alpha_t(x)$ be the flow of $X_x$, that is $X_x = \left( \tfrac{\dd}{\dd t} \alpha_t(x) \right)_{|t=0}$, then $\hX_p = \left( \tfrac{\dd}{\dd t} s(\alpha_t(x)) \cdotaction g \right)_{|t=0}$.

To any $\gamma : \manU \to \kg$, we can associate two objects. Let $p = s(x) \cdotaction g$. Firstly, let $\hgamma_p \defeq \left( \frac{\dd}{\dd t} s(x) \cdotaction e^{-t \gamma(x)} \cdotaction g \right)_{|t=0} = T_{s(x)} \raR_g \left( \frac{\dd}{\dd t} s(x) \cdotaction e^{-t \gamma(x)} \right)_{|t=0}$. Then $\hgamma \in \Gamma_G(T\manP_\manU)$. Secondly, let $\tgamma(p) \defeq g^{-1} \gamma(x) g$, then $\tgamma \in \Gamma_G(\manP_\manU, \kg)$.

\begin{lemma}
One has $\hgamma = \iota(\tgamma)$ and $\gamma = s^\ast\tgamma$.
\end{lemma}

\begin{proof}
By definition, one has $\iota(\tgamma)_{p} = \left( \frac{\dd}{\dd t} p \cdotaction e^{-t \tgamma(p)} \right)_{|t=0} = \left( \frac{\dd}{\dd t} s(x) \cdotaction g \cdotaction e^{-t g^{-1} \gamma(x) g} \right)_{|t=0} = \left( \frac{\dd}{\dd t} s(x) \cdotaction e^{-t \gamma(x)} \cdotaction g \right)_{|t=0}$.

One has $(s^\ast\tgamma) (x) = \tgamma(s(x)) = \gamma(x)$ since here $p = s(x)$.
\end{proof}

The trivialization of $\Gamma_G(T\manP)$ is then given by the following construction. To any $\kX \in \Gamma_G(T\manP)$ we associate $X = \rho(\kX) \in \Gamma(T\manM)$ (which is defined globally). Then, over $\manU$, one has $\hgamma \defeq \kX|_{\manP_\manU} - \hX \in \ker \rho = \iota(\Gamma_G(\manP_\manU, \kg))$, so that $\hgamma = \iota(\tgamma)$ for a unique $\tgamma \in \Gamma_G(\manP_\manU, \kg)$. Then, over $\manU$, define $\gamma \defeq s^\ast\tgamma : \manU \to \kg$. The trivialization of $\kX$ is denoted by $X \oplus \gamma$. Notice that $X = \rho(\kX)$ does not depend on $s$ in this construction. In the other direction, given $X \oplus \gamma$ with $X \in \Gamma(T\manU)$ and $\gamma : \manU \to \kg$, define $\kX = \hX + \hgamma$ in $\Gamma_G(T\manP_\manU)$.

Let us now consider a second trivialization $s': \manU \to \manP_\manU$. Then there is a unique map $\tg : \manU \to G$ such that $s'(x) = s(x) \cdotaction \tg(x)$. Denote by $X' \oplus \gamma'$ the trivialization of $\kX$. 

\begin{lemma}
One has
\begin{align*}
X' &= X
&\text{and}
&& 
\gamma' &= \tg^{-1} \gamma \tg + \tg^{-1} (\dd \tg)(X).
\end{align*}
\end{lemma}

\begin{proof}
Then as previously noticed, $X' = X = \rho(\kX)$. Let $(t,x) \mapsto \alpha_t(x)$ be the local flow of $X_x$, that is $X_x = \left( \frac{\dd}{\dd t} \alpha_t(x) \right)_{|t=0}$. Any $p \in \manP_\manU$ can be written as $p = s(x) \cdotaction g = s'(x) \cdotaction g'$ with $g = \tg(x) g'$. 

On the one hand, one has
\begin{align*}
\hX'_{p} &= T_{s'(x)} \raR_{g'} \circ T_x s' (X_x)
= \left( \tfrac{\dd}{\dd t} s' (\alpha_t(x)) \cdotaction g' \right)_{|t=0}
= \left( \tfrac{\dd}{\dd t} s (\alpha_t(x)) \cdotaction \tg(\alpha_t(x)) g' \right)_{|t=0}
\\
&= T_{s'(x)} \raR_{g'} \circ T_{s(x)} \raR_{\tg(x)} \circ T_x s(X_x) + T_{s'(x)} \raR_{g'} \left( \tfrac{\dd}{\dd t} s(x) \cdotaction \tg(x) \tg^{-1}(x) \tg(\alpha_t(x)) \right)_{|t=0}
\\
&= T_{s'(x)} \raR_{g'} \circ T_{s(x)} \raR_{\tg(x)} \circ T_x s(X_x) + T_{s'(x)} \raR_{g'} \left( \tfrac{\dd}{\dd t} s'(x) \cdotaction \tg^{-1}(x) \tg(\alpha_t(x)) \right)_{|t=0}
\end{align*}
where in the last term there is the vertical vector field $\left[ \tg^{-1}(x) (\dd \tg)(X_x) \right]^{\manP}_{s'(x)} = \left( \tfrac{\dd}{\dd t} s'(x) \cdotaction e^{t \tg^{-1}(x) \dd\tg(X_x)} \right)_{|t=0}$ on $\manP$ associated to $\tg^{-1}(x) (\dd \tg)(X_x) \in \kg$. Notice also that in the first term, $T_{s(x)} \raR_{\tg(x)}$ is the linear map associated to $p \mapsto p \cdotaction \tg(x)$ with $x$ considered as fixed (the variation along $x$ gives the second term). This implies that $T_{s'(x)} \raR_{g'} \circ T_{s(x)} \raR_{\tg(x)} = T_{s(x)} \raR_{\tg(x) g'} = T_{s(x)} \raR_{g}$.

On the other hand, one has
\begin{align*}
\hgamma'_{p} &=
T_{s'(x)} \raR_{g'}  \left( \tfrac{\dd}{\dd t} s'(x) \cdotaction e^{-t \gamma'(x)} \right)_{|t=0}
\end{align*}
Using $s$, one has $\hX_{p} = T_{s(x)} \raR_{g} \circ T_x s(X_x)$ and 
\begin{align*}
\hgamma_{p} &=
\left( \tfrac{\dd}{\dd t} s(x) \cdotaction e^{-t \gamma(x)} g \right)_{|t=0}
= \left( \tfrac{\dd}{\dd t} s'(x) \cdotaction \tg^{-1}(x) e^{-t \gamma(x)} \tg(x) \tg^{-1}(x) g \right)_{|t=0}
= \left( \tfrac{\dd}{\dd t} s'(x) \cdotaction e^{-t \tg^{-1}(x) \gamma(x) \tg(x)}  g' \right)_{|t=0}
\\
&= T_{s'(x)} \raR_{g'} \left( \tfrac{\dd}{\dd t} s'(x) \cdotaction e^{-t \tg^{-1}(x) \gamma(x) \tg(x)} \right)_{|t=0}
\end{align*}
From $\kX_p = \hX_{p} + \hgamma_{p} = \hX'_{p} + \hgamma'_{p}$, one gets
\begin{align*}
\left( \tfrac{\dd}{\dd t} s'(x) \cdotaction e^{-t \tg^{-1}(x) \gamma(x) \tg(x)} \right)_{|t=0}
&=
\left( \tfrac{\dd}{\dd t} s'(x) \cdotaction e^{-t \gamma'(x)} \right)_{|t=0}
+ \left( \tfrac{\dd}{\dd t} s'(x) \cdotaction e^{t \tg^{-1}(x) \dd\tg(X_x)} \right)_{|t=0}
\end{align*}
which is $-\big(\tg^{-1}(x) \gamma(x) \tg(x)\big)^\manP_{s'(x)} = -\big(\gamma'(x)\big)^\manP_{s'(x)} + \big(\tg^{-1}(x) \dd\tg(X_x)\big)^\manP_{s'(x)}$. By injectivity of the fundamental vertical vector field map at $s'(x)$, this gives the relation.
\end{proof}

Using the general notation, one has $S(X \oplus \gamma) = \nabla^0_X + \iota \circ \Psi(\gamma)$ with $\nabla^0_X = \hX$ and $\Psi(\gamma) = \tgamma$. For the section $s'$, one has $S'(X \oplus \gamma') = \nabla'^0_X + \iota \circ \Psi'(\gamma')$. Let us find $\alpha$ and $\chi$ such that $\Psi(\gamma) = \Psi' \circ \alpha(\gamma)$ and $\nabla^0_X = \nabla'^0_X + \iota \circ \Psi' \circ \chi(X)$. From $S(X \oplus \gamma) = S'(X \oplus \gamma')$, one gets $\nabla'^0_X + \iota \circ \Psi' \circ \chi(X) + \iota \circ \Psi' \circ \alpha(\gamma) = \nabla'^0_X + \iota \circ \Psi'(\tg^{-1} \gamma \tg + \tg^{-1} (\dd \tg)(X))$ so that $\Psi' \circ \alpha(\gamma) = \Psi'(\tg^{-1} \gamma \tg)$ and $\Psi' \circ \chi(X) = \Psi'(\tg^{-1} (\dd \tg)(X))$, so that 
\begin{align*}
\alpha(\gamma) &= \tg^{-1} \gamma \tg
&\text{and}
&&
\chi(X) &= \tg^{-1} (\dd \tg)(X).
\end{align*}

Let $\manE = \manP \times_\ell V$ be a vector bundle associated to $\manP$ for the representation space $(V, \ell)$. The space of smooth sections $\Gamma(\manE)$ is identified with the space $\manF_G(\manP, V)$ of $G$-equivariant maps $\phi : \manP \to V$ satisfying $\phi(p \cdotaction g) = \ell_{g^{-1}} \phi(p)$ for any $p \in \manP$ and $g \in G$. 

Here, we will only consider the natural representation $\psi \defeq (\hpsi, \tpsi)$ of $\Gamma_G(T\manP)$ on $\manF_G(\manP, V)$ defined by the action of vector fields on $\manP$ on functions on $\manP$, $\hpsi(\kX) \cdotaction \phi \defeq \kX \cdotaction \phi$. For any $\kX \in \Gamma_G(T\manP)$ and $\phi \in \manF_G(\manP, V)$, it is easy to check that $\kX \cdotaction \phi \in \manF_G(\manP, V)$.\footnote{Other representations are possible, of the form $\hpsi(\kX) \cdotaction \phi \defeq \kX \cdotaction \phi + \omega^\manE(\kX) \phi$ where $\omega^\manE \in \Omega^1(\manP) \otimes \End(V)$ with $\raR_g^\ast \omega^\manE = \ell_{g^{-1}} \omega^\manE \ell_{g}$ and $\dd \omega^\manE + \tfrac{1}{2} [\omega^\manE, \omega^\manE] = 0$.}

Let us consider a local trivialization of $\manP$ given by a local section $s : \manU \to \manP_\manU$. Then this local trivialization can be used to write any $\phi \in \manF_G(\manP, V)$ as a local map $\varphi \defeq s^\ast \phi : \manU \to V$. Let $\lambda$ be the infinitesimal representation of $\kg$ on $V$ induced by $\ell$: $\lambda(a) v = \left( \tfrac{\dd}{\dd t} \ell_{e^{t a}} v \right)_{|t=0}$ for any $a \in \kg$ and $v \in V$. 

\begin{lemma}
For any $X \in \Gamma(T\manU)$, $\gamma : \manU \to \kg$, and $\phi \in \manF_G(\manP, V)$ with $\varphi = s^\ast \phi$, one has
\begin{align*}
s^\ast (\hX \cdotaction \phi)(x) &= (X \cdotaction \varphi)(x),
&
s^\ast (\hgamma \cdotaction \phi)(x) &= \lambda(\gamma(x)) \varphi(x).
\end{align*}
The local expression of the representation $\psi$ is then 
\begin{align*}
\hpsi(\nabla^0_X + \iota \circ \Psi(\gamma)) \phi 
&\locto 
(X \oplus \gamma)\cdotaction \varphi 
= X\cdotaction \varphi + \lambda(\gamma) \varphi, 
\end{align*}
so that $\mrA = 0$.
\end{lemma}

\begin{proof}
Let $\alpha_t(x)$ be the flow of $X_x$. Then $s^\ast (\hX \cdotaction \phi)(x) = (\hX \cdotaction \phi)(s(x)) = \left( \tfrac{\dd}{\dd t} \phi (s(\alpha_t(x))) \right)_{|t=0} = \left( \tfrac{\dd}{\dd t} \varphi (\alpha_t(x)) \right)_{|t=0} = (X \cdotaction \varphi)(x)$. In the same way, $s^\ast (\hgamma \cdotaction \phi)(x) = (\hgamma \cdotaction \phi)(s(x)) = \left( \frac{\dd}{\dd t} \phi(s(x) \cdotaction e^{-t \gamma(x)}) \right)_{|t=0} = \left( \frac{\dd}{\dd t} \ell_{e^{t \gamma(x)}} \phi(s(x)) \right)_{|t=0} = \lambda(\gamma(x)) \varphi(x)$.
\end{proof}

Since $\ell$ is defined at the level of $G$, it does not depend on $x \in \manU$, so that $X \cdotaction \lambda(\gamma) - \lambda(X \cdotaction \gamma) = 0$ for any $X$ and $\gamma$. Since $\mrA = 0$, we have here the local description of $\manE$ adapted to the local description of $\Gamma_G(T\manP)$ and the representation $\psi$.

\medskip
Consider a second trivialization given by a local section $s' : \manU \to \manP_\manU$ with $s' = s \cdotaction \tg$ where $\tg : \manU \to G$. Then $\varphi' \defeq s'^\ast \phi = \ell_{\tg^{-1}} \varphi$.

\begin{lemma}
One has $s'^\ast (\kX \cdotaction \phi) = \ell_{\tg^{-1}} s^\ast (\kX \cdotaction \phi)$.
\end{lemma}

\begin{proof}
This computation looks very much like the similar computation for a covariant derivative with $\gamma$ playing the role of the connection $1$-form. Writing $\kX|_{\manP_\manU} = \hX' + \hgamma'$ in the trivialization $s'$, on the one hand one has $s'^\ast (\hX' \cdotaction \phi) = X \cdotaction \varphi' = X \cdotaction (\ell_{\tg^{-1}} \varphi) = \ell_{\tg^{-1}} X \cdotaction \varphi + \ell_{\tg^{-1}} \lambda( \tg \dd \tg^{-1}(X) ) \varphi$. On the other hand, $s'^\ast (\hgamma' \cdotaction \phi) = \lambda(\gamma') \varphi' = \lambda( \tg^{-1} \gamma \tg + \tg^{-1} \dd \tg(X) ) \ell_{\tg^{-1}} \varphi = \ell_{\tg^{-1}} \lambda(\gamma) \varphi - \ell_{\tg^{-1}} \lambda( \tg \dd \tg^{-1}(X) ) \varphi$. With $s'^\ast (\kX \cdotaction \phi) = s'^\ast (\hX' \cdotaction \phi) + s'^\ast (\hgamma' \cdotaction \phi)$, we get the result.
\end{proof}

\bibliographystyle{plainnat}
\bibliography{Gauge-theories-Lie-algebroids}
\addcontentsline{toc}{section}{References}

\end{document}